\documentclass[a4paper, dvipsnames]{ustthesis}
\usepackage[square,numbers]{natbib}
\usepackage[T1]{fontenc}

\usepackage{fancyhdr}
\usepackage{setspace}

\usepackage{titlesec}

\titleformat{\chapter}[display]
{\bfseries\Huge\raggedright}
{\LARGE\chaptertitlename~\thechapter}
{2ex}
{}
[] 

\titleformat{name=\chapter, numberless}[block]
{\centering\bfseries\huge}
{}
{0pt}
{}

\title{Leveraging Graph Decompositions for Faster Program Analysis and Compiler Optimization}  \author{Kerim Kochekov}     \degree{\PhD}             \stage{\Thesis}              \subject{Computer Science and Engineering} \department{Department of Computer Science and Engineering}       \makeatletter
\newcommand{\advisoraffiliation}[1]{\renewcommand{\@membera}{\@member{\begin{tabular}[t]{@{}c@{}}\@advisor, Thesis Supervisor\\[0.5ex] \normalsize #1\end{tabular}}}}
\let\oldmember\member
\renewcommand{\member}[1]{\oldmember{\begin{tabular}[t]{@{}c@{}}#1\end{tabular}}}
\newcommand{\memberaffiliation}[1]{\\[0.5ex] \normalsize #1}
\makeatother
\advisor{Prof. Amir Kafshdar Goharshady}     \advisoraffiliation{Department of Computer Science, University of Oxford}

\member{Prof. Jiasi Shen, Thesis Supervisor\memberaffiliation{Department of Computer Science and Engineering, HKUST}}

    \depthead{Prof. Xiaofang Zhou}     \defencedate{2026}{11}{12}

\usepackage[cal=cm,bb=ams,scr=boondoxo]{mathalfa} \usepackage{bibentry}
\usepackage[hidelinks, pdfpagelabels]{hyperref}
\usepackage{makecell}
\usepackage{rotating}
\usepackage{mathtools}
\usepackage{nicefrac}
\usepackage{float}
\usepackage{amscd}
\usepackage{amsthm}
\usepackage{verbatim}
\usepackage{tikz}
\usepackage{pgfplots}
\pgfplotsset{compat=1.18}

\usetikzlibrary{calc, matrix, shapes, arrows, positioning, decorations.pathreplacing, backgrounds}
\usetikzlibrary{shapes.geometric, fit}
\usetikzlibrary{arrows.meta}
\usepackage[many]{tcolorbox}
\usepackage{color,colortbl}
\usepackage{adjustbox}
\usepackage{changepage}
\usepackage{framed}
\tikzstyle{box_nofill}=[rectangle,draw]
\tikzstyle{box_fill1}=[rectangle,draw,fill=asparagus!50,minimum size=1.4em]
\tikzstyle{box_fill2}=[rectangle,draw,fill=babyblueeyes!50,minimum size=1.4em]

\usepackage{upgreek}

\usepackage[utf8]{inputenc}
\usepackage[T1]{fontenc}
\usepackage{xspace}

\usepackage{amssymb}
\usepackage{stmaryrd}
\DeclareSymbolFont{stmry}{U}{stmry}{m}{n}
\SetSymbolFont{stmry}{bold}{U}{stmry}{m}{n}

\usepackage{etoolbox}
\usepackage{bm}
\usepackage{textcomp}
\usepackage{tabto}
\usepackage{thm-restate}
\usepackage{blkarray}
\usepackage{refcount}

\usepackage{caption}

\usepackage{xcolor}
\def\BibTeX{{\rm B\kern-.05em{\sc i\kern-.025em b}\kern-.08em
    T\kern-.1667em\lower.7ex\hbox{E}\kern-.125emX}}

\usepackage{svg}

\usepackage[ruled,linesnumbered,algo2e]{algorithm2e}

\providecommand{\Comment}[1]{\tcp*[f]{#1}}
\providecommand{\Call}[2]{\textsc{#1}(#2)}

\definecolor{gray}{rgb}{0.3, 0.3, 0.3}

\usepackage{listings}
\usepackage{pgf}
\usepackage{graphicx}
\usepackage{dashbox}
\usepackage{float}
\usepackage{syntax}
\usepackage{hhline, booktabs}
\usepackage{array,multirow}	
\usepackage{tablefootnote}
\usepackage{cleveref}
\usepackage{subcaption}

\usepackage{paralist}
\usepackage{lscape}

\usepackage{amsmath}

\usepackage{thmtools}
\usepackage{thm-restate}

\theoremstyle{plain}
\newtheorem{namedtheorem}{Theorem}

\newtheoremstyle{noparens}{}{}{\itshape}{}{\bfseries}{.}{ }{\thmname{#1}\thmnumber{ #2}\thmnote{ {(\mdseries #3)}}}

\theoremstyle{noparens}
\newtheorem{theorem}[namedtheorem]{Theorem}

\newtheorem{proposition}{Proposition}

\newtheorem*{fact*}{Fact}

\newtheorem{corollary}{Corollary}
\newtheorem{lemma}{Lemma}

\newtheorem{definition}{Definition}
\newtheorem{example}{Example}
\theoremstyle{remark}

\newtheorem*{remark*}{Remark}

\newcommand{\para}[1]{\smallskip\noindent\textbf{\mdseries\textsc{#1.}}}
\renewcommand{\paragraph}[1]{\para{#1}}

\usepackage{listings}
\definecolor{codegreen}{rgb}{0,0.6,0}
\definecolor{codegray}{rgb}{0.5,0.5,0.5}
\definecolor{codepurple}{rgb}{0.58,0,0.82}
\definecolor{backcolour}{rgb}{0.95,0.95,0.92}
\definecolor{gruen}{rgb}{0.0, 0.5, 0.0}
\definecolor{rot}{rgb}{1.0, 0.13, 0.32}

\usepackage{enumitem}
\newlist{mycompactitem}{itemize}{3} \setlist[mycompactitem]{leftmargin=0em,label=\textbullet, nosep}
\newlist{mycompactenum}{enumerate}{3} \setlist[mycompactenum]{leftmargin=.6em,label=\textnormal{(\arabic*)},nosep}

\usepackage{pdfrender}

\lstdefinestyle{smtlib-style}
{
  language=Lisp,
  frame=single,
  keywordstyle = [1]{\color{Gray}},
  keywordstyle = [2]{\color{Blue}},
  otherkeywords = {;,<<,>>,++},
  morekeywords = [1]{;},
  keywords = [2]{define-fun, define-literal, define-let, define, declare-sort, declare-fun, LINE, (, )},
  numbers=left,
  numberstyle=\tiny,
  numbersep=5pt,
  xleftmargin=10pt,
  framexleftmargin=10pt,
  escapechar=|!,
}

\definecolor{keywordcolor}{rgb}{0.7, 0.1, 0.1}   \definecolor{tacticcolor}{rgb}{0.0, 0.1, 0.6}    \definecolor{commentcolor}{rgb}{0.4, 0.4, 0.4}   \definecolor{symbolcolor}{rgb}{0.0, 0.1, 0.6}    \definecolor{sortcolor}{rgb}{0.1, 0.5, 0.1}      \definecolor{attributecolor}{rgb}{0.7, 0.1, 0.1} 

\lstdefinelanguage{lean}{
  morekeywords={def,theorem,example,axiom,constant,inductive,structure,namespace,variable,universe,forall,exists},
  sensitive=true,
  morecomment=[l]{--},
  morestring=[b]{"},
  escapeinside={<@}{@>},
}

\lstdefinestyle{leanstyle}{
  language=lean,
  mathescape=true,
  commentstyle=\color{green!50!black},
  keywordstyle=\color{blue},
  stringstyle=\color{orange},
  showstringspaces=false,
  breaklines=true,
  frame=single,
  numbers=left,
  numberstyle=\tiny,
  numbersep=5pt,
  xleftmargin=10pt,
  framexleftmargin=10pt,
}

\renewcommand\thmcontinues[1]{Continued}

\usepackage{todonotes}

\tcbuselibrary{skins, breakable}

\newtcolorbox{doublebox}{
  enhanced,
  colback=lightgray!10,     }

\theoremstyle{plain}

\newcommand*\halfcirc[1][1ex]{\begin{tikzpicture}
  \draw[fill] (0,0)-- (90:#1) arc (90:270:#1) -- cycle ;
  \draw (0,0) circle (#1);
  \end{tikzpicture}}

\newcommand*\fullcirc[1][1ex]{\begin{tikzpicture}
  \draw[fill] (0,0) circle (#1);
  \end{tikzpicture}}

\newcommand*\emptycirc[1][1ex]{\begin{tikzpicture}
  \draw (0,0) circle (#1);
  \end{tikzpicture}}

\newcommand{\mixedType}{\halfcirc[0.06]}
\NewDocumentCommand{\patch}{o o}{\ensuremath{p^{\mixedType}\IfValueT{#1}{_{#1\IfValueT{#2}{, #2}}}\xspace}}

\newcommand{\strictType}{\fullcirc[0.06]}
\NewDocumentCommand{\patchS}{o o}{\ensuremath{p^{\strictType}\IfValueT{#1}{_{#1\IfValueT{#2}{, #2}}}\xspace}}

\newcommand{\relaxedType}{\emptycirc[0.06]}
\NewDocumentCommand{\patchR}{o o}{\ensuremath{p^{\relaxedType}\IfValueT{#1}{_{#1\IfValueT{#2}{, #2}}}\xspace}}

\NewDocumentCommand{\patchFull}{o o}{\ensuremath{\textbf{P}^{\,\mixedType}\IfValueT{#1}{_{#1\IfValueT{#2}{, #2}}}\xspace}}

\NewDocumentCommand{\patchSFull}{o o}{\ensuremath{\textbf{P}^{\,\strictType}\IfValueT{#1}{_{#1\IfValueT{#2}{, #2}}}\xspace}}

\NewDocumentCommand{\patchRFull}{o o}{\ensuremath{\textbf{P}^{\,\relaxedType}\IfValueT{#1}{_{#1\IfValueT{#2}{, #2}}}\xspace}}

\newcommand\restr[2]{{\left.\kern-\nulldelimiterspace #1 \vphantom{\big|} \right|_{#2} }}

\newcommand{\pw}{\textup{pw}}

\usetikzlibrary{shapes,arrows,positioning,calc,decorations.pathreplacing}

\newlength{\txBoxWidth}
\newlength{\txRowHeight}
\newlength{\txTotalHeight}
\newcommand{\txBox}[7][.]{\begin{scope}[shift={({\txBoxWidth*1.1*#6},{-\txTotalHeight*1.2*#7})}]
        \fill[#5!15] (0,0) rectangle (\txBoxWidth,-\txTotalHeight);
        \draw[color=\ifx.#1black\else#1\fi] (0,0) rectangle (\txBoxWidth,-\txTotalHeight);
        
        \draw[color=\ifx.#1black\else#1\fi] (0,-\txRowHeight) -- (\txBoxWidth,-\txRowHeight);
        \draw[color=\ifx.#1black\else#1\fi] (0,-2*\txRowHeight) -- (\txBoxWidth,-2*\txRowHeight);
        
        \node[anchor=west] at (-0.1,-0.5*\txRowHeight) {\scriptsize #2};
        \node[anchor=west] at (-0.1,-1.5*\txRowHeight) {\scriptsize #3};
        \node[anchor=west] at (-0.1,-2.5*\txRowHeight) {\scriptsize #4};
    \end{scope}
}

\newcommand{\regexp}{\rho}
\newcommand{\add}{\oplus}
\newcommand{\mult}{\otimes}
\newcommand{\kstar}{\circledast}
\newcommand{\zero}{\overline{0}}
\newcommand{\one}{\overline{1}}
\newcommand{\alg}{(A, \add, \mult, \kstar, \zero, \one)}
\newcommand{\sem}[1]{\llbracket #1 \rrbracket }
\newcommand{\bottom}{\perp}
\newcommand{\emptystring}{\epsilon}
\newcommand{\paths}[1]{\langle #1 \rangle}
\newcommand{\super}[1]{\widehat{#1}}
\newcommand{\bags}{\mathcal{B}}
\newcommand{\level}{\lambda}
\usepackage{makecell}
\newcommand{\tw}{\tau}
\newcommand{\td}{d}
\usepackage{listings}     \usepackage{subcaption}   \usepackage{xcolor}       

\newcommand{\minisat}{\textsf{MiniSat}}
\newcommand{\svcomp}{\textsf{SV-COMP}}
\newcommand{\kw}[1]{\textcolor{blue}{\textbf{\texttt{#1}}}}
\newcommand{\ent}[1]{\lceil #1 \rceil}
\newcommand{\ext}[1]{\lfloor #1 \rfloor}
\renewcommand{\t}{\textsf{t}}
\newcommand{\true}{\textsf{true}}
\newcommand{\false}{\textsf{false}}
\newcommand{\anc}{T^{\uparrow}}
\newcommand{\dec}{T^{\downarrow}}

\newcommand{\SA}{\texttt{SA}\xspace}
\newcommand{\LCS}{\texttt{LCS}\xspace}
\newcommand{\FMBR}{\texttt{FMBR}\xspace}
\newcommand{\XThC}{\texttt{X3C}\xspace}

\newcommand{\pds}{\mathcal{S}}
\newcommand{\semiring}{\mathcal{D}}
\newcommand{\semiringSet}{D}
\newcommand{\pdsstates}{S}
\newcommand{\pdsstk}{\Gamma}
\newcommand{\pdstrans}{\Delta}
\newcommand{\pdsmove}{\hookrightarrow}
\newcommand{\wt}{\text{wt}}
\newcommand{\pathss}{\text{Paths}}
\newcommand{\reach}{\text{Reach}}

\newcommand{\PTIME}{\textit{\textbf{P}}\xspace}
\newcommand{\NP}{\textit{\textbf{NP}}\xspace}
\newcommand{\XP}{\textit{\textbf{XP}}\xspace}
\newcommand{\FPT}{\textit{\textbf{FPT}}\xspace}

\newcommand{\func}{\texttt{F}}
\newcommand{\param}{\eta}

\newcommand{\br}{~\textbf{|}~}
\newcommand{\seq}{\cdot}

\newcommand{\progs}{\text{Prog}}
\newcommand{\reOrd}{\pi}
\newcommand{\linearize}{\text{Linear}}
\newcommand{\brFa}{\text{BrFactor}}
\newcommand{\brID}{\text{BrID}}
\newcommand{\neDe}{\text{Dep}}

\newcommand{\Ebren}{E^\text{en}}
\newcommand{\Ebrex}{E^\text{ex}}
\newcommand{\Eseq}{E^{\text{seq}}}
\newcommand{\brtext}{\textbf{br}}
\newcommand{\lab}{\text{Lab}}
\newcommand{\BG}{\text{BrGraph}}

\newcommand{\score}{\text{Score}}
\newcommand{\reg}{\text{Region}}
\newcommand{\emptysgn}{[]}

\definecolor{cbUltra}{RGB}{81,81,255}      \definecolor{cbMagenta}{RGB}{255,81,255}   \definecolor{cbCyan}{RGB}{81,255,255}      \definecolor{cbGreen}{RGB}{81,255,81}      \definecolor{cbYellow}{RGB}{255,255,81}    \definecolor{cbRed}{RGB}{255,81,81}        \definecolor{cbGrayFill}{RGB}{200,200,200}     \definecolor{cbGrayOutline}{RGB}{230,230,230}     \definecolor{cbGrayText}{RGB}{100,100,100}     
\definecolor{azure(web)(azuremist)}{rgb}{0.94, 1.0, 1.0}
\definecolor{ashgrey}{rgb}{0.7, 0.75, 0.71}
\definecolor{almond}{rgb}{0.94, 0.87, 0.8}
\definecolor{bleudefrance}{rgb}{0.19, 0.55, 0.91}
\definecolor{blue(pigment)}{rgb}{0.2, 0.2, 0.6}
\definecolor{bostonuniversityred}{rgb}{0.8, 0.0, 0.0}
\definecolor{burgundy}{rgb}{0.5, 0.0, 0.13}
\definecolor{coolblack}{rgb}{0.0, 0.18, 0.39}
\definecolor{britishracinggreen}{rgb}{0.0, 0.26, 0.15}
\definecolor{airforceblue}{rgb}{0.36, 0.54, 0.66}
\definecolor{azure(colorwheel)}{rgb}{0.0, 0.5, 1.0}
\definecolor{ao(english)}{rgb}{0.0, 0.5, 0.0}
\definecolor{cbblue}{RGB}{0,114,178}   
\definecolor{cbred}{RGB}{214,94,0}
\definecolor{black}{RGB}{0,0,0}
\definecolor{gray}{RGB}{100,100,100}

\lstdefinestyle{pythonstyle}{
  language=Python,
  basicstyle=\ttfamily\normalsize\color{black},
  keywordstyle=\color{britishracinggreen}\bfseries,
  stringstyle=\color{cbblue},
  commentstyle=\color{gray},
  showstringspaces=false, 
  breaklines=true,
  tabsize=2,
  numbers=left,
  numberstyle=\scriptsize\color{black}\ttfamily, 
  numbersep=3pt,                      
  literate={+}{{\bfseries\textcolor{burgundy}{+}}}1
           {-}{{\bfseries\textcolor{burgundy}{-}}}1
           {*}{{\bfseries\textcolor{burgundy}{*}}}1
           {/}{{\bfseries\textcolor{burgundy}{/}}}1
           {=}{{\bfseries\textcolor{burgundy}{=}}}1
           {+=}{{\bfseries\textcolor{burgundy}{+=}}}1
           {-=}{{\bfseries\textcolor{burgundy}{-=}}}1
           {*=}{{\bfseries\textcolor{burgundy}{*=}}}1
           {/=}{{\bfseries\textcolor{burgundy}{/=}}}1,
  mathescape=true
}

\newenvironment{myitemize}{
    \begin{itemize}[noitemsep,topsep=0pt,parsep=0pt,partopsep=0pt,leftmargin=*]
}{
    \end{itemize}
}

\newenvironment{myenumerate}{
    \begin{enumerate}[noitemsep,topsep=0pt,parsep=0pt,partopsep=0pt,leftmargin=*]
}{
    \end{enumerate}
}

\newif\ifisFullPaper
\isFullPaperfalse

\newif\ifaddedhighlight
\addedhighlighttrue 
\ifaddedhighlight
  
\else
  
\fi

\newif\ifremovedhighlight
\removedhighlighttrue
\ifremovedhighlight
  \newcommand{\removed}[1]{}
  \else
  \newcommand{\removed}[1]{#1}
\fi

\newcommand{\mayberemoved}[1]{}

\definecolor{asparagus}{rgb}{0.53, 0.66, 0.42}
\definecolor{babyblueeyes}{rgb}{0.63, 0.79, 0.95}

\definecolor{amazonorange}{HTML}{FF9900}
\usepackage{array, booktabs}
\usepackage{caption}
\DeclareCaptionFont{blue}{\color{LightSteelBlue3}}

\usetikzlibrary {shapes.callouts}

\newtcolorbox{GreenBox}[2][]{enhanced,
    colback = asparagus!5!white,
    colframe = asparagus!75!black, 
    arc = 2mm, outer arc = 1mm, 
    fonttitle = \large\textbf, 
    title = #2,
    #1}

\newtcolorbox{BlueBox}[2][]{enhanced,
    colback = blue!5!white,
    colframe = babyblueeyes!75!black, 
    arc = 2mm, outer arc = 1mm, 
    fonttitle = \large\textbf, 
    title = #2,
    #1}

\definecolor{codegreen}{rgb}{0,0.6,0}
\definecolor{codegray}{rgb}{0.5,0.5,0.5}
\definecolor{codepurple}{rgb}{0.58,0,0.82}
\definecolor{backcolour}{rgb}{0.95,0.95,0.92}

\usepackage{dashbox}
\usepackage{paralist}
\usepackage{lscape}

\usepackage{lmodern}
 
\AtBeginDocument{\pdfstringdefDisableCommands{\def\nbi{}}}

\newcommand{\chapterpublication}[1]{\noindent This chapter is based on the following publication:
    \begin{itemize}[leftmargin=*,topsep=1.5em,itemsep=0pt,parsep=0pt,partopsep=0pt]
        \item #1
    \end{itemize}
    \clearpage
}

\let\textspace\relax
\let\textspaceundo\relax

\begin{document}
\makeatletter
\immediate\write\@auxout{\string\citation{thesis-bibliography-options}}
\makeatother
\maketitle

\singlespacing
\abstract
\endabstract
Parameterized complexity offers a principled way to tackle computationally hard problems by exploiting structural properties of inputs. This thesis applies this framework to program analysis, formal verification, and compiler optimization, focusing on graph-based representations of programs such as control-flow and call graphs.

On the program analysis side, we leverage structural parameters such as treewidth and treedepth to design fixed-parameter tractable algorithms within the Algebraic Program Analysis (APA) framework. We present an efficient on-demand APA approach that answers multiple source--target queries by combining tree decompositions with centroid decompositions, avoiding the treewidth blowup present in prior work and significantly improving runtime performance.

On the compiler optimization side, we study function merging for binary-size reduction. We introduce a generalized formulation that allows semantics-preserving reordering of branches, enabling more flexible matching between functions. While this generalization makes the problem NP-hard, we analyze it using parameterized complexity and identify key parameters, including branching factor and nesting depth, that govern tractability.

Extending our structural approach to formal verification, we bridge the gap in SAT-based program analysis between theoretically efficient dynamic programming and practically fast conflict-driven clause learning (CDCL). By proving that control-flow graphs of structured programs possess bounded treedepth, we introduce a novel treedepth-guided CDCL algorithm. This hybrid method achieves both practical efficiency and worst-case runtime guarantees that are linear in instance size and exponential only in treedepth.

Overall, this thesis demonstrates how exploiting structural parameters enables efficient algorithms across program analysis, verification, and compiler optimization, bridging theory and practical performance improvements.
\newpage
\doublespacing
\authorise

\onehalfspacing
\acknowledgments
I am deeply grateful to have had Amir Goharshady as my PhD supervisor. His guidance, support, and mentorship have been invaluable throughout my PhD journey. I am grateful for his insightful feedback, encouragement, and patience, which have helped me grow both academically and personally. Discussing history, cultural differences, and life with him has been a privilege, and I am thankful for the opportunity to learn from him. I also thank him for inviting me to Oxford for a research visit, which was an unforgettable experience.

I am equally grateful to my co-supervisor, Jiasi Shen, for her consistent support throughout my time at HKUST. I would also like to thank the members of my PhD qualifying examination committee: Mordecai J. Golin, Chunsheng Ding, and Pedro Sander; my thesis proposal committee: Zhou Mingxun and Zihan Zhang; and my thesis committee: Hai Zhang, Zhou Mingxun, Sunil Arya, Sandip Das, and Maximilian Nitzschner.

I am thankful to my collaborators, including Ahmed Zaher, Giovanna Kobus Conrado, Tian Shu, Yun Chen Tsai, Mohsen Alambardar Meybodi, and Harshit Jitendra Motwani.

I am proud to be a part of the ALPACAS group and appreciate the support from my colleagues: Sergei Novozhilov, Soroush Farokhnia, Togzhan Barakbayeva, Jonas Ballweg, Xuran Cai, Zhuo Cai, Pavel Hudec, Hitarth Singh, Chun Kit Lam, Pingjiang Li, Richard Magambo, and Zhaorun Lin.

I owe a profound debt of gratitude to my parents, Kochek Arazov and Ogulgerek Toytyyeva. They have been my unwavering pillars of support, always prioritizing my education and well-being above all else. Their sacrifices and encouragement have been the foundation of my academic journey, and I am forever grateful for their love and guidance. I am also thankful to my siblings, Kemal, Tylla, and Kasym, for their constant support and encouragement throughout my academic journey. Their belief in me has been a source of strength and motivation.

I must also express my deepest appreciation to my wife, Jeren Annagurbanova. This journey would not have been possible without her. Her belief in me has been a constant source of motivation, and I am profoundly grateful for her presence in my life.

Finally, I gratefully acknowledge the financial support provided by the Hong Kong PhD Fellowship Scheme (HKPFS) throughout my doctoral studies. I also acknowledge a Research Travel Grant from the Hong Kong Research Grants Council and PAC funding from SIGPLAN for conference attendance and paper presentation.

\endacknowledgments
\clearpage

\singlespacing
\tableofcontents
\clearpage
\onehalfspacing

\listoffigures
\listoftables

\chapter{Introduction}
\label{chp:intro}
Static program analysis, formal verification, and compiler optimization are central to the development of reliable and efficient software. Static analysis derives information about a program without executing it, formal verification seeks mathematical guarantees that the program satisfies a specification, and compiler optimization transforms the program to improve properties such as execution time or binary size while preserving its behavior. Although their objectives differ, all three areas face a common obstacle: algorithms that reason precisely about program behavior can be prohibitively expensive on large codebases. This is especially problematic for safety-critical systems, where both correctness and computational efficiency are essential.

This thesis investigates how the structural properties of programs can be used to overcome this obstacle. In particular, program representations such as control-flow and call graphs are not arbitrary graphs: for structured programs, they often admit sparse, tree-like decompositions~\cite{thorup1998all,ifds,krause2013optimal}. We use parameterized complexity to turn this structure into efficient algorithms for three problems: answering repeated static-analysis queries, merging similar functions to reduce binary size, and solving SAT instances arising from software verification. These application areas are introduced below.

\section{Static Program Analysis}
Static program analysis infers program properties without running it. It supports bug detection, security analysis, compiler optimization, and verification by computing information about the values and states that may occur at different program points. Because exact reasoning is often infeasible, analyzers balance precision against cost. An analysis that is too coarse produces unhelpful results, whereas one that is too expensive cannot scale to real software.

Scalability is particularly important because industrial codebases may contain millions or even billions of lines of code~\cite{ivankovic2019code}. Moreover, many applications require answers to numerous related questions about the same program. Recomputing a whole-program analysis for every pair of program points wastes the work shared by these queries. This motivates the on-demand setting studied in this thesis: the program is preprocessed once, after which individual analysis queries should be answered quickly. Our approach exploits the low treewidth of control-flow graphs and the low treedepth of call graphs to obtain fast query algorithms without sacrificing the generality of the underlying algebraic analysis framework.

\section{Compiler Optimization}
Compiler optimization transforms source code or an intermediate representation to produce faster or smaller executable code while preserving program semantics. Common transformations include function inlining, loop unrolling, dead-code elimination, and function merging. This thesis focuses on function merging, a binary-size optimization that identifies similar functions and replaces them with a shared implementation. Conventional approaches compare fixed linearizations of the input functions and may therefore miss profitable matches. We study a more flexible formulation that permits semantics-preserving branch reordering before alignment, and we use structural parameters of the functions to determine when the resulting optimization problem is tractable.

\section{Formal Verification}
Formal verification uses mathematical techniques to determine whether a program satisfies a specification. A widely used approach translates a verification condition into a Boolean satisfiability (SAT) instance and invokes a SAT solver. Modern conflict-driven clause learning (CDCL) solvers are highly effective in practice, but their worst-case running time remains exponential. In contrast, dynamic-programming algorithms can solve SAT in linear time on graphs of bounded width, yet such algorithms are often less competitive in practice. This creates a gap between algorithms with strong theoretical guarantees and solvers that perform well on real instances.

Chapter~\ref{chp:sat} addresses this gap by using the structure of the program to guide CDCL itself. For structured programs, we construct in linear time a treedepth decomposition of the control-flow graph whose depth is bounded in terms of the program size and nesting depth. For local SAT encodings, in which variables and clauses are associated with the same or adjacent program points, this structure transfers to the primal graph of the SAT formula. A preorder traversal of the resulting treedepth decomposition then determines the CDCL decision order. The resulting algorithm retains conflict-driven clause learning while achieving a running time that is linear in the formula size and exponential only in the treedepth.

\section{Parameterization}
A major difficulty is that the problems studied in this thesis are computationally hard in general. Parameterized complexity provides a framework for isolating the features of an input that govern this difficulty. Instead of expressing the running time solely as a function of the total input size, a parameterized analysis separates that size from parameters such as treewidth, treedepth, branching factor, and nesting depth. This makes it possible to obtain efficient algorithms for structurally restricted instances even when the unrestricted problem is intractable.

As a branch of computer science, parameterized complexity is relatively new. Its early concepts began in 1984 with work by Gurevich, Stockmeyer, and Vishkin~\cite{gurevich1984solving}. They demonstrated that many difficult (NP-hard) problems could be solved efficiently if the graph had a ``tree-like'' structure. In the years that followed, other researchers began applying this ``parameter'' approach to different theoretical problems. The field truly began to take shape in 1990 when Downey and Fellows started working together. Through many papers, they defined this new area of complexity theory. Their work eventually led to the publication of their first book~\cite{paramcplxty}, which organized all these ideas into a single, unified foundation for the field. One of the most popular tools in this field is treewidth, which is used to measure how closely a graph resembles a tree. This concept is so fundamental that different researchers discovered it independently several times, even before the field of parameterization was officially formed. As examples of this, we highlight the following milestones in the development of treewidth and related concepts:
\begin{itemize}
    \item Between 1984 and 2004, Robertson and Seymour published twenty important papers~\cite{robertson1983graph, robertson1984graph, robertson1986graph} that established the basic rules for treewidth and the related ``pathwidth''.
    \item Algorithmic Standards: In 1988, Bodlaender~\cite{bodlaender1988dynamic} introduced a method for using dynamic programming on these types of graphs. This technique is still the standard way to create efficient algorithms based on treewidth today.
    \item In the same year, another important measure, ``treedepth'', was introduced, which describes how much a graph looks like a ``star'' shape. Early research by Pothen in 1988~\cite{pothen1988complexity} was a key step in this area, proving that finding the treedepth of a graph is an NP-complete problem and that treewidth is a lower bound for treedepth.
    \item In 1996, Bodlaender~\cite{bodlaender1996efficient} proved that determining the treewidth of a graph is an NP-complete problem. However, he also developed an algorithm that can compute the treewidth in linear time for any fixed value of $k$, making it a fixed-parameter tractable problem with respect to treewidth.
\end{itemize}

Much of this interest comes from practical applications. Because many graphs found in the real world naturally follow the parameters mentioned above, there is a strong professional interest in creating new techniques and algorithms for them. A major milestone occurred in 1998 when Thorup~\cite{thorup1998all} showed that control-flow graphs for structured programs (those that do not use ``goto'') possess a small treewidth. This finding allowed him to solve the register allocation problem in linear time, even though it is traditionally an NP-complete task. This discovery sparked a surge of research into the parameterized complexity of problems over program graphs. In this thesis, we build on that foundation across static program analysis, formal verification, and compiler optimization.

\section{Outline}
The remainder of the thesis develops this structural approach from general algorithmic foundations to applications in program analysis, compiler optimization, and formal verification. The chapters are organized as follows.

Understanding data relationships within programs typically requires analyzing the program's control flow. Representing this flow as a graph provides a powerful abstraction for static analysis. More specifically, the control-flow graph (CFG) representation of programs, introduced by Allen~\cite{cfgs}, forms the basis for many static analysis techniques. Consequently, our proposed approaches rely heavily on the CFG representation. In Chapter~\ref{chp:pa}, we introduce the necessary background on graph theory, complexity classes, and parameterized complexity. As an application of these concepts, we present a parameterized complexity analysis of the Vertex Cover problem and its variants, which serves as a foundation for our later work. We then introduce structural parameters relevant to program representations, including treewidth, treedepth, branching factor, and nesting depth. These parameters recur throughout the algorithms for static program analysis, compiler optimization, and formal verification developed in the subsequent chapters.

Chapter~\ref{chp:spfa} studies on-demand arbitrary-pair shortest-path queries. We show that queries can be answered efficiently when the graph has bounded treewidth. Our algorithm combines a tree decomposition of the graph with a centroid decomposition of the decomposition tree. After preprocessing, it answers each query in time linear in the treewidth and therefore in constant time when the treewidth is fixed.

In Chapter~\ref{chp:apa}, we consider an on-demand setting for Algebraic Program Analysis (APA): the program is given in the input and can be preprocessed. The analysis has to then answer a large number of on-line queries, each providing a pair $(s, t)$ of program lines which are the start and end points of the query, respectively. The goal is to avoid the significant cost of running a fresh APA instance for each query. Our main contribution is a series of algorithms that, after a lightweight preprocessing of $\mathcal{O}(n \cdot \log n \cdot k)$, answer each query in $\mathcal{O}(k)$ time. Our preprocessing phase achieves almost the same asymptotic complexity as a single traditional APA query, differing only by a sub-logarithmic factor. Following this, every subsequent query is answered instantly---using a constant number of algebraic operations. We achieve this remarkable speedup by relying on certain structural sparsity properties of control-flow and call graphs (CFGs and CGs).

In Chapter~\ref{chp:fm}, we introduce a generalized formulation of function merging that allows semantics-preserving reordering of branches. By permitting branch reordering within each function, we enable more flexible matching and improved merging. We show that this generalized problem is \textit{\textbf{NP}}-hard, and we therefore analyze it through the lens of parameterized complexity, focusing on two natural parameters: the \emph{branching factor} and the \emph{nesting depth} of the input functions.

In Chapter~\ref{chp:sat}, we study how the structural properties of programs can be exploited in SAT-based software verification. We first give a constructive linear-time algorithm showing that the control-flow graph of a structured program with $n$ statements and nesting depth $d$ has treedepth at most $2 \cdot d + 2 \cdot \lceil \log n \rceil + 1$. Under a standard locality condition on the SAT encoding, this bound also yields a bounded-treedepth decomposition of the formula's primal graph. We then introduce a treedepth-guided conflict-driven clause learning (CDCL) algorithm whose running time is linear in the size of the SAT instance and exponential only in its treedepth. Finally, we implement the algorithm as an extension of \minisat\ and evaluate it on standard \svcomp\ benchmarks.

\section{Summary of Contributions}
The main contributions of the chapters based on collaborative papers are outlined below:

\begin{itemize}
    \item In Chapter~\ref{chp:spfa}, we present an FPT algorithm for answering arbitrary-pair shortest-path queries on graphs of bounded treewidth; this algorithm is subsequently used to answer APA queries. The first phase performs local preprocessing on a tree decomposition of the graph in $\mathcal{O}(n\tau^3)$ time, where $n$ is the number of vertices and $\tau$ is the treewidth. The second phase performs balanced-ancestor preprocessing using a centroid decomposition of the decomposition tree in $\mathcal{O}(n\log n\,\tau^3)$ time. After these phases, each shortest-path query can be answered in $\mathcal{O}(\tau)$ time.
    \item In Chapter~\ref{chp:apa}, we present a novel and scalable algorithm for on-demand interprocedural algebraic program analysis. Our algorithms exploit the structural properties of real-world programs, specifically that their control-flow graphs have small treewidth and their call graphs have small treedepth. 
    
    Our contributions are as follows:
    \begin{itemize}
        \item \emph{Theoretical Contributions.} After a lightweight preprocessing phase that takes $\mathcal{O}(n \cdot \log n \cdot k)$ time, where $n$ is the number of lines in the program and $k$ is the time needed to evaluate an algebraic operation, our approach is able to answer each APA query instantly, i.e.,~in $\mathcal{O}(k).$ In contrast, the classical method of performing APA considers only one query and spends $\mathcal{O}(n \cdot \alpha(n) \cdot k)$ time to answer it.
        \item \emph{Practical Contributions.} We provide experimental results on real-world programs showing that our approach outperforms classical methods by several orders of magnitude when evaluating a large number of queries.  
    \end{itemize}

    \item In Chapter~\ref{chp:fm}, we introduce a generalized formulation of function merging that allows semantics-preserving reordering of branches, enabling more flexible matching between functions. We analyze the problem using parameterized complexity and identify key parameters, including branching factor and nesting depth, that govern tractability. Concretely, our input consists of two functions $\texttt{F}_1, \texttt{F}_2,$ where each $\texttt{F}_i$ has size $n_i,$ branching factor $b_i,$ and nesting depth $d_i.$ Our task is to reorder the branches of $\texttt{F}_1$ and $\texttt{F}_2$ to obtain linearizations that maximize the sequence-alignment score. Let $n=\max(n_1,n_2)$, and define $b$ and $d$ similarly. Our results are as follows:
    \begin{itemize}[noitemsep,topsep=0pt,parsep=0pt,partopsep=0pt,leftmargin=*]
    \item A simple algorithm running in time $2^{\mathcal{O}(bd)} \cdot n^2,$ establishing that the problem is fixed-parameter tractable~(\textit{\textbf{FPT}}) with respect to the parameters $b_1,d_1, b_2, d_2.$
    \item An algorithm running in time $2^{\mathcal{O}(bd_2)} \cdot n^7,$ showing that even when one of the functions has an unbounded nesting depth, the problem remains in \textit{\textbf{FPT}}.
    \item A hardness result showing that the problem is \textit{\textbf{NP}}-hard even when constrained to constant $d_1, b_2, d_2.$
    \end{itemize}

    \item In Chapter~\ref{chp:sat}, we develop a parameterized approach to SAT-based software verification that combines the structural guarantees of decomposition-based algorithms with the practical strengths of CDCL. Our contributions are as follows:
    \begin{itemize}[noitemsep,topsep=0pt,parsep=0pt,partopsep=0pt,leftmargin=*]
        \item \emph{Theoretical Contributions.} We give a linear-time algorithm that constructs a treedepth decomposition of the control-flow graph of a structured program. For a program with $n$ statements and nesting depth $d$, the resulting decomposition has depth at most $2\cdot d+2\cdot\lceil\log n\rceil+1$. We also show how, for local SAT encodings with a bounded number of variables per program point, this decomposition induces a bounded-treedepth decomposition of the formula's primal graph. Based on this result, we introduce a treedepth-guided CDCL algorithm that solves a formula of length $m$ and treedepth $\t$ in $\mathcal{O}(m\cdot 2^{\t}\cdot p(\t))$ time for a polynomial $p$. Thus, the algorithm retains the practical conflict-learning mechanisms of CDCL while providing a fixed-parameter tractability guarantee for bounded-treedepth instances.
        \item \emph{Practical Contributions.} We implement the algorithm as an extension of \minisat\ and evaluate it using 15,148 \svcomp\ 2026 ReachSafety tasks from 14 benchmark categories. We construct and validate the decompositions from CBMC's unwound SSA representation and clause provenance. The average treedepths are 20.91 for unwind bound $k=2$ and 85.64 for $k=5$. On the instances satisfying our SAT-generation and timeout criteria, the treedepth-guided solver reduces the mean runtime from 1,079.94\,ms to 406.60\,ms for $k=2$, a ratio of 2.656, and from 2,163.15\,ms to 1,084.24\,ms for $k=5$, a ratio of 1.995.
    \end{itemize}

\end{itemize}

\newpage

\chapter{Parameterized Algorithms}
\label{chp:pa}

\section{Preliminaries} 
\label{sec:pa-prem}
\para{Sets} The set of natural numbers is denoted by $\mathbb{N} = \{0, 1, 2, \dots\}$ and the set of positive integers is denoted by $\mathbb{Z}^+ = \{1, 2, 3, \dots\}$. For a set $S$, we denote by $|S|$ the size of $S$ and for any element $s \in S$, we say $s$ belongs to $S$ if $s \in S$. For two sets $A$ and $B$, we denote by $A\cup B$ the union of $A$ and $B$, by $A\cap B$ the intersection of $A$ and $B$, and by $A\setminus B$ the difference between $A$ and $B$. We say that two sets are disjoint if their intersection is empty. We denote by $\emptyset$ the empty set. For a set of sets $\mathcal{S}$, we denote by $\bigcup_{S\in \mathcal{S}} S$ the union of all sets in $\mathcal{S}$.

\paragraph{Graph} We denote an unweighted graph by $G = (V, E)$, where $V$ is its vertex set and $E$ is its edge set. Unless stated otherwise, graphs are undirected. A graph $G$ is \emph{simple} if it has neither \emph{multiple edges} (more than one edge between the same pair of vertices) nor \emph{self-loops} (edges whose endpoints coincide). A set $V' \subseteq V$ is \emph{connected} if the subgraph of $G$ induced by $V'$ is connected; equivalently, for every $u,v\in V'$, there is a path from $u$ to $v$ whose vertices all belong to $V'$. A disconnected graph can be partitioned into pairwise disjoint connected components. The size of a component with vertex set $V'$ is $|V'|$, and a vertex is \emph{isolated} if its component has size $1$. Unless a problem statement explicitly requires the input graph to be simple or connected, the graph may contain multiple edges and self-loops and may be disconnected.

A \emph{path} $P = (p_0, p_1, \dots, p_k)$ is a sequence of distinct vertices such that $(p_{i-1},p_i)\in E$ for every $i\in\{1,\dots,k\}$. Its length is the number of edges it contains, namely $k$. A \emph{cycle} $C=(p_0,p_1,\dots,p_k)$, where $k\geq 1$, is a closed sequence that uses $k$ distinct edges, satisfies $p_0=p_k$, and has distinct vertices $p_0,p_1,\dots,p_{k-1}$. Thus, a self-loop at $v$ forms the cycle $(v,v)$ of length $1$; the one-vertex path $(v)$ has length $0$ and is not a cycle. A graph is \emph{acyclic} if it contains no cycle.
Every vertex $v \in V$ has a well-defined degree $\triangle_v$, which is the number of edge endpoints incident to $v$; in an undirected graph, a self-loop contributes two. For arbitrary vertices $u,v\in V$, $d(u,v)$ denotes the minimum length of a path from $u$ to $v$, with $d(u,v)=+\infty$ if no such path exists. In an unweighted graph, this is the minimum number of edges on such a path; in a weighted graph, it is the minimum total edge weight.

\paragraph{Tree} A tree $T = (V_T, E_T)$ is a connected, simple, undirected, and acyclic graph. Equivalently, it is a connected graph with $|E_T|=|V_T|-1$. There is a unique path $P^v_u$ between every pair of vertices $u,v\in V_T$. A rooted tree is a tree together with a distinguished root $r \in V_T$. From now on, we assume that trees are rooted unless stated otherwise.

For a vertex $v\in V_T$, its \emph{depth}, denoted by $d_v$, is the length of the unique path $P^r_v$; in particular, $d_r=0$. Every non-root vertex $v$ has a unique \emph{parent} $p_v$, namely the neighbor of $v$ on $P^r_v$. The depth, or height, of $T$ is the maximum depth of any vertex in $V_T$. A vertex $u$ is an \emph{ancestor} of $v$ if $u$ appears on $P^r_v$. It is the $k$th ancestor of $v$, denoted by $a_v^k$, if $d_u=d_v-k$; in particular, $a_v^1=p_v$. Conversely, $u$ is a \emph{descendant} of $v$ if $v$ is an ancestor of $u$. The children of $v$, denoted by $C_v$, are its adjacent descendants, and $v$ is a \emph{leaf} if $C_v=\emptyset$. Finally, the lowest common ancestor of $u$ and $v$ is
$lca(u,v)=\arg\max_{w\in P^r_u\cap P^r_v} d_w$.

\para{Alphabet, Strings, Languages, and Classes} An \emph{alphabet} $\Sigma$ is a nonempty finite set which we usually fix to $\{0, 1\}$. We call $0$ and $1$ the \emph{symbols} of the alphabet. A \emph{string over an alphabet $\Sigma$} is any finite sequence of symbols from $\Sigma$. We denote by $\Sigma^n$ the set of all strings of length $n$ and denote by $\Sigma^*$ the set of all strings over $\Sigma$. We denote the empty string by $\epsilon$. Hence, we have $\Sigma^* = \{\epsilon, 0, 1, 00, 01, \dots\}$. A \emph{language} $L \subseteq \Sigma^*$ is a subset of strings, and a \emph{class} $C$ is simply a set of languages.

\paragraph{Decision Problems} Given a language $L\subseteq \Sigma^*$, we are interested in algorithms (i.e.,~Turing machines) that \emph{decide} the language $L$. An algorithm $A$ is said to decide $L$ if:
\begin{itemize}
	\item $A$ halts on all inputs $x \in \Sigma^*$.
	\item For any string $x\in\Sigma^*$, we have $x\in L \iff A(x)$ \emph{accepts}.
\end{itemize} 
Here $A(x)$ refers to the output of algorithm $A$ when fed input $x$.

A \emph{decision problem} is a computational problem that can be posed as a \emph{yes--no} or \emph{0-1} question about the input values. We are mostly concerned with decision problems and shall use the words \textbf{language} and \textbf{problem} interchangeably. When we talk about solving a (decision) problem, we usually mean deciding the language consisting of all strings to which the problem's answer is a \emph{yes}-instance.

\section{Complexity Classes} 
\label{sec:pa-complclass}
The mathematical framework, largely developed by Stephen Cook and Richard Karp, gave rise to the notions of $P$, $NP$, $NP$-hard, and $NP$-complete problems. Since then, most computational problems have been classified into one of these classes. It is widely believed that $P \neq NP$, meaning there are problems in $NP$ that cannot be solved in polynomial time; however, this remains a major open question in theoretical computer science. 
\begin{definition}
    	\textbf{P} is the class of languages that are decidable in polynomial time. That is, a language $L$ is in $P$ if there is an algorithm $A$ and a polynomial function $p$ such that for all $x \in \Sigma^*$: \begin{itemize}
		\item $x \in L \iff A(x)$ \emph{accepts}.
		\item $T(A, x) \leq p(|x|)$, where $|x|$ is the length of $x$ and $T(A, x)$ is the time $A$ takes to run on input $x$.
	\end{itemize}
\end{definition}
In other words, $P$ consists of all problems that a Turing machine can solve in time polynomial in the length of the input. We are particularly interested in polynomial time because an algorithm is typically considered \textit{efficient} if its resource consumption (like time or space) is bounded by a polynomial function of the input size. The notation $poly(\cdot)$ is often used to denote some polynomial function.

\begin{figure}[htbp]
    \centering
    \includegraphics[width=1\textwidth]{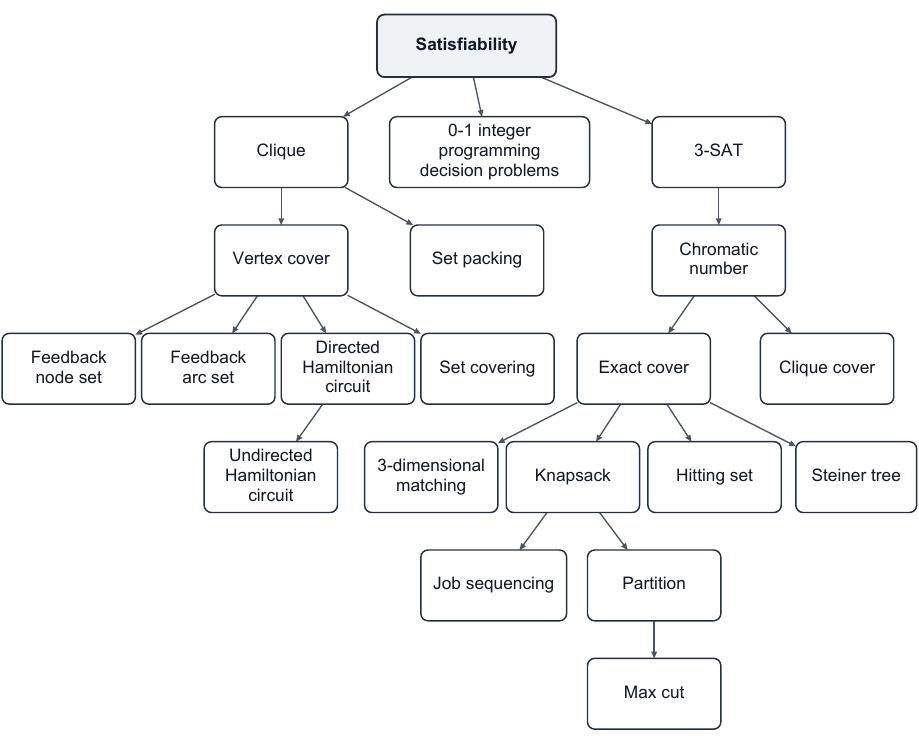}
    \caption{A polynomial-time reduction tree with $\textsc{SAT}$ as the root. Each node is a problem and there is a polynomial-time reduction from the parent to the child.}
    \label{fig:reductions}
\end{figure}

\begin{definition}
	\textbf{NP} is the set of all languages $L$ for which there exists an algorithm $A$ and polynomial functions $p_1, p_2$ such that for all $x \in \Sigma^*$: \begin{itemize}
		\item $x \in L \iff \exists y\in\Sigma^{p_1(|x|)}$ such that $A(x, y)$ \emph{accepts}.
		\item $\forall y\in\Sigma^*\; T(A, x, y)\leq p_2(|x|)$.
	\end{itemize}
\end{definition}
A language $L$ is in $NP$ if there is a verification algorithm $A$ that, given an input $x$ and an additional string $y$ (often called a \emph{proof} or \emph{certificate}), can check whether $x \in L$ in polynomial time. Essentially, if $x$ is in the language, there exists some certificate $y$ that causes $A(x, y)$ to accept. 
\begin{definition}
	Given a class of languages $C$ and a language $L$, we say that $L$ is $C$\textbf{-hard} if $L$ is harder than all problems in $C$. More precisely, we have
	$$\forall L'\in C \text{ there is a \textbf{polynomial-time reduction} from } L' \text{ to } L.$$
We say that $L$ is $C$\textbf{-complete} if $L$ is $C$-hard and $L\in C$.
\end{definition}
\textbf{Example:} In the $\textsc{SAT}$ problem, we are given a set of Boolean variables $X = \{x_1, x_2, \dots, x_n\}$ and a propositional formula in conjunctive normal form, such as $(x_1 \lor x_2) \land (x_4 \lor \neg x_2 \lor x_1) \land \dots$. The formula is a logical AND of \emph{clauses} (e.g., $x_1 \lor x_2$), where each clause is a logical OR of \emph{literals}. A literal is simply a variable from $X$ or its negation (e.g., $x_2$ or $\neg x_3$). The $\textsc{SAT}$ problem asks whether the given formula is satisfiable---that is, whether there is a truth assignment to the variables (a function $v: X \mapsto \{\text{true}, \text{false}\}$) that makes the entire formula evaluate to true. Cook demonstrated in 1971 that $\textsc{SAT}$ is $NP$-hard~\cite{cook1971complexity}, establishing it as one of the hardest problems in $NP$. In fact, if a polynomial-time algorithm were found for $\textsc{SAT}$, every problem in $NP$ could be solved in polynomial time, implying that $P = NP$. To show that another problem is $NP$-hard, we can provide a polynomial-time reduction (or a chain of reductions) from $\textsc{SAT}$ to that problem, as illustrated in Figure~\ref{fig:reductions}. For instance, $\textsc{3-SAT}$ is a special case of $\textsc{SAT}$ where every clause contains exactly three literals. We can prove that $\textsc{3-SAT}$ is $NP$-hard via a polynomial-time reduction from $\textsc{SAT}$.
\section{Parameterized Complexity Classes}
\label{sec:pa-pacomplclass}

\begin{definition} 
    A \emph{parameterized problem} is a language $L \subseteq \Sigma^* \times \mathbb{N}$. For an instance $(x, k) \in \Sigma^* \times \mathbb{N}$, $k$ is called the \emph{parameter}.
\end{definition}
For example, an instance of the $\textsc{3-SAT}$ problem, parameterized by the number of variables, is a pair $(\varphi, n)$, where $\varphi$ is the input formula encoded as a string over $\Sigma$, and $n$ is the number of variables in $\varphi$. That is, a pair $(\varphi, n)$ belongs to the parameterized $\textsc{3-SAT}$ language if and only if $\varphi$ correctly encodes an input formula with $n$ variables, and this formula is satisfiable. The size of an instance $(x, k)$ of a parameterized problem is defined as $|x| + k$. This convention essentially implies that the parameter $k$ is provided to the algorithm in unary encoding.

The primary parameterized complexity classes of interest in this thesis are \textbf{fixed-parameter tractable (FPT)} and \textbf{slice-wise polynomial (XP)}, defined as follows.
\begin{definition} 
    A parameterized problem $L \subseteq \Sigma^* \times \mathbb{N}$ is called \emph{FPT} if there exists an algorithm $A$, a computable non-decreasing function $f : \mathbb{N} \rightarrow \mathbb{N}$, and a constant $c$ such that for all $(x, k) \in \Sigma^* \times \mathbb{N}$:
    \begin{itemize}
        \item $A$ halts and decides whether $(x, k) \in L$.
        \item $T(A, x, k) \leq f(k) \cdot |(x, k)|^c$, where $|(x, k)|$ is the size of the instance and $T(A, x, k)$ is the running time of $A$ on input $(x, k)$.
    \end{itemize}
\end{definition}
The complexity class containing all such problems is denoted by \textbf{FPT}.

\begin{definition} 
    A parameterized problem $L \subseteq \Sigma^* \times \mathbb{N}$ is called \emph{XP} if there exist an algorithm $A$ and two computable non-decreasing functions $f, g : \mathbb{N} \rightarrow \mathbb{N}$ such that for all $(x, k) \in \Sigma^* \times \mathbb{N}$:
    \begin{itemize}
        \item $A$ halts and decides whether $(x, k) \in L$.
        \item $T(A, x, k) \leq f(k) \cdot |(x, k)|^{g(k)}$.
    \end{itemize}
\end{definition}
Just as a \emph{polynomial-time} algorithm denotes a time complexity bounded by a polynomial in the input size, an \emph{FPT} algorithm runs in time bounded by $f(k)$ multiplied by a polynomial in the input size $n$. Here, $f$ is a computable function depending solely on $k$, and crucially, the degree of the polynomial is independent of $k$. The class \emph{XP} follows a similar principle but relaxes this restriction: the degree of the polynomial is allowed to depend on the parameter $k$, provided it is upper-bounded by some computable function $g(k)$.

\section{Parameterized Algorithms for Vertex Cover} 
\label{sec:pa-paforvc}
\para{Problem Statement of Vertex Cover (\textsc{VC})} For a given undirected graph $G=(V, E)$, select a subset of vertices $S \subseteq V$ such that at least one endpoint of each edge in $E$ is included in $S$, or we can say an edge is covered by $S$. The weighted version of the problem can be solved with the same concept as the unweighted version. WLOG let's concentrate on unweighted and simple graphs $G$. In case $G$ is not simple, we can eliminate multiple edges or self-loops because they do not affect the solution, i.e., if we see two edges share the same endpoints, we can delete one of them, and if there is a self-loop edge, we can include the endpoint vertex in the answer or consider it included in $S$. We aim to minimize the size of $S$ and, more specifically, choose the fewest vertices possible to cover $E$. This problem is $NP$-complete if there are no special constraints on the problem as shown in Figure~\ref{fig:reductions} (reduction from the \textit{CLIQUE} problem), which means there is no algorithm that can solve the problem in polynomial time. Hereby, let's examine a much easier version (the decision version) of \textsc{VC} with an extra input parameter, so the problem can lie in XP or FPT, and we can design different parameterized algorithms.

\para{Decision Version of \textsc{VC}} The decision version of \textsc{VC}, more precisely, for a given constant integer input $k$, the problem of deciding whether there is a set $S$ such that $|S| \le k$ and $S$ is a vertex cover of $G$, solves the minimum-VC problem as well. To find the minimum possible value of $S$ for a given $G$, you can start trying each possible value of $k$ from $1$ up to $|V|$ until you get a \emph{yes}-instance from the proposed solution for the decision version of the problem. As iterating through each $k$ takes linear time, the complexity of minimum-VC would not be harder than the decision version (just an extra $|V|$ factor is included in the complexity).
    
    Here is the formal definition for the decision version of the \textsc{VC} problem. For a given graph $G = (V, E)$ and integer $k$, return \emph{YES} if there exists a set $S$ such that:
    \begin{itemize}
        \item $S \subseteq V$;
	        \item $|S| \leq k$;
        \item $G[V \setminus S]$ has no edges.
    \end{itemize}
    Next, we will present two parameterized algorithms for the decision version of \textsc{VC} dependent on $k$ in XP-time and FPT-time, respectively.

\para{XP Algorithm for \textsc{VC}} To solve VC in XP-time, we can use a brute-force approach. Run the recursive algorithm with an instance of $\left(G = (V, E), k\right)$ and try to choose the remaining vertices of $V$ one by one. After choosing or covering a vertex (let it be $v$), remove all edges in $E$ that have an endpoint to $v$, i.e., $G' = G \setminus v$, and later call $\left(G', k-1\right)$ until $k$ reaches $0$. Once it reaches the base case, we need to check whether $G$ is empty to return a \emph{yes}-instance, and if not, to return a \emph{no}-instance. Meanwhile, choosing all possible sets $S$ with a size of at most $k$ takes $\binom{|V|}{k}$ and the removal of edges takes $|E|$ in total, so the total time complexity would be:
    \[
	            \mathcal{O}\left(\binom{|V|}{k} \cdot |E|\right) \in \mathcal{O}\left(|V|^k \cdot |E|\right).
    \]
    This complexity is in XP; however, we can do better by getting rid of the $k$ dependency in the power of $|V|$ with a slight change in the algorithm using a different approach (a branching algorithm) to fit in FPT.

\para{FPT Algorithm for \textsc{VC}} Instead of trying each vertex of $V$ in each iteration, we can continue with the idea that every edge must have at least one endpoint in $S$. Hereby, selecting a random edge among the uncovered edges of $E$ and trying to cover one of the endpoints of the selected edge will narrow our search space drastically. Then in each state of the search space, we would have at most $2$ branches. Keep in mind that each edge and vertex will be covered once during the entire process; thus, the total time complexity would be $\mathcal{O}\left(2^k \cdot \left(|V|+|E|\right)\right)$. You can refer to Algorithm~\ref{algorithm:vertexcover} for more details.

\begin{algorithm2e}[H]
    \DontPrintSemicolon
    \caption{VC Branching algorithm.}\label{algorithm:vertexcover}
    \SetKwFunction{VC}{VertexCover}
    \SetKwProg{Fn}{Function}{:}{end}
    \Fn{\VC{$G=(V,E), k$}}{
        \uIf{$E = \emptyset$}{
            \Return{YES}
        }
        \uElseIf{$k = 0$}{
            \Return{NO}
        }
        \Else{
            Randomly choose $e \in E$ \\
            $(u, v) \leftarrow e$\\
             \uIf{\VC{$G\setminus \{u\}, k-1$} = YES}{\Return{YES}}
             \uIf{\VC{$G\setminus \{v\}, k-1$} = YES}{\Return{YES}}
            \Return{NO}
        }
    }
\end{algorithm2e}
As we can see from the suggested time complexities and generally from the XP and FPT time algorithms, the proposed solution is efficient if the introduced extra input $k$ is small in the input graph. In particular, if $k$ is constant, the algorithms would be \emph{poly}-time.

\section{Graph Structural Parameters}
\label{sec:pa-graphparam}
In this section, we define the graph structural parameters most commonly used in program analysis and compiler optimization. Understanding how these parameters are computed, alongside their corresponding decomposition algorithms, provides deep insight into the practical behavior of problem instances. This allows us to develop faster, specialized algorithms instead of relying on inefficient, general-purpose solutions. These structural parameters also serve as a natural foundation for developing parameterized algorithms. Treewidth and pathwidth are particularly ubiquitous in fixed-parameter tractable (FPT) algorithms, as they naturally facilitate dynamic programming approaches~\cite{bodlaender1988dynamic}.

Moreover, treewidth is a prevalent parameter in static analysis and model checking. It was first applied by Thorup~\cite{thorup1998all} to solve the register allocation problem in compiler optimization. Since then, it has seen applications across various domains, including model checking for specifications given in the monadic second-order logic of graphs~\cite{borie1992automatic, courcelle1990monadic, kneis2009practical}, smart contracts~\cite{chatterjee2019treewidth}, $\mu$-calculus~\cite{obdrvzalek2003fast}, local restrictions of LTL~\cite{ferrara2005treewidth}, and Datalog programs~\cite{dalmau2002constraint}. Throughout this section, we assume that the input graph $G = (V, E)$ is undirected and connected. To apply these techniques to directed graphs, one can simply drop the edge orientations and treat the graph as undirected. For disconnected graphs, the decompositions can be computed for each connected component independently.

\subsection{Depth Decompositions: Treedepth}
\begin{figure}[H]
\includegraphics[width=1\textwidth]{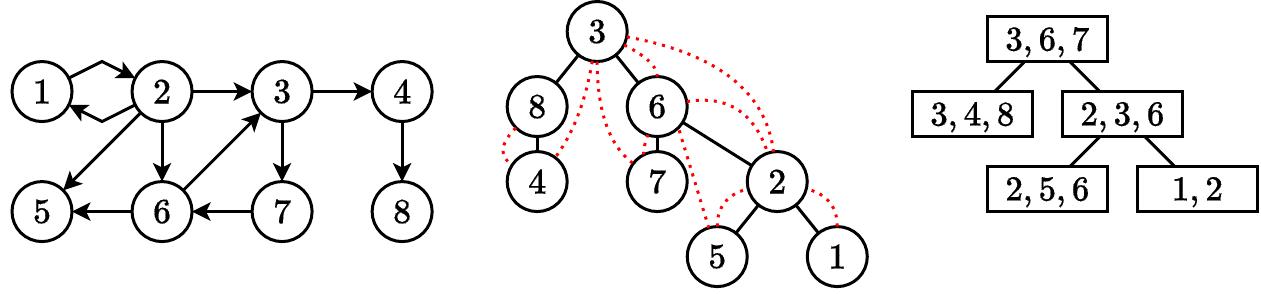}
\centering
\caption{A graph $G=(V, E)$ (left), a depth decomposition of $G$ (center), and a tree decomposition of $G$ (right)~\cite{conrado2023exploiting}.}
\label{fig:param}
\end{figure}

A depth decomposition~\cite{NESETRIL20061022} of $G$ is a rooted tree $T = (V_T, E_T)$ defined on the same vertex set as $G$, with the property that for every edge $e \in E$, its endpoints must possess an ancestor-descendant relationship in $T$. Let $A_v$ denote the set of all ancestors of a vertex $v$ in $T$. Because every edge in $G$ aligns vertically with the hierarchy of $T$, any path in $G$ connecting $u$ and $v$ must visit at least one common ancestor from $A_u \cap A_v$. As illustrated in Figure~\ref{fig:param}, the tree in the center represents a depth decomposition of the original graph $G$ on the left. The red dotted lines denote the edges of $E$ that respect this ancestor-descendant relationship.
\paragraph{Treedepth} The treedepth of a graph, denoted $td(G)$, is the minimum depth over all possible depth decompositions. It acts as a measure of how closely a graph resembles a shallow tree. For example, a star graph---a tree with a central vertex connected to $|V|-1$ leaves---has a treedepth of $2$. For any fixed integer $t$, there is an FPT linear-time algorithm that can decide whether $td(G) \le t$. If the condition holds, the algorithm is also capable of outputting a valid depth decomposition.

\subsection{Path Decompositions: Pathwidth}
A path decomposition~\cite{cygan2015parameterized} is a sequence $P = (b_1, b_2, \dots, b_k)$ of subsets of $V$, referred to as \emph{bags}. To be a valid path decomposition, $P$ must satisfy the following three rules:
\begin{itemize}
    \item \emph{Node coverage:} $\bigcup_{i=1}^k b_i = V$, meaning every vertex of $G$ must belong to at least one bag.
    \item \emph{Edge coverage:} For every edge $(u, v) \in E$, there exists a bag $b_i$ that contains both $u$ and $v$.
    \item \emph{Coherence:} If a vertex $v \in V$ appears in bags $b_l$ and $b_r$ (with $1 \le l \le r \le k$), then $v$ must also appear in every intermediate bag $b_m$ for all $l \le m \le r$.
\end{itemize}
The \emph{width} of the decomposition is defined as $\max_{i=1}^k |b_i| - 1$. The $-1$ offset is a historical convention under which a decomposition consisting of singleton bags has width $0$. In particular, a one-vertex graph has pathwidth and treewidth $0$. Every nontrivial tree has treewidth $1$, although its pathwidth may be larger than $1$.

\paragraph{Pathwidth} The pathwidth of a graph, denoted $pw(G)$, is the minimum width over all valid path decompositions. It measures how closely the graph's structure mirrors that of a simple path. Since every sequence (path) is a special case of a tree, every path decomposition is inherently a valid tree decomposition. Intuitively, if a problem is FPT when parameterized by treewidth, it will definitively be FPT when parameterized by pathwidth. However, the converse is not always true; some problems are fixed-parameter tractable relative to pathwidth but remain hard for bounded treewidth~\cite{belmonte2022grundy}. This distinction makes pathwidth an essential parameter, especially since structures like control-flow graphs frequently exhibit bounded pathwidth in practice~\cite{conrado2023bounded}. Furthermore, formulating dynamic programming solutions over path decompositions is generally much simpler than over tree decompositions, as the sequence structure completely avoids complex \emph{merge} operations.

\subsection{Tree Decompositions: Treewidth}
A tree decomposition is a tree $T = (\mathcal{B}, E_T)$, where the vertices $\mathcal{B}$ are subsets of $V$ (again called \emph{bags}), and $E_T$ defines the edges connecting these bags. For $T$ to be a valid tree decomposition, it must satisfy rules analogous to those for path decomposition:
\begin{itemize}
    \item \emph{Node coverage:} $\bigcup_{b \in \mathcal{B}} b = V$, meaning every vertex of $G$ belongs to at least one bag.
    \item \emph{Edge coverage:} For every edge $(u, v) \in E$, there exists a bag $b \in \mathcal{B}$ containing both $u$ and $v$.
    \item \emph{Coherence:} For any three bags $b_1, b_2, b_3 \in \mathcal{B}$ such that $b_3$ lies on the unique path between $b_1$ and $b_2$ in $T$, it must hold that $b_1 \cap b_2 \subseteq b_3$. This condition guarantees that all bags containing a specific vertex $v \in V$ form a connected subtree within $T$.
\end{itemize}
The \emph{width} of the decomposition is $\max_{b \in \mathcal{B}} |b| - 1$. For example, the tree decomposition shown in Figure~\ref{fig:param} (right) has a width of $2$.

A crucial feature of tree decompositions is the \emph{cut property}~\cite{cygan2015parameterized}. If a path connects $u$ and $v$ in $G$, and $u$ belongs exclusively to bag $b_u$ while $v$ belongs to bag $b_v$, then the path must intersect every bag along the unique route between $b_u$ and $b_v$ in $T$. Consequently, removing the vertices of any intermediate bag along this route from $G$ disconnects $u$ and $v$. Furthermore, the intersection $b \cap b'$ of any two adjacent bags in $T$ forms a vertex cut in $G$. This property allows dynamic programming algorithms to restrict their focus to a small set of boundary vertices at each step of the tree.

\paragraph{Treewidth} The treewidth of a graph, denoted $tw(G)$, is the minimum width over all valid tree decompositions. It measures how tree-like a graph is. Every nontrivial tree has treewidth $1$, and every series-parallel graph has treewidth at most $2$~\cite{valdes1979recognition}. For any fixed integer $k$, a linear-time algorithm can decide whether $tw(G) \le k$ and, if so, construct a corresponding tree decomposition.

Because every path decomposition is trivially a tree decomposition, and because treewidth is bounded by treedepth~\cite{NESETRIL20061022}, the inequalities $tw(G) \le pw(G)$ and $tw(G) \le td(G)$ hold simultaneously. Thus, if a graph family has bounded pathwidth or bounded treedepth, it must inherently possess bounded treewidth as well.

\subsubsection{Nice Tree Decompositions}
\label{sec:efficient}
Nice tree decompositions significantly simplify the design and implementation of dynamic programming (DP) algorithms. Because each bag in a nice tree decomposition has at most two children, aggregating values from child states during DP becomes substantially easier. The algorithm designer only needs to define state transitions for four highly structured cases: leaf, introduce, forget, and merge bags. Furthermore, in a nice decomposition, the contents of adjacent bags change minimally. Along any path in the decomposition tree, a transition to an adjacent bag involves adding or removing at most one vertex. This incremental structure greatly streamlines the formulation of DP states and transitions for arbitrary problems. While converting an arbitrary tree decomposition into a nice one increases the total number of bags---specifically by a factor proportional to the treewidth $k$---the resulting structure often simplifies and accelerates the dynamic program. For example, solving the maximum independent set problem~\cite{tarjan1977finding} using a nice tree decomposition takes $\mathcal{O}(n \cdot 2^k \cdot k^3)$ time, whereas the stated conventional approach operating directly on a general tree decomposition requires $\mathcal{O}(n \cdot 4^k)$ time.
\begin{definition}
Given a tree decomposition $T = (\mathcal{B}, E_T)$ of a graph $G$ rooted at a bag $b_{\text{root}}$ and having width $k$, we say that $T$ is \textbf{nice} if the following conditions hold:
\begin{itemize}
    \item For all leaves $b \in \mathcal{B}$, $b = \emptyset$.
    \item $b_{\text{root}} = \emptyset$.
    \item No bag has more than two children.
    \item If a bag $b \in \mathcal{B}$ has two children $b_1$ and $b_2$, then $b = b_1 = b_2$.
    \item For every bag $b$ and its child $c$, their symmetric difference is bounded by one; that is, $|b \setminus c| + |c \setminus b| \leq 1$.
\end{itemize}
\end{definition}
Any valid tree decomposition $T = (\mathcal{B}, E_T)$ can be transformed into a nice tree decomposition in $\mathcal{O}(|\mathcal{B}| \cdot k^2)$ time without increasing its width. The resulting nice decomposition contains $\mathcal{O}(k \cdot n)$ bags, where $n = |V|$ is the number of vertices in $G$. Under this definition, every bag $b \in \mathcal{B}$ in a nice tree decomposition can be uniquely classified into one of four types:
\begin{itemize}
	\item \textbf{Leaf bag:} $b$ has no children, meaning $b = \emptyset$.
	\item \textbf{Introduce bag:} $b$ has exactly one child $b'$ such that $b = b' \cup \{u\}$ for some vertex $u \notin b'$.
	\item \textbf{Forget bag:} $b$ has exactly one child $b'$ such that $b = b' \setminus \{u\}$ for some vertex $u \in b'$.
	\item \textbf{Join (or merge) bag:} $b$ has exactly two children $b_1$ and $b_2$, in which case $b = b_1 = b_2$.
\end{itemize}
Without loss of generality, we assume there are no bags $b$ with exactly one child $b'$ such that $b = b'$. If such a case occurs, $b$ and $b'$ can simply be merged into a single bag without violating the properties of a nice tree decomposition.

\subsubsection{Balanced Tree Decompositions}\label{sec:balance}
In some applications, the runtime of an algorithm depends heavily on the height (or depth) of the tree decomposition. To address this, tree decompositions can be rebalanced.
\begin{lemma}\label{def:balance} 
Given a graph $G$ with constant treewidth $t$ on $n$ vertices, a balanced binary tree decomposition containing $\mathcal{O}(n)$ bags, having a height of $\mathcal{O}(\log n)$, and a width of $\mathcal{O}(t)$ can be computed in linear time~\cite{bodlaender1998parallel}.
\end{lemma}
Applying the transformation mentioned in Lemma ~\ref{def:balance} effectively bounds the height of the decomposition to a logarithmic factor, but this comes at the expense of a constant-factor blowup in the treewidth. To preserve all features of the original decomposition while simultaneously achieving logarithmic height guarantees, we introduced an elegant alternative in our recent work~\cite{conrado2023exploiting}: layering a centroid decomposition directly on top of a standard tree decomposition.

\subsubsection{Centroid Decompositions}
A centroid~\cite{jordan1869assemblages} of a tree $T = (V, E)$ on $n = |V|$ vertices is a vertex whose removal partitions the tree into a forest where no connected component exceeds $\frac{n}{2}$ vertices. Every tree is mathematically guaranteed to contain at least one centroid. The centroid decomposition of $T$ is a rooted tree $T'$ built by recursively extracting the centroid and connecting it to the centroid of its parent component. 

Formally, the construction proceeds as follows: First, find a centroid $r$ of $T$ and make it the root of $T'$. Then, logically remove $r$ from $T$, leaving a set of smaller connected components. Recursively compute the centroid decomposition for each sub-component, yielding respective roots $r_1, r_2, \dots, r_k$. Finally, add edges $(r_1, r), (r_2, r), \dots, (r_k, r)$ to $T'$. This folklore algorithm computes the centroid decomposition efficiently in $\mathcal{O}(n \log n)$ time. 

\begin{figure}
	\includegraphics[width=1\textwidth]{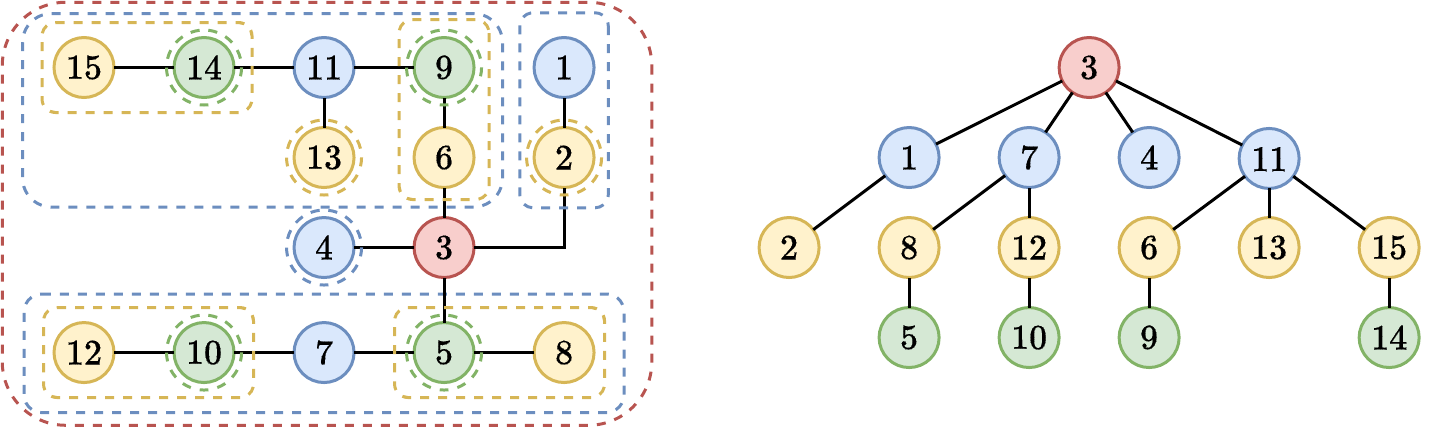}
    \centering
	\caption{A tree $T$ (left) and a centroid decomposition $T'$ of $T$ (right)~\cite{centroid}.}
	\label{fig:centroid} 
\end{figure}

Notably, centroid decomposition also satisfies a cut property, even though it does not define a structural parameter akin to treewidth. Specifically, for any vertices $u$ and $v$, their lowest common ancestor $lca(u, v)$ in $T'$ is guaranteed to lie on the unique path between $u$ and $v$ in the original tree $T$. Figure~\ref{fig:centroid} illustrates an original tree on the left and its constructed centroid decomposition on the right. Notice that $lca(2, 10) = 3$ in $T'$, confirming that vertex $3$ must be visited along the unique path connecting $2$ and $10$ in $T$.

Because the maximum component size is at least halved during each recursive step, the resulting decomposition tree $T'$ has a depth bounded by $\log n$. Consequently, each vertex in $T'$ has at most $\log n$ ancestors. This logarithmic depth is an exceptionally useful property for efficiently precomputing and storing answers for all vertex-ancestor pairs. In our recent work, we applied centroid decompositions on top of tree decompositions to achieve the functionality described in Chapter~\ref{chp:apa}, cleanly bypassing the need to enforce balanced tree decompositions explicitly.

\section{Parameterized Algorithms for Graph Coloring (GC)}
\label{sec:pa-paforcoloring}
The use of dynamic programming (DP) to solve NP-complete graph problems parameterized by bounded treewidth has become a cornerstone in the development of fixed-parameter tractable (FPT) algorithms. By exploiting the structural properties of tree decompositions, the state space of a problem can be significantly compressed. Specifically, for a graph of treewidth $w$, a DP state only needs to track local information for at most $w+1$ vertices simultaneously. Furthermore, transforming an arbitrary tree decomposition into a nice tree decomposition standardizes and simplifies these state transitions. Consequently, DP is a ubiquitous technique for achieving fixed-parameter tractability. Many classic graph problems can be solved in $\mathcal{O}(n \cdot w^{\mathcal{O}(w)})$ time on $n$-vertex graphs of treewidth at most $w$ using this approach~\cite{cygan2015parameterized, bodlaender1998parallel}, including:
\begin{itemize}
    \item $\textsc{Vertex Cover}$;
    \item $\textsc{Independent Set}$;
    \item $\textsc{Dominating Set}$;
    \item $\textsc{Odd Cycle Transversal}$;
    \item $\textsc{Max Cut}$;
    \item $\textsc{Graph Coloring}$;
    \item $\textsc{Steiner Tree}$;
    \item $\textsc{Feedback Vertex Set}$;
    \item $\textsc{Hamiltonian Path/Cycle}$;
    \item $\textsc{Longest Path/Cycle}$;
    \item $\textsc{Cycle Packing}$.
\end{itemize}
\para{Problem Statement of \textsc{GC}} Given a graph $G = (V, E)$, the Graph Coloring (\textsc{GC}) problem asks for the minimum number of colors required to color the vertices of $G$ such that no two adjacent vertices share the same color. The size of this minimum palette is known as the \emph{chromatic number} of the graph. As illustrated in Figure~\ref{fig:reductions}, finding the chromatic number is $NP$-complete. Similar to our approach for the \textsc{VC} problem, we tackle this optimization challenge by first solving its decision variant, known as the $r$-coloring problem.

\para{Decision Version of \textsc{GC}} Formally, given a graph $G$ and an integer $r$, the decision version of the problem asks whether there exists a valid $r$-coloring function $c: V \rightarrow \{1, \dots, r\}$ such that $c(u) \neq c(v)$ for every edge $(u, v) \in E$. Given a nice tree decomposition $T = (\mathcal{B}, E_T)$ of $G$ with $\mathcal{O}(n)$ bags and a constant width $w$, this problem can be solved in $\mathcal{O}(n \cdot r^{w+2})$ time. As discussed in Section~\ref{sec:efficient}, if the treewidth is bounded by a constant, linear-time FPT algorithms exist to both compute an initial tree decomposition and systematically transform it into a nice tree decomposition.

\begin{lemma}
    \label{lem:treewidth-coloring}
    Every graph of treewidth at most $w$ can be colored with $w + 1$ colors.
\end{lemma}

By leveraging Lemma~\ref{lem:treewidth-coloring}, we can bound the maximum number of colors needed, allowing us to solve the general \textsc{GC} optimization problem in $\mathcal{O}(n \cdot (w+1)^{w+2})$ time. We now detail the dynamic programming formulation for this FPT algorithm.

\para{FPT Algorithm for \textsc{GC}}\label{sec:dpform}
Given a graph $G$ and its nice tree decomposition $T = (\mathcal{B}, E_T)$ rooted at a bag $b_{\text{root}}$, we define $T^\downarrow_b$ as the subtree of $T$ rooted at bag $b \in \mathcal{B}$. We further define the induced subgraph $G^\downarrow_b = (V^\downarrow_b, E^\downarrow_b)$, where $V^\downarrow_b = \bigcup_{b'\in T^\downarrow_b} b'$ and $E^\downarrow_b = \{(u, v)\in E \mid u, v \in V^\downarrow_b\}$. Essentially, $G^\downarrow_b$ contains all vertices from the bags in the subtree at $b$, along with all edges from $G$ whose endpoints both belong to this vertex set. Note that $T^\downarrow_b$ naturally forms a valid tree decomposition for $G^\downarrow_b$.

For every bag $b\in \mathcal{B}$, we formulate a dynamic programming state based on the concept of \emph{partial colorings}. A partial coloring of $b$ is a function $c_b: b \rightarrow \{1, \dots, r\}$. Because each bag contains at most $w+1$ vertices, there are at most $r^{w+1}$ possible partial colorings per bag.

We define the Boolean state $dp[b,c_b]$ to be \textbf{true} if and only if the partial coloring $c_b$ can be extended to a proper $r$-coloring of the entire subgraph $G^\downarrow_b$. The DP values are computed bottom-up, starting from the leaves of $T$. The global solution is found at the root. Since $b_{\text{root}}=\emptyset$, it has only one trivial empty partial coloring, denoted by $\bot$. If $dp[b_{\text{root}},\bot]$ is \textbf{true}, then $G$ admits a valid $r$-coloring. Otherwise, the algorithm returns a \emph{no}-instance.

This bottom-up memoization completely avoids redundant recalculations. The state transitions for $dp[b, c_b]$ depend entirely on the classification of the bag $b$:

\begin{itemize}
    \item \textbf{Leaf bag:} For a leaf bag $l \in \mathcal{B}$, $l = \emptyset$. Consequently, $G^\downarrow_l$ is empty. We trivially set the evaluation of the empty partial coloring $\bot$ to \textbf{true}, i.e., $dp[l, \bot] = \textbf{true}$.
    
    \item \textbf{Introduce bag:} Let $b$ be an introduce bag with a single child $b'$, such that $b = b' \cup \{u\}$. For any partial coloring $c_b$ of $b$, let $c_{b'}$ be its restriction to $b'$. The coloring $c_b$ is valid for $G^\downarrow_b$ only if it is valid for $G^\downarrow_{b'}$ and the newly assigned color for $u$ does not conflict with any of its previously colored neighbors in $b$. Thus, if $c_b(u) \neq c_b(v)$ for all $v \in b'$ where $(u, v) \in E$, we set $dp[b, c_b] = dp[b', c_{b'}]$. If a conflict exists, $dp[b, c_b]$ inherently evaluates to \textbf{false}. 
        
    \item \textbf{Forget bag:} Let $b$ be a forget bag with a single child $b'$, such that $b = b' \setminus \{u\}$. To compute $dp[b, c_b]$, we must consider all possible legal colorings of the forgotten vertex $u$ in the child state. Specifically, a coloring $c_b$ is valid for $G^\downarrow_b$ if and only if there is at least one color $i \in \{1, \dots, r\}$ such that the extended coloring is valid for $G^\downarrow_{b'}$. Therefore, the transition is defined as:
        \[
            dp[b, c_b] = \bigvee_{i=1}^r dp[b', c_b \cup \{u \mapsto i\}],
        \]
        where $c_b \cup \{u \mapsto i\}$ represents the extension of $c_b$ assigning color $i$ to vertex $u$.
    
     \item \textbf{Join bag:} Let $b$ be a join bag with two children $b_1$ and $b_2$, such that $b = b_1 = b_2$. Because $G^\downarrow_b$ is formed by merging $G^\downarrow_{b_1}$ and $G^\downarrow_{b_2}$, which intersect precisely at the vertices in $b$, a coloring $c_b$ is valid for the combined structure if and only if it is simultaneously valid for both subgraphs. Thus, the transition is simply:
        \[
            dp[b, c_b] = dp[b_1, c_b] \land dp[b_2, c_b].
        \]
\end{itemize}

Since the tree decomposition is nice, $b_{\text{root}} = \emptyset$ and $G = G^\downarrow_{\text{root}}$. We can simply query $dp[b_{\text{root}}, \bot]$ to determine if the entire graph $G$ admits a valid $r$-coloring. A tree decomposition of width $w$ containing $\mathcal{O}(n)$ bags yields $\mathcal{O}(n \cdot r^{w+1})$ dynamic programming states. Because evaluating transitions takes at most $\mathcal{O}(r)$ time (in the case of forget bags), the entire DP algorithm correctly solves the $r$-coloring problem in $\mathcal{O}(n \cdot r^{w+2})$ time.

\newpage

\chapter{Parameterized On-Demand Shortest Path Algorithms}
\label{chp:spfa}
The shortest-path problem is a fundamental problem in computer science with numerous real-world applications. We consider a static weighted graph and seek the minimum-weight path between an arbitrary pair of source and destination vertices. Unweighted graphs are covered by assigning unit weight to every edge. Throughout this chapter, edge weights are real numbers and the graph contains no negative-weight cycle, so every finite shortest-path distance is well-defined. Treewidth always refers to the treewidth of the underlying undirected graph. The Floyd--Warshall algorithm computes all-pairs shortest-path distances in $\mathcal{O}(n^3)$ time~\cite{cormen2022introduction}, where $n$ is the number of vertices. For sparse graphs with nonnegative edge weights, another option is to run Dijkstra's algorithm from every source vertex~\cite{dijkstra2022note}.

\para{Parameterized Algorithms for Shortest-Path Queries} Several shortest-path algorithms exploit bounded treewidth $\tau$. Cabello and Knauer~\cite{cabello2009algorithms} present an orthogonal-range-searching approach with running time $\mathcal{O}(n\log^{\tau-1}n)$. Chaudhuri and Zaroliagis~\cite{chaudhuri2000shortest} give a dynamic programming approach with running time $\mathcal{O}(n^2\tau^2)$, while a breadth-first-search-based algorithm has running time $\mathcal{O}(n^2\tau)$~\cite{schrijver2012history}. Our approach instead preprocesses a static graph for subsequent arbitrary-pair distance queries. By combining tree and centroid decompositions, it uses $\mathcal{O}(n\log n\,\tau^3)$ preprocessing time and answers each query in $\mathcal{O}(\tau)$ time. Consequently, query time is constant when $\tau$ is treated as a fixed constant.

\section{On-Demand Shortest-Path Queries}
In the \emph{on-demand} variant, the input is a static graph $G=(V,E)$ with $n=|V|$ vertices and $m=|E|$ edges; the graph may be directed or undirected. After preprocessing $G$, the data structure receives arbitrary pairs $(u,v)\in V\times V$ and returns the distance from $u$ to $v$. This setting is motivated by applications that issue many distance queries against the same graph. Precomputing all-pairs distances with Floyd--Warshall permits constant-time lookup but requires $\mathcal{O}(n^3)$ preprocessing time and $\mathcal{O}(n^2)$ storage. The algorithm presented here offers a different tradeoff for graphs of bounded treewidth. It does not support edge or weight updates; if the graph changes, it must be preprocessed again.

\section{FPT Algorithm for On-Demand Shortest-Path Queries}
Assuming the input graph has bounded treewidth $\tau$, developing an FPT algorithm parameterized by $\tau$ is highly desirable. Because $\tau$ is typically small in many domain-specific contexts, parameterizing the algorithm by $\tau$ rather than $n$ yields dramatically faster practical runtimes.

The core idea behind our algorithm is to compute a centroid decomposition of an existing tree decomposition and then precompute summary structures from every bag to each of its ancestors in the centroid hierarchy. Because the centroid decomposition has logarithmic depth, every bag has at most $\mathcal{O}(\log n)$ ancestors. This allows us to precompute summaries between each bag and its relevant ancestors or descendants. The construction exploits a fundamental characteristic shared by both decomposition types: the \emph{cut property}.

Consider a tree decomposition $T$ of $G$, and a centroid decomposition $T'$ of $T$. For any two vertices $u$ and $v$ in $G$, suppose $u$ belongs to bag $b_u$ and $v$ belongs to bag $b_v$ in $T$. The cut property states that any path connecting $u$ and $v$ in $G$ must intersect every bag along the unique path between $b_u$ and $b_v$ in $T$. Furthermore, the lowest common ancestor $l = lca(b_u, b_v)$ in $T'$ is guaranteed to lie on this unique path in $T$. Thus, by the cut properties of these respective decompositions, any path from $u$ to $v$ in $G$ must pass through the vertices of the bag $l$. Therefore, if we have already precomputed routing summaries from every vertex $v \in V$ to all vertices within its ancestral bags in $T'$, we can reconstruct the shortest path (or similar metrics) between any arbitrary pair of vertices. We achieve this by simply joining the precomputed summaries at the intermediate vertices of their common ancestral bag $l$.

Given a tree decomposition $T = (\mathcal{B}, E_T)$, every shortest path query can be decomposed into a constant number of precomputed values via two sequential techniques: \emph{local preprocessing} and \emph{balanced ancestor preprocessing}. Together, these techniques compress the $\mathcal{O}(n^2)$ possible pairwise distances into $\mathcal{O}(n \log n)$ routing summaries. To achieve this, we first apply Algorithm~\ref{algorithm:samebag} to perform local preprocessing, followed by an ancestor-descendant preprocessing phase based on the centroid decomposition of $T$. These techniques are detailed below.

\paragraph{Local Preprocessing} \label{sec:localprep} Also referred to as same-bag or in-bag preprocessing, this technique computes the shortest paths between all pairs of vertices that coexist within the same bag in $T$. This is achieved using a treewidth-bounded variant of the Floyd--Warshall algorithm. For every bag $b \in \mathcal{B}$ and every pair $u, v \in V_b$, the shortest distance is evaluated and stored as $d_{u, v}(G)$. The algorithm employs a recursive, bottom-up approach. Let $l \in \mathcal{B}$ be a leaf bag in $T$. A vertex $v \in V$ is considered \emph{special} if it exclusively appears in $l$. The objective is to systematically remove $l$ from $T$, alongside all its special vertices from $G$, while perfectly preserving the shortest distances between all remaining non-special vertices. Initially, a localized all-pairs shortest path computation is executed on $V_l$. This applies the standard recurrence $d_{u, v}(G) := \min(d_{u, v}(G), d_{u, w}(G) + d_{w, v}(G))$ for all intermediate vertices $w \in V_l$, effectively summarizing all paths fully contained within the bag as direct virtual edges.

Let $G^-$ denote the graph obtained by removing all special vertices from $G$, and let $T^-$ denote the tree decomposition after removing $l$. It is easy to verify that $T^-$ remains a valid tree decomposition for $G^-$. The algorithm recursively computes in-bag summaries for $T^-$, adding the resulting shortest paths as new edges to both $G^-$ and $G$. For any pair of non-special vertices $(u, v)$ appearing in the same bag in $T^-$, we guarantee $d_{u, v}(G) = d_{u, v}(G^-)$. Consider a path $\pi$ from $u$ to $v$ in $G$. If $\pi$ contains no special vertices, it inherently exists in $G^-$. Otherwise, $\pi$ can be decomposed as $\pi_1 \cdot s' \cdot s \cdot s'' \cdot \pi_2$, where $s$ is the first special vertex encountered. Since $s$ solely exists in $l$, the tree decomposition's edge-coverage property dictates that its neighbors $s'$ and $s''$ must also reside in $l$. Consequently, the optimal path $d_{s', s''}(G)$ was already computed during the local Floyd--Warshall pass, allowing the subpath through $s$ to be replaced with a direct edge. This reduction yields a shortened path $\pi' := \pi_1 \cdot s' \cdot s'' \cdot \pi_2$. By repeatedly applying this logic, any path can be projected entirely into $G^-$ without loss of optimality.

Finally, we must finalize the in-bag summaries for the special vertices. To do so, we execute a second localized Floyd--Warshall pass within $l$. Following this, $d_{u, v}(G)$ perfectly reflects the global shortest path in $G$ for any $u, v \in V_l$. To see why, consider a shortest path $\pi$ and decompose it as $\pi_1 \cdot s \cdot \pi_2 \cdot t \cdot \pi_3$, where $s$ and $t$ are the boundary vertices exiting and re-entering $V_l$. Since special vertices have no external edges, $s$ and $t$ must be non-special and therefore reside in the parent bag $b_p$ of $l$. The external subpath $s \cdot \pi_2 \cdot t$ exists entirely within $G^-$. Because $s, t \in V_p$, their optimal connecting path was already summarized as a direct virtual edge during the recursive step. Thus, $\pi$ can be compressed to $\pi_1 \cdot s \cdot t \cdot \pi_3$, remaining entirely within $V_l$. Algorithm~\ref{algorithm:samebag} details this implementation, which runs in $\mathcal{O}(n \cdot \tau^3)$ time.
\begin{figure}[H]
    \includegraphics[width=1\textwidth]{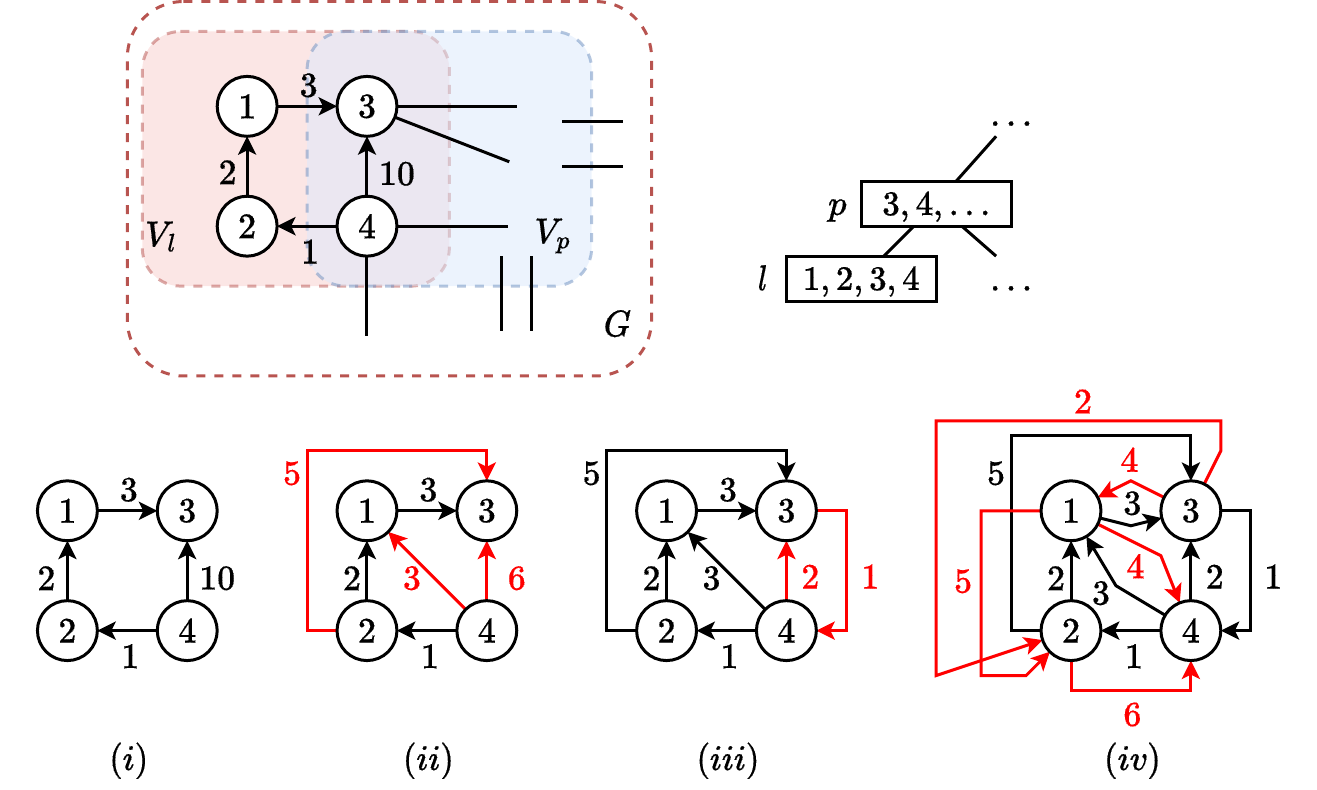}
    \centering
	\caption{Computing in-bag summaries for digraph~\cite{conrado2023exploiting}.}
	\label{fig:inbag}
\end{figure}
Figure~\ref{fig:inbag} shows part of a graph $G$ and its tree decomposition $T$. Here, $l$ is a leaf bag containing $\{1, 2, 3, 4\}$, of which $1$ and $2$ are special vertices that only appear in $l$, and $3$ and $4$ are non-special vertices that appear in the parent bag $p$, too. The initial situation in the bag $l$ is shown in (i). We first apply an all-pairs shortest path in $G[V_l]$, i.e., only inside this bag. This uncovers three new edges shown in (ii). After adding these imaginary edges via updating $d(G)$, we can be sure that there is a shortest path from $4$ to $3$ that does not have to go through the special vertices $1$ and $2$. Thus, we can remove $1$ and $2$ and the bag $l$ and recursively perform an in-bag shortest path in the rest of the graph. Note that even after removing $l$, $3$ and $4$ appear in the same bag $p$. So, this recursive call creates imaginary direct edges between them, showing their shortest path in $G$ (iii). Finally, we perform another all-pairs shortest path computation in $G[V_l]$. This creates additional imaginary edges (iv) that preserve the shortest distances for special vertices. We do not need to reconsider the rest of the graph since all corresponding shortest paths outside $V_l$ are already computed by the red edges in (iii).
\begin{algorithm2e}[H]
    \DontPrintSemicolon
    \caption{Same-bag preprocessing.}
    \label{algorithm:samebag}
    \SetKwFunction{LOC}{LocalPreprocessing}
    \SetKwProg{Fn}{Function}{:}{end}
    \SetKwFunction{FW}{Floyd--Warshall}
    \KwIn{weighted graph $G = (V, E)$ and its tree decomposition $T_G$}
    $d(:, :) \leftarrow$ $\infty$\\
    \For{$v\in V$}{
        $d(v, v) := 0$
    }
    \For{$(u, v, w)\in E$}{
        $d(u, v) := \min(d(u, v), w)$\\
    }
    \LOC{$T_G$} \\
    \Fn{\FW{$V'$}}{
        \For{$w\in V'$}{
            \For{$u,v\in V'$}{
                $d(u, v) := \min(d(u, v), d(u, w) + d(w, v))$\\
            }
        }
    }
    \Fn{\LOC{$T$}}{
        Let $b_l$ be a leaf bag in $T$\\
        $b_p \leftarrow$ parent of $b_l$\\
        \FW{$V_{b_l}$} \\
        \If{$b_l$ has a parent bag $b_p$}{
            \LOC{$T-b_l$}\\
            \FW{$V_{b_l}$} \\
        }
    }
\end{algorithm2e}

\para{Balanced Ancestor Preprocessing} This technique balances the effective height of the tree decomposition without increasing its width by overlaying a centroid decomposition. As established previously, for any vertices $u \in b_u$ and $v \in b_v$, the lowest common ancestor bag $l = lca(b_u, b_v)$ in the centroid decomposition $T'$ acts as an unavoidable bottleneck in the original tree decomposition $T$. Consequently, any path from $u$ to $v$ in $G$ must intersect $V_l$. By precomputing the shortest paths from every vertex in $V_l$ to all vertices in its $T'$-descendant bags, we can answer any distance query by joining the summaries at $l$:
$$
d_{u, v}(G) = \min_{w\in V_{l}}(d_{u, w}(G) + d_{w, v}(G)).
$$
Because $T'$ has a logarithmic depth, every bag possesses at most $\mathcal{O}(\log n)$ ancestors. Thus, we only need to compute and store $\mathcal{O}(n \log n)$ ancestor-descendant distance summaries. Specifically, for every bag $b_1 \in \mathcal{B}$ and every descendant bag $b_2$ of $b_1$ in $T'$, we must compute $d_{u, v}(G)$ for all $u \in V_{b_1}$ and $v \in V_{b_2}$.

Let $T_{b_1}$ denote the connected component of $T$ that is assigned to $b_1$ during the recursive construction of the centroid decomposition. It is a structural property of centroid decompositions that a bag $b_2$ is a descendant of $b_1$ in $T'$ if and only if $b_2 \in T_{b_1}$. (In Figure~\ref{fig:centroid}, these subcomponents $T_{b_1}$ are illustrated as dashed boxes; for instance, $T_{11}$ comprises the bags $\{6, 9, 11, 13, 14, 15\}$). 

To compute the summaries efficiently, we root the subtree $T_{b_1}$ at $b_1$ and traverse its bags top-down. If $b_2 = b_1$, the distances $d_{u, v}(G)$ are already available from the local preprocessing phase. Otherwise, let $p$ be the parent of $b_2$ in $T_{b_1}$. Because $p$ strictly separates $b_2$ from $b_1$ in $T$, the cut property implies that any path from $u \in V_{b_1}$ to $v \in V_{b_2}$ must intersect their intersection $V_p \cap V_{b_2}$. This yields the optimal substructure:
$$
d_{u, v}(G) = \min_{w \in V_p \cap V_{b_2}} \left(d_{u, w}(G) + d_{w, v}(G)\right).
$$
Since $b_2$ is processed top-down, the distances $d_{u, w}(G)$ from $b_1$ to the parent bag $p$ have already been computed. Additionally, the intra-bag distances $d_{w, v}(G)$ within $b_2$ are known from local preprocessing. This dynamic programming formulation safely computes all required summaries.

\para{Running Time Analysis} Standard algorithms can compute a tree decomposition~\cite{DBLP:journals/siamcomp/Bodlaender96} and a centroid decomposition~\cite{della2019new} in linear time. To facilitate rapid query resolution, we construct the lowest common ancestor (LCA) data structure over $T'$ in $\mathcal{O}(n \log n)$ time, which subsequently answers LCA queries in constant $\mathcal{O}(1)$ time~\cite{bender2005lowest}.

For the distance computations, local preprocessing operates in $\mathcal{O}(n \cdot \tau^3)$ time. During balanced ancestor preprocessing, the algorithm processes $\mathcal{O}(n \log n)$ valid ancestor-descendant bag pairs $(b_1, b_2)$. For each pair, the dynamic programming transition evaluates the intermediate boundary vertices (bounded by $\tau$), bringing the overall preprocessing runtime to $\mathcal{O}(n \log n \cdot \tau^3)$. Once precomputation is complete, answering a single shortest path query between any two vertices requires finding their respective bags, querying the LCA in $T'$, and taking the minimum sum over the intermediate vertices in the LCA bag. This takes exactly $\mathcal{O}(\tau)$ time. Crucially, under the assumption that the graph has a constant bounded treewidth ($\tau = \mathcal{O}(1)$), the entire preprocessing algorithm operates in $\mathcal{O}(n \log n)$ time, enabling $\mathcal{O}(1)$ on-demand query answering.

\newpage

\chapter{Exploiting the Sparseness of Control-Flow and Call Graphs for Efficient and On-Demand Algebraic Program Analysis}
\label{chp:apa}

\chapterpublication{G.K. Conrado, A.K. Goharshady, K. Kochekov, Y.C. Tsai, A.K. Zaher.
    \textbf{\textit{Exploiting the sparseness of control-flow and call graphs for efficient and on-demand algebraic program analysis}}.
    ACM Conference on Object-Oriented Programming, Systems, Languages, and Applications, OOPSLA 2023~\cite{conrado2023exploiting}.}

\section{Introduction} \label{sec:apa-intro}

\begin{figure}
	\centering
	\includegraphics[width=0.4\textwidth]{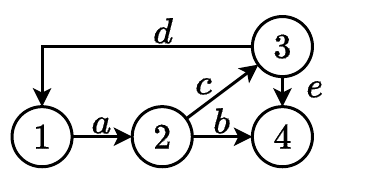}
	\caption{A graph $G$ with vertices $1, 2, 3, 4$ and edges $a, b, c, d, e$ with weights $\sem{a}, \sem{b}, \sem{c}, \sem{d}, \sem{e}$ respectively.}
	\label{fig:apa-graph}
\end{figure}

\paragraph{Algebraic Program Analysis (APA)}
 Algebraic Program Analysis traces its roots to the algebraic approach to solving path problems in graphs, as exemplified by~\cite{backhouse1975regular, Tarjan81a}. The elegant idea in~\cite{Tarjan81a} was to first compute a regular expression $\regexp$ capturing all paths of interest in a given graph and then reinterpret $\regexp$ in a different algebraic structure $\alg$, which is often a Kleene algebra. More formally, if $A$ is a Kleene algebra, then the reinterpretation is a homomorphism from regular expressions to $A$. For example, suppose we are interested in finding the length of a shortest path from vertex $1$ to $4$ in the graph $G=(V,E)$ in Figure~\ref{fig:apa-graph}, where every edge has a real weight assigned by a function $\sem{.}:E\rightarrow\mathbb R$. We can first compute a regular expression $\regexp$ that captures all paths from $1$ to $4$. For example, we can set $\regexp := (a \cdot c \cdot d)^* \cdot (a\cdot b + a \cdot c \cdot e)$. We then consider the algebra $(A, \add, \mult, \kstar, \zero, \one)$, whose components are defined as follows:
\[
 	A := \mathbb R \cup \{-\infty, +\infty\} \quad  x \add y := \min\{x, y\} \quad x \mult y := x + y \quad x^\kstar := \left\{\begin{matrix} 
 	0	& x \geq 0 \\ 
 	-\infty	& x < 0 
 	\end{matrix}\right. 
	\quad \quad
\]
\[
\zero := +\infty \quad \one := 0
\]

Replacing every edge in $\regexp$ with its weight and reinterpreting the result in $A$ will yield the shortest path from $1$ to $4$, since combining two paths means selecting the one of shortest length, which is represented by the operator $\add$, and concatenating two paths means adding their lengths, which is represented by the operator $\mult$. More specifically, the length of the shortest path is $$\sem{\regexp} := \left( \sem{a} \mult \sem{c} \mult \sem{d}\right)^\kstar \mult \left(\sem{a} \mult \sem{b} \add \sem{a} \mult \sem{c} \mult \sem{e}\right).$$
Thus, to obtain the shortest path, the first step was to compute $\regexp$ and the second step was to reinterpret it in $A$. While shortest path is interesting in its own right, algebraic program analysis is particularly focused on the case where the graph $G$ is the control-flow graph (CFG) of a program $P$, or a combination of its control-flow and call graph (CG), so that the paths in $G$ model runs of $P,$ and the elements in $A$ are program summaries. The idea is to assign a semantic meaning $\sem{e} \in A$ to every edge $e \in E$ and extend the semantics to paths and regular expressions, in a way that ensures $\sem{\regexp}$ is the desired result of the static analysis. For example, a standard data-flow analysis such as~\cite{kildall} can be modeled in this framework by an algebra in which every element $a \in A$ is a transformer function, mapping data facts that hold before the execution of a program fragment to those that may/must hold after its execution. Here, $\mult$ is function composition and $\add$ is the join/meet operator. Thus, $\sem{\regexp}$ yields the join/meet-over-all-paths answer. See Section~\ref{sec:apa-apa} for a more detailed example. 

The APA framework models a wide variety of static analysis tasks, including data-flow~\cite{kildall,ifds,DBLP:journals/tcs/SagivRH96}, recurrence analysis~\cite{DBLP:conf/pldi/KincaidBBR17}, predicate abstraction and loop summarization~\cite{DBLP:conf/atva/KroeningSTTW08}, termination analysis~\cite{DBLP:conf/pldi/0001K21} and invariant generation~\cite{DBLP:journals/pacmpl/KincaidCBR18}. See~\cite{breck2020enhancing,apa} for a more detailed treatment and a recent survey/tutorial on APA. APA provides a dualistic contrast to the classical approach of iterative abstract interpretation. Most static analyses can be thought of as ways of solving a system of possibly recursive semantic equations. As beautifully put in~\cite{apa}, APA's approach is to first find a closed-form solution, i.e.,~the regular expression $\regexp,$ and then interpret it based on program semantics. This is in contrast to the classical approach in abstract interpretation which first interprets and then solves the equations by an iterative method.

\paragraph{Intraprocedural APA} If our underlying graph $G$ is the control-flow graph of a single function in a program $P$, then the APA approach above is said to be {intraprocedural}. At the heart of intraprocedural APA is the algorithm of~\cite{DBLP:journals/jacm/Tarjan81b} which can compute the regular path expression $\regexp$ in $\mathcal{O}(n \cdot \alpha(n))$ where $n$ is the number of vertices and edges\footnote{We do not distinguish between the number of vertices and edges since a control-flow graph with $n$ vertices has $\mathcal{O}(n)$ edges.} in the graph $G$ and $\alpha$ is the inverse Ackermann function. This algorithm is applicable to reducible flow graphs, which contain almost all real-world control-flow graphs. Tarjan's algorithm produces a representation of the path expression as an expression tree (similar to a parse tree) with
$\mathcal{O}(n \cdot \alpha(n))$ vertices. This bound is tight, i.e. there are cases where the representation's size is $\Omega(n \cdot \alpha(n))$. Thus, the overall runtime of an intraprocedural APA is $\mathcal{O}(n \cdot \alpha(n) \cdot k)$ assuming that the evaluation of each atomic operation in the algebra, i.e.,~$\add, \mult$ and $\kstar,$ takes $\mathcal{O}(k)$ time. Crucially, this is the runtime when the start vertex is fixed. More specifically, given a fixed starting vertex $s,$ which usually corresponds to the entry of the function, Tarjan's algorithm computes a regular expression $\regexp_t$ for every vertex $t$. This expression models all paths from the fixed vertex $s$ to $t$ in $G.$ We then reinterpret $\regexp_t$ in $\alg.$

\paragraph{Interprocedural APA} The challenge in an interprocedural APA, analyzing the entirety of a program $P$ which can include many functions, is that we can no longer rely directly on the algorithm of~\cite{DBLP:journals/jacm/Tarjan81b}. Suppose our graph $G = (V, E)$ is an interprocedural control-flow graph, containing CFGs of each of the functions in $P,$ together with interprocedural edges that model function calls and returns. Given $s, t \in V,$ Tarjan's algorithm produces a regular expression $\regexp$ capturing all paths from $s$ to $t$ in $G.$ However, not every path in $G$ corresponds to a valid execution of $P.$ For example, suppose that $P$ has three functions $f_1, f_2, g$ and both $f_1$ and $f_2$ call $g$ in their code. An execution that starts with $f_1$ and goes into $g$ should return back to $f_1$ when $g$ reaches its endpoint. However, in the graph $G,$ the endpoint of $g$ also has an edge that goes back to $f_2$. Thus, $G$ contains a path that starts in $f_1,$ goes through $g$ and returns to the wrong caller $f_2.$ Such paths are called interprocedurally invalid and should not be included in the analysis. See~\cite{ifds} for a more formal explanation of this point. To overcome this difficulty, interprocedural APA often consists of three steps as in~\cite{sharir1978two,DBLP:conf/ifip2/CousotC77}:
\begin{compactenum}
	\item For every function $g$ of the program $P,$ a summary $\sem{g} \in A$ is computed. $\sem{g}$ models the behavior and effects of $g,$ including those of any descendant functions that might be (transitively) called by $g$\footnote{We assume function summaries are given as part of the input and account for recursion.}.
	
	\item Whenever a function $f$ contains a call to $g,$ an edge $e$ is added from the vertex of the call site in $f$ to its corresponding return site in $f.$ Moreover, we set $\sem{e}$ based on $\sem{g}$ such that the entire execution of the call to $g$ can be summarized by a single edge in the graph. We also remove the edge from the endpoint of $g$ back to $f.$
	\item The intraprocedural APA algorithm is applied on the modified graph obtained in the previous step.
\end{compactenum}
The trick above reduces interprocedural APA to the intraprocedural case. Intuitively, any run of the program that reaches the call to $g$ in $f$ is either going to return from that call, which is modeled by $e,$ or reach the analysis endpoint $t$ without returning, which is why we have removed the edge from $g$ back to $f.$ See Section~\ref{sec:apa-apa} for an example. Of course, the sticking point is how to compute the summaries in step (1) above. This can be done either using the Newtonian program analysis technique of~\cite{DBLP:journals/jacm/EsparzaKL10} or its more recent enhancement in~\cite{DBLP:journals/toplas/RepsTP17}.  Note that, although each APA query has a fixed start $s$ and endpoint $t,$ the summaries in step (1) have to be computed only once and can then be reused for different values of $s$ and $t$. 

\paragraph{On-Demand Analysis} In this work, we consider the on-demand setting for APA. In our setting, the initial input consists of a program $P,$ a regular algebra $\alg,$ a semantic function $\sem{.}: E \rightarrow A$ mapping every transition of the program to an element of the algebra, and a summary $\sem{f} \in A$ for every function $f$ in $P.$ The algorithm is allowed some time to preprocess this input and then receives a large number of on-line APA queries. Each query provides two program points $s$ and $t$ and asks for the result of the APA analysis starting from $s$ and ending at $t$. The goal is to avoid running a new APA instance for each query and instead find a more scalable solution. In other words, our goal is to spend $o(n \cdot \alpha(n) \cdot k)$ time per query so that answering many queries is strictly faster than handling each query separately.

Note that we do not consider the summarization step, i.e.,~step (1) above, and instead assume that the function summaries are given as part of the input. This is due to the following reasons: (i)~Computing function summaries is an orthogonal and well-studied task which can be handled by~\cite{DBLP:journals/jacm/EsparzaKL10,DBLP:journals/toplas/RepsTP17} or analysis-specific worklist algorithms such as~\cite{ifds}, and (ii)~Even a na\"ive algorithm that computes a new regular expression $r$ for every query can still reuse the summaries. Hence, even without our contributions in this work, the summaries never had to be computed more than once. Thus, the challenge is in speeding up steps (2) and (3).

\paragraph{Motivation for On-Demand Analysis} On-demand analyses are quite common in the static analysis literature. For example,~\cite{vmcai,DBLP:conf/popl/DuesterwaldGS95,DBLP:conf/sigsoft/HorwitzRS95,DBLP:conf/esop/ChatterjeeGIP20,DBLP:journals/acta/BabichJ78a,DBLP:conf/oopsla/SridharanGSB05,DBLP:conf/issta/YanXR11,DBLP:conf/popl/ZhengR08,DBLP:conf/deductive/Reps93} are some of the works that consider an on-demand variant of an analysis that can be modeled in the APA framework. Thus, our work can be seen as their unification and extension. To quote from~\cite{DBLP:conf/esop/ChatterjeeGIP20,DBLP:conf/deductive/Reps93}, on-demand analyses are especially important for just-in-time compilers and their speculative optimizations. They also reduce the overall runtime of the analysis by (i)~potentially reusing the information obtained in previous queries to speed up future queries, (ii)~narrowing down the focus to specific points or facts of interest, (iii)~reducing the work in preliminary phases by avoiding an exhaustive computation of all query results in preprocessing, (iv)~side-stepping incremental updating problems, and (v)~offering the analysis as a user-level operation that can be used by the programmers when debugging. Note that during debugging, the programmer is not interested in the result of an analysis whose startpoint $s$ is the beginning of the program, but would rather have an on-demand analysis starting at the current point.

\paragraph{Sparsity Parameters} The main high-level insight that allows us to speed up on-demand APA is to recognize that control-flow and call graphs (CFGs and CGs) of programs are not arbitrarily complex. Instead, they have many natural structural and sparsity properties that can be exploited to obtain faster algorithms. Indeed, the classical algorithm of~\cite{DBLP:journals/jacm/Tarjan81b} which is the basis of modern APA is itself a faster version of Kleene's NFA-to-regex translation~\cite{kleene1956representation} and the speedup was achieved by exploiting the fact that Gaussian elimination can be performed more efficiently on reducible flow graphs. Unfortunately, the assumptions of~\cite{DBLP:journals/jacm/Tarjan81b} are not enough for our case. Instead, we consider several sparsity parameters for both CFGs and CGs. More specifically, we rely on nesting depth or treewidth for CFGs, and treedepth for CGs. These parameters are formally defined in Section~\ref{sec:apa-para}, and the next paragraphs provide an intuitive summary of the process.

\paragraph{Sketch of Intraprocedural Results} We first start with intraprocedural on-demand APA and show how to make it more efficient assuming that the analyzed program $P$ is structured and has a bounded nesting depth. While most real-world programs have a small nesting depth, one can of course write structured programs with an arbitrary depth. Thus, we then extend our approach to graphs with bounded treewidth. Treewidth~\cite{robertson1986graph} is one of the most commonly-used parameters in static analysis and model checking~\cite{aiswarya2022treewidth}. It is a measure of tree-likeness of graphs. Intuitively, a graph with treewidth $w$ can be decomposed into parts of size at most $w+1$ that are connected to each other in a tree-like manner. This is called a tree decomposition. It is well-known that structured programs have CFGs with a treewidth of at most~$7$~\cite{thorup1998all}.

\paragraph{Sketch of Interprocedural Results} We then turn our attention to the more challenging problem of interprocedural APA. To handle interprocedural queries and speed up on-demand APA, we have to consider not only the CFGs but also the CG. Moreover, we cannot simply apply the interprocedural-to-intraprocedural reduction mentioned above since this leads to a graph that does not share the structural properties of the original CFGs, i.e.,~the treewidth can get arbitrarily large. Thus, the reduction above is not applicable to the on-demand setting. To overcome this challenge, we exploit two other sparsity parameters over the CGs. The first parameter is the number of call sites in each function and the second parameter is the CG's treedepth. Treedepth is a cousin of treewidth that, intuitively, models the extent to which a graph looks like a shallow tree. Call graphs of real-world programs are expected to have bounded treedepth because most functions only call a small subset of previously defined functions, so the call graph hardly forms large cliques. Even a long chain of \emph{distinct} non-recursive functions $f_1, f_2, \ldots, f_m$ such that each $f_i$ calls $f_{i+1}$ would have a treedepth of $\mathcal{O}(\log m).$ There is also a recent work~\cite{vmcai} that establishes the boundedness of CG treedepths experimentally. Note that we are only talking about the graph induced by the function calls themselves, and not putting any limits on the size of the function-call stack, which can grow arbitrarily large by recursion. In fact, functions that call themselves have no impact in the treedepth of call graph whatsoever. Notice that although it is possible for a call graph to have theoretically arbitrary treedepth, we are only claiming that, in practice, this parameter is bounded in real-world programs.

\paragraph{Our Contributions} Based on the discussion above, our specific contributions are as follows:
\begin{compactitem}
	\item \textbf{\emph{Intraprocedural APA}}
	\begin{compactitem}
	\item \emph{Exploiting Nesting Depth:}	Assuming the CFG has bounded nesting depth, we provide an algorithm for on-demand intraprocedural APA that takes $\mathcal{O}(n \cdot \log \log n \cdot k)$ preprocessing time and answers each APA query in $\mathcal{O}(k)$ time. Recall that $n$ is the number of lines of code in the program and $k$ is the time needed to evaluate an atomic operation in the algebra. This algorithm has a runtime similar to that of classical APA even for a single query, differing only by a factor of $\log \log(n) / \alpha(n)$. The improvement becomes more pronounced as the number of queries grows. Our algorithm spends only $\mathcal{O}(k)$ time on each additional query, whereas classical APA takes $\mathcal{O}(n \cdot \alpha(n) \cdot k)$ time.
	
	\item \emph{Exploiting Treewidth:} Assuming the CFG has bounded treewidth, we provide another algorithm for on-demand APA that takes $\mathcal{O}(n \cdot \log n \cdot k)$ time in preprocessing and then answers each APA query in $\mathcal{O}(k).$ Again, the improvements over classical APA are huge. Our preprocessing is slower than a single APA only by a sub-logarithmic factor of $\log n / \alpha(n).$ This is more than compensated for by our much faster query time. We spend only $\mathcal{O}(k)$ to answer each query, whereas the classical baseline takes $\mathcal{O}(n \cdot \alpha(n) \cdot k).$
	\end{compactitem}

	\item \textbf{\emph{Interprocedural APA}}
	\begin{compactitem}
		\item \emph{Exploiting Treedepth:} Assuming that the CG has bounded treedepth and that there is a constant bound on the number of function call sites in each function, we present an algorithm for interprocedural on-demand APA that matches our intraprocedural runtime bounds and provides the exact same improvements over classical APA. Specifically, our algorithm spends either $\mathcal{O}(n \cdot \log n \cdot k)$ or $\mathcal{O}(n \cdot \log \log n \cdot k + m \cdot \log m \cdot k)$ time in preprocessing, where $m$ is the number of functions, and then answers each interprocedural APA query in $\mathcal{O}(k).$
	\end{compactitem}
	
	\item \textbf{\emph{Experimental Results.}} Finally, we provide experimental results over real-world programs from the literature, demonstrating the effectiveness of our approach and its significant gains in efficiency, beating the classical APA's runtime by several orders of magnitude.
\end{compactitem}

\paragraph{Novelty} This is the first work to obtain faster runtimes for on-demand APA in comparison with repeated application of classical APA. While similar results exist for special cases of APA, as mentioned further below, none of the previous works were able to handle general APA in an on-demand setting. Thus, our approach can be seen as a unification and extension of all previous on-demand algorithms for special cases of APA, such as data-flow. In terms of algorithmic ideas, the techniques used in our nesting-depth-based algorithm are entirely novel. More importantly, our algorithm for treewidth-based APA uses an elegant combination of tree decompositions and centroid decompositions, which was not known before and helps avoid the treewidth blowup present in prior treewidth-based static analyses in the literature.

\paragraph{Related Work} We consider several families of related work:
\begin{compactitem}
	\item \emph{Treewidth-Based Model Checking.} Treewidth is arguably the most commonly used graph parameter in static analysis and model checking. It was initially used for the problem of register allocation in compiler optimization~\cite{thorup1998all}, but soon found more applications, notably in model checking when specifications are given in the monadic second order logic of graphs~\cite{kneis2009practical,courcelle1990monadic,borie1992automatic}, $\mu$-calculus~\cite{obdrvzalek2003fast}, local restrictions of LTL~\cite{ferrara2005treewidth} or Datalog and finite-variable logics~\cite{dalmau2002constraint}. Treewidth has also been used in the analysis of Markov chains and decision processes and to compute quantitative properties such as mean payoff~\cite{ab,DBLP:conf/atva/AsadiCGMP20}. See~\cite{aiswarya2022treewidth} for a survey of treewidth-based results in verification.
	
	\item \emph{On-Demand Algorithms for Special Cases of APA.} Standard formulations of data-flow analysis are special cases of APA. This holds both for the intraprocedural analyses of~\cite{kildall} and the interprocedural (IFDS) framework of~\cite{ifds}. There has been extensive research focused on producing on-demand variants of these data-flow analyses. Examples of works in this direction include~\cite{DBLP:journals/acta/BabichJ78a,DBLP:conf/sigsoft/HorwitzRS95,DBLP:conf/deductive/Reps93,DBLP:conf/popl/DuesterwaldGS95}. While these works provide significant practical gains in efficiency, their only theoretical guarantee is that of same worst-case runtime, i.e.,~they are guaranteed not to use more time than a repeated application of classical data-flow. The work~\cite{DBLP:conf/esop/ChatterjeeGIP20} provided the first on-demand interprocedural data-flow analysis with a theoretically-improved runtime bound. However, it was severely limited and could only handle \emph{same-context} interprocedural queries, i.e.,~queries limited to paths that leave the function-call stack unchanged. Notably, it used treewidth as a parameter. Thus, our work can be seen as a significant extension of~\cite{DBLP:conf/esop/ChatterjeeGIP20} which (a)~can handle general APA instead of just data-flow, and (b)~is not limited to same-context queries. If applied to data-flow analysis, our algorithms achieve the same complexity as~\cite{DBLP:conf/esop/ChatterjeeGIP20}. Another recent work in this direction is~\cite{vmcai}, which also uses treedepth for IFDS analysis. In comparison, we handle the more general case of APA, instead of IFDS, and obtain the same runtime bounds. There are also on-demand approaches to other special cases of APA such as alias and points-to analyses~\cite{DBLP:conf/popl/ZhengR08,DBLP:conf/issta/YanXR11,DBLP:conf/oopsla/SridharanGSB05}. However, these directions are not as well-studied as on-demand data-flow. Finally, the APA-based recurrence analyses in~\cite{DBLP:conf/pldi/KincaidBBR17} have a compositional nature that makes them amenable to on-demand settings.
	
	\item \emph{Semiring-Based Program Analysis.} Perhaps the closest works to ours are~\cite{a2,a3}. These works consider a nonstandard variant of APA in which summaries are taken from a semiring $(A, \add, \mult, \zero, \one)$ instead of a Kleene or regular algebra. Note the absence of the Kleene star operator $\kstar$. They then use parameterization by treewidth to obtain efficient on-demand algorithms. Thus, our work is inspired by these approaches in its use of the same parameter. However, they have important limitations that are absent from our work: (a)~like~\cite{DBLP:conf/esop/ChatterjeeGIP20}, they can handle only same-context queries, and (b)~they impose a constant bound $h$ on the stack height, whereas we consider all valid paths without limiting the height of the function-call stack. On the other hand,~\cite{a2} handles concurrent programs, whereas our setting is single-threaded. That said, the most important difference between our work and~\cite{DBLP:conf/esop/ChatterjeeGIP20,a2,a3} is our use of a different treewidth-based algorithm. The algorithms in these prior works require \emph{balanced} tree decompositions obtained from~\cite{balance1,bodlaender1998parallel} at the expense of a linear blowup in treewidth. Although this blowup does not change the asymptotic complexity, it has a significant practical impact and slows preprocessing by more than one order of magnitude because the preprocessing phase depends cubically on treewidth. We instead combine tree and centroid decompositions, thereby avoiding balancing and preserving the original treewidth.
\end{compactitem}

\section{Algebraic Program Analysis} \label{sec:apa-apa}

In this section, we formally define our notation and the algebraic program analysis (APA) problem in both intraprocedural and interprocedural settings.

\paragraph{Programs, Functions and CFGs} We define our programs in a manner similar to~\cite{ifds}. A \emph{program} $P$ is a collection $P = \{f_1, f_2, \ldots, f_m\}$ of \emph{functions}. Each function $f_i$ is defined by a \emph{control-flow graph} (CFG) $G_i = (V_i, E_i, \top_i, \bottom_i, C_i, R_i, \Phi_i)$ in which:
\begin{compactitem}
	\item $V_i$ is a finite set of vertices, $\top_i \in V_i$ is a distinguished \emph{start} vertex and $\bottom_i \in V_i$ is a distinguished \emph{end} vertex. Intuitively, each vertex corresponds to one line of the program, except that function calls are broken into two lines as described below. $\top_i$ corresponds to the first line of $f_i$ and $\bottom_i$ to its last line.
	\item $E_i \subseteq V_i \times V_i$ is a finite set of directed edges, modeling the flow of control in the program.
	\item $C_i \subseteq V_i$ is a (potentially empty) set of \emph{call site} vertices and is in one-to-one correspondence with $R_i \subseteq V_i$ which is the set of \emph{return site} vertices. In other words, every $c \in C_i$ has a corresponding $r_c \in R_i$. There is an edge from $c$ to $r_c$, which is the only outgoing edge of $c$ and the only incoming edge of $r_c.$ The sets $C_i$ and $R_i$ are disjoint.
	\item $\Phi_i: C_i \rightarrow \{f_1, \ldots, f_m\}$ assigns a function to each call site. Intuitively, when the program reaches $c \in C_i,$ it calls the function $\Phi_i(c),$ and when that function's execution ends, control returns back to the corresponding return site $r_c.$
\end{compactitem}
We let $V := \bigcup_{i=1}^m V_i$ be the set of all vertices in the entire program and define $G, E, C, R,$ and $\Phi$ analogously. A \emph{path} in $G$ is a sequence $e_1 = (v_1, v_2), e_2 = (v_2, v_3), \ldots,$ $e_k = (v_k, v_{k+1})$ of edges in $E$ where each edge starts at the endpoint of the previous edge. 

\begin{figure}
	\vspace{-1em}
	\begin{subfigure}[t]{0.54\linewidth}
	\vspace{0pt}
	\vspace{0.5em}
	\begin{lstlisting}[numbersep=1pt]
	void f(int *p, int *&q){
		unsigned int temp; cin>>temp;
		while(temp--)
			swap(p, q);
	}
	int main(){
		int *p, *q;
		p = new int(100);
		f(p, q);
		return *q;
	}
	\end{lstlisting}
	\end{subfigure}\hspace*{-0.17\linewidth}\begin{subfigure}[t]{0.62\linewidth}
		\vspace{0pt}
		\vspace{2em}
		\includegraphics[width=\linewidth]{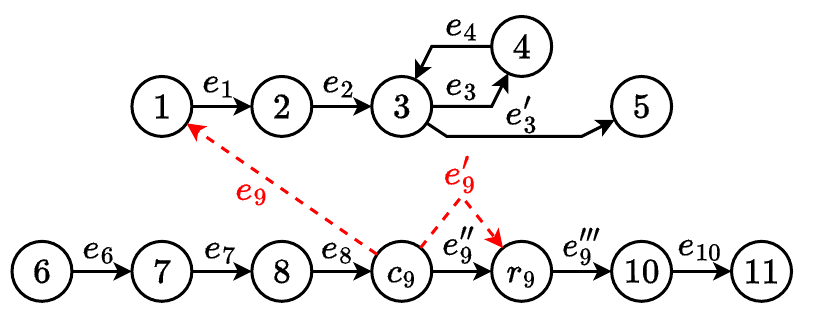}
	\end{subfigure}
\vspace{-1em}
\caption{A C++ program (left) and its CFGs (right). The added edges in the augmented graph are dashed in red.}
\label{fig:cfg}
\end{figure}

\paragraph{Example} Figure~\ref{fig:cfg} shows a program written in C++ and its CFGs (black edges).

\paragraph{Regular Expressions} The set of \emph{regular expressions} $\regexp$ over the graph $G$ is defined using the following grammar:
$$
\regexp ::=  e ~~|~~ \emptyset ~~|~~ \emptystring ~~|~~ \regexp + \regexp ~~|~~ \regexp \cdot \regexp ~~|~~ \regexp^* \quad \quad \quad e \in E
$$
We often use parentheses when writing regular expressions and otherwise assume that $^*$ takes precedence over $\cdot$ which in turn precedes $+.$ We use $\regexp^k$ as syntactic sugar defined by $\regexp^0 := \emptystring$ and $\regexp^k := \regexp^{k-1} \cdot \regexp$ for $k \geq 1.$
Every regular expression $\regexp$ defines a set $\paths{\regexp}$ of strings over $E:$
$$
\paths{e} := \{ e \} \quad \quad \paths{\emptyset} := \emptyset \quad \quad \paths{\emptystring} := \{ \emptystring \} \quad \quad \paths{\regexp_1 + \regexp_2} := \paths{\regexp_1} \cup \paths{\regexp_2} 
$$
$$
\paths{\regexp_1 \cdot \regexp_2} := \left\{ xy ~|~ x \in \paths{\regexp_1} \wedge y \in \paths{\regexp_2} \right\} \quad \quad \paths{\regexp^*} := \bigcup_{k=0}^\infty \paths{\regexp^k}
$$
Here, $\emptystring$ is the empty string.

\paragraph{Path Expressions~\cite{Tarjan81a}} Not every string of edges appearing in $\paths{\regexp}$ is necessarily a path in the graph $G.$ We say that $\regexp$ is a \emph{path expression} of type $(s, t)$ if every string appearing in $\paths{\regexp}$ is a path from $s$ to $t$ in $G.$ Furthermore, we say $\regexp$ is an \emph{$(s, t)$-summary} if $\paths{\regexp}$ is exactly the set of all paths from $s$ to $t$ in $G.$ The work~\cite{DBLP:journals/jacm/Tarjan81b} provides an algorithm that computes an $(s, t)$-summary in time $\mathcal{O}(n \cdot \alpha(n))$ where $n$ is the number of vertices in the CFG.

\paragraph{Example} In Figure~\ref{fig:cfg}, we can compute a $(1, 5)$-summary $\regexp = (e_1 \cdot e_2) \cdot (e_3 \cdot e_4)^* \cdot e_3'.$

\paragraph{Regular Algebra} A \emph{regular algebra} $\alg$ consists of a non-empty \emph{universe} set $A,$ two distinguished elements $\zero, \one \in A,$ together with two binary operations $\add: A \times A \rightarrow A$ (known as \emph{choice}, \emph{branching} or \emph{addition}) and $\mult : A \times A \rightarrow A$ (known as \emph{sequencing}, \emph{concatenation} or \emph{multiplication}), as well as a unary operation $\kstar: A \rightarrow A$ (known as \emph{iteration} or \emph{Kleene star}). With a slight misuse of notation, we  do not distinguish between the algebra and its universe and use $A$ to denote both. The precedence of operators is $\kstar > \mult > \add.$

\paragraph{Reinterpretation} Let $\sem{.} : E \rightarrow A$ be a \emph{semantic function} that assigns an algebra element $\sem{e} \in A$ to each edge $e \in E.$ Additionally, let $\regexp$ be a regular expression as above. The \emph{$\sem{.}$-interpretation} or \emph{reinterpretation} of $\regexp$ in $A$ is denoted by $\sem{\regexp}$ and defined as follows:
\[
\begin{aligned}
\sem{e} &:= \sem{e}, &
\sem{\emptyset} &:= \zero, &
\sem{\emptystring} &:= \one, \\
\sem{\regexp_1 + \regexp_2} &:= \sem{\regexp_1} \add \sem{\regexp_2}, &
\sem{\regexp_1 \cdot \regexp_2} &:= \sem{\regexp_1} \mult \sem{\regexp_2}, &
\sem{\regexp^*} &:= \sem{\regexp}^\kstar.
\end{aligned}
\]

\paragraph{Example} Suppose our goal is to do a null-pointer analysis on the program of Figure~\ref{fig:cfg}. Let $D = \{\overline{p}, \overline{q}\}$ where $\overline{x}$ models the fact that $x$ might be null. Let $A$ be the set of data-flow transformer functions of the form $2^D \rightarrow 2^D,$ mapping the set of facts before the execution of a program fragment to those that might hold afterwards. In this example, we have $\sem{e_7} := \lambda X.~~D, \sem{e_8} := \lambda X.~~X-\{\overline{p}\}$ and
$$
\sem{e_4} := \lambda X.~~\left( \overline{q} \in X ~?~ \{\overline p\} : \emptyset \right) \cup \left( \overline p \in X ~?~ \{ \overline q\} : \emptyset \right).
$$
For every other black edge $e,$ its interpretation $\sem{e}$ is the identity function $\lambda X.~~X.$ We define the addition operation as union and the multiplication as function composition. The iteration operator leads to the fixed-point that is the union of all compositions. More formally,
$$
a \add b := \lambda X.~~a(X) \cup b(X) \quad \quad a \mult b := \lambda X.~~b(a(X)) \quad \quad a^\kstar := \lambda X. ~~\cup_{k=0}^\infty  a^k(X)
$$
Recall that we already know a $(1, 5)$-summary $\regexp = (e_1 \cdot e_2) \cdot (e_3 \cdot e_4)^* \cdot e_3'.$ Let's reinterpret $\regexp$ in our algebra $A.$ We have 
$
\sem{\regexp} = (\sem{e_1} \mult \sem{e_2} ) \mult (\sem{e_3} \mult \sem{e_4})^\kstar \mult \sem{e_3'} = (\lambda X.~~X)^2 \mult (\lambda X.~~X \mult \sem{e_4})^\kstar \mult \lambda X.~~X = \sem{e_4}^\kstar = \lambda X.~~(X=\emptyset ~?~ X : D).$ In other words, $\sem{\regexp}$ is a data-flow transformer function that tells us the following: if none of $p$ and $q$ are null at the beginning of line $1,$ then none of them will be null at the end of line $5.$ However, even if one of them might be null at $1,$ then either of them might be null at $5.$

\paragraph{Intraprocedural APA} Our first APA algorithm considers the case of a single function. Our input has the following parts:
\begin{compactitem}
	\item A regular algebra $\alg;$
	\item A program $P$ consisting of a single function $f$ with no function call vertices; 
	\item A semantic function $\sem{.}: E \rightarrow A$ mapping each edge to an element of the algebra.
\end{compactitem}
Each APA query provides two vertices $s, t \in V.$ The analysis should respond to this query by outputting a single element $a \in A$ where $a = \sem{\regexp}$ for an $(s, t)$-summary $\regexp.$

\paragraph{Path Equivalence} We say two elements $a, b \in A$ are \emph{path-equivalent} and write $a \equiv b$ if there exist two path expressions $\regexp_a, \regexp_b$ such that $\sem{\regexp_a} = a, \sem{\regexp_b} = b$ and $\paths{\regexp_a} = \paths{\regexp_b}.$ Note that a query might not have a unique answer as different $(s, t)$-summaries might lead to different interpretations in $A$, but all answers are path-equivalent. The answer is unique if $A$ is a Kleene algebra (defined below). Although having more than one possible answer is technically allowed and our algorithms can handle it, this usually happens only when APA is combined with abstract interpretation~\cite{apa}. In these cases, we normally have a concrete algebra that is Kleene and an abstract one which is not. Moreover, any abstract solution in $A$ is equally acceptable.  See~\cite{apa,Tarjan81a} for examples of such analyses and more discussion.

\paragraph{Kleene Algebra~\cite{DBLP:conf/mfcs/Kozen90}} In an algebra $\alg,$ we say $a \prec b$ if $a \add b = b.$ The algebra $\alg$ is a \emph{Kleene algebra} if it satisfies the following requirements for all $a, b, c \in A$:
\begin{compactitem}
	\item \emph{Associativity:} $a \add (b \add c) = (a \add b) \add c$ and $a \mult (b \mult c) = (a \mult b) \mult c; $
	\item \emph{Commutativity of Addition:} $a \add b = b \add a;$
	\item \emph{Distributivity:} $a \mult (b \add c) = a \mult b \add a \mult c$ and $(b \add c) \mult a = b \mult a \add c \mult a;$
	\item \emph{Identity Elements:} $a \add \zero = \zero \add a = a$ and $a \mult \one = \one \mult a = a;$
	\item \emph{Idempotence:} $a \add a = a;$
	\item \emph{Annihilation:} $a \mult \zero = \zero \mult a = \zero;$
	\item As a result of the previous requirements, $\prec$ is a partial order on $A$. We further require:
	\begin{compactitem}
		\item \emph{Unfolding:} $\one \add a \mult a^\kstar \prec a^\kstar$ and $\one \add a^\kstar \mult a \prec a^\kstar.$
		\item \emph{Induction:} $a \mult b \prec b \Rightarrow a^\kstar \mult b \prec b$ and $b \mult a \prec b \Rightarrow b \mult a^\kstar \prec b.$
	\end{compactitem}
\end{compactitem}
Note that the algebra of regular expressions with union, concatenation and Kleene iteration is a Kleene algebra. Many classical static analyses, such as data-flow~\cite{kildall,ifds}, use program summaries that form a Kleene algebra. Kleene algebras also satisfy the following desirable property: If $\regexp_1$ and $\regexp_2$ are two $(s, t)$-summaries and we reinterpret them in a Kleene algebra $\alg$ using the same semantic function, we get $\sem{\regexp_1} = \sem{\regexp_2}.$ In other words, if we use a Kleene algebra in our APA, then we always get the same analysis result no matter what path expression is used to summarize all the paths from $s$ to $t,$ and thus the answer to every query is unique. Nevertheless, our algorithms do not assume that $\alg$ is a Kleene algebra and are applicable to any regular algebra. In some steps of the algorithms, it might seem like we are assuming $A$ is a Kleene algebra, e.g.,~we do not put parentheses when multiplying a series of elements, but this is not the case. Instead, we mean to emphasize the fact that multiplication order does not matter since any path-equivalent answer is acceptable and regular expressions form a Kleene algebra. We now turn to the interprocedural case of APA.

\paragraph{Function Summaries} A \emph{function summarizer} is a function $\sem{.}: \{f_1, \ldots, f_m\} \rightarrow A$ that assigns an element $\sem{f_i}$ of the algebra $A$ to every function $f_i$ in $P.$ We call $\sem{f_i}$ the \emph{summary} of $f_i.$ Intuitively, $\sem{f_i}$ models the effect of executing $f_i,$ including the actions taken by other functions that are recursively called within $f_i.$ In practice, such summaries are computed either by the Newtonian program analysis approach of~\cite{DBLP:journals/jacm/EsparzaKL10} or its recent extension with tensor products~\cite{DBLP:journals/toplas/RepsTP17}. For some analyses, there are also faster dedicated summarization procedures such as the worklist algorithm of~\cite{ifds} for data-flow.

\paragraph{Example} In Figure~\ref{fig:cfg}, since $f$ does not call any other functions, any $(1, 5)$-summary captures all possible execution paths of $f.$ We already have a $(1,5)$-summary $\regexp.$ However, note that in the call to $f$ at line $9,$ the variable $p$ is passed by value but $q$ is passed by reference. Thus, $q$ is the same variable in both the main function and $f,$ but each function has its own $p.$ Hence, $\sem{f}$ cannot affect $\overline{p}$ in the main function. In other words, we have $\sem{f} := \lambda X.~~\left( \sem{\regexp}(X) - \{\overline p\}\right) \cup (X \cap \{\overline p\}) = \lambda X.~~\left( X = \emptyset~?~ \emptyset : \{\overline q\} \right) \cup (X \cap \{\overline p\}).$ Simply put, we summarized the effects of $f$ as follows: $f$ does not affect the nullity of $p.$ If either $p$ or $q$ is null when the call to $f$ is made, then $q$ might be null at the end of $f$'s execution. Otherwise, $q$ is guaranteed to be non-null after $f$'s execution.

\paragraph{Augmented Graph~\cite{ifds}} Given a program $P$ consisting of functions $f_1, \ldots, f_m,$ we define the \emph{augmented graph} $\super{G} = (V, \super{E}) := (V, E \cup E_C \cup E_R),$ where $E_C$ is a set of \emph{interprocedural call edges} and $E_R$ is a set of \emph{intraprocedural call-to-return} edges. For every call vertex $c \in C,$ there is an edge $e_c \in E_C$ and another edge $e'_c \in E_R.$ Suppose that $\Phi(c) = f_i,$ i.e.,~$c$ calls the function $f_i,$ then $e_c$ would be an edge from $c$ to $\top_i$ and $e'_c$ a new edge from $c$ to its corresponding return site $r_c.$

\paragraph{Extending the Semantic Function} Given that we added new edges to our graph, we have to extend our semantics. The edge $e'_c = (c, r_c)$ is supposed to summarize the effect of the function call. Thus, we set $\sem{e'_c} := \sem{(c, \top_{i})} \mult \sem{f_i} \mult \sem{(\bottom_i, r_c)}.$ The edge $e_c = (c, \top_i)$ should flow information from the caller function (point $c$) to the callee $f_i$. Thus, $\sem{e_c}$ is defined based on the particular APA application. Similarly, the remaining edge between $c$ and $r_c$ should be used to transfer local information.

\paragraph{Intuition} The paths in the augmented graph $\super{G}$ correspond to interprocedurally valid execution paths in $P,$ i.e.,~paths that return to the correct callee when a called function's execution ends. To see this, consider an execution path of the program $P$ that reaches point $c$ and makes a call to $f_i$. There are two cases: Either this call to $f_i$ returns, in which case the entire execution of $f_i$ is summarized by $\sem{e'_c} = \sem{f_i},$ or the analysis endpoint $t$ is reached before $f_i$ returns, in which case we can take the edge $e_c.$ The subtle point here is that there is no edge from the endpoint of $f_i$ back to either $c$ or $r_c,$ thus a path that takes $e_c$ is committing not to return from $f_i$'s execution.

\paragraph{Example} Figure~\ref{fig:cfg} shows the additional edges in the augmented graph by dashed red lines. Since $e_9$ simply passes $p$ and $q$ to $f,$ we have $\sem{e_9} := \lambda X.~~X.$ However, $e_9'$ is supposed to short-circuit an execution of $f$ and thus we set $\sem{e_9'} := \sem{f}.$ Moreover, the edge $e_9''$ should pass the information about nullity of $p$ from $c_9$ to $r_9$. Thus, we set $\sem{e_9''} := \lambda X.~X\cap\{\overline p\}$. Suppose our goal is to see which variables might be null at line $10$ assuming the program starts at line $6.$ We compute a $(6, 10)$-summary regular expression in $\super{G}$ which is simply $e_6 \cdot e_7 \cdot e_8 \cdot (e_9' + e_9'') \cdot e_9'''.$ We then interpret it in $A$ to obtain
$
\lambda X.~~X \mult \lambda X.~~D \mult \lambda X.~~X-\{\overline p\} \mult (\sem{e_9'} \add \lambda X.~~X \cap \{\overline p\}) \mult \lambda X.~~X.
$ After a tedious calculation, the result is $\lambda X.~\{\overline q\},$ meaning that no matter which combination of variables are null at line $6,$ the variable $q$ might be null at line $10.$

\paragraph{Interprocedural APA} Based on the intuition above, the interprocedural variant of on-demand APA has an input consisting of the following parts:
\begin{compactitem}
	\item A regular algebra $\alg;$
	\item A program $P = \{f_1, f_2, \ldots, f_m\}$ together with a summary $\sem{f_i} \in A$ for each function $f_i \in P$;
	\item A semantic function $\sem{.}: \super{E} \rightarrow A$ that maps each edge of the augmented graph $\super{G}$ to an element of the algebra.
\end{compactitem}
Each interprocedural APA query provides two vertices $s, t \in V.$ The analysis should respond by outputting an element $a \in A$ where $a = \sem{\regexp}$ for an $(s, t)$-summary $\regexp$ over the augmented graph $\super{G}.$

\paragraph{Call Graph (CG)} The \emph{call graph} of $P$ is a directed graph $H = (\{f_1, \ldots, f_m\}, E_H)$ having one vertex for each function in $P$ and an edge $(f_i, f_j)$ if the function $f_i$ has a direct call to $f_j,$ i.e.,~$(f_i, f_j) \in E_H$ iff $\exists c\in V_i\quad\Phi(c) = f_j.$
While control-flow graphs $G_i$ have nice sparsity properties that we will exploit for faster on-demand APA, these properties are not preserved by the augmented graph $\super{G}.$ Thus, our algorithms instead work with the call graph $H$ and the $G_i$'s. In our example, the call graph has a single edge from main to $f$.

\section{Graph Sparsity Parameters and Decompositions} \label{sec:apa-para}

We now define the sparsity parameters that will be used in our algorithms. Throughout this section, suppose that a graph $G= (V, E)$ is fixed. The parameters and decompositions defined below assume an undirected $G.$ To apply them to a directed graph, we simply ignore the directions of the edges. Thus, every graph in the rest of this section is undirected.

\begin{figure}
	\includegraphics[width=.95\linewidth]{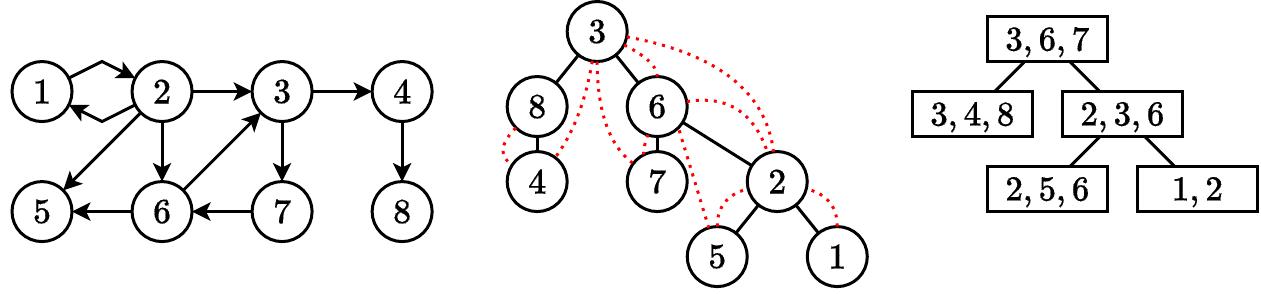}
	\vspace{-1em}
	\caption{A graph $G=(V, E)$ (left), a depth decomposition of $G$ (center) and a tree decomposition of $G$ (right).}
	\label{fig:apa-param}
	\vspace{-1em}
\end{figure}

\paragraph{Depth Decompositions~\cite{NESETRIL20061022}} A \emph{depth decomposition} of $G$ is a tree / forest $T = (V, E_T)$ on the same vertex set as $G$ such that every edge $e \in E$ of $G$ connects a vertex to one of its ancestors or descendants in $T.$ Let $A_v$ be the set of ancestors of $v$ in $T.$ If there is a path from $u$ to $v$ in $G,$ then it is straightforward to see that it has to visit $A_u \cap A_v.$ Intuitively, $A_u \cap A_v$ is a small cutset in $G$ that separates $u$ from $v.$
Figure~\ref{fig:apa-param} (center) shows a depth decomposition of the left graph. Edges of the original graph are traced in dotted red lines to show that they go between a vertex and an ancestor/descendant in the tree. 

\paragraph{Treedepth~\cite{NESETRIL20061022}} The \emph{treedepth} of a graph is defined as the smallest depth among all its depth decompositions. In our example, the treedepth is at most $3.$ Intuitively, treedepth is a measure of how much a given graph resembles a star or a shallow tree. Call graphs of real-world programs have small treedepth because the functions of a program are typically implemented in a chronological order and each function uses some of those implemented before it and potentially also a few that are implemented after it (in case of non-simple recursion)~\cite{vmcai}. For any fixed constant $d,$ there is an algorithm that decides whether an input graph has treedepth at most $d$ in linear time and also produces the witnessing depth decomposition if the answer is positive. Moreover, the treedepth of a graph $G$ is always greater than or equal to its treewidth~\cite{NESETRIL20061022}. Thus, in our algorithms, we only use treewidth.

\paragraph{Tree Decompositions~\cite{robertson1986graph}} A \emph{tree decomposition} of $G$ is a tree $T = (\bags, E_T)$ such that:
\begin{compactitem}
	\item Each node $b \in \bags$ of $T$ is called a \emph{bag} and contains a set $V_b \subseteq V$ of the vertices of $G.$ 
	\item The bags cover all vertices of $G,$ i.e.,~$\bigcup_{b \in \bags} V_b = V.$
	\item For every edge $(u, v) \in E,$ there is a bag $b \in \bags$ that contains both endpoints, i.e.,~$u, v \in V_b.$
	\item Every vertex $v \in V$ appears in a connected subtree of $T.$ Formally, suppose $b_3$ is a bag on the unique path from $b_1$ to $b_2$ in $T.$ Then, every vertex that appears in both $b_1$ and $b_2$ has to appear in $b_3,$ as well, i.e.,~$V_{b_1} \cap V_{b_2} \subseteq V_{b_3}.$
\end{compactitem}
The \emph{width} of a tree decomposition is the size of its largest bag minus 1, i.e.,~$w(T) := \max_{b \in \bags} \vert V_b\vert - 1.$ Figure~\ref{fig:apa-param} (right) shows a tree decomposition of the graph on the left with width $2.$ Much like depth decompositions, tree decompositions also allow us to find small cuts. If there is a path $\pi$ from $u$ to $v$ in $G$ and if $u$ appears in a bag $b_u$ and $v$ in $b_v$ in $T,$ then $\pi$ has to intersect every bag that appears on the unique path from $b_u$ to $b_v$ in $T.$ Thus, if $b$ and $b'$ are two neighboring bags in $T,$ their intersection $V_b \cap V_{b'}$ is a cut in $G$~\cite[Chapter 7]{cygan2015parameterized}. This is called the \emph{cut property} of tree decompositions.

\paragraph{Treewidth~\cite{robertson1986graph}} The \emph{treewidth} of $G$ is the smallest width among all of its tree decompositions. Intuitively, a graph with treewidth $w$ can be decomposed into smaller parts by repeatedly finding cuts of size $w$ and removing them. Another intuition is that it can be decomposed into small parts (bags) of size at most $w+1$ that are themselves connected in a tree-like manner. It is well-known that control-flow graphs of structured \texttt{goto}-free programs have a treewidth of at most $7$~\cite{thorup1998all}. This result comes with an algorithm that produces the corresponding tree decompositions in linear time. Moreover, each \texttt{goto} statement can increase the treewidth by at most one. 

\paragraph{Motivation for Decompositions} The main algorithmic importance of treedepth and treewidth is that they enable dynamic programming approaches over the respective decompositions~\cite{bodlaender1988dynamic}. Thus, many efficient algorithms designed for trees can be extended to graphs with bounded treedepth/treewidth, potentially by incurring an exponential runtime dependence on the parameter. Therefore, a large number of NP-hard problems become tractable when limited to the families of sparse graphs with bounded treewidth/treedepth~\cite{cygan2015parameterized,DBLP:conf/mfcs/Niedermeier04,NESETRIL20061022} and even problems with PTIME solutions can achieve an improved runtime over these sparse graphs~\cite{DBLP:journals/talg/FominLSPW18}. In our case, since it is known that CFGs and CGs have bounded treewidth and treedepth, respectively, these are the ideal parameters to exploit for efficient APA.

\paragraph{Centroid~\cite{jordan1869assemblages}} In a tree $T = (V_T, E_T)$ with $n$ vertices, a \emph{centroid} is a vertex whose removal breaks the tree into connected components of size at most $n/2$ each. Every tree has at least one centroid.

\begin{figure}
	\includegraphics[width=.95\linewidth]{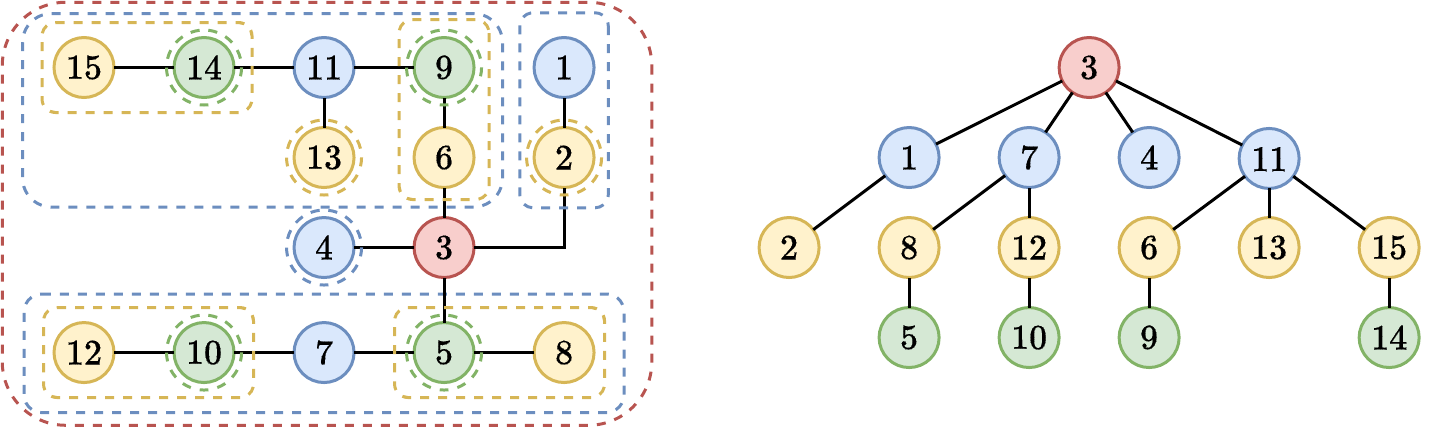}
	\caption{A tree $T$ (left) and a centroid decomposition $T'$ of $T$ (right)~\cite{centroid}.}
	\label{fig:apa-centroid} 
\end{figure}

\paragraph{Centroid Decompositions} Given a tree $T = (V_T, E_T),$ a \emph{centroid decomposition} of $T$ is a rooted tree $T'$ on the same vertex set. We define $T'$ recursively: First, find a centroid $c$ of $T$ and put it as the root of $T'.$ Then, remove $c$ from $T$ to break it into connected components $T_1, T_2, \ldots, T_m.$ Next, find a centroid decomposition $T'_i$ of each $T_i$. Finally, connect all the $T_i'$ decompositions together by making $c$ the joint parent of all their roots. Figure~\ref{fig:apa-centroid} shows a tree and a centroid decomposition. The dotted regions show the subtrees $T_i$ at each step. This figure is adapted from~\cite{centroid}, which is an excellent tutorial on centroid decompositions. The centroid decomposition has a depth of $\mathcal{O}(\log n)$ since we are cutting the size of the tree in half or less each time we find a centroid. As in previous cases, we have a cut property in centroid decompositions, too: Suppose that $u$ and $v$ are two vertices in $T$ and $\pi$ is the unique path between them. Let $l$ be the lowest common ancestor of $u$ and $v$ in $T'.$ The path $\pi$ is guaranteed to visit $l.$ Finally, it is notable that a centroid decomposition can be computed in linear time~\cite{della2019new}.

\section{Intraprocedural On-Demand APA} \label{sec:apa-intra}

In this section, we provide two algorithms for intraprocedural on-demand APA, i.e.,~the case where the program is a single function with no recursive calls. Since we have only one function, we simplify our CFG notation to $G = (V, E, \top, \bottom).$ Our first algorithm is more efficient and assumes we are given a structured program with loops and branches, but no arbitrary jumps (\texttt{goto} statements). It uses the nesting depth of the program as a parameter that is presumed to be small and obtains a preprocessing time of $\mathcal{O}(n \cdot \log \log n \cdot k),$ after which it can answer each query in $\mathcal{O}(k).$ This handles the vast majority of real-world programs as \texttt{goto} statements and large nesting depths are highly discouraged by programming style standards. However, there are also real-world programs that have large nesting depth or a few \texttt{goto} statements in each function. To handle these, we provide a second algorithm with a slightly higher preprocessing time of $\mathcal{O}(n \cdot \log n \cdot k)$ which only assumes the treewidth of the CFG is bounded. It is well-known that a structured program with $g$ \texttt{goto} statements has a treewidth of at most $7 + g$~\cite{thorup1998all} and that human-written programs never have a treewidth larger than $5$~\cite{java}.

\subsection{Exploiting Nesting Depth} \label{sec:intranest}

\paragraph{Overview} This algorithm exploits the fact that programs usually have bounded nesting depth, which is the maximum number of nested statements in a block of code. It executes the following steps, which are explained in more detail below:

\begin{compactenum}
\item Preprocessing Step 1: recursively obtain function summaries for subcomponents of a program, such as the summary for a \texttt{while} loop. This allows us to write the commands on each nesting depth as a sequence of function summaries.
\item Preprocessing Step 2: construct a data structure, namely a square-root tree, that allows us to efficiently search for function summaries of program segments at a fixed nesting depth.
\item Answering an APA query: use the data structure to query for the function summaries of the needed segment of our program. If the query endpoints are inside a nested statement, we need to find the answer within such a statement as well. This is done by another query. Since the number of nested statements is bounded by the nesting depth of the program, this is proportional to the maximum number of queries that will be necessary.
\end{compactenum}

\paragraph{Structured Programs} A \emph{simple program} is defined using the following grammar:
$$
P := P ; P ~|~ \texttt{branch}_l ~ P, P, \ldots, P~\texttt{end}_l ~|~ \texttt{loop}_l~P~\texttt{end}_l ~|~ \texttt{break}_{l} ~|~ \texttt{continue}_{l} ~|~ \sigma
$$
Here, $\sigma$ is an atomic operation that has no bearing on the control flow. \texttt{branch} captures multi-way branching caused by statements such as \texttt{if} and \texttt{switch} in common programming languages. We also have a generalized \texttt{loop} structure that can be instantiated to model \texttt{for} or \texttt{while} loops by assigning a suitable semantic meaning $\sem{e}$ to each edge $e$ of the CFG. Finally, note that our \texttt{break} and \texttt{continue} statements are labeled and can apply to any enclosing loop. We call these programs simple since they have only one procedure/function.

\paragraph{CFGs} Given a simple program $P$ we define its CFG $G_P = (V_P, E_P, \top_P, \bottom_P)$ recursively as follows:

\medskip\noindent
\resizebox{\linewidth}{!}{
\begin{tabular}{|c||c|c|c|c|}
	\hline
	$P$ & $V_P$ & $E_P$ & $\top_P$ & $\bottom_P$ \\ \hline \hline
	$\sigma$ & $\{ \sigma \}$ & $\emptyset $ & $\sigma$ & $\sigma$ \\ \hline
	$\texttt{continue}_l$  & $\{\texttt{continue}_l\}$ & $\emptyset$ & $\texttt{continue}_l$ & $\texttt{continue}_l$ \\ \hline
	$\texttt{break}_l$  & $\{\texttt{break}_l\}$ & $\emptyset$ & $\texttt{break}_l$ & $\texttt{break}_l$ \\ \hline 
	$P_1 ; P_2$ & $V_{P_1} \cup V_{P_2}$ & $E_{P_1} \cup E_{P_2} \cup \{ (\bottom_{P_1}, \top_{P_2}) \}$ & $\top_{P_1}$ & $\bottom_{P_2}$ \\ \hline
	$\texttt{branch}_l ~ P_1, P_2, \ldots, P_m~\texttt{end}_l$ & \makecell{$\bigcup_{i=1}^m V_{P_i}$ \\ $\cup \{ \texttt{branch}_l, \texttt{end}_l \}$} & $\bigcup_{i=1}^m \left(E_{P_i} \cup \{ (\texttt{branch}_l, \top_{P_i}), (\bottom_{P_i}, \texttt{end}_l) \} \right)$ & $\texttt{branch}_l$ & $\texttt{end}_l$ \\ \hline
	$\texttt{loop}_l~P' \texttt{end}_l$ & \makecell{$V_{P'}$ \\ $\cup \{\texttt{loop}_l, \texttt{end}_l\}$} & \makecell{$E_{P'} \cup \{ (\texttt{loop}_l, \top_{P'}), (\bottom_{P'}, \texttt{loop}_l), (\texttt{loop}_l, \texttt{end}_l) \}$ \\ $\cup \{ (v, \texttt{loop}_l) ~|~ v \in V_{P'} \wedge v \equiv \texttt{continue}_l \}$ \\ $\cup \{ (v, \texttt{end}_l) ~|~ v \in V_{P'} \wedge v \equiv \texttt{break}_l \}$} & $\texttt{loop}_l$ & $\texttt{end}_l$ \\ \hline
\end{tabular}
}
\smallskip

\noindent A pictorial representation is provided further below. Note that we distinguish between different instances of $\texttt{break}_l$ or $\texttt{continue}_l,$ even when they apply to the same loop. Moreover, we assume that every loop label $l$ has a constant number of corresponding break and continue statements. 

\paragraph{Nesting Depth} We define the nesting depth $d(P)$ of a program $P$ as the maximum number of nested loop and branch statements. More formally, $d(\sigma) := d(\texttt{continue}_l) := d(\texttt{break}_l) := 0,$ \mbox{$d(P_1; P_2) = \max\{d(P_1), d(P_2)\},$} $d(\texttt{branch}_l ~ P_1, P_2, \ldots, P_m~\texttt{end}_l) := 1 + \max_{i=1}^m d(P_i),$ and finally $d(\texttt{loop}_l~P' \texttt{end}_l) := 1 + d(P').$ We assign a \emph{level} to each vertex of our CFG. The level $\level(v)$ of $v \in V_P$ is the minimum depth among all subprograms $P'$ with $v \in V_{P'}.$  Intuitively, a vertex appearing in an innermost block of code has a level of 0. A vertex that appears in a block which itself includes another block nested in it has a level of 1, and so on. Figure~\ref{fig:nesting-example} shows a simple C++ intraprocedural code with the levels of each line. 

\begin{figure}[H]
	\begin{center}
		
	\vspace{-1em}
	\begin{subfigure}{0.3\linewidth}
\begin{lstlisting}[numbersep=1pt,basicstyle=\footnotesize\color{black}]
	int x = 1;		
	while (x < 100){
		x += 1; 
		if (x%2 == 1){
			x *= 3;
		}
		x += 1;
	}
	int y = 10;		
\end{lstlisting}
	\end{subfigure}
	\hspace{-1cm}
\begin{subfigure}{0.1\linewidth}
\begin{lstlisting}[numbersep=1pt,basicstyle=\footnotesize\color{red},numbers=none]
	2
	2
	1
	1
	0
	1
	1
	2
	2	
\end{lstlisting}
	\end{subfigure}
	\end{center}
\vspace{-1em}
\caption{A C++ intraprocedural code. The levels of each line are annotated in red.}
\label{fig:nesting-example}
\end{figure}

In this section, we assume our CFG $G_P$ is obtained using the definition above from a program $P$ that has a constant depth $d(P) = \delta.$ We will relax these restrictions in the next section. Recall that we assume every edge $e$ of the CFG has a semantic meaning $\sem{e} \in A.$ An APA query is of the form $q(G, s, t)$ and returns $\sem{\regexp}$ for a path expression $\regexp$ that summarizes all paths from $s$ to $t$ in $G.$ We are now ready to present our algorithm.

\paragraph{APA Preprocessing} Our preprocessing is structurally recursive. Before considering any program $P,$ we first recursively preprocess all its maximal subprograms $P'$ that have the smaller depth $d(P)-1$. This enables us to make APA queries on each such $P'.$ After all such subprograms are preprocessed, our algorithm performs the following steps on $P:$

\begin{figure}
	\vspace{-1em}
	\includegraphics[width=1\linewidth]{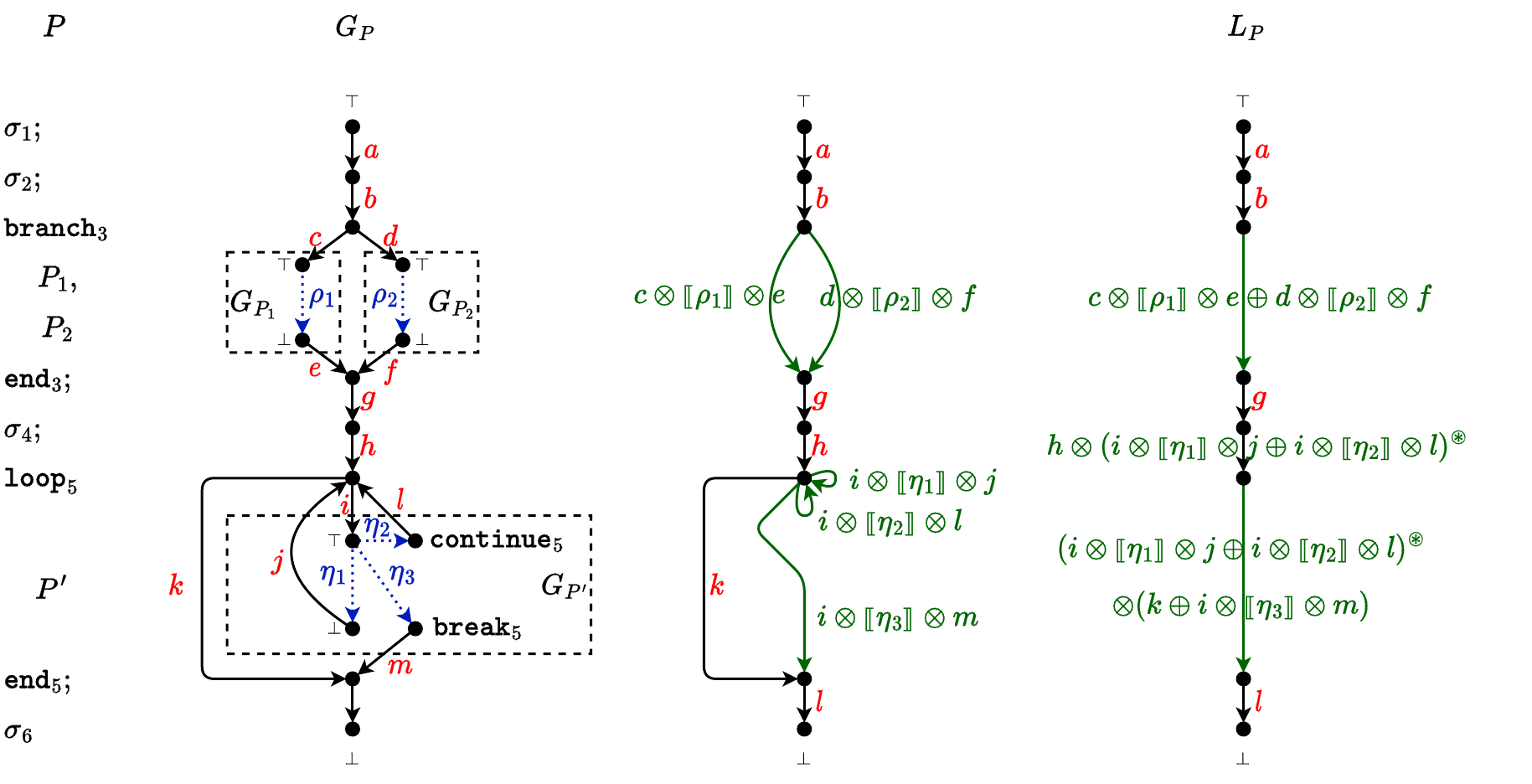}
	\vspace{-2em}
	\caption{The process of obtaining the linearized control-flow graph $L_P$. The letters in red are the semantics of the edges. Subgraphs are shown by dashed boxes. Blue letters are path expressions in the subgraphs. New edges are shown in green. Note that our algorithm is not symbolic and every green expression is actually evaluated to a single element in $A$ which is saved as the semantics of the edge.}
	\vspace{-1em}
	\label{fig:reduction}
\end{figure}

\paragraph{Preprocessing Step 1: Linearizing the CFG} In this step, our goal is to obtain a \emph{linearized CFG} $L_P = (V^L_P, E^L_P)$ in which: (i)~$V^L_P := \{v \in V_P ~|~ \level(v) = d(P)\}$ is the set of all vertices that appear in $G_P$ but not in any $G_{P'}$, (ii)~$L_P$ is a union of disjoint directed paths, and (iii)~for any two vertices $s, t \in V^L_P,$ we have $q(L_P, s, t) \equiv q(G_P, s, t).$ Intuitively, $L_P$ is a simplified version of $G_P$ in which we have summarized all the loops and branches and thus our graph is simply a path. If we ever have to answer a query between two points in $P$ that were not inside a nested loop or branch, we can perform this query in the linearized CFG $L_P$ instead of the much larger original CFG $G_P$ and we are guaranteed to obtain a path-equivalent result. To obtain $L_P,$ we start with $G_P$ and apply the following reductions (See Figure~\ref{fig:reduction}):
\begin{compactitem}
	\item \emph{Branch Summarization:} If a branching operation $\texttt{branch}_l~P_1, P_2, \ldots, P_m ~\texttt{end}_l$ appears directly in $P,$ i.e.,~not nested within another loop or branch, then we perform the following operations for each $P_i:$
	\begin{compactitem}
		\item Compute $\sem{\regexp_i} := q(G_{P_i}, \top_{P_i}, \bottom_{P_i}).$ Note that we can perform this APA query since $P_i$ has already been preprocessed before $P.$
		\item Add a new edge $e_{P_i}$ from $\texttt{branch}_l$ to $\texttt{end}_l$ and set $$\sem{e_{P_i}} := \sem{(\texttt{branch}_l, \top_{P_i})} \mult \sem{\regexp_i} \mult \sem{(\bottom_{P_i}, \texttt{end}_l)}.$$
		\item Delete all vertices in $V_{P_i}$.
	\end{compactitem}
As an example, see Figure~\ref{fig:reduction}. The top part of the changes from the first graph to the second graph show the effects of branch summarization.
	
	\item \emph{Loop Summarization:} Summarizing loops is a bit more complicated than branches due to the possible existence of break and continue statements. Let $\texttt{loop}_l~P'~\texttt{end}_l$ be a loop that appears directly in $P,$ not nested within another loop or branch. Every iteration of the loop either (1)~terminates normally and goes back to the header $\texttt{loop}_l,$ or (2)~reaches a $\texttt{continue}_l$ statement and goes to $\texttt{loop}_l,$ or (3)~reaches a $\texttt{break}_l$ statement and transitions to $\texttt{end}_l.$ We have to add summaries for each of these cases separately. Thus, we do the following:
	\begin{compactitem}
		\item Compute $\sem{\eta_1} := q(G_{P'}, \top_{P'}, \bottom_{P'})$ and add a self-loop $e^1_{P'}$ to $\texttt{loop}_l$ with $\sem{e^1_{P'}} :=  \sem{(\texttt{loop}_l, \top_{P'})} \mult \sem{\eta_1} \otimes \sem{(\bottom_{P'}, \texttt{loop}_l)}.$ This summarizes any iteration of type (1). Note that it does not add any information about iterations of type (2) and (3) above since any $\texttt{break}_l$ or $\texttt{continue}_l$ vertex is a dead-end in $G_{P'}.$ 
		\item For every vertex $v \in V_{P'}$ that is a $\texttt{continue}_l,$ compute $\sem{\eta_v^2} := q(G_{P'}, \top_{P'}, v).$ Add a self-loop $e_v^2$ from $\texttt{loop}_l$ to itself and set $\sem{e_v^2} := \sem{(\texttt{loop}_l, \top_{P'})} \mult \sem{\eta_v^2} \otimes \sem{(v, \texttt{loop}_l)}.$ This summarizes an iteration of type (2).
		\item Similarly, for each vertex $v \in V_{P'}$ that is a $\texttt{break}_l,$ compute $\sem{\eta_v^3} := q(G_{P'}, \top_{P'}, v).$ Add an edge $e_v^3$ from $\texttt{loop}_l$ to $\texttt{end}_l$ and set $\sem{e_v^3} := $ \newline $:= \sem{(\texttt{loop}_l, \top_{P'})} \mult \sem{\eta_v^3} \otimes \sem{(v, \texttt{end}_l)}.$ 
		\item Finally, delete all vertices in $V_{P'}.$
	\end{compactitem}
	The bottom part of the changes from the first graph to the second graph in Figure~\ref{fig:reduction} is an example of loop summarization. 
	
	\item \emph{Eliminating Multi-Edges and Self-Loops:} Applying the summarizations above leads to a graph containing multiple edges between the same pair of vertices and self-loops, e.g.,~Figure~\ref{fig:reduction} (middle graph). To achieve a linear CFG $L_P$ we first eliminate multi-edges. If $e_1, e_2, \ldots, e_m$ are all the edges from a vertex $u$ to another vertex $v,$ we remove them and instead add a single new edge $e = (u, v)$ with $\sem{e} := \sem{e_1} \add \sem{e_2} \add \ldots \add \sem{e_m}.$ Next, we have to eliminate self-loops. Let $e_1, e_2, \ldots, e_m$ be self-loops on vertex $u.$ Take every incoming edge of the form $e' = (v, u)$ and replace $\sem{e'}$ with $\sem{e'} \mult \chi_u$ where $\chi_u := \left( \sem{e_1} \add \sem{e_2} \add \ldots \add \sem{e_m} \right)^\kstar.$ Similarly, for every outgoing edge $e'' = (u, v)$ replace $\sem{e''}$ with $\chi_u \mult \sem{e''}.$ As an example, see the changes between the last two graphs in Figure~\ref{fig:reduction}. We also save $\chi_u$ for future use.
\end{compactitem}
Since we always preserve path equivalence, the process above produces a linearized CFG $L_P$ with the desired properties. \footnote{For brevity, we only present the case where $L_P$ is a connected path. Technically, it is possible that $L_P$ is not a single path but instead a union of disjoint paths. This can happen if $P$ contains a break or continue statement for an outer loop that encloses the entirety of $P.$ In this case, our algorithm simply processes each connected component of $L_P$ separately.}

\begin{figure}
	\begin{center}
	\begin{tikzpicture}[scale=1.1, yscale=0.97, line width=1pt, main/.style = {draw, rectangle}] 
        \node[main] at (0,1) (1) [inner sep=0.5mm,black,text=black,font=\footnotesize]{\begin{tabular}{ c|c|c|c|c|c|c|c|c|c|c|c|c|c|c|c } 
        1 & 2 & 3 & 4 & 5 & 6 & 7 & 8 & 9 & 10 & 11 & 12 & 13 & 14 & 15 & 16 \\
        \end{tabular}}; 
        \node[main] at (-4,0) (2) [inner sep=0.5mm,black,text=black,font=\footnotesize]{\begin{tabular}{ c|c|c|c } 
        
        1 & 2 & 3 & 4  \\
        
        \end{tabular}}; 
        \node[main] at (-4.7,-1) (21) [inner sep=0.5mm,black,text=black,font=\footnotesize]{\begin{tabular}{ c|c } 
        
        1 & 2  \\
        
        \end{tabular}}; 
        \node[main] at (-3.45,-1) (22) [inner sep=0.5mm,black,text=black,font=\footnotesize]{\begin{tabular}{ c|c } 
        
        3 & 4  \\
        
        \end{tabular}}; 
        \node[main] at (-1.6,0) (3) [inner sep=0.5mm,black,text=black,font=\footnotesize]{\begin{tabular}{ c|c|c|c } 
        
        5 & 6 & 7 & 8  \\
        
        \end{tabular}}; 
        \node[main] at (-2.2,-1) (31) [inner sep=0.5mm,black,text=black,font=\footnotesize]{\begin{tabular}{ c|c } 
        
        5 & 6  \\
        
        \end{tabular}}; 
        \node[main] at (-0.95,-1) (32) [inner sep=0.5mm,black,text=black,font=\footnotesize]{\begin{tabular}{ c|c } 
        
        7 & 8  \\
        
        \end{tabular}}; 
        \node[main] at (1.05,0) (4) [inner sep=0.5mm,black,text=black,font=\footnotesize]{\begin{tabular}{ c|c|c|c } 
        
        9 & 10 & 11 & 12  \\
        
        \end{tabular}}; 
        \node[main] at (0.4,-1) (41) [inner sep=0.5mm,black,text=black,font=\footnotesize]{\begin{tabular}{ c|c } 
        
        9 & 10  \\
        
        \end{tabular}}; 
        \node[main] at (1.9,-1) (42) [inner sep=0.5mm,black,text=black,font=\footnotesize]{\begin{tabular}{ c|c } 
        
        11 & 12  \\
        
        \end{tabular}}; 
        \node[main] at (4.05,0) (5) [inner sep=0.5mm,black,text=black,font=\footnotesize]{\begin{tabular}{ c|c|c|c } 
        
        13 & 14 & 15 & 16  \\
        
        \end{tabular}}; 
        \node[main] at (3.44,-1) (51) [inner sep=0.5mm,black,text=black,font=\footnotesize]{\begin{tabular}{ c|c } 
        
        13 & 14  \\
        
        \end{tabular}}; 
        \node[main] at (5,-1) (52) [inner sep=0.5mm,black,text=black,font=\footnotesize]{\begin{tabular}{ c|c } 
        
        15 & 16  \\
        
        \end{tabular}}; 
        \draw [->] (1) -- (2); 
        \draw [->] (1) -- (3); 
        \draw [->] (1) -- (4); 
        \draw [->] (1) -- (5); 
        \draw [->] (2) -- (21); 
        \draw [->] (2) -- (22); 
        \draw [->] (3) -- (31); 
        \draw [->] (3) -- (32); 
        \draw [->] (4) -- (41); 
        \draw [->] (4) -- (42); 
        \draw [->] (5) -- (51); 
        \draw [->] (5) -- (52); 
    \end{tikzpicture}
    
	\end{center}
	\caption{A square-root tree for an array of size 16.}
	\label{fig:sqrt-tree} 
\end{figure}
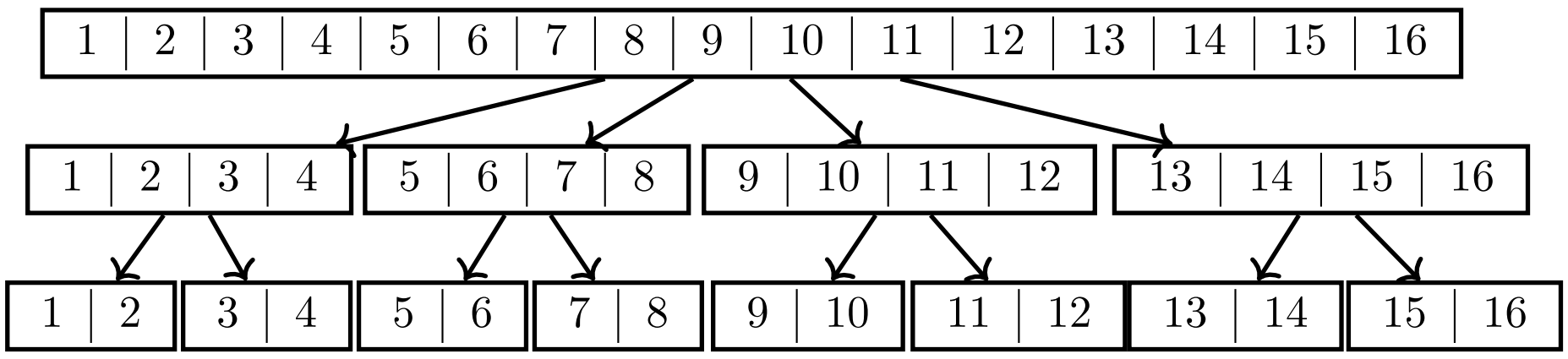

\paragraph{Preprocessing Step 2: Generating a Square-Root Tree} Our linearized CFG $L_P$ is a path. Let us denote it by $v_1, e_1, v_2, e_2, \ldots, e_{m}, v_{m+1}.$ We know that if an APA query of the form $q(G_p, v_i, v_{j+1})$ is requested, we can answer it in $L_p$ instead of $G_p.$ More precisely, if $j+1 < i,$ there is no path and the answer is $\zero.$ If $j+1=i,$ then the answer is simply $\chi_{v_i},$ which is already computed, and if $j+1>i,$ the answer is
\begin{equation}\sem{e_i} \mult \sem{e_{i+1}} \mult \ldots \mult \sem{e_{j}}. \label{eq:segment}
\end{equation}
Thus, we perform additional preprocessing so that we can later compute expressions of the form~\eqref{eq:segment} quickly. The classical solution is to create a segment tree~\cite{de2000more} on $L_P$. For greater efficiency, however, we use a different data structure called a square-root tree~\cite{sqrt}. This structure has a root node representing a segment of length $n$ and $\sqrt{n}$ children representing consecutive segments of length $\sqrt{n}$ in the original array. The definition is applied recursively to each child. Figure~\ref{fig:sqrt-tree} illustrates this structure for a simple array. The problem can also be solved using the methods of~\cite{alon1987optimal}. We preprocess $L_P$ as follows:
\begin{compactitem}
	\item Ensure the number $m$ of edges is a power of two by adding dummy edges with semantics $\one$ to the end of the path $L_P.$ If $m \leq 2,$ stop.
	\item Compute the evaluation of all prefixes of the form $\sem{e_1} \mult \sem{e_2} \mult \ldots \sem{e_j}$ and all suffixes of the form $\sem{e_i} \mult \sem{e_{i+1}} \mult \ldots \sem{e_m}.$
	\item Let $m'$ be the smallest power of two such that $m' \geq \sqrt{m}.$ Break $L_P$ into paths $L^1_P, L^2_P, \ldots, L^{m''}_P$ each of size $m'.$ 
	\item Compute the evaluation of all ``big-step'' expressions of the form $\sem{L_P^i} \mult \sem{L_P^{i+1}} \mult \ldots \mult \sem{L_P^{j}}.$ Note that there are only $\mathcal{O}(m)$ such expressions.
	\item Create a tree in which each vertex models a path and the $L^i_P$'s are children of $L_P.$
	\item Recursively process each subpath $L^i_P$ and thus extend the tree.
\end{compactitem}
This concludes our APA preprocessing. 

\begin{lemma} \label{lem:1p}
	Assuming an APA query on a preprocessed subprogram can be answered in $\mathcal{O}(k),$ the entire APA preprocessing as described above takes $\mathcal{O}(n \cdot \log \log n \cdot k)$ time.
\end{lemma}
\begin{proof}
	Since every statement in the CFG is summarized once, and thus also only produces as many multi-edges, the linearization step makes $\mathcal{O}(n)$ queries and performs an additional $\mathcal{O}(n)$ operations in the algebra $\alg.$ Thus, this part takes $\mathcal{O}(n \cdot k).$ Let $d(m)$ denote the depth of our tree when we have $m$ elements.  Our root has $\mathcal{O}(\sqrt{m})$ children, each with $\mathcal{O}(\sqrt{m})$ elements, but the number of children does not matter for the depth. Thus, we have $d(m)=1+d(\sqrt{m})$. If we define $l:=\log m$ and $D(l):=d(2^l)=d(m)$, we get $d(m)=D(l)=1+D(l/2)$. The latter can be solved by Master's theorem leading to $D(l)\in \mathcal{O}(\log l)$ which is equivalent to $d(m)\in \mathcal{O}(\log \log m)$. So the square-root tree has a depth of $\mathcal{O}(\log \log m).$ The vertices of a certain depth also represent a total of $\mathcal{O}(m)$ elements. Thus, the time it takes to create all square-root trees is
	 $$\sum_m \mathcal{O}(m \cdot \log \log m \cdot k) = \mathcal{O}(n \cdot \log \log n \cdot k)$$
\end{proof}
We now set the stage for our APA query phase.

\begin{lemma} Using the square-root tree created in the preprocessing procedure above, an expression of the form~\eqref{eq:segment} can be evaluated in $\mathcal{O}(k).$
	\label{lem:segment}
\end{lemma}
\begin{proof}
	We aim to evaluate $\sem{e_i} \mult \sem{e_{i+1}} \mult \ldots \mult \sem{e_{j}}.$ Let us look at the first level of our tree. If the segment $[e_i, e_j]$ transcends several subpaths $L^{i'}, L^{i'+1}, \ldots, L^{j'-1}, L^{j},$ we have:
	\begin{align*}	
		\sem{e_i} \mult \ldots \mult \sem{e_{j}}  = \left( \sem{e_i} \mult \ldots \mult \sem{e_{i' \cdot m'}}  \right) \mult \left( \sem{L^{i'+1}} \mult \ldots \mult \sem{L^{j'-1}} \right) \mult \\ 
		\mult \left( \sem{e_{(j'-1) \cdot m' + 1}} \mult \ldots \mult \sem{e_j}\right).
	\end{align*}

	The first part is a suffix, the second a big-step expression and the third a prefix. They are all precomputed. Thus, the query only needs to perform two operations in the algebra which takes $\mathcal{O}(k).$ The only remaining case is if $[e_i, e_j]$ is entirely inside one subpath $L^{i'}.$ In this case, a similar analysis should be performed, but at a lower level of the tree. Given that all paths in the tree have lengths that are powers of two, we can find the suitable level by simple bitwise operations on $i$ and $j$ which take $\mathcal{O}(1).$
\end{proof}

\paragraph{Predecessors and Successors at Higher Levels} Let $v \in V_P$ be a vertex of our CFG and $\level \geq \level(v).$ A vertex $u$ at level $\level$ is a \emph{$\level$-successor} of $v$ if there exists a path $\pi$ from $v$ to $u$ such that (i)~all vertices in $\pi$ are at level $\level$ or lower, and (ii)~$u$ is the first/only vertex in $\pi$ that has level $\level.$ Similarly, $u$ is a \emph{$\level$-predecessor} of $v$ if there exists a path from $u$ to $v$ such that (i)~all vertices in $\pi$ are at level $\level$ or lower, and (ii)~$u$ is the last/only vertex in $\pi$ that has level $\level.$ It is easy to verify that any vertex $v$ has exactly one $\level$-predecessor and at most two $\level$-successors at any level $\level \geq \level(v).$ More specifically, if $\level = \level(v),$ then $v$ is its own unique $\level$-predecessor and $\level$-successor. Otherwise, $v$ is nested within another structure at level $\level.$ If $v$ is nested within $\texttt{branch}_l ~P_1, P_2, \ldots, P_m ~\texttt{end}_l$ with $\level(\texttt{branch}_l) = \level(\texttt{end}_l) = \level,$ then the only $\level$-predecessor of $v$ is $\texttt{branch}_l$ and its only $\level$-successor is $\texttt{end}_l$. Similarly, if $v$ is nested within $\texttt{loop}_l~P'~\texttt{end}_l$ with $\level(\texttt{loop}_l) = \level(\texttt{end}_l) = \level,$ then its only $\level$-predecessor is $\texttt{loop}_l$ but both $\texttt{loop}_l$ and $\texttt{end}_l$ can be $\level$-successors since an execution that starts at $v$ might break/continue the loop. For every vertex $v$ and its every $\lambda$-successor $u,$ we can find a summary $\sem{v \rightarrow u}$ of all paths $\pi$ defined as above in $\mathcal{O}(k).$ More specifically, let $P'$ be the subprogram nested inside $u$ that contains $v;$ we define and compute:
$$
\sem{v \rightarrow v} := q(L_{v}, v, v) \quad \quad \sem{v \rightarrow u} := \bigoplus_{u' \in P' ~:~ (u', u) \in E_P} q(G_{P'}, v, u') \mult \sem{(u', u)} \quad\text{for $u \neq v$}.
$$
Here, $L_v$ is the linearized CFG at level $\level(v)$ that contains $v.$ Recall that a query on a linearized CFG can be answered in $\mathcal{O}(k)$ by Lemma~\ref{lem:segment}. The second part recursively calls a constant number of APA queries on $P'$ which has a lower depth. Note that there are constantly many possible vertices $u'$ since we assumed every loop is broken/continued in constantly many places. Similarly, if $u$ is the $\lambda$-predecessor of $v$ we have:
$$
\sem{v \rightarrow v} := q(L_v, v, v) \quad \quad \sem{u \rightarrow v} := \sem{(u, \top_{P'})} \mult q(G_{P'}, \top_{P'}, v)\quad\text{for $u \neq v$}.
$$
Again, the former is computed using Lemma~\ref{lem:segment} and the latter is an APA query in the program $P'$ that has lower depth than $\level.$

\paragraph{Remark} The values $\sem{u \rightarrow v}$ or $\sem{v \rightarrow u}$ above can be computed either in preprocessing or in each APA query when they are needed. This choice has no effect on the runtime complexity. Below, we assume they are computed during each query.

\paragraph{Answering an APA Query} Based on the ideas above, we are finally ready to show how a general APA query can be answered. Suppose we are given an APA query $q(G_P, s, t)$ and $P$ is a program with nesting depth $\delta.$ Let us consider all paths from $s$ to $t$ in $G_P.$ We can divide these paths in two sets: (1)~those that never visit a vertex at level $\delta,$ and (2)~those that do visit a vertex at level $\delta.$ We find an answer for each part separately and then use the $\add$ operation in our algebra:
\begin{compactenum}
	\item Paths of type (1) can exist only if there is a subprogram $P'$ of depth $\delta - 1$ that contains both $s$ and $t$. In this case, we can recursively compute $a_1 := q(G_{P'}, s, t).$ If no such $P'$ exists, we set $a_1 := \zero.$
	\item By definition, any path that starts at $s,$ gets to level $\delta,$ and then proceeds to reach $t$ has to go through one of the $\delta$-successors of $s$ and the $\delta$-predecessor of $t.$ Thus, we compute
	$
	a_2 := \bigoplus_{s'} \sem{s \rightarrow s'} \mult q(L_P, s', t') \mult \sem{t' \rightarrow t},
	$
	where $s'$ is a $\delta$-successor of $s$ and $t'$ is the $\delta$-predecessor of $t.$ The first and last multiplicands are computed as explained above and the middle multiplicand is obtained by Lemma~\ref{lem:segment}.
\end{compactenum}
Finally, our algorithm returns $a_1 \add a_2$ as the desired value for $q(G_P, s, t).$

\begin{lemma} \label{lem:1q} The algorithm above answers an intraprocedural query $q(G_P, s, t)$ in $\mathcal{O}(k).$
\end{lemma}
\begin{proof}
	Recall that we assumed the depth $\delta$ is a constant. We prove the lemma by induction on $\delta.$ The case $\delta = 0$ is trivial. For $\delta > 0,$ our algorithm makes constantly many recursive APA queries on subprograms $P'$ with depth $\delta-1$ and constantly many linearized queries using Lemma~\ref{lem:segment}, each of which takes $\mathcal{O}(k)$ by induction hypothesis and Lemma~\ref{lem:segment}.
\end{proof}

Finally, we have our main theorem, which is a direct result of Lemmas~\ref{lem:1p} and~\ref{lem:1q}:
\begin{theorem} \label{thm:main-nesting}
	Given a program $P$ with bounded nesting depth, a semantic function $\sem{.}: E \rightarrow A$ that assigns an element of $A$ to every edge of the CFG $G_P$ and an algebra $\alg,$ our algorithm preprocesses $P$ in $\mathcal{O}(n \cdot \log \log n \cdot k)$ time and then answers each intraprocedural APA query $q(G_P, s, t)$ in $\mathcal{O}(k),$ where $n$ is the size of $G_P$ and $k$ is the time needed to perform a single atomic operation in $A.$
\end{theorem}

\paragraph{Dependence on Nesting Depth} The dependence on the nesting depth $\delta$ has been omitted from the stated complexity because $\delta$ is assumed to be constant. Preprocessing does not depend on the nesting depth: linearization and construction of the square-root tree depend only on the number of vertices in the CFG. By Lemma~\ref{lem:1q}, the query phase makes a constant number of queries at each nesting level and therefore takes $\mathcal{O}(k\delta)$ time.

\subsection{Exploiting Treewidth} \label{sec:intratw}

In this section, we provide an alternative algorithm for on-demand intraprocedural APA that does not depend on nesting depth. Instead, we assume the given control-flow graph $G$ has bounded treewidth $\tw$. This assumption is shown to hold for real-world structured programs both theoretically~\cite{thorup1998all} and in practice~\cite{java}. Since we handle programs of any nesting depth, our setting is strictly more general than Section~\ref{sec:intranest}. The tradeoff is an increase in our preprocessing time from $\mathcal{O}(n \cdot \log \log n \cdot k)$ to $\mathcal{O}(n \cdot \log n \cdot k).$

\paragraph{Overview} The algorithm executes the following steps, which are explained in more detail below:

\begin{compactenum}
\item Preprocessing Step 1: compute a tree decomposition of the CFG of the program.
\item Preprocessing Step 2: find the function summary between every two nodes of the CFG that are in the same bag in the tree decomposition. This can be done using a variant of the Floyd--Warshall algorithm for bounded-treewidth graphs.
\item Preprocessing Step 3: compute a centroid decomposition of the tree decomposition. This is a tree of logarithmic height that allows us to write all $\mathcal{O}(n^2)$ function summaries between pairs of vertices in the original tree as a combination of $\mathcal{O}(n \cdot \log n)$ precomputed summaries.
\item Preprocessing Step 4: calculate the $\mathcal{O}(n \cdot \log n)$ summaries using the structure of the centroid decomposition from step 3 and the same-bag summaries from step 2.
\item Answering an APA query: find, from the centroid decomposition, which of the precomputed summaries must be combined to answer the particular query, and then combine them using the operations in the algebra.
\end{compactenum}

\paragraph{APA Preprocessing} Our preprocessing uses a novel and clever combination of tree decompositions and centroid decompositions. We precompute the answers to certain types of APA queries. The structure of these queries is such that any other query's result can be obtained from them by a constant number of operations in the algebra $\alg.$

\paragraph{Preprocessing Step 1: Computing a Tree Decomposition} We start by computing a tree decomposition $T = (\bags, E_T)$  of our control-flow graph $G$. This can be done using standard algorithms of~\cite{thorup1998all,DBLP:journals/siamcomp/Bodlaender96}.

\paragraph{Preprocessing Step 2: In-Bag Summaries} In this step, for every bag $b \in \bags$ and every two vertices $u, v \in V_b,$ we compute and save $q(G, u, v).$ We also add a new summary edge $e = (u, v)$ with $\sem{e} := q(G, u, v).$ Moreover, although adding edges to $G,$ this step keeps $T$ a valid tree decomposition for $G$ since the added edges are always to a pair of vertices that appear in the same bag.

Of course, it would not be efficient to perform all these queries separately. Instead, this step is achieved by a recursive algorithm. Suppose $l \in \bags$ is a leaf bag in the tree decomposition $T.$ We say a vertex $v \in V$ is \emph{special} if the only bag it appears in is $l.$ Our first subgoal is to remove $l$ from $T$ and all special vertices from $G$ while preserving the query values between any pair of non-special vertices (or changing them to path-equivalent values). We perform a local all-pairs summarization in $l,$ i.e.,~for any two vertices $u, v \in V_{l},$ we add a new edge $e_{u, v}$ in $G$ from $u$ to $v$ with $\sem{e_{u, v}} := q(G[V_l], u, v).$ In other words, we summarize all paths that are entirely in $V_{l}$ by direct edges. Since our algebra is idempotent, this preserves path equivalence. Now, let $T^-$ be the result of removing $l$ from $T$ and $G^-$ be the graph obtained by removing all special vertices from $G.$ It is easy to verify that $T^-$ is a tree decomposition of $G^-.$ We recursively compute in-bag summaries $q(G^-, u, v)$ for all pairs $(u, v)$ of non-special vertices that appear in the same bag in $T^-$ and add the resulting corresponding summary edges in $G^-$ and $G$.

For any such pair $(u, v),$ we claim $q(G, u, v) \equiv q(G^-, u, v).$ Consider a path $\pi$ from $u$ to $v$ in $G.$ If there are no special vertices in $\pi,$ then the same path exists in $G^-.$ Otherwise, decompose $\pi = \pi_1 \cdot a' \cdot a \cdot a'' \cdot \pi_2,$ where $a$ is the first special vertex in $\pi$. Since $a$ is special, it only appears in the bag $l$ in $T.$ Thus, all neighbors of $a$ must also appear in $l$ given that a tree decomposition has to cover all edges. Therefore, $a', a'' \in V_l$ and we have a direct summary edge $e_{a',a''}.$ Thus, we can replace $\pi$ with $\pi' := \pi_1 \cdot a' \cdot a'' \cdot \pi_2$ without loss of information. Continually applying this process, we obtain a path that does not have any special vertices and is included in $G^-$. So, $q(G, u, v) \equiv q(G^-, u, v).$ 

Finally, we have to find in-bag summaries for our special vertices, too. To do this, we simply run another all-pairs summarization in $l.$ Suppose $u, v \in V_l.$ After this second all-pairs summarization in $l,$ we claim there is now a direct $(u, v)$-edge that summarizes all paths from $u$ to $v.$ Consider one such path $\pi$ and decompose it into $\pi = \pi_1 \cdot a \cdot \pi_2 \cdot b \cdot \pi_3$ in which all vertices in $\pi_1 \cdot a$ are in $V_l,$ none of the vertices in $\pi_2$ are in $V_l$ and finally $b \in V_l.$ The vertices $a$ and $b$ are not special, because special vertices do not have edges to outside $V_l.$ Thus, both $a$ and $b$ appear in the parent bag $p$ of $l.$ The subpath $a \cdot \pi_2 \cdot b$ is entirely in $G^-$ and $a, b \in V_p$ are in the same bag. Thus, there is a direct edge between $a$ and $b$ that summarizes not only $a \cdot \pi_2 \cdot b$ but also every other path from $a$ to $b$ in $G^-.$ We can shorten $\pi$ to $\pi' := \pi_1 \cdot a \cdot b \cdot \pi_3$ without losing any information. Repeating the same process leads to a path that is entirely within $V_l.$ This path is summarized by the all-pairs summarization in $l.$
\begin{figure}[H]
	\centering
	\includegraphics[width=0.99\linewidth]{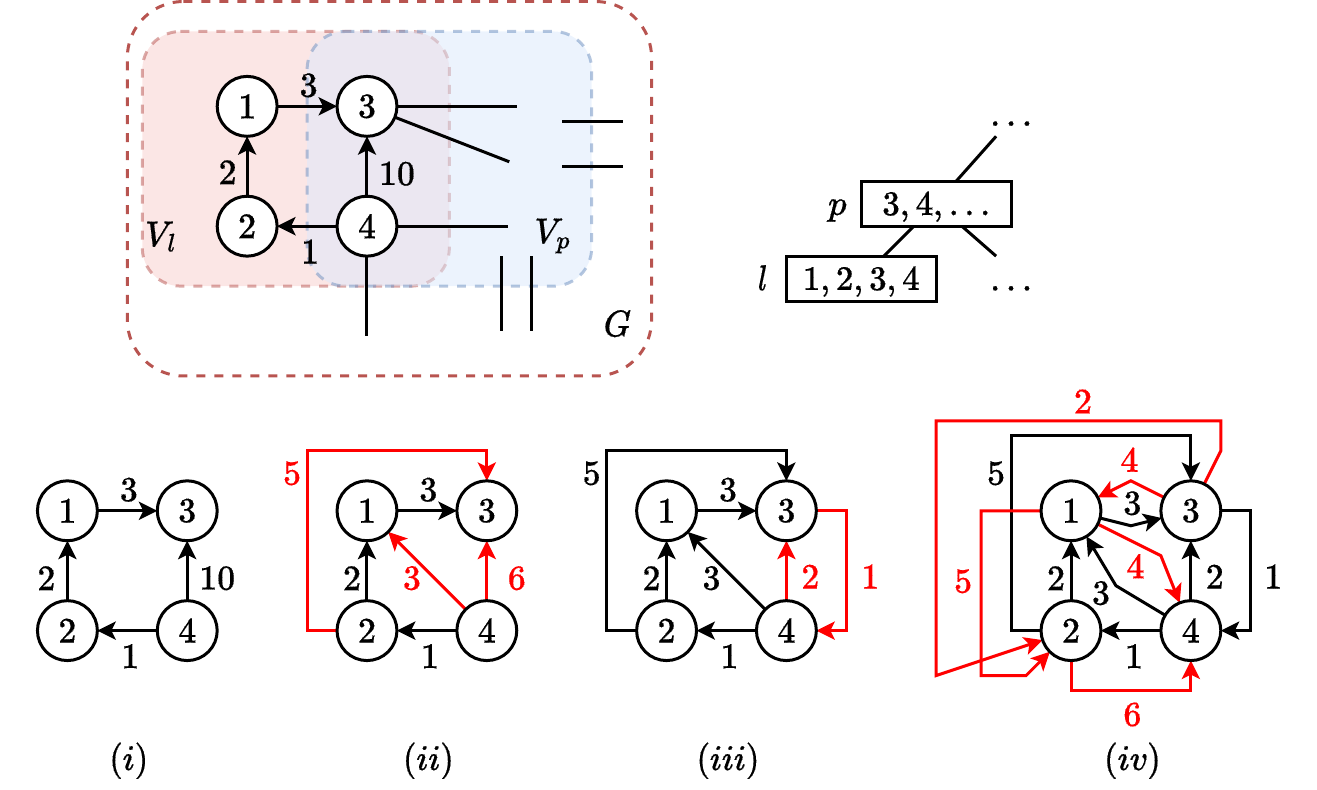}
	\caption{Computing in-bag summaries. Every vertex also has a self-loop of weight $0$ which is not shown.}
	\label{fig:apa-inbag}
\end{figure}
\textsc{Example.} Figure~\ref{fig:apa-inbag} (top) shows part of a graph $G$ and its tree decomposition $T.$ Here, $l$ is a leaf bag containing $\{1, 2, 3, 4\}$ of which $1$ and $2$ are special vertices that only appear in $l$ and $3$ and $4$ are non-special vertices that appear in the parent bag $p,$ too. Suppose that our goal is to perform a shortest-path analysis. The initial situation in the bag $l$ is shown in (i). We first apply an all-pairs shortest path in $G[V_l],$ i.e.,~only inside this bag. This uncovers three new edges shown in (ii). After adding these edges, we can be sure that there is a shortest path from $4$ to $3$ (resp. $3$ to $4$) that does not have to go through the special vertices $1$ and $2.$ Thus, we can remove $1, 2$ and the bag $l$ and recursively perform an in-bag shortest path summarization in the rest of the graph. Note that even after removing $l,$ $3$ and $4$ appear in the same bag $p$. So, this recursive call creates direct edges between them showing their shortest path in $G$ (iii). Finally, we perform another all-pairs shortest path computation in $G[V_l]$. This creates new edges (iv) that summarize distances for special vertices. We do not need to reconsider the rest of the graph since all pertinent shortest paths outside $V_l$ are already summarized by the red edges in (iii).

\paragraph{Remark} As in Section~\ref{sec:intranest}, whenever our algorithm creates multi-edges between the same pair of vertices, we remove them and add a single edge labeled with the sum of their labels. If it creates a self-loop $e$ on vertex $u,$ we left-multiply the label of every outgoing edge of $u$ by $\sem{e}$ and right-multiply every incoming edge by $\sem{e}$. Finally, if there are two self-loops $e_1, e_2$ on $u$ we replace them with a single self-loop $e$ and set $\sem{e} := (\sem{e_1} \add \sem{e_2})^\kstar.$ These simplifications do not change our runtime complexity and preserve path equivalence. It is also noteworthy that Step 2 is the only part of our preprocessing that uses the $\kstar$ operator.

\paragraph{Preprocessing Step 3: Computing a Centroid Decomposition} We compute a centroid decomposition $T' = (\bags, E_{T'})$ of our tree decomposition $T.$ This is done using a standard algorithm such as~\cite{della2019new}. Note that $T'$ is a centroid decomposition of a tree decomposition, thus every node in $T'$ is a bag. We also preprocess $T'$ for lowest common ancestor (LCA) queries using~\cite{DBLP:conf/stoc/GabowT83}. The reason we care about LCA is as follows: Let $b_u, b_v \in \bags$ and $\beta \in \bags$ be the LCA of $b_u$ and $b_v$ in the centroid decomposition $T'.$ There is a unique path $\pi_T$ from $b_u$ to $b_v$ in the original tree $T.$ This path $\pi$ has to visit $\beta.$ In other words, the path in the original tree has to visit the LCA in the centroid decomposition\footnote{This is a direct consequence of the way we defined a centroid decomposition. See~\cite{jordan1869assemblages,della2019new,centroid} for further discussion of this point.}. For example, in Figure~\ref{fig:apa-centroid}, the LCA of $9$ and $15$ in the centroid decomposition $T'$ is $11.$ The path between $9$ and $15$ in the original tree $T$ is $9, 11, 14, 15$ which visits $11.$

\paragraph{Preprocessing Step 4: Ancestor-Descendant Summaries} In this step, for every bag $b_1 \in \bags,$ every vertex $u \in V_{b_1},$ every descendant $b_2$ of $b_1$ in the centroid decomposition $T',$ and every $v \in V_{b_2},$ we compute and save $q(G, u, v)$ and $q(G, v, u).$ In other words, if $v$ appears in some bag in our centroid decomposition and $u$ appears in an ancestor of that bag in the centroid decomposition, then we compute and remember both $q(G, u, v)$ and $q(G, v, u).$

To find these values, take any bag $b_1 \in \bags$ and let $T_{b_1}$ be the subtree of $T$ whose chosen centroid was $b_1$ when creating the centroid decomposition. In Figure~\ref{fig:apa-centroid}, such subtrees are shown by dashed boxes. For example, $T_{11}$ consists of $6, 9, 11, 13, 14$ and $15.$ Note that we are considering a subtree of $T,$ not $T'.$ It is easy to verify that a bag $b_2$ is a descendant of $b_1$ in $T'$ if and only if $b_2$ appears in $T_{b_1}.$ In our example, the $T'$-descendants of $11$ are $\{6, 9, 11, 13, 14, 15\}.$ Thus, we need to compute $q(G, u, v)$ and $q(G, v, u)$ for every $u \in V_{b_1}$ and $v \in V_{b_2}$ where $b_2 \in T_{b_1}.$ Take the subtree $T_{b_1}$ and root it at $b_1.$ Pick a vertex $u \in V_{b_1}$, a bag $b_2 \in T_{b_1}$ and another vertex $v \in V_{b_2}.$ If $b_2 = b_1$ then $q(G, u, v)$ and $q(G, v, u)$ are already computed in the previous step (in-bag summaries). Otherwise, let $p$ be the parent of $b_2$ in $T_{b_1}.$ Since $p$ is on the path from $b_2$ to $b_1$ in $T,$ any path from $u \in V_{b_1}$ to $v \in V_{b_2}$ in $G$ has to intersect $V_{p} \cap V_{b_2}.$ This is a rephrasing of the cut property in tree decompositions. Thus, we have:
$$
q(G, u, v) \equiv \bigoplus_{w \in V_p \cap V_{b_2}} q(G, u, w) \mult q(G, w, v).
$$
Similarly, 
$$
q(G, v, u) \equiv \bigoplus_{w \in V_p \cap V_{b_2}} q(G, v, w) \mult q(G, w, u).
$$
The equations above lead to a simple top-down dynamic programming algorithm over $T_{b_1}.$ We pick the bags $b_2$ in a top-down order from $T_{b_1}$ and apply these equations to compute $q(G, u, v)$ and $q(G, v, u)$ for each $u \in V_{b_1}$ and $v \in V_{b_2}.$ Note that when we are at $b_2,$ we have already processed its parent $p.$ Thus, we have the values $q(G, u, w)$ and $q(G, w, u)$ for every $w \in V_p.$ Moreover, since $w$ and $v$ appear in the same bag $b_2,$ we already have $q(G, w, v)$ and $q(G, v, w)$ from our in-bag summarization step.

\begin{lemma} \label{lem:pre2} Assuming the treewidth $\tw$ is a constant, the entire APA preprocessing as described above takes $\mathcal{O}(n \cdot \log n \cdot k)$ time.
\end{lemma} 
\begin{proof}
	Steps 1 and 3 use previously-known methods which take $\mathcal{O}(n).$ Step 2 performs two all-pairs summarizations in every bag $b \in \bags.$ However, the bag size is at most $\tw + 1 \in \mathcal{O}(1)$ and thus each all-pairs summarization in $G[V_b]$ takes $\mathcal{O}(k).$ Given that we have $\mathcal{O}(n)$ bags, Step 2's total runtime is $\mathcal{O}(n \cdot k).$ In Step 4, we consider $\mathcal{O}(n \cdot \log n)$ pairs of bags $(b_1, b_2)$ since $b_1$ has to be an ancestor of $b_2$ in the centroid decomposition $T'$ which has a depth of $\mathcal{O}(\log n).$ It is easy to verify that we spend $\mathcal{O}(k)$ time for each pair of considered bags, since the bag sizes are $\mathcal{O}(1).$
\end{proof}

\begin{lemma}
	\label{lem:ct}
	Let $u, v \in V$ be two vertices of $G$ and $b_u, b_v$ two arbitrary bags in $\bags$ such that $u \in V_{b_u}$ and $v \in V_{b_v}.$ Let $\beta$ be the lowest common ancestor of $b_u$ and $b_v$ in the centroid decomposition $T'.$  Then, every path $\pi$ from $u$ to $v$ in $G$ has to visit $\beta,$ i.e.,~$\pi \cap V_{\beta} \neq \emptyset.$
\end{lemma}
\begin{proof}
	First, forget that $T$ is a tree decomposition and look at it simply as a tree. Since $T'$ is a centroid decomposition of $T$ and $\beta$ is the $T'$-LCA of $b_u$ and $b_v,$ we know that the path from $b_u$ to $b_v$ in $T$ has to visit $\beta.$ Now, let us remember that $T$ is a tree decomposition. Since $\beta$ is a bag on the path from $b_u$ to $b_v$ in $T,$ based on the cut property of tree decompositions, any path $\pi$ from $u$ to $v$ in $G$ has to intersect $V_\beta.$
\end{proof}

\paragraph{Answering an APA Query} Given an intraprocedural APA query $q(G, u, v)$ we answer it in the following steps:
\begin{compactitem}
	\item Pick two bags $b_u, b_v \in \bags$ such that $u \in b_u$ and $v \in b_v.$ If $b_u = b_v,$ then $q(G, u, v)$ is already computed as an in-bag summary and is returned.
	\item Let $\beta$ be the lowest common ancestor of $b_u$ and $b_v$ in the centroid decomposition $T'.$
	\item Compute and return
	\begin{equation} \label{eq:twq}
		q(G, u, v) = \bigoplus_{w \in V_\beta} q(G, u, w) \mult q(G, w, v).
	\end{equation}
	The answer is guaranteed to be correct based on Lemma~\ref{lem:ct}.
\end{compactitem}

\begin{lemma} \label{lem:q2} The algorithm above answers an intraprocedural query $q(G, u, v)$ in $\mathcal{O}(k).$
\end{lemma}
\begin{proof}
	We can find $b_u$ and $b_v$ in $\mathcal{O}(1)$. For this, it suffices to keep track of just one of the bags containing each vertex when we compute the tree decomposition $T.$ Similarly, the lowest common ancestor $\beta$ is computed in $\mathcal{O}(1)$ using the algorithm of~\cite{DBLP:conf/stoc/GabowT83}. All expressions on the right-hand side of~\eqref{eq:twq} are precomputed and there are $\mathcal{O}(1)$ of them since $\vert V_\beta \vert \leq \tw + 1 \in \mathcal{O}(1).$ Thus, we perform constantly many operations in the algebra, taking $\mathcal{O}(k).$
\end{proof}

Our main theorem is a direct consequence of Lemmas~\ref{lem:pre2} and~\ref{lem:q2}:

\begin{theorem} \label{thm:main-tw} Given a (control-flow) graph $G = (V, E)$, an algebra $\alg,$ and a semantic function $\sem{.}: E \rightarrow A$ that assigns an element of $A$ to every edge of $G,$ and assuming that $G$ has bounded treewidth $\tw,$ our algorithm preprocesses $G$ in $\mathcal{O}(n \cdot \log n \cdot k)$ time and then answers each intraprocedural APA query $q(G, s, t)$ in $\mathcal{O}(k),$ where $n$ is the size of $G$ and $k$ is the time needed to perform a single atomic operation in $A.$
\end{theorem}

\paragraph{Dependence on Treewidth} The dependence on treewidth $\tw$ has been omitted from the stated complexity because $\tw$ is assumed to be constant. Nevertheless, the algorithm runs in time polynomial in $\tw$ and therefore remains practical when the width is a larger constant. Here, we have summarized the complexity of each step while treating $\tw$ as a parameter. We assume that a tree decomposition is provided, as such decompositions are usually easy to generate for real-world programs~\cite{DBLP:journals/siamcomp/Bodlaender96,thorup1998all}.

\begin{compactitem}
\item Preprocessing step 2 runs a variant of the Floyd--Warshall algorithm on each bag, so the total algorithm takes $\mathcal{O}(n \cdot k \cdot \tw^3)$ time.
\item Preprocessing step 3 runs a linear algorithm on the number of bags of the tree decomposition, which is $\mathcal{O}(n \cdot \tw)$
\item Preprocessing step 4 considers $\mathcal{O}(n \cdot \log n \cdot \tw^3)$ pairs of bags, per the proof of Lemma~\ref{lem:pre2}, and each of these pairs is calculated in $\mathcal{O}(k \cdot \tw)$ time; therefore, the total runtime of this step is $\mathcal{O}(n \cdot \log n \cdot k \cdot \tw^3)$
\item The complexity of answering an APA query follows from~\ref{eq:twq}, which is $\mathcal{O}(k \cdot \tw)$
\end{compactitem}
So the final dependency on treewidth of the algorithms given above is $\mathcal{O}(n \cdot \log n \cdot k \cdot \tw^3)$ for preprocessing and $\mathcal{O}(k \cdot \tw)$ for answering an APA query.

\section{Interprocedural On-Demand APA} \label{sec:apa-inter}

In this section, we consider interprocedural APA. Recall that our program consists of $m$ functions $f_1, f_2, \ldots, f_m,$ each modeled by a CFG $G_i = (V_i, E_i, \top_i, \bottom_i, C_i, R_i, \Phi_i).$ We also have the augmented graph $\super{G} = (V, \super{E})$ as defined in Section~\ref{sec:apa-apa} and a semantic function $\sem{.}: \super{E} \rightarrow A$. Our goal is to answer APA queries of the form $q(\super{G}, s, t).$ Unfortunately, we cannot directly apply the algorithms of Section~\ref{sec:apa-intra} since $\super{G}$ might not be sparse and its treewidth might be arbitrarily large. Moreover, nesting depth is not even well-defined for $\super{G}.$ Instead, recall that we assume the CG $H$ has bounded treedepth and that every function $f_i$ contains a constant number of function call nodes.

\paragraph{Overview} This algorithm essentially extends the algorithm in Section~\ref{sec:intratw} to the interprocedural case. The algorithm executes the following steps, which will later be explained in more detail:

\begin{compactenum}
\item Preprocessing Step 1: compute the augmented CFG for each function and preprocess it using one of the intraprocedural approaches.
\item Preprocessing Step 2: assign function summaries to each edge of the call graph, representing all paths starting at one endpoint of that edge and ending in the other.
\item Preprocessing Step 3: using the edges that were defined, preprocess the call graph according to the algorithm in Section~\ref{sec:intratw}.
\item Answering an interprocedural APA query: use the preprocessing from step 1 to calculate the answer corresponding to intraprocedural segments of the queries, while using preprocessing from step 3 to summarize function calls.
\end{compactenum}

\paragraph{Augmented CFGs} For every function $f_i,$ we define the \emph{augmented CFG} of $f_i$ as $\super{G}_i := \super{G}[V_i].$ Intuitively, $\super{G}_i$ contains the call-to-return-site edges that summarize function calls in $f_i,$ but it excludes any interprocedural edge between $f_i$ and other functions. Note that $\super{G}_i$ has the same nesting depth and treewidth as the CFG $G_i$. Thus, our algorithms in Section~\ref{sec:apa-intra} can be applied to answer APA queries of the form $q(\super{G}_i, s, t).$

\paragraph{Preprocessing} The fundamental idea in our algorithm for interprocedural on-demand APA is to consider the call graph $H = (\{f_1, \ldots, f_m\}, E_H)$ of the program and assign a semantic meaning $\sem{e} \in A$ to every interprocedural edge $e \in E_H.$ Then, we break down an APA query in $\super{G}$ to a series of APA queries on the call graph $H$ and augmented control-flow graphs $\super{G}_i.$ These subqueries are then handled by our algorithms of Section~\ref{sec:apa-intra}.

\paragraph{Preprocessing Step 1: Intraprocedural Preprocessing} We compute every augmented CFG $\super{G}_i$ and preprocess it using one of the intraprocedural approaches of Sections~\ref{sec:intranest} or~\ref{sec:intratw}.

\paragraph{Preprocessing Step 2: Assigning Semantics to CG Edges} Let $e = (f_i, f_j) \in E_H$ be an edge in our call graph. We define $\sem{e}$ such that $e$ summarizes all paths in $\super{G}$ that start at the beginning of $f_i$ and end as soon as they reach the beginning of $f_j.$ By construction of $\super{G},$ these paths correspond to executions in our program that start at $\top_i,$ potentially call some intermediary functions, wait for all of them to return, and then finally call $f_j.$ Thus, the last call to $f_j$ in these paths has to be made from a call site $c$ in $f_i$. Therefore, we can compute $\sem{e}$ by a set of queries in $\super{G}_i$ instead of $\super{G}.$ More precisely, we compute:
$$
\sem{e} = \bigoplus_{c \in C_i ~:~ \Phi_i(c) = f_j} q(\super{G}_i, \top_i, c) \mult \sem{(c, \top_j)}.
$$

\paragraph{Preprocessing Step 3: CG Preprocessing} Using the semantics assigned in the previous step, we preprocess our CG $H$ for intraprocedural APA according to the algorithm of Section~\ref{sec:intratw}. Note that we cannot apply the algorithm of Section~\ref{sec:intranest} since $H$ does not have a well-defined or bounded nesting depth. However, since we know $H$ has bounded treedepth, we are sure it has bounded treewidth, too, and thus Section~\ref{sec:intratw} is applicable.

\begin{lemma} \label{lem:interp}
	The runtime of the entire preprocessing phase above is $\mathcal{O}(n \cdot \log n \cdot k)$ if our treewidth-based intraprocedural algorithm is used in Step 1 and $\mathcal{O}(n \cdot \log \log n \cdot k + m \cdot \log m \cdot k)$ if the nesting depth-based variant is utilized.
\end{lemma}
\begin{proof}
	In Step 2, each call node $c$ is used once in the computation of the $\sem{e}$'s. Thus, we perform $\mathcal{O}(n)$ queries in augmented CFGs $\super{G}_i$ plus $\mathcal{O}(n)$ computations in the algebra.
\end{proof}

\paragraph{Answering Interprocedural APA Queries} Suppose we are given a query $q(\super{G}, s, t).$ With a slight misuse of notation, let $f_s$ be the function containing $s$ and $f_t$ defined similarly. Let $\pi$ be an arbitrary path from $s$ to $t$ in $\super{G}$ and decompose it as $\pi = \pi_1 \cdot c_1 \cdot \pi_2 \cdot c_2 \cdot \pi_3$ where $c_1$ is the first call node in $\pi$ which is \emph{not} immediately followed by its corresponding return node $r_1$ and $c_2$ is the last such call node in $\pi.$ Intuitively, $c_1$ corresponds to the first function call that is triggered in $\pi$ but does not return before reaching $t$ and $c_2$ to the last such call. Since we reach $t$ at the end of $\pi,$ we are sure that $c_2$ is calling $f_t$ and $\pi_3$ is an intraprocedural path in $\super{G}_t.$ Similarly, we know that $c_1$ is a call vertex in $f_s.$ Suppose $c_1$ calls the function $f_i := \Phi_s(c_1).$ Then the subpath $\pi_2 \cdot c_2$ goes from $\top_{i}$ to $\top_{t}.$ Therefore, it is captured by $q(H, f_i, f_t).$ Based on this discussion, we answer $q(\super{G}, s, t)$ by outputting the result of the following computation:
\begin{equation} \label{eq:fin}
q(\super{G}, s, t) \equiv \bigoplus_{c_1 \in C_s~\wedge~\Phi_s(c_1) = f_i} q(\super{G}_s, s, c_1) \mult \sem{(c_1, \top_i)} \mult q(H, f_i, f_t) \mult q(\super{G}_t, \top_t, t).
\end{equation}

\begin{lemma} \label{lem:interq} The algorithm above answers an interprocedural query $q(\super{G}, s, t)$ in $\mathcal{O}(k).$
\end{lemma}
\begin{proof}
	Each $q(\cdot,\cdot,\cdot)$ expression on the right-hand side of~\eqref{eq:fin} can be computed in $\mathcal{O}(k)$ time using the intraprocedural APA queries from Section~\ref{sec:apa-intra}. Moreover, $f_s$ is assumed to contain a constant number of function-call nodes. Thus, we need to consider only a constant number of choices for $c_1$.
\end{proof}

Finally, we have the main theorem of this work, which is a direct corollary of Lemmas~\ref{lem:interp} and~\ref{lem:interq}:

\begin{theorem} \label{thm:best}
	Given a program $P$ with $n$ lines of code, consisting of $m$ functions $f_1, \ldots, f_m,$ and assuming that the call graph and all control-flow graphs of $P$ have bounded treewidth, our algorithm above preprocesses $P$ in time $\mathcal{O}(n \cdot \log n \cdot k)$ or $\mathcal{O}(n \cdot \log \log n \cdot k + m \cdot \log m \cdot k)$ and is then able to answer each interprocedural APA query in $\mathcal{O}(k).$
\end{theorem}

\paragraph{Dependence on Treedepth} The dependence on treedepth $\td$ has been omitted from the stated complexity because $\td$ is assumed to be constant. This dependence is polynomial, which is relevant in light of the treedepth bounds observed experimentally. Here, we have summarized the complexity of each step while treating treedepth $\td$, treewidth $\tw$, and nesting depth $\delta$ as parameters.

\begin{compactitem}{}
\item Analogously to the analysis of Lemma~\ref{lem:interp}, the runtime of the entire preprocessing phase is $\mathcal{O}(n \cdot \log n \cdot k \cdot \tw^3 + m \cdot \log m \cdot k \cdot \td^3)$ if our treewidth-based intraprocedural algorithm is used in Step 1 and $\mathcal{O}(n \cdot \log \log n \cdot k+ m \cdot \log m \cdot k \cdot \td^3)$ if the nesting depth-based variant is utilized.
\item Analogously to the analysis of Lemma~\ref{lem:interq}, the complexity of answering APA queries is $\mathcal{O}(k \cdot \tw + k \cdot \td)$ if our treewidth-based intraprocedural algorithm is used in Step 1 and $\mathcal{O}(k \cdot \delta + k \cdot \td)$ if the nesting depth-based variant is utilized.
\end{compactitem}

So the dependency of the algorithm is cubic on the treedepth for preprocessing and linear for querying.

\section{Experimental Results} 
\label{sec:apa-exper}

\paragraph{Implementation and Machine} We implemented the algorithm from Section~\ref{sec:intratw} and the algorithms of~\cite{DBLP:journals/jacm/Tarjan81b,Tarjan81a} in \texttt{C++}. We used tools from~\cite{DBLP:conf/iwpec/DellKTW17,DBLP:conf/iwpec/KowalikMNPSW20} to compute decompositions. All results were obtained on an Intel i7-11800H machine (2.30 GHz, 8 cores, 16 threads) with 12 GB of RAM running Microsoft Windows 11.

\paragraph{Analyses and Benchmarks} We implemented the algorithm of Section~\ref{sec:intratw} since it is the only one that extends to the interprocedural case in Section~\ref{sec:apa-inter}. The algorithm of Section~\ref{sec:intranest} can only be applied intraprocedurally given that the notion of nesting depth is not well-defined in call graphs. We then considered two different use-cases of APA:
\begin{compactitem}
	\item \emph{Data-Flow Analysis:} Our first experiment applied our approach to algebras modeling standard interprocedural data-flow analyses following the framework of~\cite{ifds}. Specifically, we modeled dead-code elimination, possibly-uninitialized variables, and null-pointer analysis. In this experiment, each element of our algebra $A$ was a data-flow transformer function mapping the data-flow facts that held before a program fragment to those that might hold after its execution. As benchmarks, we used 13 real-world Java programs from the well-known DaCapo benchmark suite~\cite{dacapo}. We also used Soot~\cite{soot,DBLP:conf/pldi/Bodden12a} to obtain control-flow and call graphs, as well as the elements of our algebra.
	\item \emph{Predicate Abstraction:} In our second experiment, we performed the predicate abstraction of~\cite[Section 5]{DBLP:journals/toplas/RepsTP17} over Boolean programs. In this analysis, every element of the algebra is a binary decision diagram (BDD) mapping valuations before the execution of a program fragment to those after its execution. We used the BDD library of~\cite{lind1999buddy} in our implementation. As benchmarks, we used 54 Boolean programs generated from Windows device drivers provided by~\cite{DBLP:conf/cav/BallBLKL10}.
\end{compactitem}

The choice of these benchmarks was due to the presence of ample experiments on these two families of problems in the literature. Thus, we could directly compare with the previous (non-parameterized) algorithms for APA.

\paragraph{Baseline and Time Limits} We compared our approach with classical APA, i.e.,~our own implementation of the algorithms of~\cite{DBLP:journals/jacm/Tarjan81b,Tarjan81a}. For each benchmark, we first obtained function summaries using a chaotic iteration method converging to a fixed-point. We then used the programs, function summaries and edge semantics as the input. Thus, our approach and the baseline received the exact same inputs. Also, they both used the same libraries for computations in the algebra. In each experiment, we set a time limit of \emph{1 hour per benchmark} and asked \emph{1 million distinct queries} on each benchmark, generated and ordered uniformly at random. In cases where the benchmark was small and the number of possible queries was less than a million, we asked them all in a uniformly-chosen random order. For each approach on each benchmark, we calculated its average runtime (AR) as its total runtime divided by the number of queries it successfully answered. Note that our preprocessing was counted in our algorithm's average runtime.

\begin{figure}[t]
	\includegraphics[width=.33\linewidth]{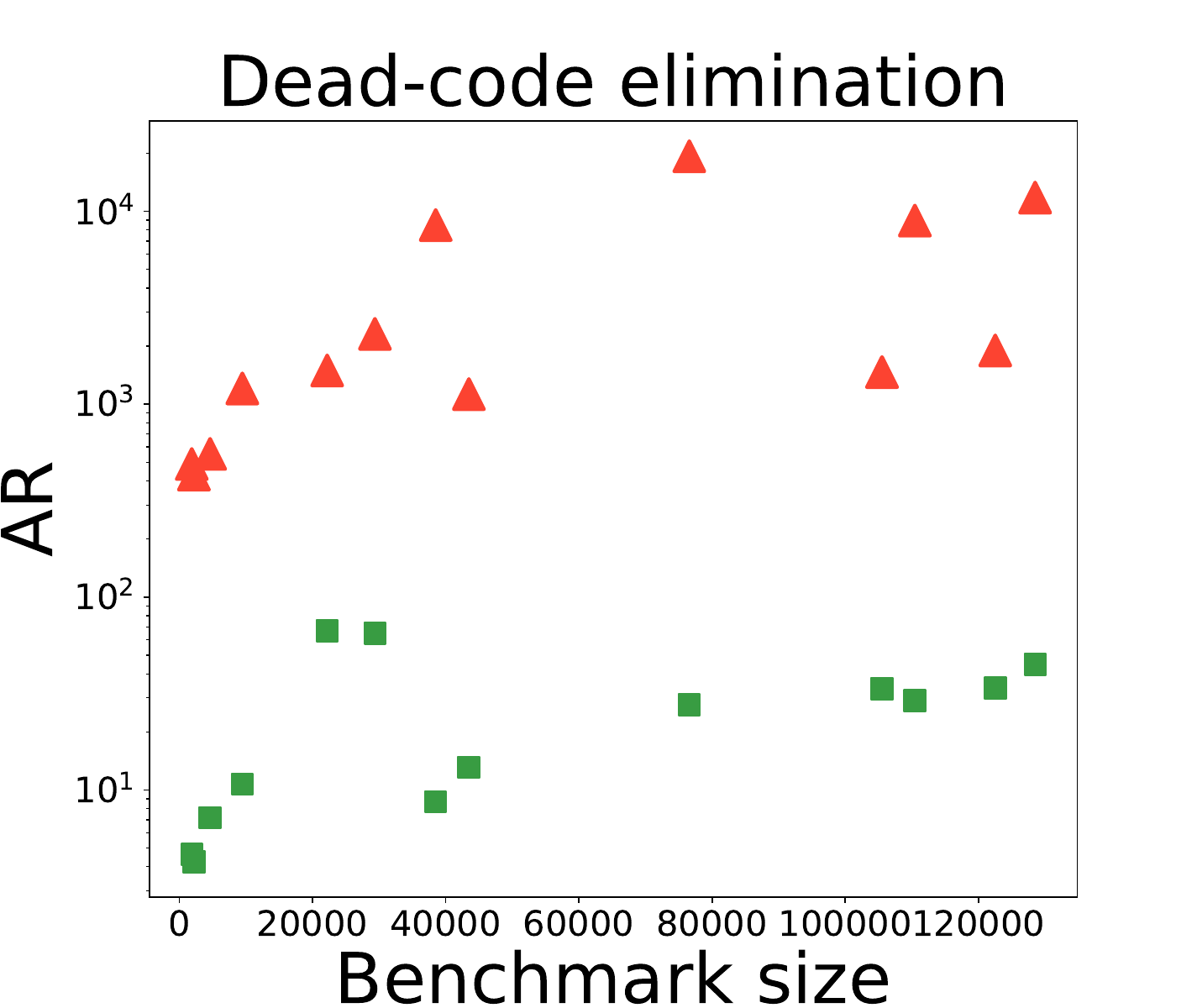} \hspace{-1.5em}
	\includegraphics[width=.33\linewidth]{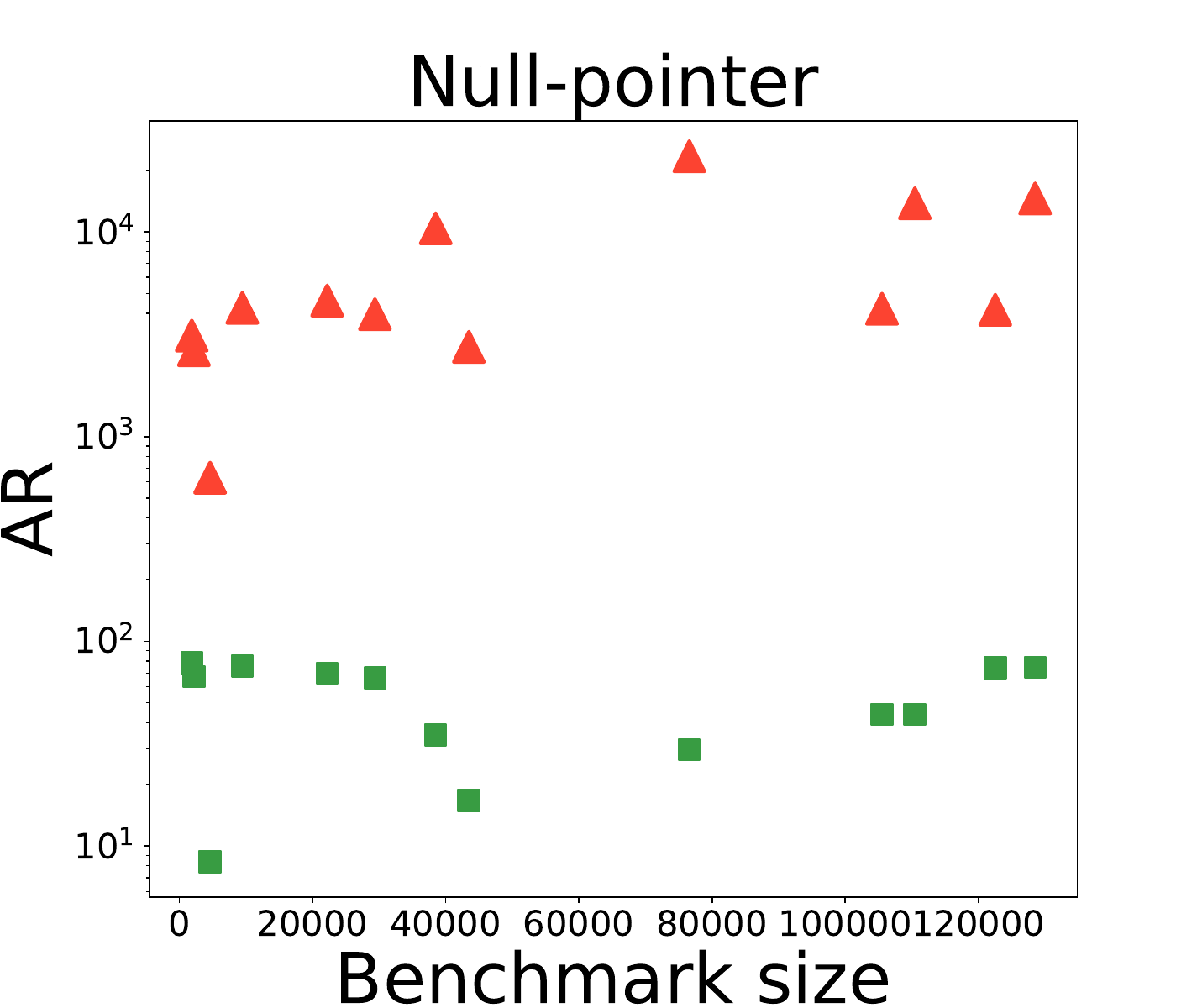} \hspace{-1.5em}
	\includegraphics[width=.33\linewidth]{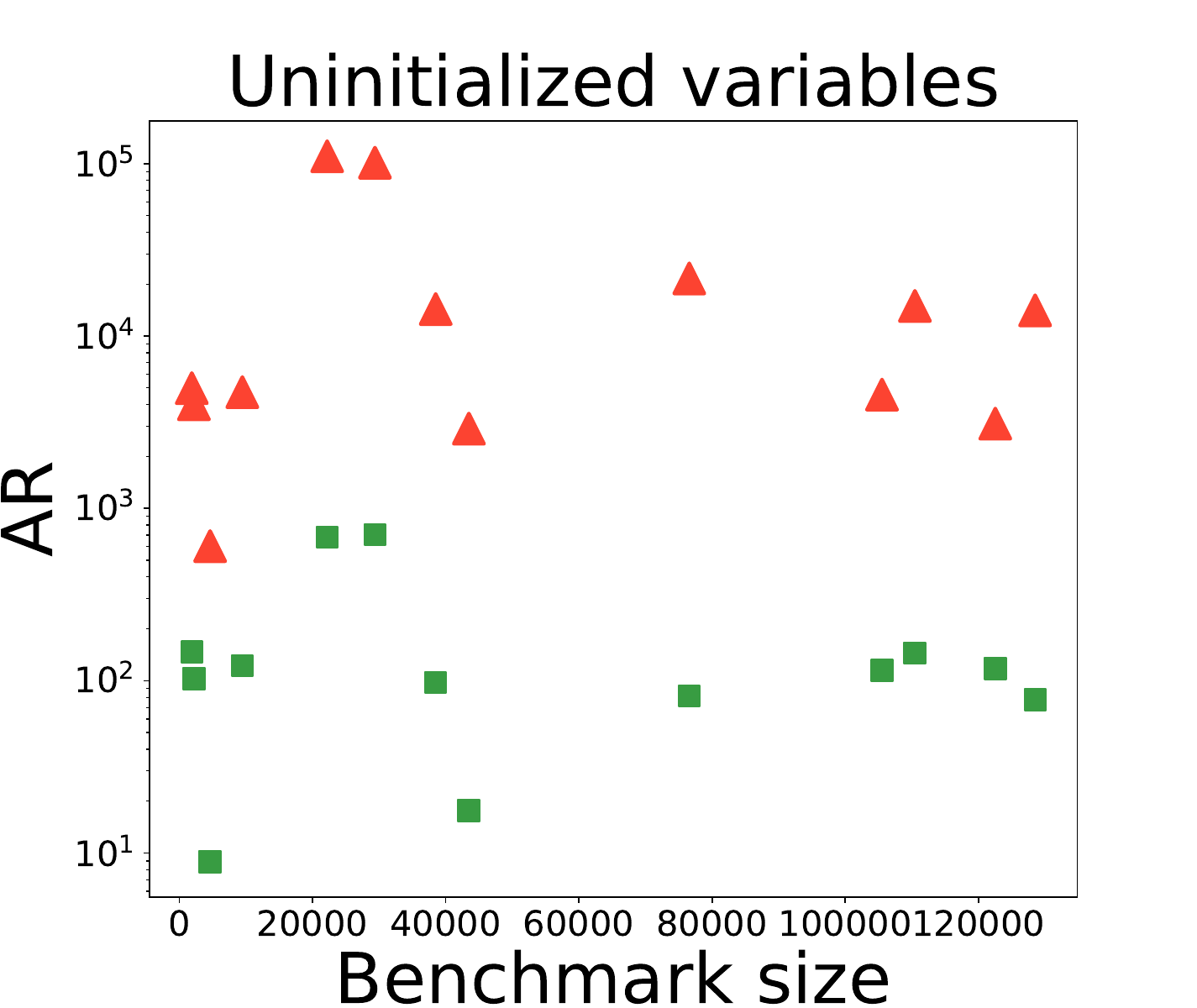}\hspace{-2em}
	\vspace{-.5em}
	\caption{Average runtimes of our approach (green squares) and the baseline (red triangles) over the data-flow benchmarks. The $y$-axis uses a logarithmic scale.}
	\vspace{-1em}
	\label{fig:df}
\end{figure}

\paragraph{Experimental Results on Data-Flow Analysis} Figure~\ref{fig:df} and Table~\ref{tab:df} show our experimental results on data-flow analysis. Our approach routinely outperforms classical APA by two orders of magnitude. The columns labeled \texttt{B/O} report the ratio of baseline's average runtime to ours.

\begin{table}[t]
	\vspace{-1em}
	\resizebox{\linewidth}{!}{
\begin{tabular}{|cccc|cccc|cccc|cccc|}
	\cline{5-16}
	\multicolumn{4}{c|}{}                                                     &  \multicolumn{4}{c|}{Dead-code Elimination}                               & \multicolumn{4}{c|}{Null-pointer Analysis}                               & \multicolumn{4}{c|}{Possibly Uninitialized Variables}                    \\ \hline
Benchmark & $\vert \super{G} \vert$ & \texttt{tw} & \texttt{td}& \texttt{Prec} & \texttt{OAR} & \texttt{BAR}& \texttt{B/O}& \texttt{Prec} & \texttt{OAR} & \texttt{BAR}& \texttt{B/O} & \texttt{Prec} & \texttt{OAR} & \texttt{BAR}& \texttt{B/O}\\ \hline 
hsqldb & 1881 & 3 & 4 & 0.04 & 5 & 490 & 105.75 & 1.25 & 79 & 3116 & 39.65 & 2.44 & 147 & 4985 & 34.00\\ \hline 
xalan & 2204 & 3 & 4 & 0.05 & 4 & 431 & 101.68 & 1.17 & 67 & 2642 & 39.38 & 1.83 & 103 & 4021 & 39.22\\ \hline 
avrora & 4632 & 3 & 13 & 0.04 & 7 & 552 & 76.93 & 0.07 & 8 & 630 & 75.24 & 0.08 & 9 & 604 & 67.94\\ \hline 
fop & 9473 & 4 & 11 & 0.25 & 11 & 1207 & 112.82 & 4.82 & 76 & 4256 & 56.14 & 10.33 & 122 & 4725 & 38.68\\ \hline 
luindex & 22207 & 4 & 15 & 3.13 & 67 & 1496 & 22.42 & 11.99 & 70 & 4615 & 66.11 & 526.64 & 679 & 110513 & 162.74\\ \hline 
lusearch & 29380 & 4 & 14 & 3.48 & 65 & 2314 & 35.60 & 12.37 & 66 & 3962 & 59.94 & 579.75 & 705 & 101392 & 143.73\\ \hline 
eclipse & 38500 & 5 & 27 & 0.48 & 9 & 8486 & 975.44 & 2.94 & 35 & 10401 & 298.87 & 45.30 & 98 & 14349 & 146.87\\ \hline 
antlr & 43485 & 4 & 44 & 0.55 & 13 & 1128 & 86.10 & 1.67 & 17 & 2744 & 164.30 & 4.10 & 18 & 2902 & 164.90\\ \hline 
pmd & 76578 & 4 & 50 & 2.87 & 28 & 19288 & 698.85 & 6.40 & 30 & 23406 & 793.42 & 57.15 & 82 & 21609 & 264.49\\ \hline 
sunflow & 105510 & 4 & 100 & 1.42 & 33 & 1467 & 43.92 & 13.13 & 44 & 4212 & 95.72 & 68.74 & 115 & 4573 & 39.92\\ \hline 
jython & 110446 & 6 & 65 & 2.68 & 29 & 8948 & 308.54 & 14.78 & 44 & 13791 & 313.43 & 117.61 & 144 & 14958 & 103.63\\ \hline 
chart & 122517 & 7 & 63 & 2.22 & 34 & 1899 & 56.35 & 39.06 & 74 & 4163 & 55.95 & 92.73 & 118 & 3104 & 26.35\\ \hline 
bloat & 128501 & 7 & 133 & 2.12 & 45 & 11777 & 262.88 & 33.44 & 75 & 14552 & 195.33 & 45.85 & 77 & 14104 & 182.22\\ \hline 
\end{tabular}
}

	\medskip
	\caption{Our experimental results on data-flow analysis. \texttt{tw} denotes the maximum treewidth among CFGs, \texttt{td} is the treedepth of the CG, \texttt{Prec} is the preprocessing time in seconds, \texttt{OAR} and \texttt{BAR} are our AR and the baseline's AR, respectively, and are both in microseconds. Finally, \texttt{B/O} is the ratio of baseline's AR to ours.}
	\label{tab:df}
	\vspace{-1.5em}
\end{table}

\begin{figure}
	\hspace{12em}
	\includegraphics[width=0.3\linewidth]{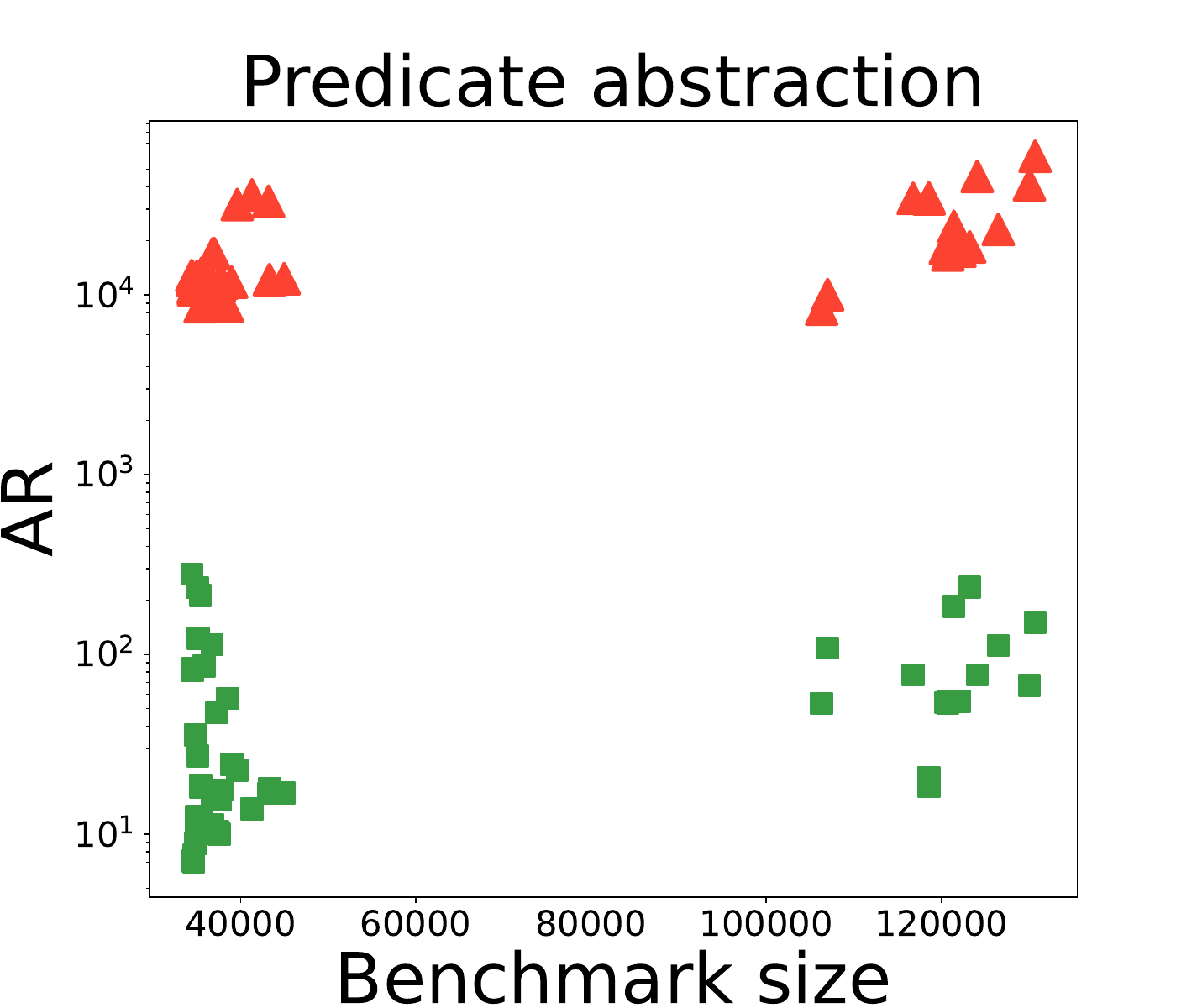}
	\caption{AR comparison on predicate abstraction benchmarks.}
	\label{fig:bool}
\end{figure}

\paragraph{Experimental Results on Treewidth and Treedepth}

The theoretical bounds of the treewidth on the CFGs hold experimentally. In our experiments on the DaCapo benchmarks and Windows device drivers, the maximum observed treewidths were 7 and 6, respectively. The average treewidths were 4.4 and 4.2, respectively.

Fortunately, the bounded treedepth assumption also holds in real-world programs with hundreds of thousands of lines of code. In our experiments on the DaCapo benchmarks and Windows device drivers, the maximum observed treedepths were 133 and 101, respectively. The average treedepths were 41.8 and 48.9, respectively. Thus, our bounded treedepth assumption is experimentally justified, rather than formally proven. Also, the bounds on CG treedepth are much larger than the bound on CFG treewidth: 133 vs 7. Finally, our algorithms' runtime dependence on the treedepth is polynomial, so even a treedepth of 133 leads to huge gains in efficiency.

\paragraph{Experimental Results on IFDS} Our runtimes for APA match those of Chatterjee et al. for IFDS.

\paragraph{Experimental Results on Boolean Programs} The predicate-abstraction experiment produced even greater improvements over the baseline because this family of benchmarks exercises APA's broader expressiveness compared with data-flow analysis (Table~\ref{tab:bool}). In these examples, each element of the algebra is a binary decision diagram (BDD). Figure~\ref{fig:bool} shows the AR obtained by our approach and classical APA on each benchmark; its $y$-axis uses a logarithmic scale. We obtained average runtime improvements of up to four orders of magnitude.

\begin{table}[h]
    \centering
    \caption{Benchmark results for predicate abstraction.}
    \label{tab:bool}
    \resizebox{\textwidth}{!}{\begin{tabular}{| l | r r r | r r r r r|}
\cline{5-9}
\multicolumn{1}{c}{} & \multicolumn{1}{c}{} & \multicolumn{1}{c}{} & \multicolumn{1}{c}{} & \multicolumn{5}{|c|}{Predicate Abstraction} \\
\hline
Benchmark & $|G|$ & tw & td & Prec & OAR & S & BAR & B/O \\
\hline
...hw\_\_IrqlReturn & 34433 & 4 & 38 & 62.69 & 280 & 5.92 & 12825 & 45.73 \\
...hw\_\_IrqlExPassive & 34506 & 4 & 38 & 12.42 & 81 & 1.84 & 12185 & 149.97 \\
...Miniport\_Driver\_Function & 34538 & 3 & 25 & 17.17 & 84 & 0.08 & 12181 & 145.13 \\
...HW\_\_WdfInterruptLockRelease & 34612 & 4 & 30 & 0.55 & 7 & 0.07 & 11002 & 1546.14 \\
...HW\_\_SpinlockRelease & 34629 & 4 & 30 & 0.64 & 7 & 0.13 & 11127 & 1581.61 \\
...HW\_\_WdfWaitlockRelease & 34631 & 4 & 30 & 0.63 & 8 & 0.81 & 10699 & 1398.9 \\
...hw\_\_IrqlDispatch & 34876 & 4 & 38 & 4.74 & 36 & 0.68 & 11294 & 316.46 \\
...hw\_\_InvalidReqAccess & 34877 & 4 & 28 & 0.85 & 9 & 0.23 & 11043 & 1240.6 \\
...hw\_\_CheckAddDevice & 34947 & 4 & 40 & 0.71 & 11 & 0.07 & 11483 & 1012.09 \\
...hw\_\_CheckDriverUnload & 34947 & 4 & 40 & 0.7 & 11 & 0.09 & 11192 & 1004.86 \\
...hw\_\_CheckIrpMjPnp & 34947 & 4 & 40 & 0.67 & 11 & 0.11 & 11206 & 1011.64 \\
...hw\_\_IrqlKeDispatchLte & 34980 & 4 & 39 & 1.03 & 13 & 70.05 & 10972 & 875.2 \\
...hw\_\_MarkingQueuedIrps & 35048 & 4 & 39 & 141.75 & 236 & 0.24 & 12703 & 53.88 \\
...HW\_\_WdfSpinlockRelease & 35140 & 4 & 29 & 2.85 & 27 & 0.39 & 11126 & 406.52 \\
...hw\_\_CancelSpinlockRelease & 35186 & 4 & 40 & 0.65 & 10 & 0.39 & 11147 & 1063.16 \\
...hw\_\_IrqlExAllocatePool & 35194 & 4 & 38 & 20.52 & 123 & 2.71 & 12565 & 101.94 \\
...hw\_\_AddDeviceBus & 35227 & 4 & 40 & 0.69 & 11 & 0.09 & 11162 & 1007.71 \\
...sys\_\_KmdfIrql & 35395 & 3 & 12 & 21.66 & 213 & 8.87 & 8620 & 40.44 \\
...ndis6\_\_SpinLock & 35462 & 3 & 26 & 4.66 & 18 & 0.06 & 11447 & 625.21 \\
...ndis6\_\_SpinLockDpr & 35462 & 3 & 26 & 4.47 & 19 & 5.27 & 11212 & 604.9 \\
...hw\_\_CancelSpinLock & 35546 & 4 & 40 & 0.89 & 12 & 0.12 & 13209 & 1111.13 \\
...NetBuffer\_Function & 35842 & 3 & 25 & 18.56 & 87 & 0.09 & 12089 & 139.76 \\
...classpnp\_\_WmiComplete & 36662 & 4 & 31 & 0.84 & 11 & 0.16 & 11421 & 1072.69 \\
...sys\_\_KmdfIrql & 36742 & 3 & 21 & 21.07 & 114 & 0.07 & 9484 & 83.44 \\
...sfloppy\_\_WmiComplete & 36775 & 4 & 31 & 0.77 & 16 & 13.4 & 11384 & 691.11 \\
...sfloppy\_\_WmiForward & 36810 & 4 & 31 & 0.78 & 11 & 0.13 & 16927 & 1488.24 \\
...WmiForward & 37011 & 4 & 31 & 0.7 & 18 & 1.82 & 16961 & 969.07 \\
...sys\_\_KmdfIrql & 37271 & 3 & 18 & 5.85 & 48 & 0.12 & 8823 & 185.43 \\
...hw\_\_QueuedSpinLockRelease & 37429 & 4 & 42 & 0.57 & 10 & 0.12 & 11343 & 1095.63 \\
...hw\_\_ExclusiveResourceAccessRelease & 37573 & 4 & 42 & 0.7 & 10 & 0.17 & 11302 & 1129.87 \\
...HW\_\_WdfSpinlock & 37656 & 4 & 32 & 2.15 & 16 & 0.1 & 11759 & 758.2 \\
...hw\_\_SpinlockRelease & 37896 & 4 & 42 & 1.59 & 18 & 1.22 & 11675 & 662.62 \\
...sys\_\_KmdfIrql & 38511 & 3 & 15 & 3.43 & 57 & 0.19 & 8654 & 151.68 \\
...hw\_\_SpinLock & 38980 & 4 & 42 & 2.73 & 25 & 0.26 & 11800 & 480.69 \\
...disk\_\_MarkIrpPending2 & 39620 & 4 & 32 & 0.87 & 23 & 0.1 & 31858 & 1399.62 \\
...cdrom\_\_PagedCodeAtD0 & 41308 & 4 & 33 & 0.75 & 14 & 0.08 & 36009 & 2597.11 \\
...sfloppy\_\_DispatchRoutine & 43203 & 4 & 32 & 1 & 17 & 0.1 & 33180 & 1963.1 \\
...classpnp\_\_StartIoRoutine & 43298 & 4 & 32 & 0.95 & 18 & 0.12 & 12169 & 675.25 \\
...classpnp\_\_IrpCancelField & 44979 & 4 & 33 & 1.19 & 17 & 0.94 & 12317 & 723.7 \\
...cdrom\_\_KmdfIrql & 106339 & 6 & 61 & 15.08 & 53 & 5.36 & 8352 & 156.56 \\
...cdrom\_\_InvalidReqAccessLocal & 107022 & 6 & 72 & 35.45 & 109 & 1.18 & 10035 & 92.25 \\
...PeriodicTimer & 116788 & 6 & 91 & 20.9 & 77 & 0.23 & 34463 & 446.86 \\
...NdisStallExecution\_Delay & 118573 & 6 & 97 & 3.58 & 21 & 0.43 & 34732 & 1673.65 \\
...NdisAllocateMemoryWithTagPriority & 118595 & 6 & 93 & 3.04 & 19 & 1 & 34251 & 1844.83 \\
...IrqlSetting\_Function & 120461 & 7 & 97 & 15.93 & 54 & 0.63 & 18231 & 337.28 \\
...Irql\_Timer\_Function & 120746 & 6 & 93 & 16.04 & 53 & 7.34 & 16714 & 313.17 \\
...Irql\_SendRcv\_Function & 120834 & 7 & 93 & 17.07 & 55 & 6.8 & 18137 & 329.06 \\
...Irql\_StatusIndication\_Function & 121440 & 6 & 95 & 57.09 & 185 & 1.17 & 24058 & 129.75 \\
...Irql\_Miniport\_Driver\_Function & 122115 & 6 & 95 & 17.89 & 55 & 1.85 & 17515 & 319.73 \\
...Irql\_Synch\_Function & 123241 & 6 & 95 & 79.99 & 236 & 4.51 & 18505 & 78.27 \\
...Irql\_NetBuffer\_Function & 124106 & 6 & 97 & 23.84 & 77 & 1.29 & 45635 & 592.09 \\
...Irql\_Miscellaneous\_Function & 126513 & 6 & 95 & 35.61 & 112 & 1.83 & 23152 & 206.02 \\
...atheros\_\_SpinLockDpr & 130062 & 6 & 97 & 26.03 & 67 & 1.22 & 40997 & 608.34 \\
...atheros\_\_SpinLock & 130710 & 7 & 101 & 62.26 & 151 & 3.31 & 59090 & 391.06 \\
\hline
Average & 59994.33 & 4.46 & 48.94 & 14.73 & 57.06 & 2.88 & 17100.41 & 724.62 \\
\hline
\end{tabular}

    }
\end{table}

\paragraph{Availability} The code and experiments of Section~\ref{sec:apa-exper} are freely available on Zenodo~\cite{apa-code}.

\clearpage
\section{Summary} \label{sec:apa-conclusion}

This chapter presented efficient algorithms for on-demand algebraic program analysis by exploiting structural sparsity in control-flow and call graphs. For intraprocedural analysis, we obtained algorithms with $\mathcal{O}(k)$ query time after $\mathcal{O}(n \cdot \log\log n \cdot k)$ preprocessing for control-flow graphs of bounded nesting depth, or $\mathcal{O}(n \cdot \log n \cdot k)$ preprocessing for graphs of bounded treewidth. These bounds make the cost of each subsequent query independent of the program size.

For interprocedural analysis, we combined the structural properties of control-flow graphs with bounded treedepth of the call graph and a bounded number of call sites per function. This yields the same $\mathcal{O}(k)$ query time with near-linear preprocessing. Our experiments on real-world programs demonstrated that the resulting algorithms outperform repeated applications of classical algebraic program analysis by several orders of magnitude. Overall, these results show that the structural sparsity of program graphs can make general on-demand program analysis both theoretically efficient and practically scalable.

\newpage

\chapter{Parameterized Algorithms and Complexity for Function Merging with Branch Reordering}
\label{chp:fm}

\chapterpublication{A.K. Goharshady, K. Kochekov, T. Shu, A.K. Zaher.
    \textbf{\textit{Parameterized Algorithms and Complexity for Function Merging with Branch Reordering}}.
    ACM SIGPLAN Conference on Programming Language Design and Implementation, PLDI 2026~\cite{goharshady2026parameterized}.}

\section{Introduction}
\label{sec:fm-introduction}

\paragraph{Binary Size Optimization} Binary size reduction is an increasingly important optimization objective for compilers, and there has been an influx of works in this area from researchers in academia and industry across the compilers and embedded systems communities~\cite{postiz,profguided,rollbin,linkersz,looproll,reordering,mobile,f3m,hybf,newfm,inlinemobile}. Two key applications that drive this interest are mobile applications, e.g.,~iOS and Android apps, as well as resource-constrained embedded devices, e.g.,~Internet-of-Things (IoT) devices. As new features and updates are continuously added to mobile applications, their binary size is often compromised~\cite{mobile}. At the same time, software vendors usually impose a maximum limit on the size of apps that can be downloaded, and users tend to avoid downloading large apps~\cite{mobile,google}. In embedded devices, it is typical to have minimal computational capabilities available in order to reduce production cost~\cite{iot}. In such devices, large code size can occupy a significant portion of storage and lead to increased power consumption~\cite{rollbin}. These reasons necessitate effective size minimization techniques, even at the cost of longer compilation time.

\paragraph{Function Merging} One emerging technique that has proved effective for binary-size reduction is \emph{function merging}~\cite{funcsim,seqalign,ssafuncmerg,hyfm,f3m,multimerge,newfm}. At a high level, the technique repeatedly performs the following process. It identifies a pair of functions $\func_1,\func_2$ that are highly similar under some notion of similarity and introduces a new function $\func_\star$ that captures their combined behavior. Code common to both $\func_1$ and $\func_2$ appears only once in $\func_\star$, while an additional parameter selects between the differing parts and determines which $\func_i$ to simulate. Finally, the body of each $\func_i$ is replaced with a call to $\func_\star$ using the appropriate argument. Greater similarity between $\func_1$ and $\func_2$ generally allows merging to reduce more code. The usefulness of this optimization therefore depends on redundancy in the code. Such redundancy may arise, for example, when templates in a high-level language are instantiated as multiple highly similar copies in the low-level code to which the optimization is applied. Interprocedural compiler optimizations may create additional redundancy that can subsequently be eliminated through merging. See~\cite[Section 1]{funcsim} for further discussion.

\paragraph{Remark} For simplicity, we focus on merging two functions, but all our results generalize readily to merging $k\geq 3$ functions.

\paragraph{Running Example} We use the Python code in Figure~\ref{fig:F1F2seqalign} as a running example throughout this chapter. It contains two functions, $\func_1$ (left) and $\func_2$ (right), that we wish to merge. Figure~\ref{fig:F1F2seqalignmerged} (left) shows one possible merging, in which the shared portions of $\func_1$ and $\func_2$ are highlighted in green. These instructions are equivalent and appear in the same order; that is, they are \emph{aligned} across $\func_1$ and $\func_2$. Code that appears only in $\func_1$ or $\func_2$ is highlighted in red and blue, respectively, and is not merged. In the merged function $\func_\star$, we introduce a new parameter \texttt{b}. Shared code is executed unconditionally, while code specific to $\func_1$ or $\func_2$ is executed according to the value of \texttt{b}. Finally, the bodies of $\func_1$ and $\func_2$ are replaced with calls to the merged function, as shown in Figure~\ref{fig:F1F2seqalignmerged} (right). If code size is measured by the number of lines, the two functions occupy $29$ lines before merging and $25$ lines afterward, yielding a reduction of $4$ lines.

\begin{figure}[h]
  \centering
  \hspace{0.03\linewidth}
  \begin{subfigure}{0.46\linewidth}
    \centering
    \scalebox{00.85}{
    \begin{tikzpicture}
      \node[anchor=north west, inner sep=0] (code) at (0, 0) {
\begin{lstlisting}[firstline=1, lastline=15, style=pythonstyle]
def F$_1$(x):
  x += 1
  y = x * 75
  z = -2 * x
  print(y)
  if x == 0:
    print(x)
    for i in range(3):
      print(i)
      print(i**2)
  elif x == 1:
    print(z)
    print(x * z)
  print(x**2)
  print(z**3)
\end{lstlisting}\par
      };

      \pgfmathsetmacro{\lineLen}{0.515}
      \pgfmathsetmacro{\shift}{0.09}
      \pgfmathsetmacro{\decr}{0.05}

      \pgfmathsetmacro{\X}{1}
      \pgfmathsetmacro{\len}{1}

      \draw[ao(english)!100, thick, rounded corners, fill=green!10, fill opacity=0.1] ($(code.north west) + (0,-\shift-\X * \lineLen)$) rectangle ($(code.north east) + (0, -\shift)+ (0, -\X * \lineLen - \len * \lineLen + \decr)$);

      \pgfmathsetmacro{\X}{2}
      \pgfmathsetmacro{\len}{1}

      \draw[bostonuniversityred!100, thick, rounded corners, fill=red!10, fill opacity=0.1] ($(code.north west) + (0,-\shift-\X * \lineLen)$) rectangle ($(code.north east) + (0, -\shift)+ (0, -\X * \lineLen - \len * \lineLen + \decr)$);

      \pgfmathsetmacro{\X}{3}
      \pgfmathsetmacro{\len}{1}

      \draw[ao(english)!100, thick, rounded corners, fill=green!10, fill opacity=0.1] ($(code.north west) + (0,-\shift-\X * \lineLen)$) rectangle ($(code.north east) + (0, -\shift)+ (0, -\X * \lineLen - \len * \lineLen + \decr)$);

      \pgfmathsetmacro{\X}{4}
      \pgfmathsetmacro{\len}{1}

      \draw[bostonuniversityred!100, thick, rounded corners, fill=red!10, fill opacity=0.1] ($(code.north west) + (0,-\shift-\X * \lineLen)$) rectangle ($(code.north east) + (0, -\shift)+ (0, -\X * \lineLen - \len * \lineLen + \decr)$);

      \pgfmathsetmacro{\X}{5}
      \pgfmathsetmacro{\len}{5}

      \draw[ao(english)!100, thick, rounded corners, fill=green!10, fill opacity=0.1] ($(code.north west) + (0,-\shift-\X * \lineLen)$) rectangle ($(code.north east) + (0, -\shift)+ (0, -\X * \lineLen - \len * \lineLen + \decr)$);

      \pgfmathsetmacro{\X}{10}
      \pgfmathsetmacro{\len}{3}

      \draw[bostonuniversityred!100, thick, rounded corners, fill=red!10, fill opacity=0.1] ($(code.north west) + (0,-\shift-\X * \lineLen)$) rectangle ($(code.north east) + (0, -\shift)+ (0, -\X * \lineLen - \len * \lineLen + \decr)$);

      \pgfmathsetmacro{\X}{13}
      \pgfmathsetmacro{\len}{2}

      \draw[ao(english)!100, thick, rounded corners, fill=green!10, fill opacity=0.1] ($(code.north west) + (0,-\shift-\X * \lineLen)$) rectangle ($(code.north east) + (0, -\shift)+ (0, -\X * \lineLen - \len * \lineLen + \decr)$);
    \end{tikzpicture}
    }
  \end{subfigure}
  \hfill
  \begin{subfigure}{0.48\linewidth}
    \centering
    \scalebox{00.85}{
    \begin{tikzpicture}
      \node[anchor=north west, inner sep=0] (code) at (0, 0) {
\begin{lstlisting}[firstline=18, lastline=31, firstnumber=16, style=pythonstyle]
def F$_2$(x):
  x += 1
  z = -2 * x
  print(x + z)
  if x == 1:
    print(z)
    print(x * z)
  elif x == 0:
    print(x)
    for i in range(3):
      print(i)
      print(i**2)
  print(x**2)
  print(z**3)
\end{lstlisting}\par
      };

      \pgfmathsetmacro{\lineLen}{0.515}
      \pgfmathsetmacro{\shift}{0.09}
      \pgfmathsetmacro{\decr}{0.05}

      \pgfmathsetmacro{\X}{1}
      \pgfmathsetmacro{\len}{1}

      \draw[ao(english)!100, thick, rounded corners, fill=green!10, fill opacity=0.1] ($(code.north west) + (0,-\shift-\X * \lineLen)$) rectangle ($(code.north east) + (0, -\shift)+ (0, -\X * \lineLen - \len * \lineLen + \decr)$);

      \pgfmathsetmacro{\X}{2}
      \pgfmathsetmacro{\len}{1}

      \draw[ao(english)!100, thick, rounded corners, fill=green!10, fill opacity=0.1] ($(code.north west) + (0,-\shift-\X * \lineLen)$) rectangle ($(code.north east) + (0, -\shift)+ (0, -\X * \lineLen - \len * \lineLen + \decr)$);

      \pgfmathsetmacro{\X}{3}
      \pgfmathsetmacro{\len}{1}

      \draw[blue(pigment)!100, thick, rounded corners, fill=blue!10, fill opacity=0.1] ($(code.north west) + (0,-\shift-\X * \lineLen)$) rectangle ($(code.north east) + (0, -\shift)+ (0, -\X * \lineLen - \len * \lineLen + \decr)$);

      \pgfmathsetmacro{\X}{4}
      \pgfmathsetmacro{\len}{3}

      \draw[blue(pigment)!100, thick, rounded corners, fill=blue!10, fill opacity=0.1] ($(code.north west) + (0,-\shift-\X * \lineLen)$) rectangle ($(code.north east) + (0, -\shift)+ (0, -\X * \lineLen - \len * \lineLen + \decr)$);

      \pgfmathsetmacro{\X}{7}
      \pgfmathsetmacro{\len}{5}

      \draw[ao(english)!100, thick, rounded corners, fill=green!10, fill opacity=0.1] ($(code.north west) + (0,-\shift-\X * \lineLen)$) rectangle ($(code.north east) + (0, -\shift)+ (0, -\X * \lineLen - \len * \lineLen + \decr)$);

      \pgfmathsetmacro{\X}{12}
      \pgfmathsetmacro{\len}{2}

      \draw[ao(english)!100, thick, rounded corners, fill=green!10, fill opacity=0.1] ($(code.north west) + (0,-\shift-\X * \lineLen)$) rectangle ($(code.north east) + (0, -\shift)+ (0, -\X * \lineLen - \len * \lineLen + \decr)$);
    \end{tikzpicture}
    }
    \vspace{.7em}
  \end{subfigure}
  \caption{Two functions $\func_1$ (left) and $\func_2$ (right) to be merged. The shared code is highlighted in green, whereas code only in $\func_1$ or $\func_2$ is highlighted in red and blue, respectively.}
  \label{fig:F1F2seqalign}
\end{figure}

\begin{figure}[h]
\vspace{-1.5em}
  \centering
  \hspace{0.03\linewidth}
  \begin{subfigure}{0.46\linewidth}
    \centering
    \scalebox{00.85}{
    \begin{tikzpicture}
      \node[anchor=north west, inner sep=0] (code) at (0, 0) {
\begin{lstlisting}[firstline=34, lastline=55, firstnumber=1, style=pythonstyle]
def F$_\star$(x, b):
  x += 1
  if b == 1:
    y = x * 75
  z = -2 * x
  if b == 1:
    print(y)
  else:
    print(x + z)
  if b == 2 and x == 1:
    print(z)
    print(x * z)
  elif x == 0:
    print(x)
    for i in range(3):
      print(i)
      print(i**2)
  elif b == 1 and x == 1:
    print(z)
    print(x * z)
  print(x**2)
  print(z**3)
\end{lstlisting}\par
      };
      \pgfmathsetmacro{\lineLen}{0.515}
      \pgfmathsetmacro{\shift}{0.09}
      \pgfmathsetmacro{\decr}{0.05}

      \pgfmathsetmacro{\X}{1}
      \pgfmathsetmacro{\len}{1}

      \draw[ao(english)!100, thick, rounded corners, fill=green!10, fill opacity=0.1] ($(code.north west) + (0,-\shift-\X * \lineLen)$) rectangle ($(code.north east) + (0, -\shift)+ (0, -\X * \lineLen - \len * \lineLen + \decr)$);

      \pgfmathsetmacro{\X}{2}
      \pgfmathsetmacro{\len}{2}

      \draw[bostonuniversityred!100, thick, rounded corners, fill=red!10, fill opacity=0.1] ($(code.north west) + (0,-\shift-\X * \lineLen)$) rectangle ($(code.north east) + (0, -\shift)+ (0, -\X * \lineLen - \len * \lineLen + \decr)$);

      \pgfmathsetmacro{\X}{4}
      \pgfmathsetmacro{\len}{1}

      \draw[ao(english)!100, thick, rounded corners, fill=green!10, fill opacity=0.1] ($(code.north west) + (0,-\shift-\X * \lineLen)$) rectangle ($(code.north east) + (0, -\shift)+ (0, -\X * \lineLen - \len * \lineLen + \decr)$);

      \pgfmathsetmacro{\X}{5}
      \pgfmathsetmacro{\len}{2}

      \draw[bostonuniversityred!100, thick, rounded corners, fill=red!10, fill opacity=0.1] ($(code.north west) + (0,-\shift-\X * \lineLen)$) rectangle ($(code.north east) + (0, -\shift)+ (0, -\X * \lineLen - \len * \lineLen + \decr)$);

      \pgfmathsetmacro{\X}{7}
      \pgfmathsetmacro{\len}{2}
      
      \draw[blue(pigment)!100, thick, rounded corners, fill=blue!10, fill opacity=0.1] ($(code.north west) + (0,-\shift-\X * \lineLen)$) rectangle ($(code.north east) + (0, -\shift)+ (0, -\X * \lineLen - \len * \lineLen + \decr)$);

      \pgfmathsetmacro{\X}{9}
      \pgfmathsetmacro{\len}{3}
      
      \draw[blue(pigment)!100, thick, rounded corners, fill=blue!10, fill opacity=0.1] ($(code.north west) + (0,-\shift-\X * \lineLen)$) rectangle ($(code.north east) + (0, -\shift)+ (0, -\X * \lineLen - \len * \lineLen + \decr)$);

      \pgfmathsetmacro{\X}{12}
      \pgfmathsetmacro{\len}{5}

      \draw[ao(english)!100, thick, rounded corners, fill=green!10, fill opacity=0.1] ($(code.north west) + (0,-\shift-\X * \lineLen)$) rectangle ($(code.north east) + (0, -\shift)+ (0, -\X * \lineLen - \len * \lineLen + \decr)$);

      \pgfmathsetmacro{\X}{17}
      \pgfmathsetmacro{\len}{3}

      \draw[bostonuniversityred!100, thick, rounded corners, fill=red!10, fill opacity=0.1] ($(code.north west) + (0,-\shift-\X * \lineLen)$) rectangle ($(code.north east) + (0, -\shift)+ (0, -\X * \lineLen - \len * \lineLen + \decr)$);

      \pgfmathsetmacro{\X}{20}
      \pgfmathsetmacro{\len}{2}

      \draw[ao(english)!100, thick, rounded corners, fill=green!10, fill opacity=0.1] ($(code.north west) + (0,-\shift-\X * \lineLen)$) rectangle ($(code.north east) + (0, -\shift)+ (0, -\X * \lineLen - \len * \lineLen + \decr)$);

    \end{tikzpicture}
    }
  \end{subfigure}
  \hfill
  \begin{subfigure}{0.48\linewidth}
    \centering

    \scalebox{00.85}{
    \begin{tikzpicture}
      \node[anchor=north west, inner sep=0] (code) at (0, 0) {
\begin{lstlisting}[firstline=77, lastline=78, firstnumber=23, style=pythonstyle]
def F$_1$(x):
  F$_\star$(x, 1)
\end{lstlisting}\par
      };
    \end{tikzpicture}
    }

    ~

    \scalebox{00.85}{
    \begin{tikzpicture}
      \node[anchor=north west, inner sep=0] (code) at (0, 0) {
\begin{lstlisting}[firstline=79, lastline=80, firstnumber=25, style=pythonstyle]
def F$_2$(x):
  F$_\star$(x, 2)
\end{lstlisting}\par
      };
    \end{tikzpicture}
    }
    \vspace{10em}
  \end{subfigure}
  \caption{Merged function $\func_\star$ (left) and the updated bodies of $\func_1$ and $\func_2$ after the merge (right).}
  \label{fig:F1F2seqalignmerged}
\end{figure}

\paragraph{Pair Selection vs. Merging} We distinguish between the following two tasks in function merging: 
\begin{compactenum}
  \item[\textbf{Pair Selection:}] From $n$ functions $\func_1,\dots,\func_n,$ optimally \emph{select then merge} a pair of functions $\func_{i_1}, \func_{i_2}.$
  \item[\textbf{Merging}:] Optimally merge a \emph{given} pair of functions $\func_1, \func_2.$
\end{compactenum}
As the pair selection problem involves not only merging a pair of functions optimally, but also finding the best pair to merge, it clearly subsumes the merging problem. At the same time, pair selection is too difficult, as it seems to require $\Theta(n^2)$ invocations of the merging routine. For this reason, all related works~\cite{seqalign,ssafuncmerg,f3m,funcsim} take a heuristic approach to pair selection by first identifying a \emph{seemingly promising} pair of functions, and then delegating the extraction of as much profit from that pair to the merging routine. In this work, we only focus on the merging task, and whenever we speak of function merging, we are referring to optimally merging two functions that are readily given as part of the input.

\paragraph{Sequence Alignment} \emph{Sequence alignment (SA)} is a classical problem that has its roots in bioinformatics, and it generalizes other standard problems such as \emph{edit distance} and \emph{longest common subsequence}~\cite{bioinfintro}. Informally, the input consists of two strings/sequences $S_1, S_2$ of $n_1, n_2$ characters, respectively, and our goal is to insert or delete characters from them in order to maximize their character-wise alignment. This optimal alignment has a value denoted by $\SA(S_1, S_2).$ Formal definitions are delegated to~Section~\ref{sec:formulation}, but we note that $\SA(S_1, S_2)$ and its corresponding alignment can be computed in time $\mathcal{O}\left(n_1 n_2\right)$ via a standard dynamic programming algorithm~\cite{bioinfintro,cormen2022introduction}.

\paragraph{Function Merging via Sequence Alignment~\cite{seqalign,ssafuncmerg}} The state-of-the-art approach to perform function merging is based on sequence alignment~\cite{seqalign,ssafuncmerg}. Their insight is to view each instruction as a character, and each function $\func_i$ ($i\in\{1, 2\}$) as a string $S_i$ of such characters. Then, they run an SA algorithm to compute $\SA(S_1, S_2)$ and find the best alignment, which then guides the merging of the two functions. This is precisely the approach used to perform the merging in Figures~\ref{fig:F1F2seqalign} and~\ref{fig:F1F2seqalignmerged}: The SA algorithm identifies the aligned regions in $\func_1$ and $\func_2$ highlighted in green, and moreover guarantees that this is the best possible alignment that, say, maximizes the number of aligned instructions. Given this alignment, a merging procedure merges the aligned instructions (green) together, while the unaligned instructions (red and blue) are kept separate, as explained above.

\paragraph{Control-Flow Graphs} A major limitation of the SA-based approach is that it treats a function's code as a fixed \emph{linear} string of instructions, although the code can be represented more generally as a \emph{control-flow graph (CFG)}~\cite{cfgs}. The CFG of a function $\func$ is a directed graph $G_\func=(V_\func,E_\func)$ in which each node $v\in V_\func$ represents a basic block of sequential statements and each edge $(u,v)\in E_\func$ indicates that control can flow from block $u$ to block $v$. Such edges model branching constructs, including \texttt{if-else} statements and loops.\footnote{We treat a loop as a branching construct with one branch: the loop body.} Given a CFG $G_\func$ and a valid \emph{traversal order} of $V_\func$, a \emph{linearization} procedure produces a function $\func'$ that respects this order~\cite{seqalign}. The resulting function $\func'$ is equivalent to $\func$ but may be syntactically different. Throughout this chapter, \emph{equivalence} is used informally to mean that the syntactic representations in question (e.g., $\func$ and $\func'$) have the same behavior.

As an example, Figure~\ref{fig:cfgandreorder} (left) shows the CFG $G_{\func_1}$ of the function $\func_1$ in Figure~\ref{fig:F1F2seqalign}. At the end of the basic block at $v_1,$ we are free to choose, in the linearized program, whether to put the branch $\{v_2, v_3\}$ (corresponding to the $\texttt{x == 0}$ case) before or after the branch $\{v_4\}$ (corresponding to the $\texttt{x == 1}$ case). The former choice yields $\func_1,$ whereas the latter yields the function $\func_1'$ shown in Figure~\ref{fig:cfgandreorder}~(right), where we swap the two branches.

\begin{figure}[h]
  \centering
  \begin{subfigure}{0.60\linewidth}
    
    \scalebox{00.85}{
    \begin{tikzpicture}[
        node distance=2cm and 2.5cm,
        every node/.style={draw, rounded corners, align=left, font=\ttfamily\footnotesize},
        edge from parent/.style={draw, thick, ->, >=stealth},
        edge label/.style={midway, fill=azure(web)(azuremist), font=\footnotesize\itshape}
      ]

      \node (v1) [fill=almond!10] {
        $v_1$:\\
\begin{lstlisting}[firstline=86, lastline=89, style=pythonstyle,numbers=none]
x += 1
y = x * 75
z = -2 * x
print(y)
\end{lstlisting}\par
      };
      \node (v2) [below left=of v1,xshift=2cm,yshift=1.35cm, fill=almond!10] {
        $v_2$:\\
\begin{lstlisting}[firstline=121, lastline=122, style=pythonstyle,numbers=none]
print(x)
i = 0
\end{lstlisting}\par
      };
      \node (v3) [below=of v2, xshift=0.4cm, yshift=1.1cm,fill=almond!10] {
        $v_3$:\\
\begin{lstlisting}[firstline=126, lastline=128, style=pythonstyle,numbers=none]
print(i)
print(i**2)
i += 1
\end{lstlisting}\par
      };

      \node (v4) [below right=of v1, xshift=-2.9cm, yshift=-1.2cm, fill=almond!10] {
        $v_4$:\\
\begin{lstlisting}[firstline=96, lastline=97, style=pythonstyle,numbers=none]
print(z)
print(x * z)
\end{lstlisting}\par
      };
      \node (v5) [below=of v3, xshift=2.5cm, yshift=1cm, fill=almond!10] {
        $v_5$:\\
\begin{lstlisting}[firstline=98, lastline=99, style=pythonstyle,numbers=none]
print(x**2)
print(z**3)
\end{lstlisting}\par
        };

      \draw[->] (v1) to[out=200,in=80,looseness=0.9] node[edge label] {\texttt{x == 0}} (v2);
      \draw[->] (v1) to[out=-18,in=82,looseness=0.75] node[edge label] {\texttt{x == 1}} (v4);
      \draw[->] (v2) to[out=-90,in=110,looseness=0.5] (v3);
      \draw[->, loop above, looseness=4, out=120, in=160] (v3) to node[edge label,yshift=-5pt] {\texttt{i < 3}} (v3) ;
      \draw[->] (v3) to[out=-90,in=160,looseness=0.8] node[edge label] {\texttt{i >= 3}} (v5);
      \draw[->] (v4) to[out=-95,in=38,looseness=0.7] (v5);
      \draw[->] (v1) to[out=-75, in=120] node[edge label, pos=0.3] {\texttt{x != 0 and x != 1}} (v5);

    \end{tikzpicture}
    }
  \end{subfigure}
  \hfill
  \begin{subfigure}{0.36\linewidth}
    \centering

    \scalebox{00.85}{
    \begin{tikzpicture}
      \node[anchor=north west, inner sep=0] (code) at (0, 0) {
\begin{lstlisting}[firstline=103, lastline=117, style=pythonstyle]
def F$_1'$(x):
  x += 1
  y = x * 75
  z = -2 * x
  print(y)
  if x == 1:
    print(z)
    print(x * z)
  elif x == 0:
    print(x)
    for i in range(3):
      print(i)
      print(i**2)
  print(x**2)
  print(z**3)
\end{lstlisting}\par
      };
      \pgfmathsetmacro{\lineLen}{0.515}
      \pgfmathsetmacro{\shift}{0.09}
      \pgfmathsetmacro{\decr}{0.05}

      \pgfmathsetmacro{\X}{1}
      \pgfmathsetmacro{\len}{1}

      \draw[ao(english)!100, thick, rounded corners, fill=green!10, fill opacity=0.1] ($(code.north west) + (0,-\shift-\X * \lineLen)$) rectangle ($(code.north east) + (0, -\shift)+ (0, -\X * \lineLen - \len * \lineLen + \decr)$);

      \pgfmathsetmacro{\X}{2}
      \pgfmathsetmacro{\len}{1}

      \draw[bostonuniversityred!100, thick, rounded corners, fill=red!10, fill opacity=0.1] ($(code.north west) + (0,-\shift-\X * \lineLen)$) rectangle ($(code.north east) + (0, -\shift)+ (0, -\X * \lineLen - \len * \lineLen + \decr)$);

      \pgfmathsetmacro{\X}{3}
      \pgfmathsetmacro{\len}{1}

      \draw[ao(english)!100, thick, rounded corners, fill=green!10, fill opacity=0.1] ($(code.north west) + (0,-\shift-\X * \lineLen)$) rectangle ($(code.north east) + (0, -\shift)+ (0, -\X * \lineLen - \len * \lineLen + \decr)$);

      \pgfmathsetmacro{\X}{4}
      \pgfmathsetmacro{\len}{1}

      \draw[bostonuniversityred!100, thick, rounded corners, fill=red!10, fill opacity=0.1] ($(code.north west) + (0,-\shift-\X * \lineLen)$) rectangle ($(code.north east) + (0, -\shift)+ (0, -\X * \lineLen - \len * \lineLen + \decr)$);

      \pgfmathsetmacro{\X}{5}
      \pgfmathsetmacro{\len}{8}

      \draw[ao(english)!100, thick, rounded corners, fill=green!10, fill opacity=0.1] ($(code.north west) + (0,-\shift-\X * \lineLen)$) rectangle ($(code.north east) + (0, -\shift)+ (0, -\X * \lineLen - \len * \lineLen + \decr)$);

      \pgfmathsetmacro{\X}{13}
      \pgfmathsetmacro{\len}{2}

      \draw[ao(english)!100, thick, rounded corners, fill=green!10, fill opacity=0.1] ($(code.north west) + (0,-\shift-\X * \lineLen)$) rectangle ($(code.north east) + (0, -\shift)+ (0, -\X * \lineLen - \len * \lineLen + \decr)$);

    \end{tikzpicture}
    }
    \vspace{4em}
  \end{subfigure}
  \caption{CFG of $\func_1$ from Figure~\ref{fig:F1F2seqalign} (left) and the resulting linearization if we traverse $\{v_2,v_3\}$ before $\{v_4\}$ (right).}
  \label{fig:cfgandreorder}
\end{figure}

\paragraph{Reordering Branches} In this sense, the SA-based approach only works on a single linearization of the input functions, which may be suboptimal. A natural question is whether we can do better by considering \emph{multiple} linearizations of the input functions, and selecting the best one for merging. In particular, we consider \emph{reordering the branches} appearing in each function to obtain equivalent but syntactically different functions, and then performing the SA-based merging on the resulting strings. Slightly more formally, our problem is as follows: Given two functions $\func_1, \func_2,$ we want to reorder the branches of their branching constructs (e.g.,~$\texttt{if}/\texttt{switch}$) to obtain equivalent functions $\func_1', \func_2'$ such that $\SA(\func'_1, \func'_2)$ is maximized. The benefit of doing so can be readily seen in our example: The function $\func_1'$ obtained by swapping the two branches in $\func_1$ has a better alignment with $\func_2$ than $\func_1$ itself.  In particular, the entirety of the \texttt{if-elif} block of $\func_1'$ and $\func_2$ can now be aligned, resulting in the merged function $\func_\star'$ shown in Figure~\ref{fig:F1'F2seqalignmerged}, which is 3 lines smaller than the first merging in $\func_\star.$

\paragraph{Branching Factor and Nesting Depth} The \emph{branching factor} of a function $\func$ is the maximum number of branches in any of its branching constructs, and its \emph{nesting depth} is the maximum number of nested branching constructs, e.g.,~the function $\func_1$ in Figure~\ref{fig:F1F2seqalign} has branching factor of $2,$ since it has an \texttt{if-elif} with two branches, and it has nesting depth of $2$ due to lines 9-10 which are enclosed within a \texttt{for} within an \texttt{if}. As our results suggest, these parameters play a key role in the complexity of the problem, and naturally lend themselves to \emph{parameterized} analysis.

\vspace{-0.6em}

\begin{figure}[h]
  \centering
  \hspace{0.5em}\scalebox{0.85}{
  \begin{tikzpicture}
    \node[anchor=north west, inner sep=0] (code) at (0, 0) {
\begin{lstlisting}[firstline=57, lastline=75, style=pythonstyle]
def F$_\star'$(x, b):
  x += 1
  if b == 1:
    y = x * 75
  z = -2 * x
  if b == 1:
    print(y)
  else:
    print(x + z)
  if x == 1:
    print(z)
    print(x * z)
  elif x == 0:
    print(x)
    for i in range(3):
      print(i)
      print(i**2)
  print(x**2)
  print(z**3)
\end{lstlisting}\par
    };
      \pgfmathsetmacro{\lineLen}{0.51}
      \pgfmathsetmacro{\shift}{0.16}
      \pgfmathsetmacro{\decr}{0.07}

    \pgfmathsetmacro{\X}{1}
    \pgfmathsetmacro{\len}{1}

    \draw[ao(english)!100, thick, rounded corners, fill=green!10, fill opacity=0.1] ($(code.north west) + (0,-\shift-\X * \lineLen)$) rectangle ($(code.north east) + (0, -\shift)+ (0, -\X * \lineLen - \len * \lineLen + \decr)$);

    \pgfmathsetmacro{\X}{2}
    \pgfmathsetmacro{\len}{2}

    \draw[bostonuniversityred!100, thick, rounded corners, fill=red!10, fill opacity=0.1] ($(code.north west) + (0,-\shift-\X * \lineLen)$) rectangle ($(code.north east) + (0, -\shift)+ (0, -\X * \lineLen - \len * \lineLen + \decr)$);

    \pgfmathsetmacro{\X}{4}
    \pgfmathsetmacro{\len}{1}

    \draw[ao(english)!100, thick, rounded corners, fill=green!10, fill opacity=0.1] ($(code.north west) + (0,-\shift-\X * \lineLen)$) rectangle ($(code.north east) + (0, -\shift)+ (0, -\X * \lineLen - \len * \lineLen + \decr)$);

    \pgfmathsetmacro{\X}{5}
    \pgfmathsetmacro{\len}{2}

    \draw[bostonuniversityred!100, thick, rounded corners, fill=red!10, fill opacity=0.1] ($(code.north west) + (0,-\shift-\X * \lineLen)$) rectangle ($(code.north east) + (0, -\shift)+ (0, -\X * \lineLen - \len * \lineLen + \decr)$);

    \pgfmathsetmacro{\X}{7}
    \pgfmathsetmacro{\len}{2}
    
    \draw[blue(pigment)!100, thick, rounded corners, fill=blue!10, fill opacity=0.1] ($(code.north west) + (0,-\shift-\X * \lineLen)$) rectangle ($(code.north east) + (0, -\shift)+ (0, -\X * \lineLen - \len * \lineLen + \decr)$);

    \pgfmathsetmacro{\X}{9}
    \pgfmathsetmacro{\len}{8}

    \draw[ao(english)!100, thick, rounded corners, fill=green!10, fill opacity=0.1] ($(code.north west) + (0,-\shift-\X * \lineLen)$) rectangle ($(code.north east) + (0, -\shift)+ (0, -\X * \lineLen - \len * \lineLen + \decr)$);

    \pgfmathsetmacro{\X}{17}
    \pgfmathsetmacro{\len}{2}

    \draw[ao(english)!100, thick, rounded corners, fill=green!10, fill opacity=0.1] ($(code.north west) + (0,-\shift-\X * \lineLen)$) rectangle ($(code.north east) + (0, -\shift)+ (0, -\X * \lineLen - \len * \lineLen + \decr)$);

  \end{tikzpicture}
  }
  \caption{Merged function $\func_\star'$ obtained via the SA-based approach on $\func_1'$ from Figure~\ref{fig:cfgandreorder} and $\func_2$ from Figure~\ref{fig:F1F2seqalign}.}

  \label{fig:F1'F2seqalignmerged}
\end{figure}

\paragraph{Parameterized Algorithms and Complexity~\cite{paramcplxty}} In classical complexity theory, we analyze the complexity of a computational problem $\mathcal{A}$ based on its behavior with respect to the \emph{size} of its inputs. That is, given an input $x$ of size $|x|,$ $\mathcal{A}$ is considered efficiently solvable if it has an algorithm with a low dependence (e.g.,~polynomial) on the input size $|x|.$ \emph{Parameterized complexity theory} generalizes this idea by allowing additional parameters to be associated with an input $x.$ It then explores whether problems that are hard on general inputs can be solved by an algorithm that depends polynomially on $|x|,$ but might have a higher dependence on these extra parameters. We call such an algorithm \emph{fixed-parameter tractable} (\FPT). Formal definitions are given in Section~\ref{sec:formulation}. In addition to its theoretical elegance and depth, parameterized complexity offers a practical workaround for problems that are hard in the classical sense: Suppose that $\mathcal{A}$ is \NP-hard, and thus not in \PTIME~unless \PTIME=\NP. If we can identify certain parameters that are typically small on instances of interest in practice, and if we further design an \FPT~algorithm for $\mathcal{A}$ under these parameters, then we get an efficient practical algorithm for $\mathcal{A}.$ This is despite its \NP-hardness on general inputs, and while still providing guarantees on the optimality and running time of the algorithm. Indeed, various \NP-hard problems admit an \FPT~algorithm under many natural parameters~\cite{paramcplxty,cygan2015parameterized}.

\paragraph{Contributions} We consider the problem of function merging with branch reordering defined above. Though the state-of-the-art on function merging~\cite{seqalign,ssafuncmerg} mentions this problem as an open question, it has remained unstudied so far. We formulate the problem rigorously in Section~\ref{sec:formulation}, and then we study it through the lens of parameterized algorithms and complexity. We look at two natural parameters: the \emph{branching factor} and \emph{nesting depth} of input functions. Given two functions $\func_1, \func_2$ to merge, let $n_i, b_i, d_i$ denote the size, branching factor, and nesting depth of $\func_i$ for $i\in\{1, 2\}.$ Let $n=\max(n_1, n_2),$ and define $b, d$ similarly. Our results are as follows:
\begin{myitemize}
  \item A simple algorithm running in time $\mathcal{O}\left(2^{b_1 d_1 + b_2 d_2} (b_1+b_2)^2(d_1+d_2)\cdot n_1n_2\right)$~(Theorem~\ref{thm:fpt1}). This shows that the problem is in \FPT~when parameterized by $b_1,d_1, b_2, d_2.$ The algorithm is based on a dynamic programming approach and generalizes the classical SA algorithm.
  \item An algorithm running in time $2^{\mathcal{O}(b_2d_2+b_1)}(n_1n_2)^3(n_1+n_2)$ (Theorem~\ref{thm:fpt2}). That is, the problem remains in \FPT~even when one of the functions is of unbounded nesting depth. This algorithm relies on reducing the problem to reachability on a weighted pushdown system~\cite{wpds}.
  \item A compelling hardness result, showing that the problem is \NP-hard even when restricted to $d_1=1,b_2 = d_2 = 0$ (Theorem~\ref{thm:dbdhard}). This implies that the parameterization by $d_1, b_2, d_2$ is not in \FPT, unless \PTIME=\NP.
\end{myitemize}
To the best of our knowledge, this is the first systematic study of function merging with branch reordering from an algorithmic or complexity-theoretic perspective.

\paragraph{Related Work on Function Merging} Several recent works study function merging~\cite{funcsim,seqalign,ssafuncmerg,hyfm,f3m,multimerge,newfm}. They generally consider the broader problem of selecting promising function pairs as well as merging them. Existing compilers, such as LLVM, were initially limited to merging identical functions; the first work to go beyond this limitation was~\cite{funcsim}. That approach merges two functions when their CFGs satisfy a strong notion of isomorphism and the total difference between the basic-block code at corresponding nodes is below a threshold. This problem is simpler than general graph isomorphism and can be solved in polynomial time. The sequence-alignment approach~\cite{seqalign} examines one linearization of each function and computes an alignment to guide merging. A major limitation of~\cite{seqalign} is its inability to handle phi nodes in SSA-form programs. This technical challenge, which is orthogonal to the theory of merging, was addressed in~\cite{ssafuncmerg}, yielding better size reductions in practice. The optimizations proposed in~\cite{hyfm} provide faster, more memory-efficient compilation without significantly compromising size reduction. The hash-based technique of~\cite{f3m} more effectively identifies promising function pairs before merging. These works focus on merging two functions at a time. Merging three or more functions has been explored in~\cite{multimerge}, which builds on~\cite{f3m}. Finally,~\cite{newfm} proposes a scalable approach that combines function merging with function outlining and performs well in distributed build environments.

\section{Formulation and Preliminaries}
\label{sec:formulation}

In this section, we formally define the problem of function merging with branch reordering (Section~\ref{sec:formulation-1}). Then, we provide some background from parameterized complexity (Section~\ref{sec:formulation-2}) and pushdown systems (Section~\ref{sec:formulation-3}) that will be used in subsequent sections.

\subsection{Function Merging with Branch Reordering}\label{sec:formulation-1}

\paragraph{Abstract Syntax} Let $\Sigma$ be an alphabet containing all instructions of interest, e.g.,~arithmetic operations, memory accesses, etc. We consider programs written in an abstract syntax over the extended alphabet $\hat{\Sigma} := \Sigma\cup \left\{\br, [,],\seq\right\}$ defined by the following grammar:
\begin{equation*}
  \begin{split}
    P \rightarrow \sigma \in \Sigma \;\;\Big|\;\; [P \br \dots\br P] \;\;\Big|\;\;  P \seq P.
  \end{split}
\end{equation*}
That is, a program $P$ can either be a single instruction from $\Sigma,$ a \emph{branching construct} $[P_1\br\dots\br P_k]$ with \emph{branches} $P_1,\dots, P_k,$ each of which is a program, or a \emph{sequential composition} of two programs $P_1\seq P_2.$ We note that the number of branches can be arbitrary, but must be finite. Let $\progs(\Sigma)$ denote the set of all programs derived from this grammar. To illustrate, consider the function $\func_1$ from Figure~\ref{fig:F1F2seqalign}. We denote the instruction on line $i$ by $\texttt{i}.$ Then, its representation in our abstract syntax is:
\begin{equation}\label{eqn:prog}
  P_{\texttt{\func}_1} := \texttt{2}\seq\texttt{3}\seq\texttt{4}\seq\texttt{5}\seq[\texttt{7}\seq [\texttt{9}\seq\texttt{10}] \br \texttt{12}\seq\texttt{13}]\seq\texttt{14}\seq\texttt{15}.
\end{equation}

\paragraph{Remark} Though minimal, this syntax is expressive enough to capture the features relevant to our task of reordering branches for optimal merging. Constructs omitted from the syntax are either unaffected by reordering (e.g.,~the function's name and parameters) or reordering has a negligible effect on them (e.g.,~conditions of branching), so they can be left as an implementation detail.

\paragraph{Size, Branching Factor, and Nesting Depth} The \emph{size} of a program $P\in\progs(\Sigma),$ denoted by $|P|,$ is the number of its characters. Its \emph{branching factor} \newline $\brFa(P)$ is the maximum $k$ such that $P$ contains a subexpression of the form $[P_1 \br \dots \br P_k].$ Finally, the \emph{nesting depth}, or simply the \emph{depth} of $P,$ is denoted by $\neDe(P)$ and defined as the maximum number of nested branching constructs in $P,$ e.g.,~$\neDe(\sigma)=0,\neDe([\sigma\br[\sigma]])=2$ where $\sigma\in\Sigma.$ For $P_{\texttt{\func}_1}$ from Equation~(\ref{eqn:prog}), we have $\brFa(P_{\texttt{\func}_1})=\neDe(P_{\texttt{\func}_1})=2,$ which aligns with its original representation in Figure~\ref{fig:F1F2seqalign}~(left).

\paragraph{Reorderings} Given a program $P\in\progs(\Sigma),$ a \emph{reordering} of it is a function $\reOrd$ defined over the subexpressions of $P$ that form a branching construct $Q = [Q_1\br \dots \br Q_k].$ $\reOrd(Q)$ gives an order over the branches of $Q,$ i.e.,~$\reOrd(Q)$ is a permutation $(i_1,\dots, i_k)$ of the set $\{1,\dots, k\}.$ A reordering $\reOrd$ induces a \emph{reordered program} $P^{\reOrd}\in\progs(\Sigma)$ by replacing $[Q_1\br \dots \br Q_k]$ with $[Q_{i_1}\br \dots \br Q_{i_k}]$ for all branching subexpressions $Q.$ The \emph{identity reordering} $\pi_{\text{I}}$ is a reordering that always returns the identity permutation. For example, $P_{\texttt{\func}_1}$ has only two possible reorderings: the identity reordering $\pi_{\text{I}}$ which induces $P_{\texttt{\func}_1}^{\pi_{\text{I}}}=P_{\texttt{\func}_1},$ and the reordering $\pi_2$ that swaps the two subexpressions $\texttt{7}\seq [\texttt{9}\seq\texttt{10}]$ and $\texttt{12}\seq\texttt{13},$ inducing the reordered program $P_{\texttt{\func}_1}^{\pi_2} := \texttt{2}\seq\texttt{3}\seq\texttt{4}\seq\texttt{5}\seq[\texttt{12}\seq\texttt{13} \br \texttt{7}\seq [\texttt{9}\seq\texttt{10}]]\seq\texttt{14}\seq\texttt{15}.$

\paragraph{Linearizations}

Given a reordering $\reOrd$ of $P,$ the \emph{linearization of $P$ under $\reOrd$} is a string $\linearize(P, \reOrd)\in\Sigma^*$\footnote{Recall that $\Sigma^*$ denotes the set of all finite-length strings over alphabet $\Sigma.$} obtained by removing non-$\Sigma$ characters from the reordered program $P^\reOrd.$ It is clear that $|\linearize(P,\reOrd)|\leq |P^\reOrd|=|P|.$ For instance, the linearization of $P_{\texttt{\func}_1}$ under $\pi_2$ is:
\begin{equation}\label{eqn:linearization2}
  \begin{split}
     \linearize(P_{\texttt{\func}_1},\pi_2) = \texttt{2}\;\;\texttt{3}\;\;\texttt{4}\;\;\texttt{5}\;\;\texttt{12}\;\;\texttt{13}\;\;\texttt{7}\;\;\texttt{9}\;\;\texttt{10}\;\;\texttt{14}\;\;\texttt{15}.
  \end{split}
\end{equation}
As argued in Section~\ref{sec:fm-introduction}, a linearization preserves the meaning of $P$ but is stricter in the sense that it fixes the order of its branches according to $\reOrd$ without the possibility of further reordering.

\paragraph{Sequence Alignment and Longest Common Subsequence} Consider two strings $S_1, S_2\in\Sigma^*$ of respective lengths $n_1, n_2,$ and a \emph{scoring function} $\delta : (\Sigma\cup \{-\}) \times (\Sigma \cup \{-\})\rightarrow \mathbb{R}$ that can be evaluated in $\mathcal{O}(1)$ time.\footnote{It is more standard that the scoring function is given as a $(|\Sigma|+1) \times (|\Sigma|+1)$ matrix~\cite{bioinfintro}, but since the number of possible instructions can be infinite, we define the scoring as a function and assume oracle access to it.} `$-$' is a special gap character not in $\Sigma.$  An \emph{alignment} of $S_1, S_2$ is a $2\times m$ matrix $M$ where:
\begin{myitemize}
  \item Every row contains an element from $\Sigma\cup \{-\};$
  \item For $i\in\{1, 2\},$ removing all `$-$' characters from the $i$'th row yields $S_i;$ and
  \item No column contains two `$-$' characters.
\end{myitemize}
Note that we necessarily have $\max(n_1, n_2)\leq m\leq n_1 + n_2.$ The \emph{score} of an alignment $M$ under $\delta$ is defined as $\score_\delta(M)=\sum_{j=1}^m \delta(M[1, j], M[2, j]),$ where $M[i, j]$ is the element in the $i$'th row and $j$'th column of $M.$ In the sequence alignment problem, the goal is to compute: $$\SA(S_1, S_2, \delta) := \max_{M}\; \score_\delta(M),$$ where $M$ ranges over all alignments of $S_1, S_2.$ A well-known special case of sequence alignment is the \emph{longest common subsequence} (LCS) problem,\footnote{Recall that for a sequence $a_1, \dots, a_n,$ a \emph{subsequence} of it is any sequence of the form $a_{i_1},\dots a_{i_k}$ where $k\geq 0$ and $i_j<i_{j+1}$ for all $j$ s.t. $1\leq j<k.$} where $\delta$ is defined as $\delta_{\LCS}(a, a) = 1$ for all $a\in\Sigma,$ and $\delta_{\LCS}(a, b) = \delta_{\LCS}(a, -) = \delta_{\LCS}(-, a) = 0$ for all $a, b\in\Sigma$ with $a\neq b.$ In this case, the optimal score, denoted by $\LCS(S_1,S_2) := \SA(S_1, S_2,\delta_{\LCS}),$ is simply the length of the longest common subsequence between $S_1$ and $S_2.$ Both $\SA$ and $\LCS$ can be computed using dynamic programming in time $\mathcal{O}(n_1 n_2)$~\cite{bioinfintro,cormen2022introduction}.

For instance, let $S_1 := \linearize(P_{\texttt{\func}_1},\pi_2)$ (from Equation~(\ref{eqn:linearization2})), and let $S_2:=\linearize(P_{\texttt{\func}_2},\pi_{\text{I}}),$ i.e.,~the result of abstracting $\func_2$ (Figure~\ref{fig:F1F2seqalign} (right)) then linearizing it without reordering. We get the strings:
\begin{equation*}
  \begin{split}
  S_1 = \texttt{2}\;\;\texttt{3}\;\;\texttt{4}\;\;\texttt{5}\;\;\texttt{12}\;\;\texttt{13}\;\;\texttt{7}\;\;\texttt{9}\;\;\texttt{10}\;\;\texttt{14}\;\;\texttt{15},\quad\quad
  S_2 = \texttt{17} \;\; \texttt{18} \;\; \texttt{19}\;\; \texttt{21}\;\; \texttt{22}\;\; \texttt{24}\;\; \texttt{26}\;\; \texttt{27}\;\; \texttt{28}\;\; \texttt{29}.
  \end{split}
\end{equation*}
By replacing line numbers with symbols that identify equivalent instructions, we get:
\begin{equation*}
  \begin{split}
  S_1 = a\;\;b\;\;c\;\;d\;\;h\;\;i\;\;e\;\;f\;\;g\;\;j\;\;k,\quad\quad
  S_2 = a\;\;c\;\;l\;\;h\;\;i\;\;e\;\;f\;\;g\;\;j\;\;k.
  \end{split}
\end{equation*}
The following is an optimal alignment with a score of $9$ under the LCS scoring function $\delta_{\LCS}$:
\begin{equation*}
  \begin{array}{cccccccccccc}
    a & b & c & d & - & h & i & e & f & g & j & k, \\
    a & - & c & - & l & h & i & e & f & g & j & k.
  \end{array}
\end{equation*}
This alignment corresponds to the merged function $\func'_\star$ in Figure~\ref{fig:F1'F2seqalignmerged}. The value $\SA(S_1, S_2,\delta_{\LCS})=\LCS(S_1, S_2)=9$ is precisely the number of matched instructions between $\func'_1$ (i.e.,~$\func_1$ after reordering) and $\func_2,$ excluding the instructions that were abstracted away.

\paragraph{Problem Statement} We are now ready to formally define the problem of function merging with branch reordering. Given two functions with abstract programs $P_1, P_2\in\progs(\Sigma),$ and a scoring function $\delta,$ the goal is to compute:
$$
  \FMBR(P_1, P_2,\delta) := \max_{\reOrd_1, \reOrd_2}\; \SA(\linearize({P_1},{\reOrd_1}),\linearize({P_2},{\reOrd_2}),\delta),
$$
where $\reOrd_1$ and $\reOrd_2$ range over all possible reorderings of $P_1$ and $P_2$, respectively. For consistency with the complexity-theoretic notions introduced in Section~\ref{sec:formulation-2} and used in later sections, we also consider the decision variant of \FMBR. Its input includes an additional integer threshold $\tau$, and the goal is to decide whether the optimal value $\FMBR(P_1,P_2,\delta)$ is at least $\tau$. Throughout the remainder of this chapter, we let $n_i:=|P_i|$, $b_i:=\brFa(P_i)$, and $d_i:=\neDe(P_i)$ for $i\in\{1,2\}$.

\subsection{Background from Parameterized Complexity}\label{sec:formulation-2}

\paragraph{Parameterized Problems} Our definitions follow the standard reference~\cite{cygan2015parameterized}. We fix $\Phi$ as our finite alphabet. In classical complexity theory, a problem is defined as a \emph{language} $L\subseteq \Phi^*.$ Then, an algorithm for this problem decides, on a given input $x\in\Phi^*,$ whether $x\in L.$ In parameterized complexity theory, inputs are augmented with one or more \emph{parameters} that capture certain aspects of the input. More formally, a \emph{parameterized problem with $k$ parameters} is a language $L\subseteq \Phi^* \times \mathbb{N}^k.$ An input instance of $L$ is a tuple $\langle x, \param_1,\dots,\param_k\rangle$ where $x\in\Phi^*$ is the main part of the input and $\langle\param_1,\dots, \param_k\rangle\in\mathbb{N}^k$ are the \emph{parameters} associated with $x.$

The standard notion of efficiency in classical complexity is taken to be the class \PTIME, which encompasses all problems with an algorithm running in polynomial time, i.e.,~$\mathcal{O}\left(|x|^c\right)$ for some constant $c.$ In the parameterized world, two other complexity classes fulfill this role: \XP~and \FPT.

\paragraph{\XP and \FPT} Let $L$ be a parameterized problem with $k$ parameters. We say that $L\in\XP$ if there is an algorithm that, given an input $\langle x,\param_1,\dots, \param_k\rangle,$ decides whether $\langle x,\param_1,\dots, \param_k \rangle\in L$ in time $\mathcal{O}\left(|x|^{f(\param_1,\dots, \param_k)}\right)$ for some computable function $f:\mathbb{N}^k\rightarrow \mathbb{N}.$ We also call such an algorithm an \XP~algorithm. This algorithm is polynomial-time for every fixed value of the parameters, but the degree of the polynomial may depend on the parameters' value. \FPT, short for \emph{fixed-parameter tractable,} is a stricter class than \XP~which requires polynomial input-size dependence regardless of the parameter. We say that $L\in\FPT$ if there is an algorithm that decides whether $\langle x, \param_1,\dots, \param_k\rangle\in L$ in time $\mathcal{O}\left(f(\param_1,\dots, \param_k)\cdot |x|^{c}\right)$ for some constant $c$ and a computable function $f:\mathbb{N}^k\rightarrow \mathbb{N}.$ Such an algorithm is also called an \FPT~algorithm. It is immediate that $\FPT\subseteq\XP.$

\paragraph{Parameters of Interest} In our problem $\FMBR,$ the corresponding (unparameterized) language is simply the set $L_{\FMBR} := \{(P_1, P_2,\delta,\tau)\;|\; \FMBR(P_1, P_2,\delta) \geq \tau\}.$ Here, we assume standard binary encoding of the input where programs are represented as a sequence of characters and the scoring function is given as a constant-sized Turing machine. Given an input $x = (P_1, P_2,\delta,\tau),$ we are interested in parameterized variants of $L_{\FMBR}$ obtained by associating with $x$ a non-empty subset of the four parameters $b_1,b_2, d_1,d_2.$ For each parameterization, we can ask whether it is in \FPT~or \XP. For instance, if we choose $b_1,d_2,$ we get the parameterized problem:
\[
\begin{aligned}
L_{\FMBR}^{b_1,d_2} := \big\{\big\langle (P_1,P_2,\delta,\tau),b_1,d_2\big\rangle \;\big|\;&
\FMBR(P_1,P_2,\delta) \geq \tau,\\[-0.2em]
& b_1=\brFa(P_1),\ d_2=\neDe(P_2)\big\}.
\end{aligned}
\]
which we simply refer to as $\FMBR$ \emph{parameterized by} $b_1$ and $d_2.$ Finally, note that if a parameterized problem with $k$ parameters $\param_1,\dots,\param_k$ is in \FPT~(\XP), then the same problem parameterized by any superset of these parameters is also in \FPT~(\XP).
\subsection{Background from Pushdown Systems}\label{sec:formulation-3}

In this subsection, we provide some relevant background on weighted pushdown systems and reachability over them. Our presentation mostly follows the seminal work of~\cite{wpds}.

\paragraph{Idempotent Semirings} An \emph{idempotent semiring} $\semiring$ is a tuple $\semiring = (\semiringSet, \add, \mult, \zero, \one)$ where $\semiringSet$ is a set, $\zero$ and $\one$ are elements of $\semiringSet,$ and $\add,\mult : \semiringSet^2\rightarrow \semiringSet$ are binary operations over $\semiringSet$ satisfying:
\begin{myenumerate}
  \item $\add$ is commutative, associative, and idempotent, i.e.,~$a\add a = a$ for all $a\in \semiringSet;$
  \item $\mult$ is associative and distributes over $\add;$
  \item $\zero$ is the neutral element for $\add$ and an annihilator for $\mult,$ i.e.,~$a\mult \zero = \zero \mult a = \zero$ for all $a\in \semiringSet;$
  \item $\one$ is the neutral element for $\mult.$
\end{myenumerate}

\paragraph{Weighted Pushdown Systems} A \emph{weighted pushdown system (WPDS) $\pds$ over semiring $\semiring$} is a tuple $\pds = (\pdsstates, \pdsstk, \pdstrans,\wt)$ where:
\begin{myenumerate}
  \item $\pdsstates$ is a finite set of \emph{control locations};
  \item $\pdsstk$ is a finite set called the \emph{stack alphabet};
  \item $\pdstrans\subseteq (\pdsstates\times \pdsstk) \times (\pdsstates\times \pdsstk^*)$ is a finite set of \emph{transitions}, each of which is denoted by $(s, \gamma)\pdsmove(s',w)$ where $s,s'\in\pdsstates,\gamma\in\pdsstk,w\in\pdsstk^*$; and
  \item $\wt : \pdstrans\rightarrow \semiringSet$ is a \emph{weight function} that assigns a weight from $\semiringSet$ to each transition.
\end{myenumerate}
A \emph{configuration} is a pair $\langle s, w\rangle$ where $s\in\pdsstates,w\in\pdsstk^*.$ We call $w$ the \emph{stack} of the configuration, whose first element refers to the top of the stack. The WPDS $\pds$ induces a \emph{configuration graph} $G_\pds$ where:
\begin{myitemize}
  \item The set of nodes is the (infinite) set of all configurations of $\pds;$ and
  \item For every transition $t:(s, \gamma)\pdsmove(s', w)\in\pdstrans$ in $\pds$ and every $w'\in\pdsstk^*,$ we add to $G_\pds$ the edge $e:\left(\langle s, \gamma w'\rangle,\langle s', w w'\rangle\right)$ and we further assign to $e$ a weight $\wt(e):=\wt(t).$ 
\end{myitemize} 

\paragraph{Reachability on WPDSs} Given a WPDS $\pds$ over $\semiring,$ we can now ask reachability questions over its configuration graph $G_\pds.$ Given a (possibly infinite) path of configurations $\rho=c_0,c_1,c_2\dots$ in $G_\pds,$ we define its weight as $\wt(\rho)=\wt(c_0, c_1)\mult\wt(c_1,c_2)\mult\dots,$ where $\wt(\rho)=\one$ if $\rho$ is empty. Given a source configuration $c$ and a target configuration $c',$ we define $\pathss(c, c')$ as the set of all paths in $G_\pds$ starting from $c$ and ending at $c'.$ Given $c, c',$ we are interested in computing: 
$$
  \reach(c,c') := \bigoplus_{\rho\in\pathss(c, c')} \wt(\rho),
$$ 
where $\oplus(\emptyset)=\zero.$ The work~\cite{wpds} gives an algorithm for computing $\reach(c,c'),$ which we will use in Section~\ref{sec:algorithms-2} to solve $\FMBR.$ 

\section{Algorithms}
\label{sec:algorithms}

In this section, we present two \FPT~algorithms for \FMBR. The first one, presented in Section~\ref{sec:algorithms-1}, is for the parameterization by all four parameters $b_1, d_1, b_2, d_2.$ It is based on dynamic programming, and when instantiated with straight-line programs, it coincides with the classical algorithm for \SA/\LCS. Next, in Section~\ref{sec:algorithms-2}, we give an algorithm that allows one of the programs to have unbounded depth, showing that the parameterization by $b_1, b_2, d_i,$ for $i\in\{1, 2\},$ is in \FPT. The main insight behind it is that we can reduce \FMBR~to reachability on a compact WPDS. Combining this with the algorithm of~\cite{wpds}, we obtain an \FPT~algorithm.

\paragraph{Remark} Throughout this section, we use three pseudocodes (Algorithms~\ref{alg:enum-eulerian}-\ref{alg:signature-ops}). We present them modularly to simplify development and avoid repetition, which may make an algorithm seem more complicated than necessary when viewed in isolation.

\subsection{Dynamic Programming Algorithm}\label{sec:algorithms-1}

\paragraph{Source of Hardness} We give an algorithm for \FMBR~parameterized by $b_1, d_1, b_2, d_2.$ First, we give an intuition for the source of hardness in this parameterization. Observe that if our input programs only have sequential composition, then the problem reduces to \SA, which is solvable in $\mathcal{O}(n^2)$ time~\cite{bioinfintro,cormen2022introduction}. On the other hand, if we only have branching, then we readily have an \FPT algorithm: Each of the programs $P_i$ is a branching construct with at most $b_i$ branches, each of which is also a branching-only program, and this recursion continues until depth at most $d_i.$ Thus, we have $\mathcal{O}(b_i^{d_i})$ branching constructs in $P_i,$ and we can enumerate all $b_i!^{\mathcal{O}(b_i^{d_i})}$ reorderings of each program, and then apply \SA~on each pair of resulting linearizations. This gives us a running time of $b!^{\mathcal{O}(b^d)} n^2,$ which is \FPT~with respect to $b_1, d_1, b_2, d_2.$ The hardness comes from the simultaneous presence of both sequencing and branching: If we have $n$ sequential compositions of a program with branching factor $b$ and depth $d,$ then we have $b!^{\mathcal{O}(b^d\cdot n)}$ linearizations, which is not in \FPT. We tackle this combinatorial explosion of linearizations through dynamic programming, as described next.

\paragraph{Overview}  For ease of understanding, we present our solution in four steps as follows:
\begin{myenumerate}
  \item We first define a convenient graph representation for a program $P$ in $\progs(\Sigma),$ which we call the \emph{branching graph} $\BG(P).$ For a reordering $\pi$ of $P,$ its linearization $\linearize(P,\pi)$ corresponds to an \emph{Eulerian path} in $\BG(P),$ i.e.,~a path visiting each edge exactly once.
  \item We give a recursive exponential-time algorithm to enumerate all Eulerian paths in $\BG(P),$ thereby capturing all possible linearizations of $P$ induced by reordering its branches.
  \item We show how two simultaneous runs of the above algorithm on branching graphs $\BG(P_1)$ and $\BG(P_2)$ can be combined with the ideas from the classical \SA/\LCS~algorithm to give us an exponential-time algorithm for \FMBR.
  \item Finally, and this is the crux of the algorithm, we carefully analyze the state space and compactly represent it using only $f(b_1, d_1, b_2, d_2)\cdot n_1n_2$ states, yielding an \FPT~algorithm.
\end{myenumerate}

\paragraph{Branching Graphs} As noted above, we define a convenient graph representation for programs, which will make it easier to illustrate our algorithmic ideas. An actual implementation can skip this representation and work directly at the program level, avoiding any overhead associated with generating the graph.  Given a program $P\in \progs(\Sigma),$ its \emph{branching graph} $\BG(P)$ is a directed graph which (i)~has three types of edges: sequential edges, branch-entry edges, and branch-exit edges, (ii)~has two designated nodes which we call the \emph{left} and \emph{right} nodes, and (iii)~each node in $\BG(P)$ has three attributes: a label holding the instruction associated with it, if any, a value denoting its nesting depth, and a \emph{branch ID} which is an identifier for the branch containing the node. Formally, $\BG(P)$ is a tuple $\BG(P) = (V, \Eseq,\Ebren,\Ebrex, l, r,\lab,\neDe,\brID)$ where:
\begin{myenumerate}
  \item $V$ is the set of nodes, which roughly correspond to nodes of the parse tree of $P.$
  \item $\Eseq,\Ebren,\Ebrex \subseteq V\times V$ are the set of sequential, branch-entry, and branch-exit edges, respectively. $\Eseq$ encodes moving from one node to the next using sequential composition, $\Ebren$ encodes moving from a branching construct to the left node of one of its branches, and $\Ebrex$ encodes moving from the right node of a branch back to the enclosing branching construct.
  \item $l, r\in V$ are respectively the left and right nodes, denoting the start and end of $P.$
  \item $\lab : V\rightarrow \Sigma\cup\{\brtext\}$ is the labeling function, which either tells us the instruction associated with a node, or indicates that it corresponds to a branching construct.
  \item $\neDe:V \rightarrow \mathbb{N}$ is the nesting depth for nodes.
  \item $\brID: V\rightarrow V$ gives the ID of the branch that a node belongs to, where a branch is identified by its unique leftmost node.
\end{myenumerate}

We construct the branching graph $\BG(P)$ inductively as follows:

\noindent (1)~\textbf{If $P = \sigma\in\Sigma$:} Let $u$ be a fresh node. We set $V=\{u\},\Eseq=\Ebren=\Ebrex=\emptyset,l = r = u,$ and $\lab(u) = \sigma,\neDe(u) = 0,\brID(u) = u.$

\noindent (2)~\textbf{If $P = [P_1 \br \dots \br P_k]$:} Let $\BG(P_i) = (V_i, \Eseq_i, \Ebren_i, \Ebrex_i, l_i, r_i,\lab_i,\neDe_i,\brID_i)$ for $1\leq i\leq k.$ Let $u$ be a fresh node and define:
\begin{myitemize}
  \item $V=\bigcup_{i=1}^k V_i\cup\{u\},$
  \item $\Eseq=\bigcup_{i=1}^k \Eseq_i, \Ebren=\bigcup_{i=1}^k \Ebren_i \cup \{(u, l_i)~|~ 1\leq i\leq k\}, \Ebrex=\bigcup_{i=1}^k \Ebrex_i \cup \{(r_i, u)~|~ 1\leq i\leq k\},$
  \item $l = r = u,$
  \item $\lab(u) = \brtext$ and $\lab(v) = \lab_i(v)$ for $i\in\{1,\dots, k\}$ and $v\in V_i,$
  \item $\neDe(u) = 0$ and $\neDe(v) = \neDe_i(v) + 1$ for $i\in\{1,\dots, k\}$ and $v\in V_i,$
  \item $\brID(u) = u$ and $\brID(v) = \brID_i(v)$ for $i\in\{1,\dots, k\}$ and $v\in V_i.$
\end{myitemize}

\begin{figure}[h]
  \centering
  \includegraphics[scale=.975]{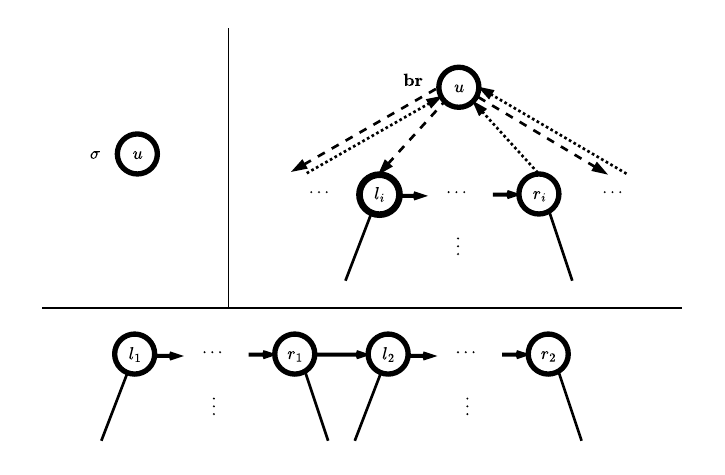}
  \caption{Illustration of the inductive construction of branching graphs. Cases~(1),~(2), and (3) are represented on the top left, top right, and bottom, respectively.}
  \label{fig:branching-graph}
\end{figure}

\begin{figure}[h]
  \centering
  \includegraphics[scale=.975]{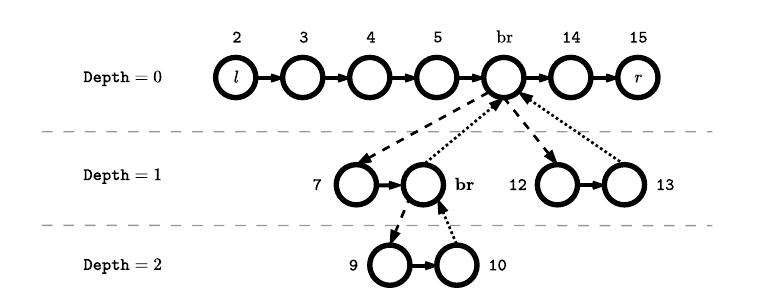}
  \caption{The branching graph corresponding to the program $P_{\texttt{\func}_1}$ in Equation~(\ref{eqn:prog}).}
  \label{fig:branching-graph-ex}
\end{figure}

\noindent (3)~\textbf{If $P = P_1\seq P_2$:} Let $\BG(P_i) = (V_i, \Eseq_i, \Ebren_i, \Ebrex_i,l_i, r_i,\lab_i, \neDe_i,\brID_i)$ for $i\in\{1, 2\}.$ Define:
\begin{myitemize}
  \item $V = V_1\cup V_2,\Eseq = \Eseq_1\cup \Eseq_2\cup \{(r_1, l_2)\}, \Ebren = \Ebren_1\cup\Ebren_2, \Ebrex = \Ebrex_1\cup\Ebrex_2,l = l_1, r = r_2,$ and
  \item $\lab = \lab_1\cup\lab_2,\neDe = \neDe_1\cup\neDe_2,\brID(v) = \begin{cases}
      \brID_1(v) & \quad \text{if }v\in V_1,                       \\
      l_1        & \quad \text{if } v\in V_2\land \\
                 & \quad \land \brID_2(v) = l_2 \\
      \brID_2(v) & \quad \text{otherwise.}
    \end{cases}$
\end{myitemize}
Figure~\ref{fig:branching-graph} illustrates the main aspects of the construction. Sequential edges are shown in solid, branch-entry edges in dashed, and branch-exit edges in dotted lines. When relevant, the label of the node is shown next to it. Note that $\BG(P)$ has at most $2|P|$ nodes and edges, and that $\neDe(P) = \max_{u\in V}\neDe(u),\brFa(P) = \max_{u\in V}\big|\{v\;|\; (u, v)\in\Ebren\}\big|.$ As a concrete example, consider again the program $P_{\texttt{\func}_1}$ from Equation~(\ref{eqn:prog}). Its branching graph $\BG(P_{\texttt{\func}_1})$ is given in Figure~\ref{fig:branching-graph-ex}.

\paragraph{Linearizations as Eulerian Paths} The intuition behind branching graphs is that, for a linearization $\linearize(P,\pi)$ of $P$ under a reordering $\pi,$ it has a corresponding \emph{Eulerian path} in $\BG(P),$ meaning that it visits every edge of $\BG(P)$ exactly once. Moreover, an Eulerian path in $\BG(P)$ can be uniquely mapped back to a linearization, creating a one-to-one correspondence between linearizations of $P$ and Eulerian paths in $\BG(P).$ 

Given $\linearize(P,\pi),$ we construct the corresponding Eulerian path in $\BG(P)$ as follows. The path starts from the left node $l$ and is extended incrementally. If we are at a node $u$ with label $\sigma\in\Sigma,$ we follow the unique edge outgoing from $u,$ which must be either a sequential or a branch-exit edge. Otherwise, we are at a node $u$ with label $\brtext$ and we have multiple ways of extending the path. Here, we observe that since $\pi$ is a function over branching constructs in $P,$ we can equivalently view it as a function over the $\brtext$-labelled nodes of $\BG(P).$ Given that, we extend the path by visiting the branches of $u$ in the order given by $\pi(u),$ where we initiate the traversal of a branch $P_i$ of $u$ by taking the branch-entry edge $(u, l_i)$ to the left node $l_i$ of $P_i.$ After visiting all branches, we follow the unique edge in $\Eseq\cup\Ebrex$ emitting from $u.$ It is easy to see that this traversal will visit every edge in $\BG(P)$ exactly once and will eventually end at the right node $r,$ which makes it indeed an Eulerian path. It is also easy to see that given an Eulerian path, we can uniquely identify a corresponding linearization of $P$ by simply reading the labels of the $\Sigma$-labelled nodes in the order they are visited along the path. Note that any Eulerian path necessarily starts at $l$ and ends at $r.$

\paragraph{Enumerating Eulerian Paths} Using the insight above, to capture all possible linearizations, it suffices to consider all possible Eulerian paths from $l$ to $r$ in $\BG(P)$ by simply exhausting all possible orders of branches at the $\brtext$-labelled nodes. This is shown in Algorithm~\ref{alg:enum-eulerian}.

\begin{algorithm2e}[h]
  \caption{Enumerating all linearizations}\label{alg:enum-eulerian}
  
  \SetKwProg{Fn}{Function}{ is}{end}
  \SetKwFunction{FExplore}{Explore}
  
  \KwIn{A program $P \in \progs(\Sigma).$}
  
  Let $\BG(P) = (V, \Eseq, \Ebren, \Ebrex, l, r, \lab, \neDe, \brID)$\;
  \KwRet \FExplore{$l, \emptyset, \epsilon$}\;
  
  \BlankLine
  \tcp{$u$: currently traversed node; $S$: accumulated linearization; $X$: set of visited nodes.}
  \Fn{\FExplore{$u, X, S$}}{
    \If{$u = \bot$}{
      \KwRet $\{S\}$ \Comment{$\bot$ indicates full traversal.}
    }
    
    \If{$\lab(u) \in \Sigma$}{
      $S \gets S \seq \lab(u)$\;
    }
    
    \BlankLine
    \tcp{Expanding the traversal.}
    $Z \gets \{v \mid (u, v) \in \Ebren \land v \notin X\}$ \Comment{$Z$: unvisited branches.}
    
    \tcp{$\mathit{next}$ holds potential next nodes; never empty if $u \neq \bot.$}
    \eIf{$Z \neq \emptyset$}{
      $\mathit{next} \gets Z$ \Comment{Can only hold if $\lab(u) = \brtext.$}
    }{
      \eIf{$u \neq r$}{
        $\mathit{next} \gets \{v\}$ where $v$ is the unique node s.t. $(u, v) \in \Eseq \cup \Ebrex$\;
      }{
        $\mathit{next} \gets \{\bot\}$ \Comment{It must be that $u = r.$}
      }
    }
    
    \BlankLine
    \tcp{Updating $X$ and continuing traversal.}
    $Y \gets X \cup \{u\}$\;
    \KwRet $\bigcup_{v \in \mathit{next}} \text{\FExplore{$v, Y, S$}}$\;
  }
\end{algorithm2e}

\begin{lemma}\label{lem:enum-eulerian}
  Given a program $P\in\progs(\Sigma),$ Algorithm~\ref{alg:enum-eulerian} explores all Eulerian paths from $l$ to $r$ in $\BG(P),$ and returns the set $\big\{\linearize(P,\pi)\;|\;\pi\text{ is a reordering of }P\big\}.$
\end{lemma}

\paragraph{Simultaneous Exploration for Two Programs} We can now run Algorithm~\ref{alg:enum-eulerian} on branching graphs $\BG(P_1)$ and $\BG(P_2)$ to obtain two sets of strings $\textbf{S}_1, \textbf{S}_2.$ This readily gives us an algorithm for \FMBR by simply returning $\max_{S_1\in\textbf{S}_1, S_2\in\textbf{S}_2} \SA(S_1, S_2,\delta).$ Alternatively, we can interleave those steps by simultaneously exploring both branching graphs while computing the SA on-the-fly. This is a key step to enable us to later compact the state space. See Algorithm~\ref{alg:fmbr}. {\scshape Upd-$\ast$} denotes the implementation of all the update operations referenced in {\scshape FuncMerg}. These functions, along with {\scshape Contains}, will be re-defined later to allow us to achieve a better running time.

\begin{restatable}{lemma}{lemcorrectness}\label{lem:correctness}
  Given two programs $P_1, P_2\in\progs(\Sigma)$ and a scoring function $\delta,$ Algorithm~\ref{alg:fmbr} returns $\FMBR(P_1, P_2,\delta).$
\end{restatable}
\begin{proof}
  We first give a quick refresher on the classical \SA algorithm. Given two strings $S_1, S_2,$ we define dynamic programming states for $i\in\{1,\dots, |S_1|\}, j\in\{1,\dots, |S_2|\}$ as: $$dp[i, j] = \SA(S_1[i,\dots, |S_1|],S_2[j,\dots, |S_2|],\delta).$$ That is, $dp[i, j]$ is the score of the optimal alignment between the suffixes $S_1[i,\dots, |S_1|]$ and $S_2[j,\dots, |S_2|].$ Each state is computed by exhausting all possibilities of the first column in the alignment between those suffixes, and then we handle the rest of the problem recursively. Namely, we have the following transitions for $i\in\{1,\dots, |S_1|\}, j\in\{1,\dots, |S_2|\}$:
\begin{align}\label{eqn:dp}
  dp[i, j] = \max \begin{cases}
                    \delta(S_1[i], S_2[j]) + dp[i+1, j+1], \\
                    \delta(S_1[i], -) + dp[i+1, j],        \\
                    \delta(-, S_2[j]) + dp[i, j+1].
                  \end{cases}
\end{align}
If $i=|S_1|+1\land j=|S_2|+1,$ then $dp[i, j] = 0.$ Otherwise, if $i=|S_1|+1,$ then $dp[i, j] = \delta(-, S_2[j]) + dp[i, j+1],$ and if $j=|S_2|+1,$ then $dp[i, j] = \delta(S_1[i], -) + dp[i+1, j].$

Back to \FMBR, let $\mathbf{S}_i$ be the set of all possible linearizations of $P_i,$ for $i\in\{1, 2\}.$ By definition, we have $\FMBR(P_1, P_2,\delta) = \max_{S_1\in\mathbf{S}_1, S_2\in\mathbf{S}_2} \SA(S_1, S_2,\delta).$ If we show that Algorithm~\ref{alg:fmbr} explores all pairs of linearizations $S_1, S_2,$ and that it moreover computes $\SA(S_1, S_2,\delta),$ ultimately taking the maximum over all pairs, then we are done. 

Consider a sequence of states $$(u_1^0, X_1^0, u_2^0, X_2^0), (u_1^1, X_1^1, u_2^1, X_2^1),\dots, (u_1^m, X_1^m, u_2^m, X_2^m)$$ visited along some series of recursive calls in Algorithm~\ref{alg:fmbr} starting from $(u_1^0, X_1^0, u_2^0, X_2^0)$ $:=(l_1, \emptyset, l_2, \emptyset).$ Fix $i\in\{1, 2\}.$ Consider the restricted sequence $(u_i^{j_1}, X_i^{j_1}),\dots,$ \newline $(u_i^{j_{m'}}, X_i^{j_{m'}}),$ $ m'\leq m,$ which ignores the $u_{3-i},X_{3-i}$ components and merges consecutive duplicates. This restricted sequence corresponds to a sequence of states visited by Algorithm~\ref{alg:enum-eulerian} when run on $\BG(P_i),$ and vice versa. In particular, reading $\Sigma$-labels of such restricted sequence gives a linearization in $\mathbf{S}_i.$ By Lemma~\ref{lem:enum-eulerian}, the union of all restricted sequences for the runs of Algorithm~\ref{alg:fmbr} is precisely the set $\mathbf{S}_i.$ 

Then, note that Algorithm~\ref{alg:fmbr} interleaves two runs of Algorithm~\ref{alg:enum-eulerian} on $\BG(P_1),$ $\BG(P_2).$ Therefore, for every $S_1\in \mathbf{S}_1$ and $S_2\in\mathbf{S}_2,$ there is a sequence of states visited by Algorithm~\ref{alg:fmbr} whose restricted sequence over the $u_1, X_1$ components spells out $S_1$ and over the $u_2, X_2$ components spells out $S_2.$ If we fix one such pair, then the algorithm's transitions coincide with those of the \SA~algorithm sketched above, which computes $\SA(S_1, S_2,\delta).$ Namely, the base case is when $u_1 = u_2 = \bot,$ in which case we correctly return $0$ (lines 5-6). If only one of the $S_i$'s is fully traversed, then we apply the corresponding transition for the other string (lines 29-32). Otherwise, if both $S_1, S_2$ have more instructions, then we apply the transitions in Equation~(\ref{eqn:dp}) of the \SA algorithm (line 34). Given that we take the maximum over all pairs of linearizations, we get the desired result.
\end{proof}

\begin{algorithm2e}
  \footnotesize
  \linespread{0.92}\selectfont
  \caption{Computing \FMBR}\label{alg:fmbr}
  
  \SetKwProg{Fn}{Function}{is}{end}
  
  \SetKwFunction{FFuncMerg}{FuncMerg}
  \SetKwFunction{FContains}{Contains}
  \SetKwFunction{FUpden}{Upd-en}
  \SetKwFunction{FUpdseq}{Upd-seq}
  \SetKwFunction{FUpdex}{Upd-ex}
  \SetKwFunction{FUpddone}{Upd-done}
  \SetKwFunction{FUpdstar}{Upd-${\ast}$}
  
  \KwIn{Two programs $P_1,P_2 \in \progs(\Sigma)$ and a scoring function $\delta.$}
  
  Let $\BG(P_i) = (V_i, \Eseq_i, \Ebren_i, \Ebrex_i, l_i, r_i, \lab_i, \neDe_i, \brID_i)$ for $i \in \{1, 2\}$\;
  \KwRet \FFuncMerg{$l_1, \emptyset, l_2, \emptyset$}\;

  \tcp{In $\BG(P_i),$ $u_i$: current node; $X_i$: visited nodes.}
  \Fn{\FFuncMerg{$u_1, X_1, u_2, X_2$}}{
    \If{$u_1 = \bot \land u_2 = \bot$}{
      \KwRet $0$ \Comment{$\bot$ indicates full traversal.}
    }
    
    \For{$i \in \{1,2\}$}{
      $Y_i \gets X_i$; \Comment{$Y_i$ holds the updated set of visited nodes after traversing $u_i.$}
    }
    
    \tcp{Expanding the traversal.}
    \For{$i \in \{1, 2\}$ such that $u_i \neq \bot$}{
      $Z_i \gets \{v \mid (u_i, v) \in \Ebren_i \land \lnot \text{\FContains{$u_i, v, X_i$}}\}$; \Comment{$Z_i$: IDs of unvisited branches}
      
      \eIf{$Z_i \neq \emptyset$}{
        $\mathit{next}_i \gets Z_i, Y_i \gets \FUpden{$i, u_i, X_i$}$ \Comment{$\lab_i(u_i) = \brtext.$}
      }{
        \eIf{$u_i \neq r_i$}{
          $v \gets$ unique node s.t. $(u_i, v) \in \Eseq_i \cup \Ebrex_i$\;
          $\mathit{next}_i \gets \{v\}$\;
          \eIf{$(u_i, v) \in \Eseq_i$}{
            $Y_i \gets \FUpdseq{$i, u_i, X_i$}$\;
          }{
            $Y_i \gets \FUpdex{$i, u_i, X_i$}$\;
          }
        }{
          $\mathit{next}_i \gets \{\bot\}, Y_i \gets \FUpddone{$i, u_i, X_i$}$ \Comment{$u_i = r_i.$}
        }
      }
    }

    \tcp{Continue traversal if $u_i$ is a branching construct.}
    \If{$u_1 \neq \bot \land \lab_1(u_1) = \text{'}\brtext\text{'}$}{
      \KwRet $\max_{w_1 \in \mathit{next}_1} \FFuncMerg{$w_1, Y_1, u_2, X_2$}$\;
    }
    \If{$u_2 \neq \bot \land \lab_2(u_2) = \text{'}\brtext\text{'}$}{
      \KwRet $\max_{w_2 \in \mathit{next}_2} \FFuncMerg{$u_1, X_1, w_2, Y_2$}$\;
    }

    \tcp{SA-like transitions.}
    For $i \in \{1, 2\},$ if $u_i \neq \bot,$ let $w_i$ be the unique element of $\mathit{next}_i$\;
    
    \If{$u_1 = \bot$}{
      \KwRet $\delta(-, \lab_2(u_2)) + \FFuncMerg{$u_1, X_1, w_2, Y_2$}$\;
    }
    \eIf{$u_2 = \bot$}{
      \KwRet $\delta(\lab_1(u_1), -) + \FFuncMerg{$w_1, Y_1, u_2, X_2$}$\;
    }{
      \KwRet $\max \begin{cases}
          \delta(\lab_1(u_1), \lab_2(u_2)) + \FFuncMerg{$w_1, Y_1, w_2, Y_2$} \\
          \delta(\lab_1(u_1), -) + \FFuncMerg{$w_1, Y_1, u_2, X_2$} \\
          \delta(-, \lab_2(u_2)) + \FFuncMerg{$u_1, X_1, w_2, Y_2$}
        \end{cases}$\;
    }
  }

  \Fn{\FUpdstar{$i, u, X$}}{
    \KwRet $X \cup \{u\}$\;
  }

  \Fn{\FContains{$u, v, X$}}{
    \KwRet (\textbf{if} $v \in X$ \textbf{then} True \textbf{else} False)\;
  }
\end{algorithm2e}

\paragraph{Analysis of the State Space} We can apply dynamic programming on Algorithm~\ref{alg:fmbr} through a standard memoization: Whenever we reach a state $(u_1, X_1, u_2, X_2),$ we first check if we have already computed its value; if so, we return the stored value. Given the exponential number of states, this takes exponential time in the worst case. However, we can get a much better upper bound by carefully analyzing the structure of the sets $X_1, X_2.$ Namely, we will show that at a node $u_i$ currently traversed in $\BG(P_i),$ any corresponding set $X_i$ of visited nodes can be characterized by the reordering choices made at the $\mathcal{O}(d_i)$ branching constructs enclosing $u_i,$ leading to a limited number of possibilities for $X_i,$ which only depends on $b_i$ and $d_i.$ We now formalize this intuition.

In a program $P$ and a node $u$ in $\BG(P),$ we define its \emph{region} as the set of nodes whose subexpression appears within $u$'s subexpression. Formally, define $Region(u)= \{u\}\cup\bigcup_{(u, v)\in E^{en}}\overline{Region}(v)$ where $\overline{Region}(u)=\{u\}\cup\bigcup_{(u, v)\in E^{en}\cup E^{seq}}\overline{Region}(v).$ Note that this recursive definition eventually terminates as it only traverses edges in $\Ebren\cup\Eseq,$ which are acyclic. Finally, given a branch $B$ identified by a left node $l',$ define the \emph{region of $B$} as $\overline{\reg}(l').$ That is, $\reg(B)$ is union of the regions of all nodes in $B.$

Now suppose that we are traversing a node $u$ in $\BG(P)$ with the set of visited nodes being $X.$ Suppose that $\neDe(u) = d.$ Then, there are $d$ branching constructs enclosing $u$ with corresponding $\brtext$-labelled nodes $v^0,\dots, v^{d-1}$ such that $\neDe(v^i) = i.$ Let $v^d= u.$ For every $i\in\{0, \dots, d\},$ let $l^i, r^i$ be the right and left nodes of the branch of $v^i.$ This situation is illustrated in Figure~\ref{fig:compact}. We have $d+1$ paths $\rho_i=l^i\leadsto v^i\leadsto r^i$ using only $\Eseq$-edges for $i\in\{0, \dots, d\}.$ By definition of how we traverse branching graphs, we observe the following:
\begin{myitemize}
  \item For every $i$ and every node $w$ in the prefix $l^i\leadsto v^i$ with $w\neq v^i,$ we have $\reg(w)\subseteq X.$
  \item For every $i$ and node $w$ in the suffix $v^i\leadsto r^i$ with $w\neq v^i,$ we have $X\cap\reg(w)=\emptyset.$
  \item $\{v^0,\dots, v^{d-1}\}\subseteq X,$ and either $\reg(v^d)\cap X=\emptyset$ or $\reg(v^d)\subseteq X.$
  \item For every $i,$ suppose $v^i$ has $k_i$ branches $B_1^i,\dots, B_{k_i}^i$ with left nodes $l_1^i,\dots, l_{k_i}^i.$ Then, for every $j\in\{1,\dots, k_i\}$ s.t. $v^d\notin\reg(B_j^i),$ either $\reg(B_j^i)\subseteq X$ or $X\cap \reg(B_j^i) = \emptyset.$
\end{myitemize}
Based on these observations, it is now clear that the different possible values for $X$ when traversing $u$ are completely determined by the choice of which branches to include from each branching construct $v^i,$ for $i\in\{0, \dots, d\}.$\footnote{If $u=v^d$ is $\Sigma$-labelled, then we treat it as a branching construct with 0 branches.} Since each branching construct has at most $\brFa(P)$ branches, there are at most $2^{\brFa(P)}$ choices per branching construct. At the same time, either $\lab(u)=\brtext$ and we need to make $d+1\leq\neDe(P)$ choices at $v^0,\dots, v^d,$ or $\lab(u)\in\Sigma$ and we need to make $d\leq\neDe(P)$ choices at $v^0,\dots, v^{d-1},$ because there is only a single choice at $v^d.$ In either case, we have at most $2^{\brFa(P)\cdot \neDe(P)}$ possible values for $X$ when traversing $u.$ 

With this analysis, we get that throughout the execution of Algorithm~\ref{alg:fmbr}, for a fixed node $u_i,$ there are at most $2^{b_id_i}$ possible values for $X_i.$ As we remember $u_i, X_i$ for each of the two programs, we get the following:

\begin{figure}[h]
  \centering
  \includegraphics[scale=.975]{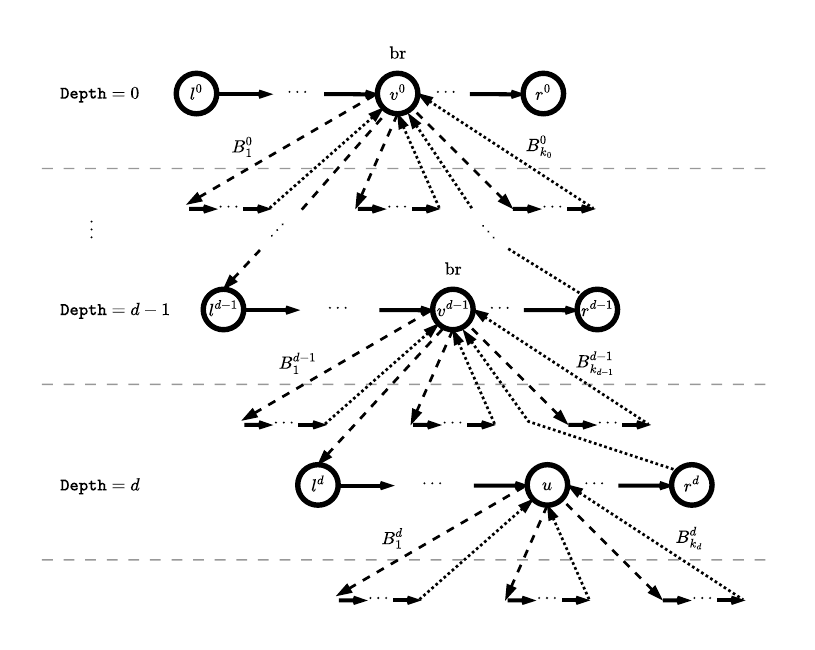}
  \caption{An illustration of the shape of visited nodes $X$ when traversing a node $u.$}
  \label{fig:compact}
\end{figure}

\begin{lemma}\label{lem:state-space}
  Given two programs $P_1, P_2\in\progs(\Sigma)$ and a scoring function $\delta,$ the number of distinct states $(u_1, X_1, u_2, X_2)$ encountered while executing Algorithm~\ref{alg:fmbr} is at most $\mathcal{O}\left(2^{b_1 d_1 + b_2 d_2}\cdot n_1n_2 \right)$.
\end{lemma}

\paragraph{Signatures} Lemma~\ref{lem:state-space} makes Algorithm~\ref{alg:fmbr} with memoization an \FPT~algorithm. However, manipulating and passing the sets $X_1, X_2$ throughout the recursive calls incurs an additional cost of $\mathcal{O}(n_1+n_2),$ leading to a costly input dependence of $\mathcal{O}(n_1n_2(n_1+n_2)).$ We avoid this by representing $X_i$ compactly via a \emph{signature.} Consider again the situation in Figure~\ref{fig:compact} when we traverse a node $u$ of $\BG(P).$ A \emph{signature} for $u$ is a \emph{stack} of $d+1$ records $[S_d, \dots, S_0]$ where each $S_i$ is a subset of $\{1,\dots, k_i\}$ indicating which branches of $v^i$ have been fully traversed. That is, $j\in S_i$ iff $\reg(B_j^i)\subseteq X.$ Here, the leftmost record $S_d$ is the top record of the stack. We now modify the algorithm to let $X_i$ denote a signature instead of a subset of $V_i,$ and change the {\scshape Upd-$\ast$} and {\scshape Contains} functions accordingly as shown in Algorithm~\ref{alg:signature-ops}. Finally, we replace the initial call to {\scshape FuncMerg} in line 3 to pass $[\emptyset],$ i.e.,~a signature containing one empty record, for $X_1$ and $X_2.$ With this change, the work we do in every state is only polynomial in $b_1, b_2, d_1, d_2,$ giving us the following theorem, which establishes that the parameterization by $b_1, b_2, d_1, d_2$ is in \FPT:

\begin{restatable}{theorem}{thmfptone}\label{thm:fpt1}
  Given two programs $P_1, P_2\in\progs(\Sigma)$ and a scoring function $\delta,$ the modified algorithm described above returns $\FMBR(P_1, P_2,\delta)$ and runs in time \newline $\mathcal{O}\left(2^{b_1 d_1 + b_2 d_2} (b_1+b_2)^2(d_1+d_2)\cdot n_1n_2\right).$
\end{restatable}
\begin{proof}
  For correctness, by Lemma~\ref{lem:correctness}, we only need to show correctness of the updated {\scshape Upd-$\ast$} and {\scshape Contains} functions in Algorithm~\ref{alg:signature-ops}. It is not hard to see that with these definitions, invoking {\scshape Contains}$(u_i, v,X_i)$ in the modified Algorithm~\ref{alg:fmbr}, where $X_i$ is a signature, returns the same Boolean value as invoking $\text{\scshape Contains}(u_i, v, X_i)$ in the original Algorithm~\ref{alg:fmbr}, where $X_i$ is a set of visited nodes. This implies that the modified Algorithm~\ref{alg:fmbr} explores the state space in the same way as the original Algorithm~\ref{alg:fmbr}, and thus computes the same value.
  
  Namely, we start with a signature $X_i$ containing one empty record, corresponding to the empty set initially passed in the original algorithm. At {\scshape Upd-en}, we increase the depth and go to a previously unvisited node, so we push a new empty record on the stack. At {\scshape Upd-seq}, we move to the neighbouring same-depth node, which cannot have been visited before, so we get rid of the current top record and replace it with a new empty record. At {\scshape Upd-ex}, we decrease the depth and pop the current record from the stack. Moreover, we need to update the record of the (immediate) enclosing branching construct to inform it that $u_i$'s branch has been fully visited, which we do by inserting the index of that branch. At {\scshape Upd-done}, we have $u_i=r_i$ and the signature has exactly one record, so we pop it to get the empty signature $\emptysgn,$ which will persist until $P_i$ is fully processed, because $u_i$ will be set to $\bot.$ Finally, {\scshape Contains}$(u_i, v, X_i)$ checks whether the branch of $u_i$ identified by $v$ is not yet processed, which is a simple membership check on the top record of the stack.

  For the time complexity, note a signature for $P_i$ can be directly represented as a stack, with each of its elements being a subset of $\{1,\dots, b_i\}.$ Clearly, operations on a given stack element, e.g., inserting an index or checking membership, can be done in $\mathcal{O}(b_i)$ time. Manipulating the stack itself, e.g., copying, pushing, popping, can be naively done in $\mathcal{O}(b_i h)$ time, where $h$ is the height of the stack, which can be as large as $\mathcal{O}(d_i).$ Thus, each call to {\scshape Upd}-$\ast$ and {\scshape Contains} takes $\mathcal{O}(b_id_i)$ time.
  
  As argued in Lemma~\ref{lem:state-space}, we have $\mathcal{O}(2^{b_i\cdot d_i})$ possible signatures for $P_i.$ Since we remember an index and a signature for each program $P_i,$ we get $\mathcal{O}(2^{b_1 d_1 + b_2 d_2}\cdot n_1n_2)$ dynamic programming states. In each state, for $i\in\{1, 2\},$ we make $\mathcal{O}(b_i)$ calls to {\scshape Contains} and $\mathcal{O}(1)$ calls to {\scshape Upd}-$\ast,$ each taking $\mathcal{O}(b_i d_i)$ time, which is clearly upper bounded by $\mathcal{O}((b_1+b_2)^2(d_1+d_2)).$ Other routine operations, such as checking and fetching values from the memoization table, can also be done within the same time bound. This gives the claimed time complexity.
\end{proof}

\begin{algorithm2e}[h]
  \DontPrintSemicolon
  \caption{Operations on signatures}\label{alg:signature-ops}
  
  \SetKwProg{Fn}{Function}{ is}{end}
  \SetKwFunction{FUpden}{Upd-en}
  \SetKwFunction{FUpdseq}{Upd-seq}
  \SetKwFunction{FUpdex}{Upd-ex}
  \SetKwFunction{FUpddone}{Upd-done}
  \SetKwFunction{FContains}{Contains}

  \lFn{\FUpden{$i, u, X$}}{$X.push(\emptyset)$; \KwRet $X$}
  
  \lFn{\FUpdseq{$i, u, X$}}{$X.pop(), X.push(\emptyset)$; \KwRet $X$}

  \Fn{\FUpdex{$i, u, X$}}{
    $X.pop()$\;
    $v \gets$ unique node s.t. $(u, v) \in \mathcal{E}_{i}^{brex}$\;
    Let $j$ be s.t. $\text{brID}(u)$ is the ID of the $j$-th branch of $v$\;
    $X.top \gets X.top \cup \{j\}$ \tcp*[r]{Add $j$ to stack top record}
    \KwRet $X$\;
  }

  \Fn{\FUpddone{$i, u, X$}}{
    \tcp*[h]{Requirement: $u=r_i \land |X|=1$}\;
    $X.pop()$\;
    \KwRet $X$ \tcp*[r]{Now $X = \emptyset$}
  }

  \Fn{\FContains{$u, v, X$}}{
    Let $j$ be s.t. $v$ is the ID of the $j$-th branch of $u$\;
    \KwRet (\textbf{if} $j \in X.top$ \textbf{then} True \textbf{else} False)\;
  }
\end{algorithm2e}

\subsection{WPDS-Based Algorithm}\label{sec:algorithms-2}

We further modify the algorithm of~Theorem~\ref{thm:fpt1} to avoid the high dependence on one of the depth parameters $d_i,$ resulting in an \FPT algorithm w.r.t. $b_1, b_2, d_{3-i}$ only. The idea is to first view the previous solution as solving a reachability problem on a stack-less WPDS, i.e.,~a weighted finite state machine. Then, we exploit the stack-like structure of signatures to encode one of the two signatures on the stack of the WPDS, subsequently allowing for arbitrary depth over that signature. In this subsection, when we refer to Algorithm~\ref{alg:fmbr}, we mean the modified version with signatures as described above.

\paragraph{Bounded SA/LCS Values} Our algorithm assumes that the scoring function $\delta$ either returns small integer values, or a very large negative value to forbid certain pairs in $(\Sigma\cup\{-\})^2$ from being aligned. This does not impose a restriction in practice as alignment scores for realistic programs are based on a simple scoring scheme where equivalent pairs of instructions get a small non-negative score, and other cases are either forbidden or incur a small penalty~\cite{seqalign,ssafuncmerg}. Thus, throughout the rest of this section, we suppose that $\delta(a,b)\in\{L,\dots, R\}\cup\{-\infty\}$ for all $a,b\in\Sigma\cup\{-\},$ where $L, R$ are integers in $\mathcal{O}(1).$ Without loss of generality, we further suppose that $L\leq 0\land 1\leq R.$ Note that $\delta_\LCS$ has $L=0,R=1.$

\paragraph{Intuition} The main insight behind our WPDS formulation is to look at the graph of the recursive calls induced by Algorithm~\ref{alg:fmbr}. Every node corresponds to a dynamic programming state $(u_1, X_1, u_2, X_2)$ and has an associated optimal value, i.e.,~the value {\scshape FuncMerg}$(u_1, X_1, u_2, X_2).$ The crucial observation is that a (possibly suboptimal) solution for this state corresponds to a path from this state to the terminal state $(\bot, \emptysgn, \bot, \emptysgn)$ in the graph of recursive calls, and the value of that solution is the \emph{sum} of the scores accumulated along the edges (choices) in that path. Thus, finding the optimal \FMBR solution boils down to finding the best path from $(l_1, [\emptyset], l_2, [\emptyset])$ to $(\bot, \emptysgn, \bot, \emptysgn)$  achieving the \emph{maximum} value. This motivates the choice of the semiring. 

Formally, we use the semiring $\semiring=(\semiringSet,\add,\mult,\zero,\one)$ where
$\semiringSet=\mathbb{Z}\cup\{-\infty\},\add = \max,\mult=+.$\footnote{Here, it is implicit that for $a\in\mathbb{Z}\cup\{-\infty\},$ we have $a+(-\infty)=(-\infty)+a=-\infty$ and $\max(a,-\infty)=\max(-\infty,a)=a.$} We define $\zero = -\infty,\one = 0.$ It is easy to verify that $\semiring$ is an idempotent semiring as defined in Section~\ref{sec:formulation-3}.

\paragraph{Stackless WPDS} We now define a \emph{stackless WPDS} $\pds_1$ where we have a single stack symbol $ \$ $ and all transitions are of the form $(s, \$)\pdsmove(s',\$).$ Each node corresponds to a dynamic programming state and transitions encode the recursive calls of the algorithm. For convenience, we define the unique signature of $\bot$ to be $\emptysgn.$ More formally, we define a WPDS $\pds_1=(\pdsstates_1,\{ \$ \}, \pdstrans_1,\wt_1)$ over $\semiring$ where:
  \begin{myitemize}
    \item $\pdsstates_1 = \big\{(u_1, X_1, u_2, X_2) \;|\; \forall i\in\{1, 2\}.\; u_i\in V_i\cup\{\bot\}\land X_i\text{ is a signature for } u_i\big\},$ which corresponds to all the dynamic programming states, including terminal states.
    \item For every $s = (u_1, X_1, u_2, X_2)$ where $u_1\neq\bot\lor u_2\neq\bot,$ we look at the execution of {\scshape FuncMerg}$(s).$ It is not hard to see that it always returns a value of the form:
    $$\max\begin{cases}
        \mu_1 + \text{\Call{FuncMerg}{$s_1$}}, \\
        \quad\quad\quad\quad\vdots                    \\
        \mu_k  + \text{\Call{FuncMerg}{$s_k$}},
      \end{cases}$$
    where $k\geq 1$ and $\mu_i\in\{L,\dots, R\}\cup\{-\infty\}.$ Then, for every $i\in\{1,\dots, k\},$ we add to $\pdstrans_1$ a transition $(s, \$)\pdsmove(s_i, \$)$ and set $\wt_1((s, \$)\pdsmove(s_i, \$)) =  \mu_i.$
  \end{myitemize}

  \begin{restatable}{lemma}{lempdsreach}\label{lem:pds-reach}
    Given two programs $P_1, P_2\in\progs(\Sigma)$ and a scoring function $\delta,$ in the WPDS $\pds_1$ over $\semiring$ defined above, we have $\FMBR(P_1, P_2,\delta)=\reach(\langle (l_1, [\emptyset], l_2, [\emptyset]), \$ \rangle,$ 
    $\langle(\bot, \emptysgn, \bot, \emptysgn),\$\rangle).$
  \end{restatable}
 \begin{proof}  
  Let $c_1:=\langle (l_1, [\emptyset], l_2, [\emptyset]), \$ \rangle, c_2:=\langle ( \bot,\emptysgn,\bot,\emptysgn), \$ \rangle.$ Define $H$ as the subgraph of the configuration graph $G_{\pds_1}$ induced by nodes reachable from the initial configuration $c_1.$ By construction of $\pds_1,$ we have that $H$ is isomorphic to the graph of recursive calls of Algorithm~\ref{alg:fmbr} when run on $(P_1, P_2,\delta).$ Note that this implies that $H$ is finite and acyclic and thus $\pathss(c_1, c_2)$ is finite, making the value $\reach(c_1, c_2)$ well-defined. By definition of how {\scshape FuncMerg} computes its values, we have that {\scshape FuncMerg}$(l_1,[\emptyset],l_2,[\emptyset])$ is the $\add$ of path weights over paths $\rho$ in the recursion graph s.t. $\rho$ starts from $(l_1,[\emptyset],l_2,[\emptyset])$ and ends at $(\bot,\emptysgn,\bot,\emptysgn).$ By the aforementioned isomorphism, we have $\reach(c_1, c_2) = \text{\scshape FuncMerg}(l_1,[\emptyset],l_2,[\emptyset]).$ By Theorem~\ref{thm:fpt1}, we have $\FMBR(P_1, P_2,\delta)=\text{\scshape FuncMerg}(l_1,[\emptyset],l_2,[\emptyset])$ and thus $\reach(c_1, c_2) = \FMBR(P_1, P_2,\delta),$ as desired.
\end{proof}

  \paragraph{Encoding Signatures on the Stack} We now turn the above stack-less WPDS $\pds_1$ into another one $\pds_2$ which only remembers the signature for one of the two programs, say $P_2,$ and uses the pushdown behavior of WPDSs to encode the signature for $P_1.$ 
  Concretely, we define $\pds_2=(\pdsstates_2,\pdsstk_2,\pdstrans_2,\wt_2)$.
  \begin{myitemize}
    \item $\pdsstates_2 = \big\{(u_1, u_2, X_2),(u_1, u_2, X_2)_j \;|\; u_1\in V_1\cup\{\bot\}\land u_2\in V_2\cup\{\bot\}\land X_2\text{ is a signature for }u_2\land j\in\{1,\dots,b_1\}\big\}.$
    \item $\pdsstk_2 = \{S \;|\; S\subseteq \{1,\dots,b_1\}\}\cup\{\$\}.$
      \item For every $s = (u_1, X_1, u_2, X_2)$ where $u_1\neq\bot\lor u_2\neq\bot,$ we have two cases:
      
      \textbf{If $u_1=\bot$:} Then we look at the execution of {\scshape FuncMerg}$(\bot,\emptysgn,u_2,X_2).$ Similar to before, we obtain a set $\{(\mu_i, u_1^i, X_1^i, u_2^i, X_2^i)\}_i$ corresponding to successor states. Note that in this case, we are guaranteed to have, for all $i,$ $u_1^i=\bot\land X_1^i=\emptysgn.$ For all $i,$ we add to $\pdstrans_2$ a transition $((\bot, u_2, X_2), \$)\pdsmove((\bot, u_2^i, X_2^i), \$)$ with weight $\mu_i.$

      \textbf{If $u_1\neq\bot$:} Let $\alpha$ be the number of branches of $u_1.$ We consider every set $S\in\pdsstk_2\backslash\{ \$ \}$ where $S\subseteq\{1,\dots,\alpha\}.$ If $\alpha=0,$ then only $S=\emptyset$ is considered. We further distinguish two cases:
    \begin{myitemize}
      \item If there is no $v$ s.t. $(u_1,v)\in \Ebrex_1$ or $S\subset\{1,\dots, \alpha\},$ then trace {\scshape FuncMerg}$(u_1,[S],$
      $u_2, X_2)$ to get a set $\{(\mu_i, u_1^i, X_1^i, u_2^i, X_2^i)\}_i.$ We claim that this is a sound way of invoking {\scshape FuncMerg}. Note that by the conditions assumed on $S,$ {\scshape Upd-ex}$(1, u_1, [S])$ will not be called. All other signature operations only need to see the top record of the signature, which, for $u_1,$ is precisely $S.$ Now observe that for every $i,$ we can view $X_1^i$ as a string $T^i\in(\pdsstk_2)^*$ with its first character being the top record. This string tells us precisely how to update a signature with top record $S,$ and thus we simply add the transition $((u_1, u_2, X_2), S)\pdsmove((u_1^i, u_2^i, X_2^i), T^i)$ with weight $\mu_i.$
      \item Otherwise, we need special care to encode the effect of calling {\scshape Upd-ex}. We look at the execution of {\scshape FuncMerg}$(u_1,[S,\emptyset],u_2, X_2)$ to get $\{(\mu_i, u_1^i, X_1^i, u_2^i, X_2^i)\}_i,$ which is again sound as {\scshape Upd-ex} only needs to access the two topmost records. For every $i,$ we must have $X_1^i=\text{\scshape Upd-ex}(1, u_1, [S, \emptyset]) = [\{j\}]$ for some $j\in\{1,\dots, b_1\}.$ We add a transition $((u_1, u_2, X_2), S)\pdsmove((u_1^i, u_2^i, X_2^i)_j, \epsilon)$ with weight $\mu_i.$ Further, let $v$ be s.t. $(u_1, v)\in\Ebrex_1$ and let $\beta$ be the number of branches of $v.$ For every $S'\subseteq\{1,\dots, \beta\}$ with $j\notin S',$ we add a transition $((u_1^i, u_2^i, X_2^i)_j, S')\pdsmove((u_1^i, u_2^i, X_2^i), S'\cup\{j\})$ with weight $0.$
    \end{myitemize}

  \end{myitemize}

  This construction is the basis of the following theorem which shows that \FMBR~is in \FPT~w.r.t. $b_1, b_2, d_2.$ Clearly, this also gives an \FPT~algorithm w.r.t. $b_1, b_2, d_1,$ by swapping the two programs. The proof makes use of the boundedness of score values to show that application of the algorithm of~\cite{wpds} would only take polynomial time. The exponential dependence in the theorem follows in a manner similar to Theorem~\ref{thm:fpt1}, and the extra polynomial dependence on $n_1, n_2$ is due to the overhead of applying the WPDS algorithm.

\begin{restatable}{theorem}{thmfpttwo}\label{thm:fpt2}
  Given two programs $P_1, P_2\in\progs(\Sigma)$ and a scoring function $\delta$ returning values in $\{L,\dots, R\}$ where $L,R\in\mathcal{O}(1)\land L < 1\leq R,$ we can compute $\FMBR(P_1, P_2,\delta)$ in time $$2^{\mathcal{O}(b_2d_2+b_1)}(n_1n_2)^3(n_1+n_2).$$
\end{restatable}

Before proving Theorem~\ref{thm:fpt2}, we make some adjustments to allow the use of the reachability algorithm of~\cite{wpds} which, given configurations $c, c',$ computes $\reach(c, c').$ The algorithm's running time is polynomial in the size of input WPDS and the \emph{length of the longest ascending chain} in the semiring. Since our semiring can have infinite ascending chains, this is not directly applicable. However, we will show an alternative more fine-grained condition that suffices for the algorithm to work efficiently, and we will show that this condition is satisfied by the WPDS $\pds_2$ constructed for our problem.

Specifically, given WPDS $\pds=(\pdsstates, \pdsstk, \pdstrans,\wt)$ over semiring $\semiring,$ and configurations $c,c',$~\cite[Algorithm 1]{wpds} computes $\reach(c, c')$ by means of a saturation procedure that iteratively adds transitions to an $\pds$-automaton (which we do not formally define here) representing the set of configurations that can reach $c'.$ The algorithm runs in $\mathcal{O}(|\pdsstates| \cdot |\pdstrans|^2 \cdot X)$ operations, where $X$ is the number of times a transition $t$ of the $\pds$-automaton is updated to a new, previously unencountered, semiring value~\cite[pg. 219]{wpds}. Here, we observe that at any moment, the value of $t$ can be expressed as $\bigoplus_{\rho\in Q} \wt(\rho),$ where $Q$ is a set of paths in the configuration graph $G_{\pds}$ of $\pds.$ That is, the values encountered while running the algorithm are derived from the input WPDS and are not necessarily arbitrary elements of the semiring. Define the \emph{diversity} of $\pds,$ denoted $div(\pds),$ as the smallest size of a set $Y$ s.t. for any set of paths $Q$ in $G_{\pds},$ we have $\bigoplus_{\rho\in Q} \wt(\rho) \in Y.$ It follows that $X$ is upper bounded by the diversity of $\pds,$ giving us the following alternative running time bound:

\begin{theorem}[\cite{wpds}]\label{thm:wpdsreach}
   Given a WPDS $\pds$ and configurations $c, c',$
  $\reach(c, c')$ can be computed in $\mathcal{O}(|\pdsstates| \cdot |\pdstrans|^2 \cdot div(\pds))$ basic operations.
\end{theorem}
Here, basic operations refer to semiring operations, comparisons, and manipulations of stack elements and states. We next show that the diversity of $\pds_2$ defined in Section~\ref{sec:algorithms-2} is polynomial:

\begin{proposition}\label{prop:div}
  $div(\pds_2)\in\mathcal{O}(n_1+n_2).$
\end{proposition}
\begin{proof}
Take a path $\rho$ in $G_{\pds_2}.$ If one of $\rho$'s edges has weight $-\infty,$ then $\wt(\rho)=-\infty.$ Otherwise, observe that:
\begin{myitemize}
  \item $\rho$ has at most $2(n_1+n_2)$ edges $e$ with $\wt(e)\neq 0.$\footnote{Recall that all the transitions of the form $((u_1, u_2, X_2)_j, S)\pdsmove((u_1, u_2, X_2), S\cup\{j\})$ have weight $0.$} Indeed, at every such edge of $\rho,$ we traverse a new edge of the branching graph $\BG(P_1)$ or $\BG(P_2),$ and $\BG(P_i)$ has at most $2|P_i|=2n_i$ edges.
  \item The weight of every edge in $\rho$ is in $\{L,\dots, R\}.$
\end{myitemize}
These two facts imply that the weight of $\rho$ is in $\{2L(n_1+n_2),\dots, 2R(n_1+n_2)\}.$ Recall that $L\leq 0\land 1\leq R.$ Overall, we have $\wt(\rho)\in\{2L(n_1+n_2),\dots, 2R(n_1+n_2)\}\cup\{-\infty\}.$ Since $\add = \max,$ for any set $Q$ of paths in $G_{\pds_2},$ we have that $\bigoplus_{\rho\in Q} \wt(\rho)$ is also in $\{2L(n_1+n_2),\dots, 2R(n_1+n_2)\}\cup\{-\infty\},$ which has size $\mathcal{O}(n_1+n_2).$
\end{proof}

We are now ready to prove Theorem~\ref{thm:fpt2}.

\thmfpttwo*

\begin{proof}
  The algorithm is simple: We first construct the WPDS $\pds_2$ as described, and then use Theorem~\ref{thm:wpdsreach} to compute $\nu := \reach(\langle (l_1, l_2, [\emptyset]), \emptyset\$\rangle,\langle (\bot,\bot,[]),\$\rangle),$ and then return $\nu.$ 
  
  \paragraph{Correctness} We rely on the proof of Lemma~\ref{lem:pds-reach}. In the stack-less WPDS $\pds_1,$ let $H$ be the subgraph of the configuration graph $G_{\pds_1}$ induced by nodes reachable from $\langle (l_1, [\emptyset], l_2, [\emptyset]), \$\rangle.$ Similarly, define $K$ as the subgraph of $G_{\pds_2}$ induced by nodes reachable from $\langle (l_1, l_2, [\emptyset]), \emptyset\$\rangle.$ Further, let $K'$ be the result of taking all edges in $K$ whose respective transition is of the form $((u_1, u_2, X_2)_j, S)\pdsmove((u_1, u_2, X_2), S\cup\{j\}),$ then merging their endpoints. By construction of $\pds_2$ and definition of configuration graphs, it is clear that $K'$ is isomorphic to $H,$ and thus $\reach_{K'}(\langle (l_1, l_2, [\emptyset]), \emptyset\$\rangle,\langle (\bot,\bot,[]),\$\rangle)$ \newline $=\reach_H(\langle (l_1, [\emptyset], l_2, [\emptyset]), \$ \rangle,\langle(\bot, \emptysgn, \bot, \emptysgn),\$\rangle)=\FMBR(P_1, P_2,\delta),$ by Lemma~\ref{lem:pds-reach}. By unmerging the edges of $K'$ back to get $K,$ all paths only get an extra edge of weight $0,$ and thus reachability values are preserved, implying: $$\nu=\reach_K(\langle (l_1, l_2, [\emptyset]), \emptyset\$\rangle,\langle (\bot,\bot,[]),\$\rangle)=\FMBR(P_1, P_2,\delta).$$
  
  \paragraph{Running Time} $\pds_2$ has $|\pdsstates_2| =2^{\mathcal{O}(b_2d_2)}b_1 n_1n_2$ states and $|\Delta_2|=2^{\mathcal{O}(b_2d_2+b_1)} n_1n_2$ transitions. Note that any polynomial term $\param^{\mathcal{O}(1)}$ can be absorbed into a $2^{\mathcal{O}(\param)}$ term. The construction of the WPDS can be done in time $|\Delta_2|\cdot (b_1b_2d_2)^{\mathcal{O}(1)}=2^{\mathcal{O}(b_2d_2+b_1)} n_1n_2$ time. By Theorem~\ref{thm:wpdsreach}, computing $\nu$ takes $\mathcal{O}(|\pdsstates_2|  |\Delta_2|^2  div(\pds_2))$ basic operations. Here, a basic operation potentially involves manipulating a signature for $u_2$ or manipulating a \emph{single record} of $u_1$'s signature, which is bounded by $(b_1b_2d_2)^{\mathcal{O}(1)}.$ Note that at no point do we incur a dependence on $d_1.$ By substitution and Proposition~\ref{prop:div}, we get the claimed running time of $2^{\mathcal{O}(b_2d_2+b_1)}  (n_1n_2)^3(n_1+n_2).$
\end{proof}

\section{Complexity}\label{sec:hardness}

In this section, we study the complexity of \FMBR.

\paragraph{Program Size Dependence} Note that our dynamic programming algorithm in Section~\ref{sec:algorithms-1} has an $\mathcal{O}(n_1 n_2)$ factor in its running time. It is natural to ask whether this quadratic dependence can be improved to $\mathcal{O}\left(f(b_1,b_2,d_1,d_2)\cdot(n_1 n_2)^{1-\epsilon}\right)$ for some $\epsilon > 0,$ perhaps at the cost of a large $f.$ Unfortunately, this is impossible under the Strong Exponential Time Hypothesis (SETH) due to existing lower bounds for the computation of \LCS~\cite{lcshard1,lcshard2}, and the fact that \FMBR~is a generalization of \LCS. Namely,~\cite{lcshard1,lcshard2} prove that under SETH, computing $\LCS(S_1, S_2)$ on two strings of size $n$ cannot be done in time $\mathcal{O}(n^{2-\epsilon})$ for any $\epsilon > 0.$ Since \LCS~is a special case of \FMBR~where both input programs have no branching (i.e.,~for $i\in\{1, 2\},\;b_i=d_i=0$), we have the following corollary:

\begin{corollary}
  Unless SETH fails, there is no algorithm for $\FMBR$ that runs in time $$\mathcal{O}\left(f(b_1, b_2, d_1, d_2)\cdot (n_1 n_2)^{1-\epsilon}\right)$$ for an arbitrary computable function $f$ and any $\epsilon > 0.$
\end{corollary}

We now consider lower bounds for parameterized variants of the problem. In the previous section, we showed that \FMBR parameterized by $b_1,b_2,d_i$ is in \FPT~for $i\in\{1, 2\},$ which raises the question of whether we can get rid of more parameters while keeping the problem in \FPT, or at least in \XP. In this direction, we prove a negative result: Relaxing the branching factor of one of the programs, while restricting all other three parameters, makes the problem \NP-hard, even with the \LCS~scoring function. This implies that any parameterization not including $b_i,$ for some $i\in\{1, 2\},$ is not in \XP, and thus not in \FPT, unless \PTIME= \NP.

\begin{theorem}\label{thm:dbdhard}
  For $i\in\{1, 2\},$ \FMBR~is \NP-hard even when restricted to inputs where $P_i$ has depth 1, i.e.,~$d_i=1,$ $P_{3-i}$ has no branching at all, i.e.,~$b_{3 - i} = d_{3 - i} = 0,$ and the scoring function is $\delta_\LCS.$
\end{theorem}

\begin{restatable}{corollary}{cornotxp}\label{cor:notxp}
  For $i\in\{1, 2\},$ \FMBR~parameterized by $d_i, b_{3-i}, d_{3-i}$ is not in \XP~and thus not \FPT, unless \PTIME= \NP.
\end{restatable}
\begin{proof}
  Suppose for the sake of a contradiction that \FMBR~parameterized by $d_i, b_{3-i}, d_{3-i}$ is in \XP. This implies that there is an algorithm for \FMBR~running in time \newline $\mathcal{O}(n^{f(d_{i}, b_{3-i}, d_{3-i})})$ for some computable function $f.$ We can use this algorithm to solve \FMBR~restricted to inputs where $d_i=1$ and $b_{3-i} = d_{3-i} = 0.$ The algorithm will run in time $\mathcal{O}(n^{f(1, 0, 0)}).$ Since $f(1, 0, 0)$ is an absolute constant independent of $n$ and the parameters, this is a polynomial-time algorithm for the restricted version of \FMBR. However, by Theorem~\ref{thm:dbdhard}, this restricted version is \NP-hard, leading to a contradiction, unless $\PTIME= \NP.$
\end{proof}

The remainder of this section is dedicated to proving Theorem~\ref{thm:dbdhard}. The proof is a reduction from the \emph{exact cover by 3-sets} problem, denoted by \XThC, which is known to be \NP-hard~\cite{nphard}. Our reduction produces an \FMBR instance in which $d_1=1$, $b_2=d_2=0$, and $\delta=\delta_\LCS$, proving the theorem for $i=1$. The case $i=2$ follows by swapping the two programs in the reduction.

\paragraph{\XThC} In \XThC, we are given a universe $U = \{u_1,\dots, u_{3n}\}$ of size $3n,$ and a family of 3-sets $\mathcal{Q} = \{Q_1, \dots, Q_m\}, \forall i.\;|Q_i| = 3.$ The task is to find $n$ sets $Q_{p_1},\dots, Q_{p_n}$ in that family that cover $U,$ i.e.,~$\bigcup_{i = 1}^n Q_{p_i} = U.$ Note that this necessarily implies that the $Q_{p_i}$'s are mutually disjoint. We assume that $m > n$ as otherwise the problem would be trivial.

\paragraph{Reduction to \FMBR} In the reduced instance, we use alphabet $\Sigma := \{u_1,\dots, u_{3n}, *, Y,$ \newline $Z\}.$ We suppose that for any set $Q_i,$ its elements have a fixed order. When writing $Q_i$ in a program (string), we are referring to the sequential composition (concatenation) of its elements according to this order. The reduced instance contains the following programs:

\begin{align*}
  P_1  :=  [u_1 \br \dots \br u_{3n} \br \underbrace{Y\seq * \br Y\seq * \br\dots\br Y\seq *}_{n\text{ times}}\br \underbrace{Y\seq Z \br Y\seq Z \br\dots\br Y\seq Z}_{m-n\text{ times}}]\seq Y \\
  P_2  := Y \seq H_1\seq\;\; \dots \;\;\seq H_m\quad\quad\quad\quad\quad\quad\quad\quad H_i := *\seq Q_i\seq Z\seq Y.\quad\quad\;\;
\end{align*}

We use the \LCS~scoring function $\delta_\LCS$ and use $\tau_\star := 3n + 2m + 1.$ The reduced instance is $(P_1, P_2,\delta_\LCS, \tau_\star).$ Clearly, the reduction runs in polynomial time.
The following lemma establishes the correctness of the reduction, thus concluding the proof of Theorem~\ref{thm:dbdhard}.
\begin{lemma}
  The \XThC instance has a solution if and only if
  \[
    \max_{\pi_1,\pi_2}\LCS\bigl(\linearize(P_1,\pi_1),\linearize(P_2,\pi_2)\bigr)\geq\tau_\star.
  \]
\end{lemma}
\begin{proof}  
  As $P_1$ has a single branching construct $[B_{1}\br\dots \br B_{3n+m}]$ with $3n+m$ branches, reorderings of $P_1$ correspond to permuting those branches. Let $\textbf{B} = (\linearize(B_{1},\reOrd_{\text{I}}),\dots,$ $\linearize(B_{3n+m},\reOrd_{\text{I}})).$ For a permutation $\pi$ of $\textbf{B},$ let $S_1^\pi$ be the string obtained by permuting $\textbf{B}$ according to $\pi,$ concatenating its elements, then appending the character $Y.$ Let $S_2 :=\linearize(P_2,\reOrd_{\text{I}}).$ Since $P_2$ has no branching, and thus only has the identity reordering $\pi_\text{I},$ we get:
  $$\max_{\pi_1,\pi_2} \LCS(\linearize(P_1,{\pi_1}),\linearize(P_2,{\pi_2})) = \max_{\pi\text{ permutation of }\textbf{B}} \LCS(S_1^\pi, S_2),$$

  and therefore it suffices to show that $\XThC$ has a solution iff $\max_{\pi} \LCS(S_1^\pi, S_2)\geq\tau_\star.$ Observe that any $S_1^\pi$ has exactly $3n+2m+1=\tau_\star$ characters and hence $\max_\pi\LCS(S_1^\pi, S_2)$ $\geq\tau_\star$ holds iff there is a permutation $\pi$ and an alignment between $S_1^\pi$ and $S_2$ where \emph{every} character $\sigma_1$ in $S_1^\pi$ is aligned with a character $\sigma_2$ in $S_2$ in the alignment matrix. In this case we say that $\sigma_1$ and $\sigma_2$ are \emph{matched} and that $S_1^\pi$ is \emph{fully matched} with $S_2.$ We now prove the two directions of the lemma.

  \paragraph{$\implies$} Suppose there is a cover $Q_{p_1},\dots, Q_{p_n}$ of $n$ mutually disjoint sets, where $p_1< \dots < p_n.$ We will construct a string $S_1^\pi,$ for some permutation $\pi$ of $\textbf{B},$ that is fully matched with $S_2.$ This is done in $m+1$ steps. Let $S_1^{(i)}$ be the string constructed after the $i$'th step, where we start with $S_1^{(0)}$ being the empty string. In the $i$'th step, $i\in\{1\dots, m\},$ if $i=p_j$ for some $j\in\{1,\dots, n\},$ then we set $S_1^{(i)} = S_1^{(i-1)} Y*Q_{p_j},$ and otherwise we set $S_1^{(i)} = S_1^{(i-1)} YZ.$ After those $m$ steps, we finally set $S_1^{(m+1)} = S_1^{(m)} Y,$ which adds the last $Y$ in $P_1$ to the string. We now claim that $S_1^{(m+1)}$ corresponds to a string of the form $S_1^\pi$ for some permutation $\pi$ of $\textbf{B}.$ Each of the first $m$ steps can be seen as \emph{removing} some strings from $\textbf{B},$ and throughout those steps, we remove exactly $n$ $Y*$'s, $m-n$ $YZ$'s, and we also remove every $u_i$ exactly once, which follows from the fact that the $Q_{p_i}$'s partition $U.$ Thus, after $m$ steps, we removed precisely all strings in $\textbf{B},$ and $\pi$ can be constructed from the removal order. With the last step, by definition we get $S_1^{(m+1)} = S_1^\pi.$
  
  We show that $S_1^\pi$ is fully matched with $S_2$ inductively by maintaining the following invariant for $i\in\{1, \dots, m\}$: All letters of $S_1^{(i)}$ are matched with $S_2,$ and the last letter in $S_1^{(i)}$ is matched with a letter strictly before the $Y$ in $H_i.$ For $i=1$ regardless of whether $S_1^{(1)} = Y*Q_{1}$ or $S_1^{(1)} = YZ,$ we can fully match it with the $Y*Q_1Z$ prefix of $S_2,$ which makes the invariant hold initially. For $i\in\{2,\dots, m\},$ we have by the invariant that $S_1^{(i-1)}$ is fully matched with $S_2,$ with last character being matched strictly before the $Y$ in $H_{i-1}.$ If $i=p_j$ for some $j\in\{1,\dots, n\},$ then $S_1^{(i)} = S_1^{(i-1)} Y*Q_{p_j}.$ Then, we match $S_1^{(i-1)}$ as before and in the $Y*Q_{p_j}$ suffix of $S_1^{(i)},$ we match the $Y$ with its counterpart in $H_{i-1}$ and match the $*Q_{p_j}$ with its counterpart in $H_i.$ In the other case, we have $S_1^{(i)} = S_1^{(i-1)} YZ.$ Again, we match the $S_1^{(i-1)}$ as before, match the last $Y$ in $S_1^{(i)}$ with the $Y$ in $H_{i-1},$ and finally match the last $Z$ in $S_1^{(i)}$ with the $Z$ in $H_i.$ In both cases, the invariant continues to hold. After we have matched all of $S_1^{(m)}$ with $S_2,$ the invariant tells us that the $Y$ in $H_m$ is still available for matching. We match it with the last $Y$ in $S_1^\pi = S_1^{(m)} Y,$ and now we have a full matching.

  \paragraph{$\impliedby$} For the other direction, suppose that there is a permutation of $\textbf{B}$ such that $S_1^\pi$ is fully matched with $S_2$. We show that this permutation yields a valid solution to the $\XThC$ instance. The concern is that $S_1^\pi$ might attempt to cover $U$ inconsistently by using more than $n$ sets while omitting some elements of those sets. The $Z$ symbols prevent this: they ensure that the elements $u_1,\dots,u_{3n}$ in $S_1^\pi$ are matched using exactly $n$ sets in $S_2$, while the remaining $m-n$ sets, represented by $YZ$, must be skipped entirely.

  First, observe that $S_1^\pi$ and $S_2$ have the same number of $Y$'s ($m+1$), and since $S_1^\pi$ is fully matched with $S_2,$ \emph{the matching between the $Y$'s is determined.} This implies that $S_1^\pi$ must start with a $Y*$ or $YZ$ because otherwise we would miss the chance to match the first $Y$ in $S_2.$ Then, we can write $S_1^\pi$ in the form
  $
    V_1 R_1 V_2 \dots V_m R_m Y
  $
  where $V_i \in \{Y*, YZ\}$ with exactly $n$ of the $V_i$'s being $Y*$'s, and the $R_{i}$'s form a partition of $U$ with some $R_i$'s being possibly empty. We will show for any $i\in\{1,\dots, m\},$ any matching of $V_1R_1\dots V_{i} R_{i},$ satisfies the following:
  \begin{myenumerate}
    \item Its last character is matched with a character lying in $H_i$ and strictly before the $Y$ in $H_i;$ and
    \item Either $V_i = Y*$ and $R_i \subseteq Q_i,$ or $V_i = YZ$ and $R_i = \emptyset.$
  \end{myenumerate}
  To see this, let $V_iR_i = YxR_i,$ where $i\in\{1,\dots,m\}$ and $x\in\{*, Z\}.$ Using the fact that the matching for $Y$'s is determined, we get that the $Y$ in $V_i$ must be matched with the first $Y$ in $S_2$ (if $i=1$) or with the $Y$ in $H_{i-1}$ (if $i>1$). At the same time, the $Y$ right after $R_i$ (it always exists) must be matched with the $Y$ in $H_i,$ implying that $xR_i$ is forced to be matched with the $*Q_iZ$ substring of $H_i,$ which already proves the first part of the statement. With this restriction, $x$ must be matched with the corresponding symbol in $H_i$ and $R_i$ must be matched with the set $Q_i$ in $H_i,$ which shows that $R_i\subseteq Q_i.$ It remains to show that if $V_i = YZ$ (i.e.,~$x=Z$), then $R_i=\emptyset.$ Indeed, this is the case because the $Z$ in $V_i$ is matched strictly after the $Q_i,$ and hence we cannot have a non-empty matching from $R_i$ at all. Since $S_1^\pi$ is fully matched, it must be that $R_i=\emptyset.$

  The above statement implies that there are at most $n$ $R_i$'s that are non-empty, and they correspond to subsets of sets from $\mathcal{Q}.$ Since $R_i$'s partition $U,$ those $n$ $R_i$'s must actually represent full sets from $\mathcal{Q}$ because otherwise they will miss some elements from $U;$ recall that each set has exactly $3$ elements. Hence, the $R_i$'s give us a valid solution, which concludes our proof.  
\end{proof}

\section{Experiments}
\label{sec:fm-experiments}
\begin{figure}
	\includegraphics[width=0.99\textwidth]{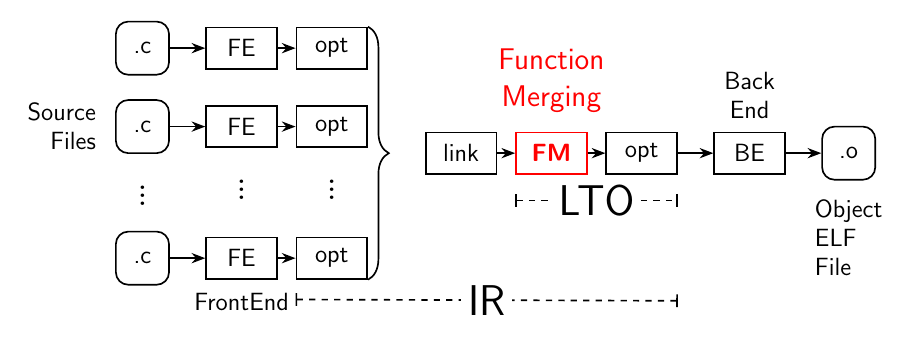}
	\caption{Compilation pipeline used for the evaluation. Our algorithm is applied in LTO mode.}
	\label{fig:setup} 
\end{figure}

This section evaluates the code size reduction achieved on final object files using the SPEC CPU 2017~\cite{spec2014} benchmark suite. We utilize the same compilation pipeline and function selection framework as the SalSSA study~\cite{ssafuncmerg}, which is illustrated in Figure~\ref{fig:setup}. Our proposed optimization is implemented within the LLVM 11 compiler infrastructure, focusing specifically on the transformation logic for merging function pairs. Consistent with the SalSSA methodology, our approach employs a fingerprint-based ranking mechanism to identify candidate functions for merging. Our primary contribution focuses on the merging process itself rather than the initial selection heuristic. This strategy utilizes a configurable exploration threshold, $t$, which dictates the number of potential candidates evaluated for each function before either selecting the most profitable merge or abandoning the attempt. While a larger exploration threshold $t$ generally yields superior code size reduction, it entails a corresponding increase in compilation time. To provide a comprehensive comparison with SalSSA, we evaluate the performance of our algorithm across three distinct exploration thresholds: $t \in \{1, 5, 10\}$.

\subsection{Experimental Setup}
We evaluated our work on all C/C++ benchmarks within the SPEC CPU suite, targeting the Intel x86 architecture. SPEC 2017 originally consists of 24 distinct programs; however, we do not include any benchmarks that are (partially or fully) written in Fortran. This leaves us with 13 programs (6 from the ``integer'' suite and 7 from the ``floating-point'' suite). All experiments were performed on a dedicated server featuring a 12-core Intel Core i7-12700 processor and 32 GiB of RAM, operating on Ubuntu 24.04.4 LTS.

\subsection{Evaluation on SPEC CPU}

\begin{figure}
	\includegraphics[width=0.99\textwidth]{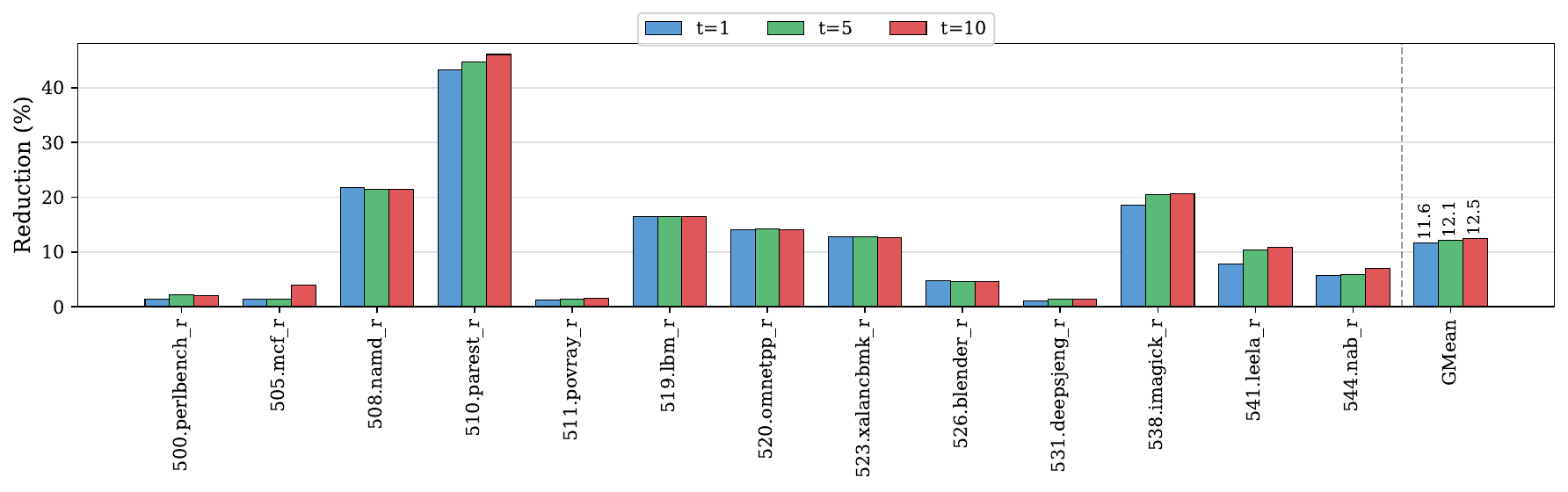}
	\caption{Linked object size reduction over LLVM LTO on SPEC CPU 2017 benchmarks. The algorithm was evaluated using three different exploration values for $t$. The proposed approach together with SalSSA's ranking mechanism reduces code size by 11.6\% to 12.5\% on average (GMean).}
	\label{fig:fm-experiments}
\end{figure}

Figure~\ref{fig:fm-experiments} reports the code size reduction on linked objects over the LLVM link-time optimizer (LTO). The proposed algorithm significantly improves the baseline. With the lowest exploration threshold ($t=1$), the algorithm on average reduces the compiled code size by 11.6\%. These results further improve as the exploration threshold increases, reaching a geometric mean (GMean) of 12.1\% and 12.5\% for $t=5$ and $t=10$, respectively. The highest reductions are seen for \texttt{510.parest\_r}, which achieves over 40\% reduction across all tested thresholds. This is mainly due to the heavy use of template functions, which leads to multiple similar functions that the algorithm can effectively optimize. Other C++ programs display similar behavior, where the algorithm achieves substantial code size reduction, notably in \texttt{508.namd\_r} and \texttt{538.imagick\_r} with reductions exceeding 18\%. Remarkable gains are also observed in several other benchmarks, such as \texttt{519.lbm\_r} and \texttt{520.omnetpp\_r}, while more modest reductions are seen in workloads like \texttt{531.deepsjeng\_r} and \texttt{511.povray\_r}.

\section{Discussion}\label{sec:fm-discussion}

In this section, we discuss some high-level aspects of our formulation and results, possible extensions, and limitations.

\paragraph{Scoring Functions} The scoring function can be exploited to capture various notions of similarity between instructions. Namely, it can be more involved than simple equality checking of its arguments~\cite{seqalign,ssafuncmerg}, and the returned score can be proportional to the similarity of the two instructions. More generally, we can define the scoring function to consider a pair of (sequences of) instructions equivalent if they induce the same transfer function over the program state. In this sense, we can let $\delta$ consider, say, the instructions \texttt{x++;y++} and \texttt{y++;x++} as equivalent and thus candidates for alignment as they both induce the same update to the program's state. However, in general, for longer sequences, this will require costly SMT calls to check equivalence.

\paragraph{Balancing Depth and Branching} We remark that any function can be rewritten so that its branching factor is at most $2$. However, this transformation restricts the set of possible linearizations and also increases nesting depth. For instance, the program $[A\br B\br C]$ (with $b=3,d=1$) can be rewritten as $[[A\br B]\br C]$ (with $b=2,d=2$). The former can be linearized as $BCA$, whereas the latter cannot. This loss of information occurs under any such rewriting. Nevertheless, the transformation provides a useful approximation when the goal is to reduce the branching factor. We can also apply the reverse transformation to reduce nesting depth and increase the branching factor while gaining more linearizations. A well-engineered implementation should use these transformations during preprocessing to find a balance in which both $b$ and $d$ are small without sacrificing too much precision.

\paragraph{Fine-Tuning Pair Selection} Our algorithm's runtime is inherently dependent on $b$ and $d.$ One can use this as a heuristic to only try pairs of functions that have smaller $b, d,$ thus reducing the optimization runtime. We note, however, that there is no direct tradeoff between the estimated similarity of selected pairs and our runtime. The algorithm runs fast on two non-similar functions if $b,d$ are small and will be slow if $b,d$ are large, even if the two functions are highly similar.

\paragraph{Variable Renaming} Variable renaming can also increase the effectiveness of function merging: renaming variables in the two functions may increase their similarity and thus their potential for merging. This technique can be integrated into our algorithms as follows. Given a pair of functions, the merging algorithm can be run multiple times under different variable renamings, after which we choose the best result. Alternatively, we can interleave renaming with merging by augmenting the dynamic programming state with information indicating the correspondence between renamed variables. There are, however, exponentially many possible renamings, so such an extension would require heuristics to identify profitable choices.

\paragraph{Encoding Conditionals} Conditionals are not encoded explicitly in our formulation, and incorporating them depends on both their representation and the procedure used to merge two already-aligned functions. Function merging is most likely to be applied to a low-level intermediate representation. In such a representation, compilers such as GCC and LLVM typically lower a condition to an instruction that computes the predicate, followed by a conditional jump; they also append an unconditional jump to the end of the conditional body. For example, \texttt{if ($X_1$) \{$Y_1$\} elif ($X_2$) \{$Y_2$\}; $Z$} can be lowered to a sequence of instructions involving predicate evaluations and conditional jumps:
\texttt{b1 = ..; cond-jmp b1 L1; Y1; jmp L\_end; b2 = ..; cond-jmp b2 L2; Y2; jmp L\_end; Z}. 

This structure is formally captured by the following abstraction:
\[
\left[ 
  (b_1 = \dots \seq \text{cond-jmp } b_1, L_1 \seq Y_1 \seq \text{jmp } L') 
  \br 
  (b_2 = \dots \seq \text{cond-jmp } b_2, L_2 \seq Y_2 \seq \text{jmp } L') 
\right] \seq Z
\]
This abstraction soundly accounts for branching logic. When merged with another function, this representation enables the alignment of Boolean predicates ($b_1,b_2$) with their corresponding instructions in the target function.

\paragraph{Branch Fusion} Our techniques can be adapted to merge any two programs that use standard sequential and branching constructs, and not just functions. In particular, our results carry over to the closely related problem of \emph{branch fusion}, where the goal is to merge two similar branches of an \texttt{if-else} statement into a single branch in order to reduce code size~\cite{diverg,hybf}.

\paragraph{The Need for Well-Nesting} Our approach heavily relies on the well-nesting of branches and only considers reorderings local to each branching construct. We note that our results can be stated more generally in terms of reordering the successors of nodes at the CFG-level, even when the CFG is not well-nested. However, this would crucially depend on the procedure used to identify meaningful points of reordering so as to balance the branching factor and the depth of the reordering.

\paragraph{Handling Code Motion and Data Dependencies} An interesting direction for future work is to extend our approach so that it supports code motion based on an arbitrary set of data dependence rules between the program statements, which do not necessarily follow the well-nested structure of the program. For example, an optimizing compiler might choose to move out a statement from the body of a loop, while keeping the program equivalent to its original version. This would enable new reorderings, which might open up the possibility of better alignments.

\section{Summary} \label{chp:fm-conclusion}
This chapter studied function merging when branches may be reordered before sequence alignment. We formalized this setting as the function merging with branch reordering problem (\FMBR) over well-nested programs. Unlike conventional sequence-alignment approaches, the formulation exposes matches that are hidden by the original order of sibling branches. It also identifies the branching factors $b_1,b_2$ and nesting depths $d_1,d_2$ of the input functions as the structural parameters governing the cost of exploring these reorderings.

We established upper and lower bounds that delineate the tractable cases of \FMBR. Our first algorithm combines dynamic programming with a branching-graph representation and runs in time $\mathcal{O}\left(2^{b_1d_1+b_2d_2}(b_1+b_2)^2(d_1+d_2)n_1n_2\right)$, proving fixed-parameter tractability with respect to all four structural parameters. Our second algorithm reduces the problem to reachability in a weighted pushdown system and removes the dependence on one of the two nesting depths; its running time is $2^{\mathcal{O}(b_2d_2+b_1)}(n_1n_2)^3(n_1+n_2)$, with the symmetric result obtained by exchanging the two functions. Conversely, \FMBR remains \NP-hard even when one function has nesting depth one and the other contains no branching. Thus, omitting either branching factor from the parameterization rules out even membership in \XP, unless $\PTIME=\NP$. Moreover, the quadratic dependence on program size in the dynamic programming algorithm is essentially optimal under the Strong Exponential Time Hypothesis.

\newpage

\chapter{The Bounded Treedepth of Programs and Treedepth-Guided CDCL}
\label{chp:sat}

\chapterpublication{M. Alambardar Meybodi, A.K. Goharshady, K. Kochekov, H.J. Motwani.
    \textbf{\textit{The Bounded Treedepth of Programs and Treedepth-Guided CDCL}}. International Symposium on Dependable Software Engineering: Theories, Tools and Applications SETTA 2026 ~\cite{alambardar2026bounded}.}

\section{Introduction} \label{sec:sat-intro}

\paragraph{SAT} Boolean satisfiability is one of the classical NP-complete problems in computer science~\cite{cook1971complexity,DBLP:conf/coco/Karp72}. It also forms the backbone of many tasks in program analysis and verification~\cite{kroening-tautschnig-cbmc,DBLP:conf/tacas/BiereCCZ99,DBLP:conf/tacas/ClarkeKSY05,DBLP:journals/toplas/XieA07,DBLP:conf/tacas/ClarkeKL04,DBLP:conf/tacas/MerzFS12}. Advances in modern SAT solvers allow them to handle real-world instances much more efficiently than the general NP-hardness of the problem might suggest~\cite{DBLP:series/faia/0001LM21,een-sorensson-minisat}.

\paragraph{Structural Properties of Programs} It is well known that structured programs have sparse, decomposable control-flow graphs. For example, these graphs have bounded treewidth and pathwidth~\cite{thorup1998all,conrado2023bounded} and admit series-parallel-loop decompositions~\cite{DBLP:journals/jsa/CaiGHL26}. Decompositions of control-flow graphs have been used to speed up a wide variety of tasks in program analysis and compiler optimization~\cite{thorup1998all,DBLP:journals/dam/KrauseLS20,DBLP:conf/esop/ChatterjeeGIP20,a2,a3,DBLP:journals/pacmpl/ChatterjeeGOP19,DBLP:conf/pldi/AhmadiDGP22,conrado2023exploiting,DBLP:conf/asplos/CaiGHL25,chatterjee2019treewidth,DBLP:conf/atva/AsadiCGMP20,DBLP:journals/pacmpl/GoharshadyLP24,DBLP:conf/setta/CaiG25,goharshady2026parameterized,vmcai,goharshady2026inlining,DBLP:conf/scopes/Krause21,DBLP:conf/soda/BodlaenderGT98,ferrara2005treewidth}. However, to the best of our knowledge, they have not previously been applied to SAT solving.

\paragraph{Parameterized Algorithms for SAT Solving} There is a substantial body of literature on parameterized algorithms for SAT~\cite{cygan2015parameterized}. SAT instances of bounded treewidth can be solved in linear time for every fixed treewidth~\cite{samer2007fixed,cygan2015parameterized}, and several works focus on finding backdoors to bounded-treewidth SAT~\cite{DBLP:conf/focs/GaspersS13,fomin2015backdoors}. However, such approaches remain less efficient than DPLL and CDCL on practical instances. This creates a natural tradeoff: parameterized algorithms provide polynomial worst-case guarantees, whereas DPLL and CDCL are typically faster on real-world instances.

\paragraph{Our Contributions} We make two main contributions: (i)~we prove a constructive treedepth bound for the control-flow graphs of structured programs. Treedepth is a stronger parameter than treewidth and pathwidth~\cite{nevsetvril2012bounded,cygan2015parameterized}, so this provides a stronger decomposition for structured programs; and (ii)~using this parameter, we introduce treedepth-guided CDCL. The resulting algorithm retains the practical strengths of CDCL while achieving a worst-case running time that is linear in the formula length for every fixed treedepth. In our experiments, it is also faster than the unmodified \minisat\ baseline.

\paragraph{Related Work} Tree decompositions have previously been used to speed up DPLL~\cite{habet2009tree}. However, that approach does not support clause learning and cannot be combined directly with CDCL, because learned clauses may increase the treewidth. In contrast, our approach combines CDCL with treedepth and proves that learned clauses preserve the given treedepth decomposition (see Lemma~\ref{lemma:leaf-to-root}). Chen and He considered CFG-guided SMT solving for program verification~\cite{DBLP:conf/kbse/ChenH18}. Their use of the CFG to determine a variable decision order is similar to ours, but they use the CFG itself rather than a decomposition. They show that CFG-guided variable ordering can speed up SMT solving in practice but do not provide a corresponding worst-case guarantee. We instead use treedepth decompositions, focus on SAT, and establish a worst-case running-time bound.

\section{Preliminaries} \label{sec:sat-prelim}

\subsection{SAT, DPLL and CDCL}

We provide a concise overview of the SAT background required for the next sections. For a more thorough treatment, we refer to~\cite{biere2009handbook}.

\paragraph{CNF Formulas} A Boolean formula $F$ over the variables $X = \{x_1, x_2, \ldots, x_n\}$ is in conjunctive normal form (CNF) if we have $F = C_1 \land \dots \land C_m$ where each $C_i$ is a clause of the form $\ell_{i, 1} \lor \dots \lor \ell_{i, k_i}$ in which each literal $\ell_{i, j}$ is either a variable or a negation of a variable. Without loss of generality, we assume every clause in $F$ has at least two literals. Otherwise, we can simplify $F.$

\paragraph{Assignments and Models} An assignment is a function $\alpha : X \rightarrow \{\true, \false\}.$ We assume that $\neg x_i$ is assigned the value $\neg \alpha(x_i).$ The assignment $\alpha$ satisfies a clause $C_i$ if at least one of the literals in $C_i$ is assigned $\true.$ It violates $C_i$ if all literals in $C_i$ are assigned $\false.$ An assignment $\alpha$ is a model of $F$ if it satisfies every clause in $F.$ A partial assignment is a partial function $\beta: X \rightharpoonup \{\true, \false\}.$ It is consistent if it does not violate any clause in $F.$

\paragraph{SAT} The SAT problem asks, given a CNF formula $F,$ whether there exists a model for $F.$ If a model exists, we say that $F$ is satisfiable.

\paragraph{Unit Clauses} A clause $C$ is a unit clause under a consistent partial assignment $\beta$ if it contains an unassigned literal $\ell$ and every other literal $\ell'$ in $C$ is assigned $\false.$ We call $\ell$ the unit literal and its variable the unit variable.

\paragraph{DPLL~\cite{dpll,darwiche2009complete}} DPLL is a simple backtracking method and one of the classical algorithms for SAT solving. Given a formula $F,$ DPLL starts with an empty partial assignment $\sigma.$ It repeatedly \emph{chooses} an unassigned variable $x \in X$ and \emph{decides} a value for $x,$ i.e., it sets $\sigma(x)$ to either $\true$ or $\false.$ It also performs \emph{unit propagation}: it identifies unit clauses and sets their unit literals to $\true.$ If this causes a clause violation, also known as a \emph{conflict}, DPLL backtracks to its last unreversed decision, reverses it, and tries again.

\begingroup
\setlength{\intextsep}{4pt}
\begin{algorithm2e}[H]
    \footnotesize
    \DontPrintSemicolon
    \SetKwFunction{DPLL}{DPLL}
    \SetKwProg{Fn}{Function}{:}{end}
    \Fn{\DPLL{$F,\sigma$}}{
        \If{$\sigma(F) = \true$}{
            \Return{$\mathsf{satisfiable}$}
        }
        \If{$\sigma(F) = \false$}{
            \Return{$\mathsf{unsatisfiable}$}
        }
        \If{there is a unit literal $\ell$ under $\sigma$}{
            \Return{\DPLL{$F,\sigma[\ell\mapsto\true]$}}
        }
        Choose a variable $x \in X \setminus \operatorname{dom}(\sigma)$ and decide on a value $b\in\{\true, \false\}$\;
        \eIf{\DPLL{$F,\sigma[x\mapsto b]$} $=\mathsf{satisfiable}$}{
            \Return{$\mathsf{satisfiable}$}
        }{
            \Return{\DPLL{$F,\sigma[x\mapsto \neg b]$}}
        }
    }
\end{algorithm2e}
\endgroup

\paragraph{Implication Graph} During a run of DPLL or a similar backtracking method for SAT solving, we can maintain an implication graph $I.$ Its vertices are the variables that are currently assigned, i.e., $\operatorname{dom}(\sigma).$ Suppose we perform unit propagation on a unit clause $C.$ Let $x$ be the unit variable in $C$ and let $x'_1, \ldots, x'_k$ be the other variables appearing in $C.$ When $x$ is assigned, we add it to $I$ as a new vertex, together with an edge from every $x'_i$ to $x.$ Intuitively, the current values of the variables $x'_i$ caused the assignment to $x.$ The roots of $I$ (the vertices with no incoming edges) are precisely the variables whose values were decided rather than propagated.

\paragraph{Primal Graph} The \emph{primal graph} of the formula $F$ is an undirected graph $G_F = (X, E)$ whose vertices are the variables appearing in $F.$ There is an edge $e = (x_i, x_j) \in E$ iff there exists a clause in which both $x_i$ and $x_j$ appear. Let $\overline{I}$ be the undirected graph obtained from the implication graph $I$ by ignoring the directions of its edges. By construction, $\overline{I}$ is a subgraph of $G_F.$

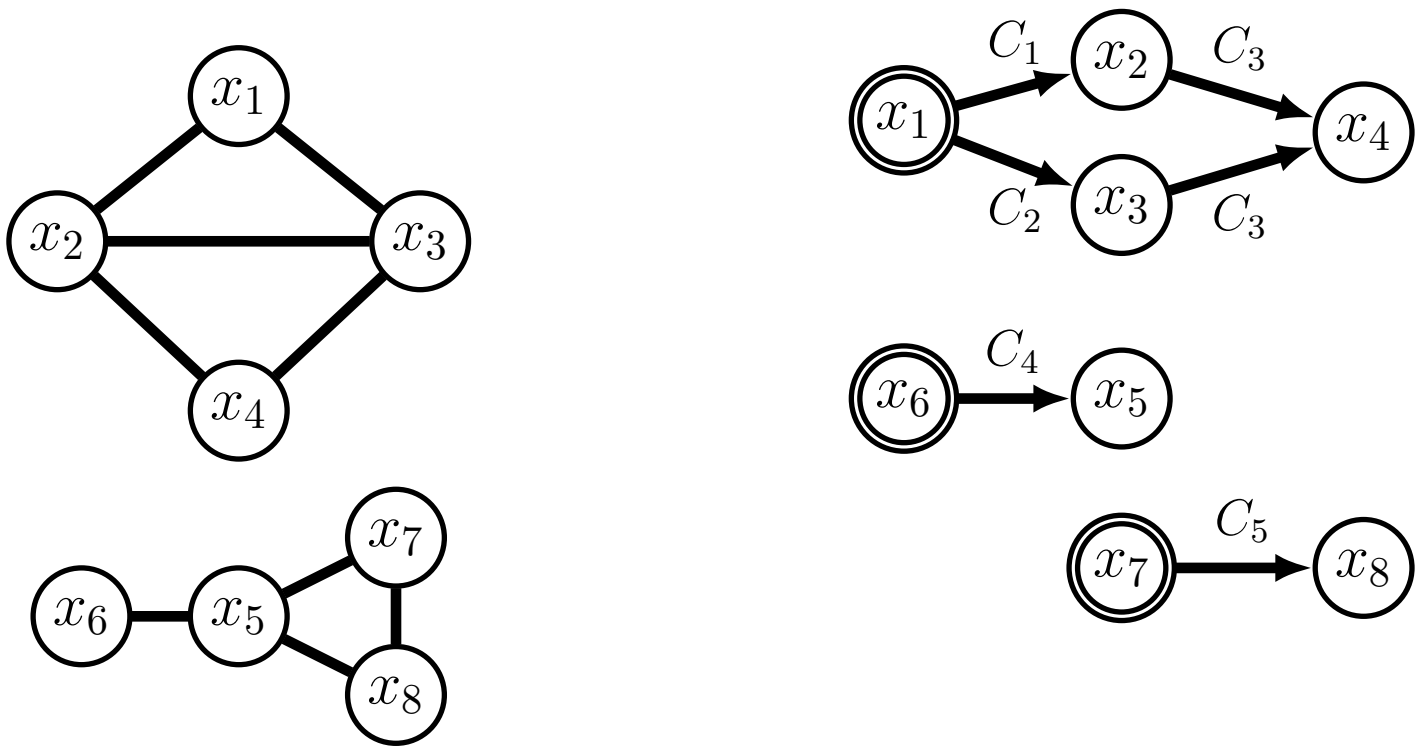
\begin{figure}[H]
\centering
\begin{tikzpicture}[
    scale=0.8,
    transform shape,
    vertex/.style={circle, draw=black, line width=1pt, minimum size=8mm,
        inner sep=0pt, font=\large\bfseries},
    decision/.style={vertex, double},
    graph edge/.style={black, line width=2pt},
    implication edge/.style={-{Latex[length=2.5mm]}, black, line width=2pt},
    edge label/.style={inner sep=1pt, font=\normalsize}
]
    \begin{scope}
        \node[vertex] (p1) at (1.5,1.8) {$x_1$};
        \node[vertex] (p2) at (0,0.6) {$x_2$};
        \node[vertex] (p3) at (3,0.6) {$x_3$};
        \node[vertex] (p4) at (1.5,-0.8) {$x_4$};

        \node[vertex] (p6) at (0.2,-2.5) {$x_6$};
        \node[vertex] (p5) at (1.5,-2.5) {$x_5$};
        \node[vertex] (p7) at (2.8,-1.85) {$x_7$};
        \node[vertex] (p8) at (2.8,-3.15) {$x_8$};

        \draw[graph edge] (p1) -- (p2);
        \draw[graph edge] (p1) -- (p3);
        \draw[graph edge] (p2) -- (p3);
        \draw[graph edge] (p2) -- (p4);
        \draw[graph edge] (p3) -- (p4);
        \draw[graph edge] (p6) -- (p5);
        \draw[graph edge] (p5) -- (p7) -- (p8) -- (p5);
    \end{scope}

    \begin{scope}[xshift=7cm]
        \node[decision] (i1) at (0,1.6) {$x_1$};
        \node[vertex] (i2) at (1.8,2.1) {$x_2$};
        \node[vertex] (i3) at (1.8,0.9) {$x_3$};
        \node[vertex] (i4) at (3.8,1.5) {$x_4$};

        \node[decision] (i6) at (0,-0.7) {$x_6$};
        \node[vertex] (i5) at (1.8,-0.7) {$x_5$};
        \node[decision] (i7) at (1.8,-2.1) {$x_7$};
        \node[vertex] (i8) at (3.8,-2.1) {$x_8$};

        \draw[implication edge] (i1) -- node[edge label, pos=0.52, above=4pt] {$C_1$} (i2);
        \draw[implication edge] (i1) -- node[edge label, pos=0.52, below=4pt] {$C_2$} (i3);
        \draw[implication edge] (i2) -- node[edge label, pos=0.48, above=4pt] {$C_3$} (i4);
        \draw[implication edge] (i3) -- node[edge label, pos=0.48, below=4pt] {$C_3$} (i4);
        \draw[implication edge] (i6) -- node[edge label, midway, above=4pt] {$C_4$} (i5);
        \draw[implication edge] (i7) -- node[edge label, midway, above=4pt] {$C_5$} (i8);
    \end{scope}
\end{tikzpicture}
\caption{The primal graph of $F$ (left) and the implication graph for the run in the example (right). The decisions/root vertices are shown with double borders. Edges are labeled with the unit clause causing the propagation.}
\label{fig:ex1}
\end{figure}

\begin{example} \label{ex-run1} Consider the following formula $F$:
\[
\begin{aligned}
F ={}& \underbrace{(x_1 \lor \neg x_2)}_{C_1}
\land \underbrace{(x_1 \lor \neg x_3)}_{C_2}
\land \underbrace{(x_2 \lor x_3 \lor x_4)}_{C_3} \\
& {}\land \underbrace{(x_5 \lor x_6)}_{C_4}
\land \underbrace{(\neg x_7 \lor x_8)}_{C_5}
\land \underbrace{(\neg x_5 \lor \neg x_7 \lor \neg x_8)}_{C_6}.
\end{aligned}
\]
Suppose we decide $\sigma(x_1) = \false.$ This turns $C_1$ and $C_2$ into unit clauses and propagation forces $\sigma(x_2) = \sigma(x_3) = \false.$ Now, $C_3$ is a unit clause and we must set $\sigma(x_4) = \true.$ Suppose that we next decide to set $\sigma(x_6) = \false.$ Unit propagation on $C_4$ forces us to set $\sigma(x_5) = \true.$ Finally, suppose we decide $\sigma(x_7) = \true.$ Unit propagation on $C_5$ forces $\sigma(x_8) = \true,$ at which point $C_6$ is violated and we need to backtrack. Figure~\ref{fig:ex1} shows the primal graph $G_F$ (left) and the implication graph $I$ (right).
\end{example}

One of the major improvements over DPLL is conflict-driven clause learning (CDCL). When DPLL reaches a conflict, it backtracks to the first decision it can reverse and continues from there. However, it fails to remember which decisions caused the current conflict and may end up reaching the same conflict again in the future. In contrast, CDCL backtracks in a smarter manner by learning new clauses based on each conflict.

\paragraph{CDCL~\cite{DBLP:conf/iccad/SilvaS96,DBLP:series/faia/0001LM21}}  Suppose $C$ is our conflict clause and $x_1, \ldots, x_k$ are the variables in $C.$ Given that every literal in $C$ is set to $\false,$ all $x_i$'s have values in the current partial assignment $\sigma.$ By analyzing our implication graph $I,$ we can trace the decisions that led to these particular values of $x_i$'s and caused the conflict. These are precisely the root vertices $y_1, \ldots, y_r$ in $I$ that can reach an $x_i$ through a path in $I.$ The conflict has been caused by, and only by, the decisions we have made regarding $y_j$'s. Thus, CDCL \emph{learns} not to repeat the same decisions again, by adding the following \emph{learned clause} $C'$ to $F:$
$$
C' := \neg (y_1 = \sigma(y_1)) \lor \dots \lor \neg (y_r = \sigma(y_r)) 
$$
Note that $F$ and $F \land C'$ are equivalent. Thus, adding $C'$ preserves the models and satisfiability of $F$. Without loss of generality, assume the $y_j$'s are ordered based on the time at which they were decided. After adding $C',$ CDCL should backtrack. There is no point in backtracking on a variable other than the $y_j$'s, since such a variable had no contribution to the conflict. Given that we now have the clause $C',$ we cannot backtrack on $y_r$ either, since $y_r$ would be a unit variable given the values assigned to $y_1, \ldots, y_{r-1}$. Thus, CDCL backtracks on the second-to-last root variable $y_{r-1},$ if it exists.

\begin{example}
    \label{ex-run2}
    Continuing with the previous example (Figure~\ref{fig:ex1}), since clause $C_6 = (\neg x_5 \lor \neg x_7 \lor \neg x_8)$ is violated, we need to trace all decisions that caused this violation. In our implication graph (Figure~\ref{fig:ex1}, right), the root vertices that have paths to $x_5,$ $x_7,$ or $x_8$ are $x_6$ and $x_7.$ Thus, we add the new clause
$C_7 = (x_6 \lor \neg x_7)$ to our formula.
\end{example}

\subsection{Structured Programs}

We define structured programs following the approach of~\cite{thorup1998all,conrado2023bounded}. Our goal is to capture programs that contain standard structures such as loops and conditional branches while keeping the definition as simple as possible. We do not allow arbitrary jumps or \kw{goto} statements. However, we extend the setting of~\cite{thorup1998all} by allowing programs to include labeled loops and \kw{break} and \kw{continue} statements.

\paragraph{Formal Syntax} A structured program $P$ is defined by the following grammar:

{\small
\[
\begin{array}{rcl@{\qquad}l}
P & ::= & \kw{program}\ S\ \kw{margorp} & \mathit{program} \\[0.8em]
S & ::= & & \mathit{subprogram} \\
  &     & S\kw{;}S & \mathit{sequential\ composition\ of\ subprograms} \\
  &     & \kw{if}_{l}\ B\ \kw{then}\ S\ \kw{else}\ S\ \kw{fi}_{l}
  & \mathit{conditional\ branching\ statement} \\
  &     & \kw{while}_{l}\ B\ \kw{do}\ S\ \kw{done}_{l}
  & \mathit{while\ loop\ statement} \\
  &     & \kw{return} & \mathit{termination\ statement} \\
  &     & \kw{break}_{l} & \mathit{statement\ that\ exits\ loop\ } l \\
  &     & \kw{continue}_{l} & \mathit{statement\ that\ starts\ the\ next\ iteration\ of\ loop\ } l \\
  &     & \alpha & \mathit{atomic\ statement}
\end{array}
\]
}

Here, $l$ is a label assigned to a loop or branch, $B$ is a Boolean expression, and $\alpha$ is any atomic statement that does not affect the program's control flow. We work with intraprocedural control-flow graphs, so function calls are captured by $\alpha$. We assume that all loop and branch labels are unique and that the program is well-formed, meaning that every \kw{break} and \kw{continue} statement refers to the label of an enclosing \kw{while} loop. For brevity, we often drop the subscript $l$ when it is clear from context.
The grammar captures the structured fragments of real-world programming languages such as C and Java. Statements such as \kw{for}, \kw{switch}, and \kw{do-while} can be defined as syntactic sugar in the standard manner.

\paragraph{Semantics} We now formalize the semantics of structured programs as control-flow graphs (CFGs). Note that we do not need a finer-grained semantic model in this work and can leave the details of atomic statements and Boolean expressions unspecified. 

\paragraph{Entry and Exit Nodes} For a subprogram $Q$, we recursively define its entry node 
$\ent{Q}$ as follows:
$$
\begin{array}{rcl@{\qquad}l}
\ent{\kw{program}\ S\ \kw{margorp}}
& = &
\kw{program}
\\\ent{S_{1}\kw{;}S_{2}}
& = &
\ent{S_{1}}
&
\mathit{sequential\ composition}
\\
\ent{\kw{if}_{l}\ B\ \kw{then}\ S_{1}\ \kw{else}\ S_{2}\ \kw{fi}_{l}}
& = &
\kw{if}_{l}
&
\mathit{conditional\ branching}
\\
\ent{\kw{while}_{l}\ B\ \kw{do}\ S\ \kw{done}_{l}}
& = &
\kw{while}_{l}
&
\mathit{while\ loop}
\\
\ent{Q}
& = &
Q
&
\mathit{other\ cases}
\end{array}
$$
Similarly, we define the exit node $\ext{Q}$ as follows:

$$
\begin{array}{rcl@{\qquad}l}
\ext{\kw{program}\ S\ \kw{margorp}}
& = &
\kw{margorp}
\\
\ext{S_{1}\kw{;}S_{2}}
& = &
\ext{S_{2}}
&
\mathit{sequential\ composition}
\\
\ext{\kw{if}_{l}\ B\ \kw{then}\ S_{1}\ \kw{else}\ S_{2}\ \kw{fi}_{l}}
& = &
\kw{fi}_{l}
&
\mathit{conditional\ branching}
\\
\ext{\kw{while}_{l}\ B\ \kw{do}\ S\ \kw{done}_{l}}
& = &
\kw{done}_{l}
&
\mathit{while\ loop}
\\
\ext{Q}
& = &
Q
&
\mathit{other\ cases}
\end{array}
$$
Note that we use the subscript labels to distinguish between the entry and exit nodes of different loops and branches.

\paragraph{Control-Flow Graphs} Given a program $P$, its control-flow graph (CFG) is a directed graph $G=(V, E)$. The set $V$ contains a vertex for every entry/exit node in $P$ or any subprogram of $P.$ In other words, there is a single vertex for every atomic statement and every $\kw{break}, \kw{continue}, \kw{return}, \kw{program}, \kw{margorp}$, whereas each loop has two vertices $\kw{while}_l$ and $\kw{done}_l$. Similarly, every branch operation has two vertices $\kw{if}_l$ and $\kw{fi}_l.$ The set $E$ of edges is defined as follows:
\begin{itemize}
    \item If $P = \kw{program}\ S\ \kw{margorp},$ then there is a directed edge from $\kw{program}$ to $\ent{S}$ and a directed edge from $\ext{S}$ to $\kw{margorp}.$
    \item For every subprogram of the form $S_1\kw{;}S_2$ appearing in $P$, there is a directed edge from $\ext{S_1}$ to $\ent{S_2}.$
    \item For every subprogram of the form $\kw{if}_{l}\ B\ \kw{then}\ S_{1}\ \kw{else}\ S_{2}\ \kw{fi}_{l}$ appearing in $P$, there is a directed edge from $\kw{if}_l$ to $\ent{S_1}$ and a directed edge from $\kw{if}_l$ to $\ent{S_2}.$ There are also directed edges from $\ext{S_1}$ to $\kw{fi}_l$ and from $\ext{S_2}$ to $\kw{fi}_l.$
    \item For every subprogram of the form $\kw{while}_{l}\ B\ \kw{do}\ S\ \kw{done}_{l}$ appearing in $P$, there is a directed edge from $\kw{while}_l$ to $\ent{S}$ and another edge from $\ext{S}$ back to $\kw{while}_l.$ Moreover, there is an edge from $\kw{while}_l$ to $\kw{done}_l$ capturing the case when the loop condition is not satisfied.
    \item If the rules above create an outgoing edge from a $\kw{break}_l,$ $\kw{continue}_l$ or $\kw{return}$ statement, we ignore that edge and do not add it to the CFG. Instead, we add an edge from every $\kw{break}_l$ to the corresponding $\kw{done}_l$ and from every $\kw{continue}_l$ to the corresponding $\kw{while}_l.$ Similarly, we add an edge from every $\kw{return}$ statement to $\kw{margorp}.$
\end{itemize}

\begin{figure}[H]
\centering
\begin{minipage}[t]{0.24\textwidth}
\vspace{0pt}
\centering
\normalsize
\begin{tabular}{@{}l@{}}
$\kw{program}$\\
$\quad \kw{while}_{1}\ B\ \kw{do}$\\
$\qquad \kw{if}_{1}\ B\ \kw{then}$\\
$\qquad\quad \kw{break}_{1}$\\
$\qquad \kw{else}$\\
$\qquad\quad \alpha_{1}$\\
$\qquad \kw{fi}_{1}\kw{;}$\\
$\qquad \kw{while}_{2}\ B\ \kw{do}$\\
$\qquad\quad \kw{if}_{2}\ B\ \kw{then}$\\
$\qquad\qquad \kw{break}_{2}$\\
$\qquad\quad \kw{else}$\\
$\qquad\qquad \alpha_{2}\kw{;}$\\
$\qquad\qquad \kw{continue}_{2}$\\
$\qquad\quad \kw{fi}_{2}$\\
$\qquad \kw{done}_{2}$\\
$\quad \kw{done}_{1}\kw{;}$\\
$\quad \kw{if}_{3}\ B\ \kw{then}$\\
$\qquad \alpha_{3}$\\
$\quad \kw{else}$\\
$\qquad \alpha_{4}$\\
$\quad \kw{fi}_{3}$\\
$\kw{margorp}$
\end{tabular}
\end{minipage}\hfill
\begin{minipage}[t]{0.65\textwidth}
\vspace{0pt}
\centering
\includegraphics[width=\linewidth]{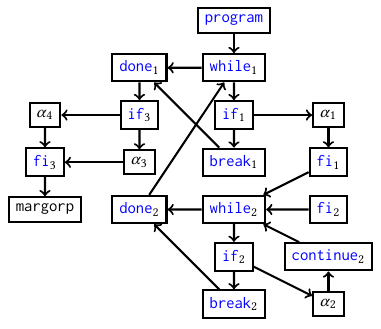}
\end{minipage}
\caption{A structured program $P$ (left) and its control-flow graph $G$ (right). This example is adapted from~\cite{conrado2023bounded}.}

\label{fig:sat-cfg}
\end{figure}

\paragraph{Example} Figure~\ref{fig:sat-cfg} shows an example structured program (left) and its control-flow graph (right).

\paragraph{Nesting Depth} Following~\cite{conrado2023bounded}, we define the structural nesting depth $d(P)$ of a structured program $P$ as the maximum number of nested program, loop, and branch constructs. More formally, we have:
$$
\begin{array}{rcl}
d(\kw{program}\ S\ \kw{margorp})
& = &
1 + d(S)
\\
d(S_1\kw{;}S_2)
& = &
\max\{d(S_1), d(S_2)\}
\\
d(\kw{if}\ B\ \kw{then}\ S_1\ \kw{else}\ S_2\ \kw{fi})
& = &
1 + \max\{d(S_1), d(S_2)\}
\\
d(\kw{while}\ B\ \kw{do}\ S\ \kw{done})
& = &
1 + d(S)
\\
d(\alpha)
 = 
d(\kw{break}) = d(\kw{continue}) = d(\kw{return}) & = & 0
\end{array}
$$
For brevity, we sometimes write $d$ instead of $d(P)$.

\paragraph{Nesting Depth in Practice} Real-world programs tend to have a small nesting depth of $2$ or $3$~\cite{conrado2023bounded}. Larger nesting depths make code difficult to understand and maintain. Many style guides discourage or even prohibit a depth of $5$ or more~\cite{DBLP:books/sp/Ausnit97,barr2009embedded,king1999code,mcconnell2004mcconnell,sutter2004cpp}. Thus, for practical purposes, we can treat $d$ as a small constant.

\subsection{Treedepth}

The sparsity of control-flow graphs has already been studied extensively, especially through graph decompositions and width parameters. It is known that CFGs of structured programs have treewidth at most $7$~\cite{thorup1998all,DBLP:journals/dam/KrauseLS20}. Intuitively, this means that such CFGs resemble trees and can be decomposed into parts of at most $8$ vertices that are connected in a tree-like manner. The CFGs also have pathwidth at most $2 \cdot d,$ where $d$ is the nesting depth~\cite{conrado2023bounded}. Pathwidth is a stronger parameter than treewidth and measures the extent to which a graph resembles a path. Informally, this result means that CFGs of structured programs can be decomposed into parts of at most $2 \cdot d + 1$ vertices that are connected in a path-like manner.

In this work, we use an even stronger parameter, namely \emph{treedepth}. This section gives an overview and definition of the parameter, and the next section establishes a treedepth bound for CFGs. See Lemma~\ref{lem:strong} for a formal relationship among treewidth, pathwidth, and treedepth. For a more thorough treatment of treewidth and pathwidth, we refer the reader to~\cite{cygan2015parameterized,thorup1998all,conrado2023bounded}.

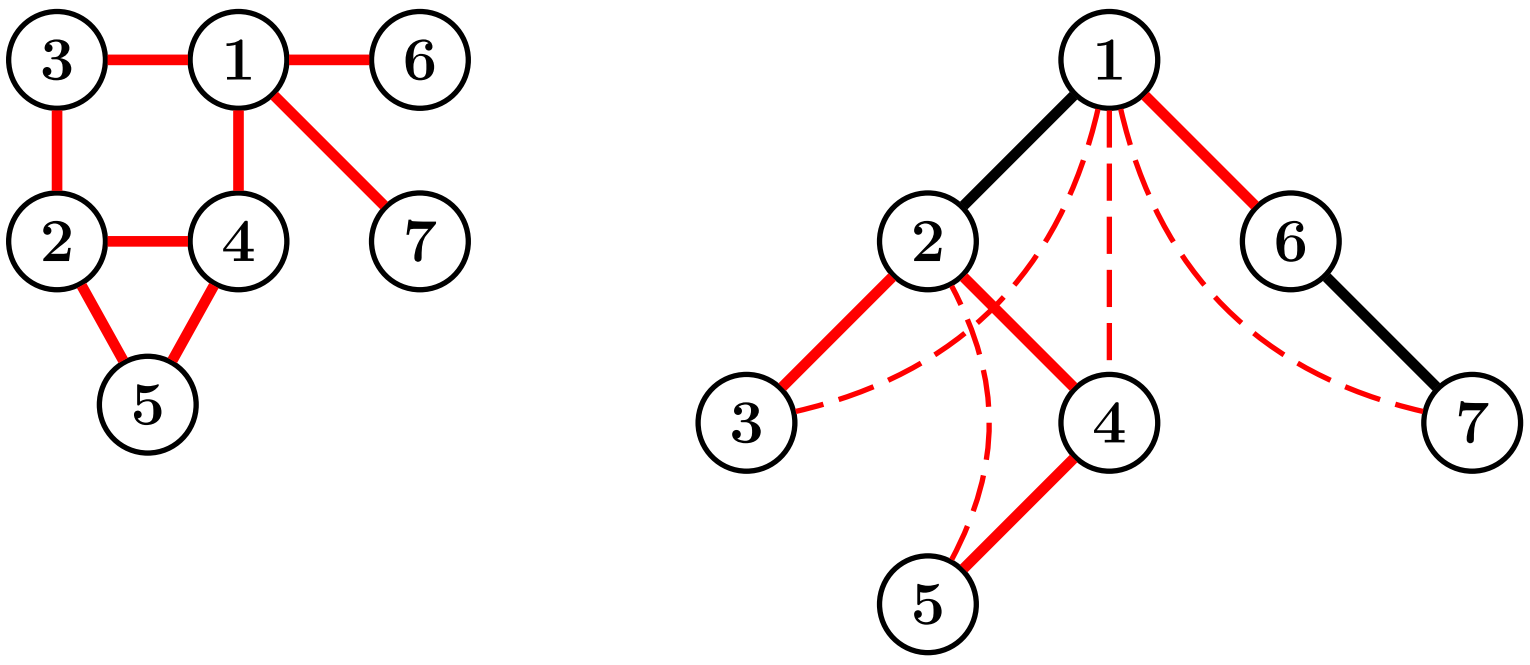
\begin{figure}[H]
\centering
\begin{tikzpicture}[
    scale=0.8,
    transform shape,
    vertex/.style={circle, draw=black, line width=1pt, minimum size=8mm, inner sep=0pt, font=\large\bfseries},
    graph edge/.style={red, line width=2pt},
    tree edge/.style={black, line width=2pt},
    shared edge/.style={red, line width=2pt},
    non-tree edge/.style={red, dash pattern=on 7pt off 3pt, line width=1pt}
]
    \begin{scope}[xshift=0cm]
        \node[vertex] (g3) at (0, 1.5) {3};
        \node[vertex] (g1) at (1.5, 1.5) {1};
        \node[vertex] (g6) at (3, 1.5) {6};
        \node[vertex] (g2) at (0, 0) {2};
        \node[vertex] (g4) at (1.5, 0) {4};
        \node[vertex] (g7) at (3, 0) {7};
        \node[vertex] (g5) at (0.75, -1.35) {5};

        \draw[graph edge] (g3) -- (g1);
        \draw[graph edge] (g1) -- (g6);
        \draw[graph edge] (g1) -- (g7);
        \draw[graph edge] (g1) -- (g4);
        \draw[graph edge] (g3) -- (g2);
        \draw[graph edge] (g2) -- (g4);
        \draw[graph edge] (g4) -- (g5);
        \draw[graph edge] (g5) -- (g2);
    \end{scope}

    \begin{scope}[xshift=7.2cm]
        \node[vertex] (t1) at (1.5, 1.5) {1};
        \node[vertex] (t2) at (0, 0) {2};
        \node[vertex] (t6) at (3, 0) {6};
        \node[vertex] (t3) at (-1.5, -1.5) {3};
        \node[vertex] (t4) at (1.5, -1.5) {4};
        \node[vertex] (t7) at (4.5, -1.5) {7};
        \node[vertex] (t5) at (0, -3) {5};

        \draw[tree edge] (t1) -- (t2);
        \draw[shared edge] (t1) -- (t6);
        \draw[shared edge] (t2) -- (t3);
        \draw[shared edge] (t2) -- (t4);
        \draw[shared edge] (t4) -- (t5);
        \draw[tree edge] (t6) -- (t7);

        \draw[non-tree edge] (t1) to[bend left=32] (t3);
        \draw[non-tree edge] (t1) -- (t4);
        \draw[non-tree edge] (t1) to[bend left=-32] (t7);
        \draw[non-tree edge] (t5) to[bend right=28] (t2);
    \end{scope}
\end{tikzpicture}
\caption{A graph $G$ (left) and a treedepth decomposition $T$ of $G$ of depth $4$ (right). The edges of $T$ are shown by solid lines. The edges of $G$ that are not in $T$ are shown by dashed lines. As expected, they always connect an ancestor to a descendant. The edges that are shared between $G$ and $T$ are shown in solid red. This figure was adapted from~\cite{DBLP:conf/blockchain2/BarakbayevaFGGN24}.}
\label{fig:treedepth}
\end{figure}

\paragraph{Decompositions and Treedepth~\cite{nevsetvril2012bounded,DBLP:journals/gc/NesetrilM15}} Since disconnected components can be handled independently, we state the definition for connected graphs. Given a connected undirected graph $G=(V, E)$, a treedepth decomposition of $G$ is a rooted tree $T = (V, E_T)$ on the same vertex set as $G$ that satisfies the following property:
\begin{itemize}
    \item For every edge $(u, v) \in E$, either $u$ is an ancestor of $v$ in $T$ or $v$ is an ancestor of $u$ in $T$.
\end{itemize}
The depth of $T$ is the number of vertices in the longest path from its root to a leaf. The \emph{treedepth} of $G$, denoted $\t(G)$, or simply $\t,$ is the minimum depth of any treedepth decomposition of $G$. See Figure~\ref{fig:treedepth} for an example.

\paragraph{Intuition} Informally, a treedepth decomposition is similar to a shallow depth-first search (DFS) tree of the graph $G,$ in the sense that every edge of $G$ is either an edge of $T$ or connects a descendant to an ancestor, i.e., it is a back edge with respect to $T$. Just as in DFS trees, there are no cross edges in $G.$ Intuitively, treedepth is a measure of how similar the graph $G$ is to a star. 

\paragraph{Note} In this work, when referring to a treedepth decomposition of a directed graph $G,$ e.g.,~a control-flow graph, we simply ignore the edge directions and treat $G$ as undirected. This is standard practice.

\paragraph{Computing Treedepth} Computing the treedepth of a general graph is NP-hard and hard to approximate~\cite{DBLP:conf/iwpec/BonnetN025,bodlaender1998rankings}. However, for every fixed $\t,$ a linear-time algorithm can decide whether an input graph $G$ has treedepth at most $\t$ and, if so, output a corresponding decomposition~\cite{DBLP:conf/icalp/ReidlRVS14,DBLP:conf/esa/NadaraPS22}. Highly optimized tools also use advanced heuristics to compute treedepth decompositions~\cite{DBLP:conf/iwpec/Strasser20}. We are interested specifically in treedepth decompositions of \emph{control-flow graphs}. Our bound in the next section is constructive and generates a decomposition with a single linear-time pass over the program's parse tree. Therefore, we do not rely on algorithms or tools for computing the treedepth of general graphs.

We note that treedepth is a stronger parameter than pathwidth and treewidth. More formally, we have the following lemma:

\begin{lemma} \label{lem:strong}
     For every connected graph $G$ on $N \geq 2$ vertices, we have $$\tw(G) + 1 \leq \pw(G) + 1 \leq \t(G) \leq (\tw(G) + 1) \cdot \lceil \lg_2 N \rceil.$$
Here, $\tw(G), \pw(G)$ and $\t(G)$ are the treewidth, pathwidth and treedepth of $G,$ respectively~\cite{nevsetvril2012bounded}. 
\end{lemma}

The lemma above shows that bounding treedepth is stronger than bounding pathwidth or treewidth. Moreover, combining its final inequality with the bounded-treewidth result of~\cite{thorup1998all,DBLP:journals/dam/KrauseLS20} immediately shows that the control-flow graph of a structured program has treedepth at most $8 \cdot \lceil \lg N \rceil,$ where $N$ is its number of vertices. In the next section, we establish a tighter and more general bound. We improve this result in two directions: (i)~we show that the treedepth of the CFG is at most $2 \cdot d + 2 \cdot \lceil \lg n \rceil + 1,$ where $d$ is the nesting depth and $n$ is the number of statements; and (ii)~our bound applies to a more general class of programs than~\cite{thorup1998all,DBLP:journals/dam/KrauseLS20}, because it supports labeled loops and \kw{break} and \kw{continue} statements. Many real-world programming languages, including Java, provide these constructs, so the earlier result does not apply directly to programs that use them~\cite{java}.

\section{Our Constructive Bound on the Treedepth of CFGs} \label{sec:sat-bound}

In this section, we first provide a linear-time algorithm that, given a structured program $P$ as input, outputs a treedepth decomposition $T(P)$ of the control-flow graph of $P.$ Our algorithm is a structural recursion that builds treedepth decompositions for each subprogram of $P$ based on the decompositions of smaller subprograms. 
We then analyze our algorithm and prove that the generated decomposition has a depth of at most $2 \cdot d(P) + 2 \cdot \lceil \lg n(P) \rceil + 1,$ where $d(P)$ is the nesting depth of $P$ and $n(P)$ is the number of statements in $P.$ Thus, our output serves as a constructive bound on the treedepth of $P$'s control-flow graph.

\paragraph{Notation} For any subprogram $Q$ of $P,$ we write $n(Q), d(Q), G(Q), T(Q)$ and $r(Q)$ to denote the number of statements in $Q,$ the nesting depth of $Q,$ the control-flow graph of $Q,$ the treedepth decomposition of $G(Q)$ generated by our algorithm, and the root node of this decomposition, respectively. 
 To clarify how we count statements, we provide a formal definition for $n(Q)$ below.

\paragraph{Number of Statements} We define the number of statements in a program or subprogram as follows:
$$
\begin{array}{rcl}
n(\kw{program}\ S\ \kw{margorp})
& = &
n(S)
\\
n(S_1\kw{;}S_2)
& = &
n(S_1) + n(S_2)
\\
n(\kw{if}\ B\ \kw{then}\ S_1\ \kw{else}\ S_2\ \kw{fi})
& = &
1 + n(S_1) + n(S_2)
\\
n(\kw{while}\ B\ \kw{do}\ S\ \kw{done})
& = &
1 + n(S)
\\
n(\alpha)
 = 
n(\kw{break}) = n(\kw{continue}) = n(\kw{return}) & = & 1
\end{array}
$$

\paragraph{Our Algorithm} We are now ready to provide our recursive algorithm that generates treedepth decompositions for the control-flow graphs of $P$ and its subprograms. For a subprogram $Q,$ our algorithm generates a treedepth decomposition $T(Q),$ rooted at $r(Q).$ For every subprogram, we also keep a pointer $r'(Q).$ If $r(Q)$ has a unique child, then $r'(Q)$ points to this child. Otherwise, $r'(Q) = r(Q).$
Here is how our algorithm handles each subprogram $Q:$

\paragraph{Base Cases} If $Q$ is empty, we return an empty decomposition. If $Q \in \{\alpha, \kw{break}_l,$ $\kw{continue}_l, \kw{return}\},$ then its control-flow graph $G(Q)$ has a single vertex $Q.$ Thus, our algorithm generates the trivial decomposition $T(Q)$ consisting of this one vertex and sets $r(Q) = r'(Q) = Q.$

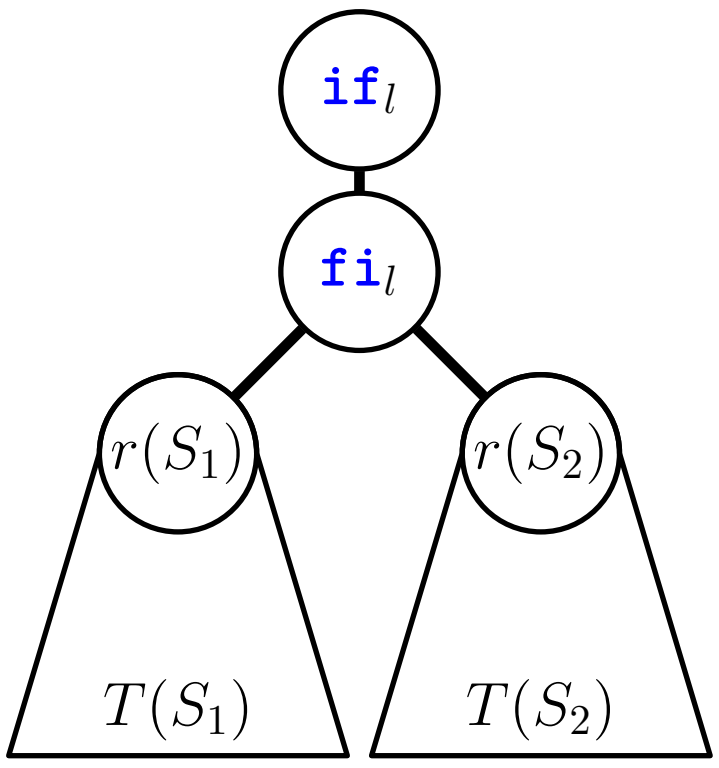
\begin{figure}[H]
    \centering
    \begin{tikzpicture}[
        scale=0.8,
        transform shape,
        vertex/.style={circle, draw=black, line width=1pt, minimum size=13mm,
            inner sep=0pt, font=\large\bfseries},
        tree edge/.style={black, line width=2pt},
        subtree/.style={
            draw=black,
            line width=1pt,
            line join=round
        },
        subtree label/.style={font=\large}
    ]
        \path[subtree]
            (-1.50,2.15)
            .. controls (-1.86,2.15) and (-2.15,1.86) .. (-2.15,1.50)
            -- (-2.90,-1.00) -- (-0.10,-1.00)
            -- (-0.85,1.50)
            .. controls (-0.85,1.86) and (-1.14,2.15) .. (-1.50,2.15);
        \path[subtree]
            ( 1.50,2.15)
            .. controls ( 1.14,2.15) and ( 0.85,1.86) .. ( 0.85,1.50)
            -- ( 0.10,-1.00) -- ( 2.90,-1.00)
            -- ( 2.15,1.50)
            .. controls ( 2.15,1.86) and ( 1.86,2.15) .. ( 1.50,2.15);

        \node[vertex] (if) at (0,4.50) {$\kw{if}_{l}$};
        \node[vertex] (fi) at (0,3.00) {$\kw{fi}_{l}$};
        \node[vertex] (r1) at (-1.50,1.50) {$r(S_1)$};
        \node[vertex] (r2) at ( 1.50,1.50) {$r(S_2)$};

        \draw[tree edge] (if) -- (fi);
        \draw[tree edge] (fi) -- (r1);
        \draw[tree edge] (fi) -- (r2);

        \node[subtree label] at (-1.50,-0.62) {$T(S_1)$};
        \node[subtree label] at ( 1.50,-0.62) {$T(S_2)$};
    \end{tikzpicture}\caption{Our construction of $T(\kw{if}_l\ B\ \kw{then}\ S_1\ \kw{else}\ S_2\ \kw{fi}_l)$ based on $T(S_1)$ and $T(S_2)$.}
    \label{fig:sat-conditional}
\end{figure}

\paragraph{Conditional Branching} Suppose $Q = \kw{if}_l\ B\ \kw{then}\ S_1\ \kw{else}\ S_2\ \kw{fi}_l.$
    Let $T(S_i)$ be the treedepth decomposition generated for $S_i$ and $r(S_i)$ be its root.
    The algorithm creates a tree $T(Q)$ in which the root is $r(Q) = \kw{if}_l,$ which has a single child $r'(Q) = \kw{fi}_l,$ which in turn has two children $r(S_1)$ and $r(S_2).$ Intuitively, we glue together the decompositions for $S_1$ and $S_2$ by adding $\kw{if}_l$ and $\kw{fi}_l$ to the top of the tree. See Figure~\ref{fig:sat-conditional}.

\begin{figure}[H]
    \centering
    \begin{tikzpicture}[
        scale=0.8,
        transform shape,
        vertex/.style={circle, draw=black, line width=1pt, minimum size=13mm,
            inner sep=0pt, font=\large\bfseries},
        tree edge/.style={black, line width=2pt},
        subtree/.style={
            draw=black,
            line width=1pt,
            line join=round
        },
        subtree label/.style={font=\large}
    ]
        \path[subtree]
            (0.00,2.15)
            .. controls (-0.36,2.15) and (-0.65,1.86) .. (-0.65,1.50)
            -- (-1.40,-1.00) -- (1.40,-1.00)
            -- (0.65,1.50)
            .. controls (0.65,1.86) and (0.36,2.15) .. (0.00,2.15);

        \node[vertex, font=\normalsize\bfseries] (while) at (0,4.50)
            {$\kw{while}_{l}$};
        \node[vertex, font=\normalsize\bfseries] (done) at (0,3.00)
            {$\kw{done}_{l}$};
        \node[vertex] (r) at (0,1.50)
            {$r(S)$};

        \draw[tree edge] (while) -- (done);
        \draw[tree edge] (done) -- (r);

        \node[subtree label] at (0,-0.62) {$T(S)$};
    \end{tikzpicture}\caption{Our construction of $T(\kw{while}_l\ B\ \kw{do}\ S\ \kw{done}_l)$ based on $T(S)$.}
    \label{fig:sat-loop}
\end{figure}
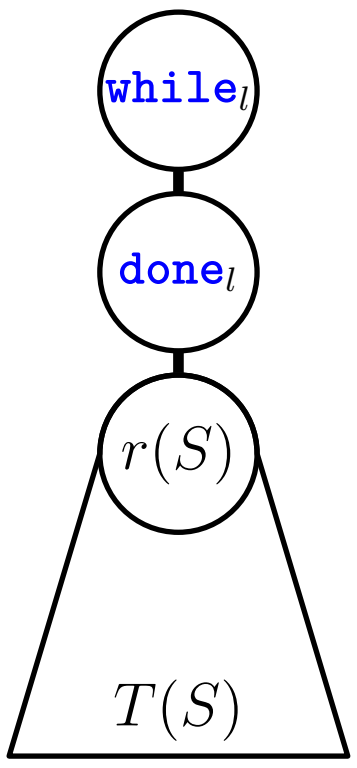

    \paragraph{Loops} The case where our subprogram is $Q= \kw{while}_l\ B\ \kw{do}\ S\ \kw{done}_l$ is similar. We create $T(Q)$ by having $r(Q) = \kw{while}_l$ as its root, with a single child $r'(Q) = \kw{done}_l,$ which in turn has a single child $r(S),$ i.e., the root of the treedepth decomposition of $S.$ See Figure~\ref{fig:sat-loop}.

    \paragraph{Sequential Composition} Suppose we have
    $$
    Q = S_1 \kw{;} S_2 \kw{;} \ldots \kw{;} S_k
    $$
    where each $S_i$ is not itself a sequential composition of smaller subprograms. We define the \emph{centroid} of $Q$ as the subprogram $S_c$ such that
         $\textstyle \sum_{i=1}^{c-1} n(S_i) \leq \frac{n(Q)}{2}$ and also
         $\textstyle \sum_{i=c+1}^{k} n(S_i) < \frac{n(Q)}{2}.$
    Intuitively, $S_c$ is the subprogram that divides $Q$ almost evenly based on the number of statements on each side. It is easy to verify that $c$ is unique.
    We can now see that
    $ Q = Q_1 \kw{;} S_c \kw{;} Q_2$ where 
    $Q_1 = S_1 \kw{;} \ldots \kw{;} S_{c-1}$ and
    $Q_2 = S_{c+1} \kw{;} \ldots \kw{;} S_k.
    $
    Based on this idea, we recursively define a \emph{centroid decomposition} $C(Q)$ for the subprogram $Q.$ If $k=1,$ then $C(Q)$ contains a single vertex labeled $1.$ Otherwise, the root of $C(Q)$ is labeled with the centroid index $c$ and has two subtrees, being centroid decompositions of $Q_1$ and $Q_2$ respectively. 
    
    \begin{figure}[H]
    \centering
    \begin{tikzpicture}[
        scale=0.8,
        transform shape,
        vertex/.style={circle, draw=black, text=black,
            line width=1pt, minimum size=8mm,
            inner sep=0pt, font=\large\bfseries},
        tree edge/.style={green!40!black, line width=2pt}
    ]
        \node[vertex] (v4) at (0, 1.5) {4};

        \node[vertex] (v2) at (-1.5, 0) {2};
        \node[vertex] (v6) at ( 1.5, 0) {6};

        \node[vertex] (v1) at (-2.25, -1.5) {1};
        \node[vertex] (v3) at (-0.75, -1.5) {3};
        \node[vertex] (v5) at ( 0.75, -1.5) {5};
        \node[vertex] (v7) at ( 2.25, -1.5) {7};

        \draw[tree edge] (v4) -- (v2);
        \draw[tree edge] (v4) -- (v6);
        \draw[tree edge] (v2) -- (v1);
        \draw[tree edge] (v2) -- (v3);
        \draw[tree edge] (v6) -- (v5);
        \draw[tree edge] (v6) -- (v7);
    \end{tikzpicture}\caption{The centroid decomposition $C(Q)$ of $Q = S_1 \kw{;} S_2 \kw{;} S_3 \kw{;} S_4 \kw{;} S_5 \kw{;} S_6 \kw{;} S_7,$ assuming $n(S_1) = \ldots = n(S_7).$}
    \label{fig:sat-centroid}
\end{figure} 

    Intuitively, the centroid decomposition of $Q$ tells us how to repeatedly and evenly break it down into smaller parts.
    For example, suppose $$Q = S_1 \kw{;} S_2 \kw{;} S_3 \kw{;} S_4 \kw{;} S_5 \kw{;} S_6 \kw{;} S_7$$ with all $S_i$'s having the same number of statements. Then, $Q$'s centroid is $S_4,$ the centroid of $Q_1 = S_1 \kw{;} S_2 \kw{;} S_3$ is $S_2,$ and the centroid decomposition of $Q$ is shown in Figure~\ref{fig:sat-centroid}.

\begin{figure}[t]
    \centering
    \begin{tikzpicture}[
        scale=0.8,
        transform shape,
        vertex/.style={circle, draw=black, line width=1pt, minimum size=13mm,
            inner sep=0pt, font=\large\bfseries},
        tree edge/.style={green!40!black, line width=2pt},
        subtree/.style={
            draw=black,
            line width=1pt,
            line join=round
        },
        subtree label/.style={font=\large}
    ]
        \path[subtree]
            (0.00,10.65)
            .. controls (-0.36,10.65) and (-0.65,10.36) .. (-0.65,10.00)
            -- (-1.80,6.15) -- (1.80,6.15)
            -- (0.65,10.00)
            .. controls (0.65,10.36) and (0.36,10.65) .. (0.00,10.65);

        \path[subtree]
            (-4.00,5.65)
            .. controls (-4.36,5.65) and (-4.65,5.36) .. (-4.65,5.00)
            -- (-5.80,1.15) -- (-2.20,1.15)
            -- (-3.35,5.00)
            .. controls (-3.35,5.36) and (-3.64,5.65) .. (-4.00,5.65);
        \path[subtree]
            (4.00,5.65)
            .. controls (3.64,5.65) and (3.35,5.36) .. (3.35,5.00)
            -- (2.20,1.15) -- (5.80,1.15)
            -- (4.65,5.00)
            .. controls (4.65,5.36) and (4.36,5.65) .. (4.00,5.65);

        \path[subtree]
            (-6.00,0.65)
            .. controls (-6.36,0.65) and (-6.65,0.36) .. (-6.65,0.00)
            -- (-7.80,-3.85) -- (-4.20,-3.85)
            -- (-5.35,0.00)
            .. controls (-5.35,0.36) and (-5.64,0.65) .. (-6.00,0.65);
        \path[subtree]
            (-2.00,0.65)
            .. controls (-2.36,0.65) and (-2.65,0.36) .. (-2.65,0.00)
            -- (-3.80,-3.85) -- (-0.20,-3.85)
            -- (-1.35,0.00)
            .. controls (-1.35,0.36) and (-1.64,0.65) .. (-2.00,0.65);
        \path[subtree]
            (2.00,0.65)
            .. controls (1.64,0.65) and (1.35,0.36) .. (1.35,0.00)
            -- (0.20,-3.85) -- (3.80,-3.85)
            -- (2.65,0.00)
            .. controls (2.65,0.36) and (2.36,0.65) .. (2.00,0.65);
        \path[subtree]
            (6.00,0.65)
            .. controls (5.64,0.65) and (5.35,0.36) .. (5.35,0.00)
            -- (4.20,-3.85) -- (7.80,-3.85)
            -- (6.65,0.00)
            .. controls (6.65,0.36) and (6.36,0.65) .. (6.00,0.65);

        \node[vertex] (r4) at (0,10.00) {$r(S_4)$};
        \node[vertex] (rp4) at (0,8.45) {$r'(S_4)$};

        \node[vertex] (r2) at (-4,5.00) {$r(S_2)$};
        \node[vertex] (rp2) at (-4,3.45) {$r'(S_2)$};
        \node[vertex] (r6) at ( 4,5.00) {$r(S_6)$};
        \node[vertex] (rp6) at ( 4,3.45) {$r'(S_6)$};

        \node[vertex] (r1) at (-6,0.00) {$r(S_1)$};
        \node[vertex] (rp1) at (-6,-1.55) {$r'(S_1)$};
        \node[vertex] (r3) at (-2,0.00) {$r(S_3)$};
        \node[vertex] (rp3) at (-2,-1.55) {$r'(S_3)$};
        \node[vertex] (r5) at ( 2,0.00) {$r(S_5)$};
        \node[vertex] (rp5) at ( 2,-1.55) {$r'(S_5)$};
        \node[vertex] (r7) at ( 6,0.00) {$r(S_7)$};
        \node[vertex] (rp7) at ( 6,-1.55) {$r'(S_7)$};

        \draw[line width=1pt] (r4) -- (rp4);
        \draw[line width=1pt] (r2) -- (rp2);
        \draw[line width=1pt] (r6) -- (rp6);
        \draw[line width=1pt] (r1) -- (rp1);
        \draw[line width=1pt] (r3) -- (rp3);
        \draw[line width=1pt] (r5) -- (rp5);
        \draw[line width=1pt] (r7) -- (rp7);

        \draw[tree edge] (rp4.west) to[out=210,in=90] (r2.north);
        \draw[tree edge] (rp4.east) to[out=330,in=90] (r6.north);
        \draw[tree edge] (rp2.west) to[out=215,in=90] (r1.north);
        \draw[tree edge] (rp2.east) to[out=325,in=90] (r3.north);
        \draw[tree edge] (rp6.west) to[out=215,in=90] (r5.north);
        \draw[tree edge] (rp6.east) to[out=325,in=90] (r7.north);

        \node[subtree label] at ( 0.00, 5.83) {$T(S_4)$};
        \node[subtree label] at (-4.00, 0.83) {$T(S_2)$};
        \node[subtree label] at ( 4.00, 0.83) {$T(S_6)$};
        \node[subtree label] at (-6.00,-4.17) {$T(S_1)$};
        \node[subtree label] at (-2.00,-4.17) {$T(S_3)$};
        \node[subtree label] at ( 2.00,-4.17) {$T(S_5)$};
        \node[subtree label] at ( 6.00,-4.17) {$T(S_7)$};
    \end{tikzpicture}\caption{The treedepth decomposition $T(Q)$ generated from the centroid decomposition $C(Q)$ of Figure~\ref{fig:sat-centroid}.}
    \label{fig:sat-sequential}
\end{figure}
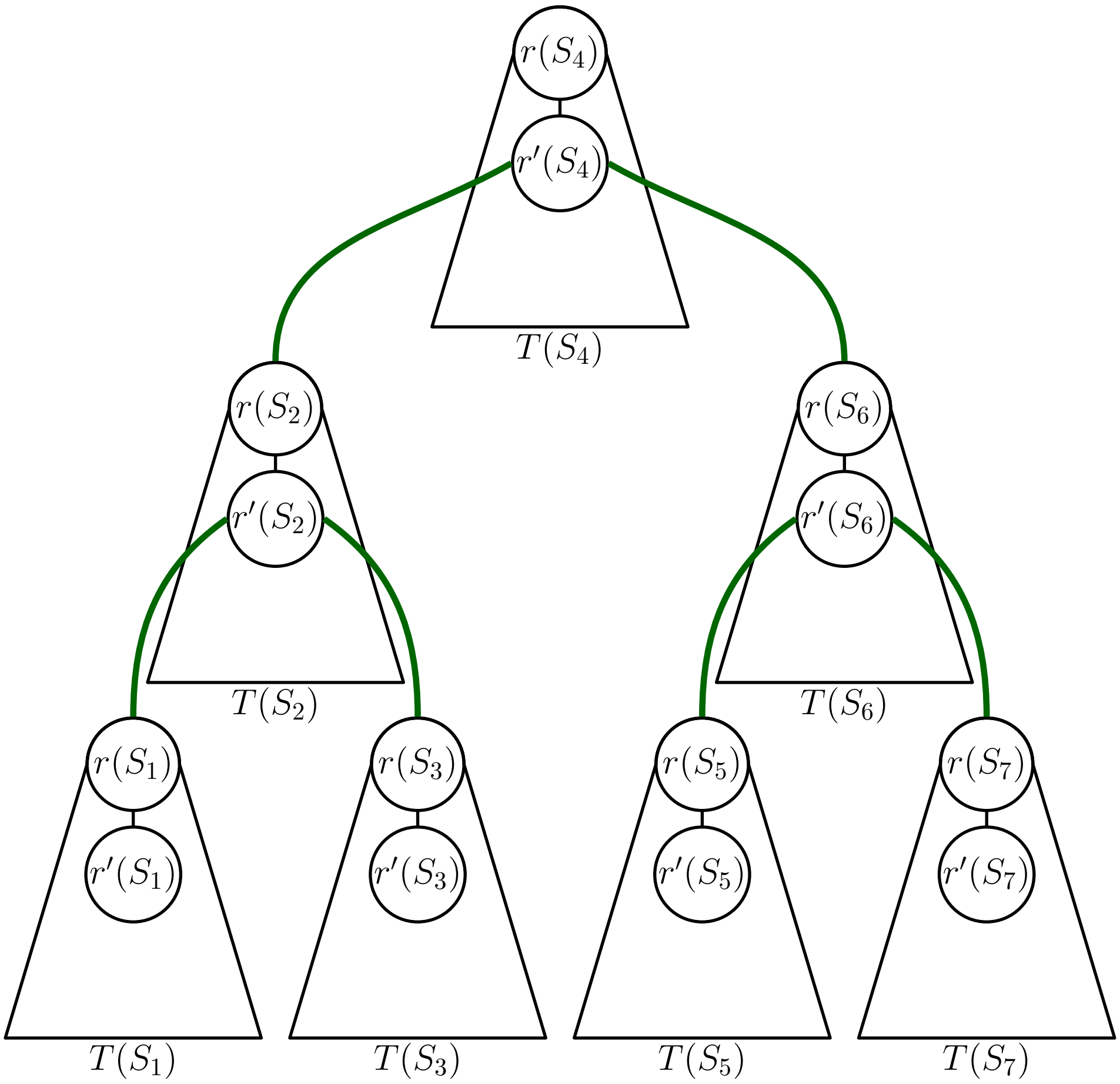

    Our algorithm uses the centroid decomposition $C(Q)$ to generate a treedepth decomposition $T(Q)$ for the control-flow graph of $Q.$ 
    The process is straightforward. We replace each vertex $i$ in $C(Q)$ with the two-vertex chain consisting of the root $r(S_i)$ of the treedepth decomposition of $S_i$ and its child $r'(S_i)$; that is, we put $r(S_i)$ and $r'(S_i)$ in place of $i.$ Note that $r'(S_i)$ retains its subtree and might also gain new children based on the structure of $C(Q).$ See Figure~\ref{fig:sat-sequential} for an example. If $r(S_i) = r'(S_i),$ we simply replace $i$ by $r(S_i).$

Finally, for $P = \kw{program}\ S\ \kw{margorp},$ we create the treedepth decomposition $T(P)$ by putting $\kw{program}$ at the root, $\kw{margorp}$ as its only child, and $r(S)$ as the only child of $\kw{margorp}.$ This is similar to our loop construction in Figure~\ref{fig:sat-loop}. This concludes our algorithm. We now analyze its correctness and runtime.

\begin{theorem}
    Given an input structured program $P,$ the algorithm above runs in linear time and produces a valid treedepth decomposition $T(P)$ of the control-flow graph $G(P)$.
\end{theorem}
\begin{proof}
    We consider every possible edge $e$ in the control-flow graph $G(P)$ and show that it is between an ancestor and a descendant in $T(P).$ Since we put $\kw{program}$ and $\kw{margorp}$ at the top of the tree, if one endpoint of $e$ is $\kw{program}$ or $\kw{margorp},$ then the other endpoint is one of its descendants. The same argument applies to any edge whose one endpoint is $\kw{if}_l, \kw{fi}_l, \kw{while}_l,$ or $\kw{done}_l$ and whose other endpoint is inside the loop or branch labeled $l.$ This includes edges for $\kw{break}_l$ and $\kw{continue}_l.$ The edge from $\kw{while}_l$ to $\kw{done}_l$ is covered by the fact that the latter is an immediate child of the former. The only remaining case is that of edges formed by sequential composition. Consider a subprogram $Q = S_1 \kw{;} S_2 \kw{;} \ldots \kw{;} S_k$ in which no $S_i$ is a sequential composition of smaller subprograms. For every $i < k,$ we have an edge from $\ext{S_i}$ to $\ent{S_{i+1}}.$ Recall the process of generating the centroid decomposition $C(Q).$ At every step, we pick a centroid index and divide the program at that point. If index $i$ is chosen as a centroid before index $i+1,$ then $i+1$ becomes a descendant of $i$ in $C(Q).$ Otherwise, $i$ becomes a descendant of $i+1$ in $C(Q).$ For example, in Figure~\ref{fig:sat-centroid}, $4$ is chosen as a centroid before $5$, so $5$ is in the subtree of $4.$ In either case, $i$ and $i+1$ are in an ancestor-descendant relationship in $C(Q)$ and, by construction, $\ext{S_i} = r'(S_i)$ and $\ent{S_{i+1}} = r(S_{i+1})$ are also in an ancestor-descendant relationship in $T(Q).$
    Finally, we refer to~\cite{della2019new,DBLP:journals/tc/EppsteinG11} for linear-time algorithms that construct the necessary centroid decompositions. The other steps of our algorithm also take linear time.
    
\end{proof}

\begin{theorem}
    Given an input program $P,$ the depth of the decomposition $T(P)$ generated by the algorithm above is at most $2 \cdot d(P) + 2 \cdot \lceil \lg n(P) \rceil + 1,$ where $d(P)$ is the nesting depth of $P$ and $n(P)$ is the number of statements in $P.$\footnote{For consistency, we set the number of statements and nesting depth of the empty subprogram to $0,$ and assume $\lceil \lg 0 \rceil = 0.$}
\end{theorem}
\begin{proof}
    Let $\delta(Q)$ be the depth of the decomposition $T(Q)$ generated for $Q.$ We use structural induction to show that for every subprogram $Q$ of $P,$ we have $\delta(Q) \leq 2 \cdot d(Q) + 2 \cdot \lceil \lg n(Q) \rceil + 1.$
    \begin{compactitem}
    \item As the base case, if $Q$ is empty or $Q \in \{\alpha, \kw{break}_l, \kw{continue}_l, \kw{return}\},$ then $\delta(Q) \leq 1$ and the inequality holds trivially.
    
    \item If $Q = \kw{while}_l\ B\ \kw{do}\ S\ \kw{done}_l,$ we have
    $$
    \begin{array}{rcl}
        \delta(Q) & = & 2 + \delta(S)
        \\
        & \leq & 2 + 2 \cdot d(S) + 2 \cdot \lceil \lg n(S) \rceil + 1\\
        & \leq & 2 + 2 \cdot (d(Q) - 1) + 2 \cdot \lceil \lg n(Q) \rceil + 1 = 2 \cdot d(Q) + 2 \cdot \lceil \lg n(Q) \rceil + 1.
    \end{array}
    $$
    The exact same reasoning applies to the case of $Q = \kw{program}\ S\ \kw{margorp}.$

    \item Similarly, if $Q = \kw{if}_l\ B\ \kw{then}\ S_1\ \kw{else}\ S_2\ \kw{fi}_l,$ then, by construction, 
    $$
    \begin{array}{rcl}
        \delta(Q) & = & 2 + \max\{\delta(S_1), \delta(S_2)\}
        \\
        & \leq & 2 + \max\{ 2 \cdot d(S_1) + 2 \cdot \lceil \lg n(S_1) \rceil + 1, 2 \cdot d(S_2) + 2 \cdot \lceil \lg n(S_2) \rceil + 1 \}\\
        & \leq & 2 + 2 \cdot (d(Q) - 1) + 2 \cdot \lceil \lg n(Q) \rceil + 1 = 2 \cdot d(Q) + 2 \cdot \lceil \lg n(Q) \rceil + 1.
    \end{array}
    $$
    \item The only remaining case is sequential composition. Let $
    Q = S_1 \kw{;} S_2 \kw{;} \ldots \kw{;} S_k,
    $
    in which none of the $S_i$'s are sequential compositions of smaller subprograms. Consider a root-to-leaf path $\pi$ in the treedepth decomposition $T(Q).$ See Figure~\ref{fig:sat-sequential}. We can break $\pi = \pi_1 \cdot \pi_2$ into two parts:
    \begin{compactitem}
        \item A prefix $\pi_1$ of the form $r(S_{i_1}), r'(S_{i_1}), r(S_{i_2}), r'(S_{i_2}), \ldots, r(S_{i_m}),$ which corresponds to the path $i_1, i_2, \ldots, i_m$ in the centroid decomposition $C(Q).$ In Figure~\ref{fig:sat-sequential}, $\pi_1$ is the shortest prefix of $\pi$ that contains all of its green edges;
        \item A suffix $\pi_2$ which starts at $r(S_{i_m})$ and goes to a leaf in $T(S_{i_m}).$
    \end{compactitem}
    Intuitively, each root-to-leaf path in the decomposition of $Q$ consists of a path in its centroid decomposition followed by a path in the decomposition of one of the subprograms $S_{i_m}$.

    There are at most $2 \cdot m - 1$ vertices in $\pi_1.$ Recall that in the centroid decomposition, the number of statements is cut in half or less at every level of the tree. Since $i_m$ appears at level $m$ in the centroid decomposition, by construction, we have $n(S_{i_m}) \leq \frac{n(Q)}{2^{m-1}}.$ Thus, by induction hypothesis, the number of vertices in $\pi_2$ is at most
    $2 \cdot d(S_{i_m}) + 2 \cdot \lceil \lg n(Q) - m + 1 \rceil + 1.$ Note that $r(S_{i_m})$ appears in both $\pi_1$ and $\pi_2.$ Therefore, the total number of vertices in $\pi$ is at most 
    $
    2 \cdot m - 1 + 2 \cdot d(S_{i_m}) + 2 \cdot \lceil \lg n(Q) - m + 1 \rceil + 1 - 1 \leq 2 \cdot d(Q) + 2 \cdot \lceil \lg n(Q) \rceil + 1.
    $
    \end{compactitem}
\end{proof}

\begin{corollary}
    The control-flow graph $G(P)$ of any structured program $P$ has a treedepth of at most $2 \cdot d(P) + 2 \cdot \lceil  \lg n(P) \rceil + 1,$ where $d(P)$ is the nesting depth of $P$ and $n(P)$ is the number of statements in $P.$
\end{corollary}

So far, we have proved a bound on the treedepth of CFGs of structured programs. In many SAT-based verification pipelines, including the CBMC-based pipeline used in our experiments in Section~\ref{sec:sat-exper}, a small number of Boolean variables are defined at each program statement. The SAT clauses then impose constraints that relate variables associated with the same or neighboring CFG vertices. Thus, the primal graph $G_F$ of the resulting SAT instance resembles the CFG $G$ and inherits its low-treedepth property. The following lemma formalizes this observation.

\begin{lemma}
    Given a (control-flow) graph $G=(V, E)$, suppose each vertex $v \in V$ has an associated set $X_v$ of Boolean variables, disjoint from those of other vertices, and let $k = \max_{v\in V} |X_v|$ be the maximum number of variables associated with any vertex. Suppose $F$ is a CNF formula over the variable set $X = \bigcup_{v \in V} X_v$ such that, for every two variables $x, y \in X$ that appear in the same clause $C,$ either there exists $v \in V$ such that $x, y \in X_v$ or there exist neighboring vertices $u, v \in V$ such that $x \in X_u$ and $y \in X_v.$ Then $\t(G_F) \leq k \cdot \t(G).$
\end{lemma}
\begin{proof}
    Let $T$ be a treedepth decomposition of $G.$ Replace every vertex $v$ in $T$ with a chain of at most $k$ vertices, one for every variable in $X_v.$ This yields a valid treedepth decomposition of $G_F.$
\end{proof}
The proof is constructive. Given a program $P$ and a SAT instance $F$ as above, we can first apply our algorithm to obtain a treedepth decomposition of the CFG of $P$ and then use the construction in the proof to obtain a decomposition of the primal graph of $F.$ In the sequel, we therefore focus on solving SAT instances given a treedepth decomposition of their primal graph $G_F$ as input.

\section{Our Treedepth-Guided CDCL Algorithm} \label{sec:sat-cdcl}

We now focus on exploiting treedepth in CDCL for SAT solving. We assume that the input consists of a CNF formula $F$ of length $m$ over $n$ variables $X = \{x_1, \ldots, x_n\}$, together with a treedepth decomposition $T$ of its primal graph $G_F.$ We denote the depth of the given decomposition by $\t.$

\paragraph{Decision Order in CDCL} Standard specifications of DPLL and CDCL are often nondeterministic: when a new decision is needed, they do not specify which variable to choose or which value ($\true$ or $\false$) to assign. Practical implementations select variables and values randomly or through heuristics.

\paragraph{Central Idea} We use the treedepth decomposition $T$ to guide CDCL by deriving a decision order from the decomposition. This is the only change needed to standard CDCL. We then show that the worst-case running time of treedepth-guided CDCL is linear in the input size and exponential in $\t.$

\paragraph{Our Variable Ordering} We perform a single depth-first search of the treedepth decomposition $T$ and list its variables (vertices) in visitation order. We first visit the root and then recursively visit its children from left to right. Let $\chi = \langle \chi_1, \ldots, \chi_n \rangle$ denote this order. It is a permutation of $X$ and is also the preorder of $T.$

\begin{figure}[H]
\centering
\begin{tikzpicture}[
    scale=0.8,
    transform shape,
    vertex/.style={circle, draw=black, line width=1pt, minimum size=8mm,
        inner sep=0pt, font=\large\bfseries},
    tree edge/.style={black, line width=2pt},
    shared edge/.style={red, line width=2pt},
    non-tree edge/.style={red, dash pattern=on 7pt off 3pt, line width=1pt}
]
    \node[vertex] (x1) at (0,0) {$x_1$};

    \node[vertex] (x2) at (-1.5,-1.5) {$x_2$};
    \node[vertex] (x6) at (1.5,-1.5) {$x_6$};

    \node[vertex] (x3) at (-1.5,-3) {$x_3$};
    \node[vertex] (x7) at (1.5,-3) {$x_7$};

    \node[vertex] (x4) at (-1.5,-4.5) {$x_4$};
    \node[vertex] (x5) at (1.5,-4.5) {$x_5$};

    \node[vertex] (x8) at (1.5,-6) {$x_8$};

    \draw[shared edge] (x1) -- (x2);
    \draw[shared edge] (x2) -- (x3);
    \draw[shared edge] (x3) -- (x4);
    \draw[shared edge] (x7) -- (x5);
    \draw[shared edge] (x5) -- (x8);

    \draw[tree edge] (x1) -- (x6);
    \draw[tree edge] (x6) -- (x7);

    \draw[non-tree edge] (x1) to[bend left=28] (x3);
    \draw[non-tree edge] (x2) to[bend right=28] (x4);
    \draw[non-tree edge] (x6) to[bend left=28] (x5);
    \draw[non-tree edge] (x7) to[bend left=28] (x8);
\end{tikzpicture}
\caption{A treedepth decomposition of the primal graph $G_F$ from Figure~\ref{fig:ex1}.}
\label{fig:td-example-1}
\end{figure}
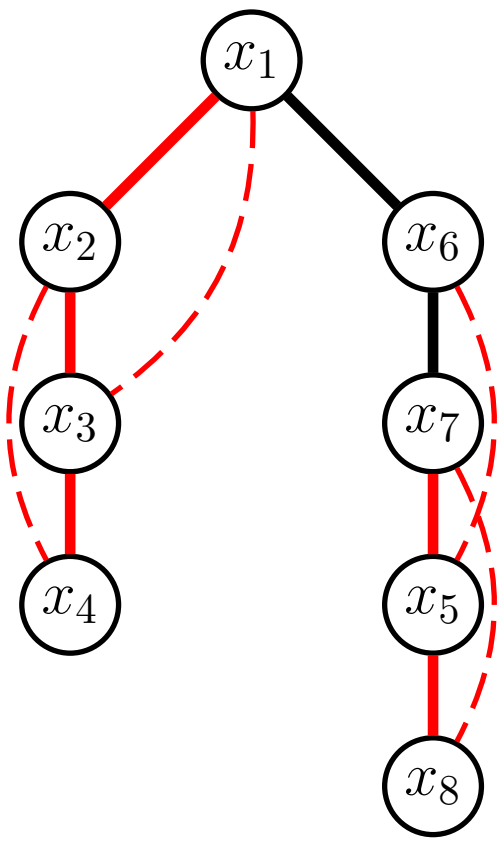

\begin{example} \label{ex-run3}
Continuing with Examples~\ref{ex-run1} and~\ref{ex-run2}, Figure~\ref{fig:td-example-1} shows a depth-$5$ treedepth decomposition $T$ of the primal graph $G_F$. Based on $T,$ our decision order is $\chi = \langle x_1, x_2, x_3, x_4, x_6, x_7, x_5, x_8 \rangle.$

\end{example}

\paragraph{Treedepth-Guided CDCL} Our algorithm is identical to standard CDCL except for variable selection. Whenever a new decision is required, we choose the first unassigned variable in $\chi$; that is, we pick the smallest $i$ such that $\chi_i$ is unassigned and assign a value to $\chi_i.$

The following is our central theorem in this section and the rest of the section will focus on proving it:

\begin{theorem} \label{theorem:td-time}
    The treedepth-guided CDCL algorithm above has a worst-case running time of $\mathcal{O}(m \cdot 2^\t \cdot p(\t)),$ where $m$ is the length of the input formula, $\t$ is the depth of the input decomposition, and $p$ is a polynomial.
\end{theorem}

\paragraph{Ancestor and Descendant Sets} Let $x \in X$ be a variable (vertex) in $T.$ We denote the set of ancestors of $x$ by $\anc(x)$ and the set of descendants of $x$ by $\dec(x).$ These sets both include $x$ itself.

\begin{lemma} \label{lemma:down-propagation}
   Consider the implication graph $I$ at any point during the execution of our treedepth-guided CDCL algorithm. Suppose that $y$ is a root vertex in $I$ that can reach a vertex $x$ via a path in $I.$ Then, $y \in \anc(x).$
\end{lemma}
\begin{proof}
    The root vertex $y$ has no incoming edges in $I$, so its value was assigned by a decision. Consider a path $\pi$ of the form $y = \pi_0, \pi_1, \ldots, \pi_k = x$ in $I.$ Since every edge of $\overline{I}$ is also an edge of the primal graph $G_F$, each $\pi_i$ is either an ancestor or a descendant of $\pi_{i+1}$ in $T.$ We prove that $y$ is an ancestor of every $\pi_i.$ The vertex $\pi_1$ cannot be an ancestor of $y = \pi_0$, because $y$ is decided only after all its ancestors have been assigned. Thus, $\pi_1 \in \dec(y).$ Now suppose inductively that $\pi_i \in \dec(y).$ If $\pi_{i+1} \in \dec(\pi_i)$, then $\pi_{i+1} \in \dec(y).$ Otherwise, $\pi_{i+1} \in \anc(\pi_i).$ However, $\pi_{i+1}$ cannot be a proper ancestor of $y$, because it was unassigned when $y$ was decided. Thus, $\pi_{i+1}$ lies on the path between $\pi_i$ and $y$ in $T$, and therefore $\pi_{i+1} \in \dec(y).$
\end{proof}

\begin{example}
    In Example~\ref{ex-run1}, the root vertex $x_1$ can reach $x_4$ in the implication graph $I$ (Figure~\ref{fig:ex1}, right). In the treedepth decomposition $T$ of Figure~\ref{fig:td-example-1}, $x_1$ is an ancestor of $x_4.$
\end{example}

\begin{lemma} \label{lemma:leaf-to-root}
    Let $C'$ be a clause learned by our treedepth-guided CDCL algorithm and let $X_{C'}$ be the set of variables appearing in $C'.$ There exists a variable $x$ such that $X_{C'} \subseteq \anc(x).$ Also, after adding $C'$ to our formula $F$, the treedepth decomposition $T$ remains valid for the primal graph of the updated formula $F \land C'$.
\end{lemma}
\begin{proof}
    Suppose that the clause $C'$ was learned because a conflict violated an existing clause $C.$ Let $X_C$ be the set of variables in $C.$ Every pair of these variables is adjacent in the primal graph $G_F$ and is therefore in an ancestor-descendant relationship in $T.$ Let $x \in X_C$ be the lowest variable in $X_C$, i.e., the one farthest from the root of $T.$ We have $X_C \subseteq \anc(x).$ Now consider a decision variable $y$ that contributed to the violation of $C.$ Then $y$ has a path to some $x' \in X_C$ in the implication graph $I.$ By Lemma~\ref{lemma:down-propagation}, $y \in \anc(x') \subseteq \anc(x).$

    Finally, consider two variables $y, y' \in X_{C'}.$ Since they are both ancestors of $x,$ one of them has to be an ancestor of the other. Thus, adding $C'$ to the formula only adds edges between pairs of vertices $y, y'$ that were already ancestor-descendant in $T.$ Hence, $T$ is a valid treedepth decomposition for both $G_F$ and $G_{F \land C'}.$
\end{proof}

\begin{example}
    In Example~\ref{ex-run2}, the violated clause was $C_6 = (\neg x_5 \lor \neg x_7 \lor \neg x_8).$ Note that all the variables in this clause are in a path in $T$ (Figure~\ref{fig:td-example-1}). The lowest variable is $x_8.$ We then learned the clause $C_7 = (x_6 \lor \neg x_7).$ Both variables in this clause are ancestors of $x_8$ in Figure~\ref{fig:td-example-1}.
\end{example}

\begin{corollary}
    Our treedepth-guided CDCL algorithm learns at most $\mathcal{O}(n \cdot 3^\t)$ new clauses.
\end{corollary}
\begin{proof}
    Consider the root-to-leaf paths in $T.$ There are $\mathcal{O}(n)$ such paths, each containing at most $\t$ vertices. By Lemma~\ref{lemma:leaf-to-root}, the variables of every learned clause lie entirely on one of these paths. Each of the at most $\t$ variables on a path can be absent from the learned clause or appear positively or negatively. Thus, at most $3^\t$ distinct clauses can be learned for each path.
\end{proof}

\begin{corollary}
    The treedepth-guided CDCL algorithm runs in time $\mathcal{O}(m \cdot 3^\t \cdot p(\t)),$ where $m$ is the length of the formula $F$, $\t$ is the depth of the decomposition $T$, and $p$ is a polynomial.
\end{corollary}

The corollary already establishes a polynomial worst-case running time for SAT instances of bounded treedepth $\t.$ We now derive a tighter bound with better dependence on $\t.$

\paragraph{Notation} Let $\sigma$ be a partial assignment and $Y \subseteq X$ be a set of variables. We write $\sigma_{|Y}$ for the restriction of $\sigma$ to $Y.$

\begin{lemma} \label{lemma:twot}
    Each time the treedepth-guided CDCL algorithm assigns a value to a variable $x$, either by decision or propagation, the restricted assignment $\sigma_{|\anc(x)}$ differs from every such restricted assignment previously observed when $x$ was assigned. In other words, the algorithm never tries the same assignment to the ancestors of $x$ twice.
\end{lemma}
\begin{proof}
    We prove this by a top-down induction on $T.$ The lemma trivially holds if $x$ is the root of $T.$ Suppose $x$ is not the root. Consider the partial assignment $\sigma$ when $x$ is just assigned. If $x$ were assigned by propagation, by Lemma~\ref{lemma:down-propagation}, the last decision was made at an ancestor $y$ of $x.$ Thus, the same $\sigma_{|\anc(y)}$ will never be seen again in the future. If $x$ were decided, then, following the decision order $\chi,$ our treedepth-guided CDCL will move to the subtree of $x.$ We have two cases: either (i)~CDCL successfully assigns values to every descendant of $x$, or (ii)~it fails to do so. In case (i), CDCL goes to a vertex to the right of $x,$ i.e., after $x$ and its ancestors and descendants according to the order $\chi,$ for the next decision and never returns to $x,$ unless a decision made at one of the ancestors of $x$ is reversed. However, this would mean that the value of $\sigma_{|\anc(x)}$ will also change. In case (ii), CDCL learns a new clause $C'$ whose variables are all among the ancestors of $x.$ In other words, it learns that the current assignment to $\anc(x),$ or a subset of it, cannot be extended to a model and does not try it again. This also guarantees that we will not see the same restricted assignment $\sigma_{|\anc(x)}$ again.
\end{proof}

Our main theorem is now a simple corollary of Lemma~\ref{lemma:twot}.

\begingroup
\renewcommand{\proofname}{Proof of Theorem~\ref{theorem:td-time}}
\begin{proof}
    For each variable $x$, there are at most $2^\t$ possible restricted assignments $\sigma_{|\anc(x)}.$ By Lemma~\ref{lemma:twot}, each occurs at most once when $x$ is assigned. Thus, each variable is assigned at most $2^\t$ times, and the execution contains at most $n \cdot 2^\t$ variable assignments. Each original or learned clause contains at most $\t$ variables because its variables form a clique in the primal graph and therefore lie on an ancestor chain in $T.$ With standard CDCL data structures, propagation and conflict analysis process each relevant literal occurrence with at most polynomial overhead in $\t.$ Summing this work over the input formula and all assignments yields $\mathcal{O}(m \cdot 2^\t \cdot p(\t))$ time.
\end{proof}
\endgroup

\section{Experimental Results}\label{sec:sat-exper}

In this section, we compare our treedepth-guided CDCL method with the widely used CDCL-based SAT solver \minisat~\cite{een-sorensson-minisat}. Our experiments use SAT instances obtained from verification benchmarks in \svcomp~\cite{svcomp2026,svcomp2026-artifact}.

\paragraph{Implementation}
We implemented our algorithms for constructing treedepth decompositions and decision orders in Python and integrated them into \minisat~2.2~\cite{een-sorensson-minisat}. Our tool is open source and publicly available at
\url{https://anonymous.4open.science/status/solvefast}.
The same link also contains detailed experimental results for each instance.

\paragraph{Benchmarks}
We used the \svcomp~2026 ReachSafety tasks~\cite{svcomp2026,svcomp2026-artifact}. The dataset contains
15,148 task entries from 14 categories: Arrays, BitVectors, Combinations,
ControlFlow, ECA, Floats, Hardness, Hardware, Heap, Loops, ProductLines,
Recursive, Sequentialized, and XCSP. We used the well-known bounded model checker CBMC
6.10~\cite{kroening-tautschnig-cbmc} to obtain SAT instances for each task.
For each task, CBMC was called with \texttt{--unwind} $k$, \texttt{--slice-formula}, and
\texttt{--dimacs} flags. Here, $k$ is the number of unwindings applied by CBMC. We evaluated both $k=2$ and $k=5$.

\paragraph{Obtaining Treedepth Decompositions}
We constructed the decompositions from CBMC's unwound static single assignment (SSA) representation and the generated CNF formula. We extended CBMC to record clause provenance, associating emitted clauses with their originating SSA steps. Loop and conditional nesting were recovered from CBMC's GOTO representation and mapped to the unwound steps using source locations. We then built an intermediate tree by recursively processing the nested regions and combining straight-line sequences and unwound loop iterations through balanced splitting.

To obtain a decomposition of the primal graph $G_F$, we assigned each Boolean variable a home at the lowest common ancestor of the steps owning clauses in which it occurs. Missing homes were inferred through clause co-occurrences, while conflicting homes were promoted to common ancestors. At each home, variables connecting to deeper homes were arranged into an interface chain. The remaining variables were grouped by clause connectivity, with each component forming a separate chain below the interface. Finally, we checked that the variables of every clause lie on a single ancestor--descendant path, thereby validating the resulting treedepth decomposition. Both the construction and validation operated directly on the clause representation, without explicitly constructing $G_F$.

\paragraph{Baseline}
We compare our treedepth-guided CDCL algorithm against \minisat, which includes CDCL together with further improvements and heuristics. We did not disable any of its heuristics; we only injected our treedepth-based variable ordering into \minisat's CDCL implementation. Both \minisat\ and our approach received exactly the same CNF formulas as input. Our approach additionally received the treedepth decomposition.

\paragraph{Machine}
All experiments were performed on a machine with 20 cores and 32 GB of
RAM, equipped with a 12th Gen Intel\textregistered{} Core\texttrademark{} i7-12700 processor and running
Ubuntu 24.04.4 LTS.
We used a timeout of $60$ seconds for each run of CBMC, our approach, and \minisat.

\begin{figure}[H]
    \centering
    \begin{minipage}[t]{0.49\textwidth}
        \centering
        \includegraphics[width=\linewidth]{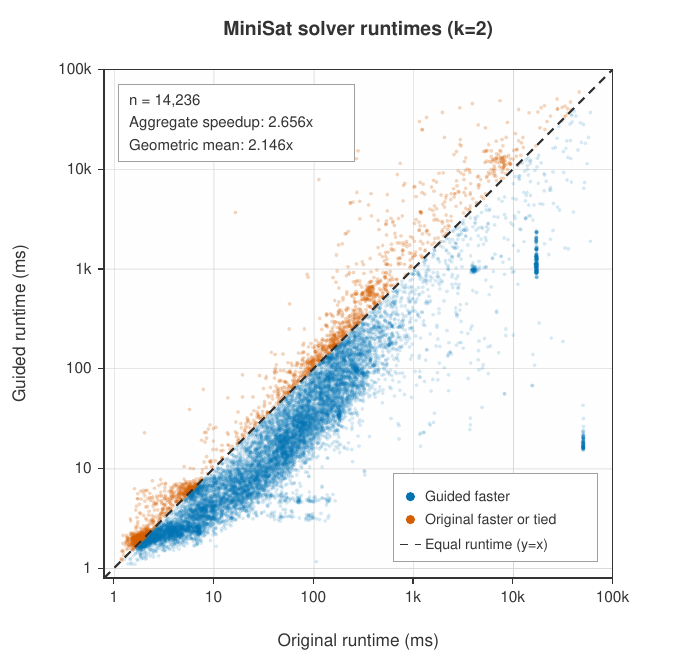}
        \small (a) $k=2$.
    \end{minipage}\hfill
    \begin{minipage}[t]{0.49\textwidth}
        \centering
        \includegraphics[width=\linewidth]{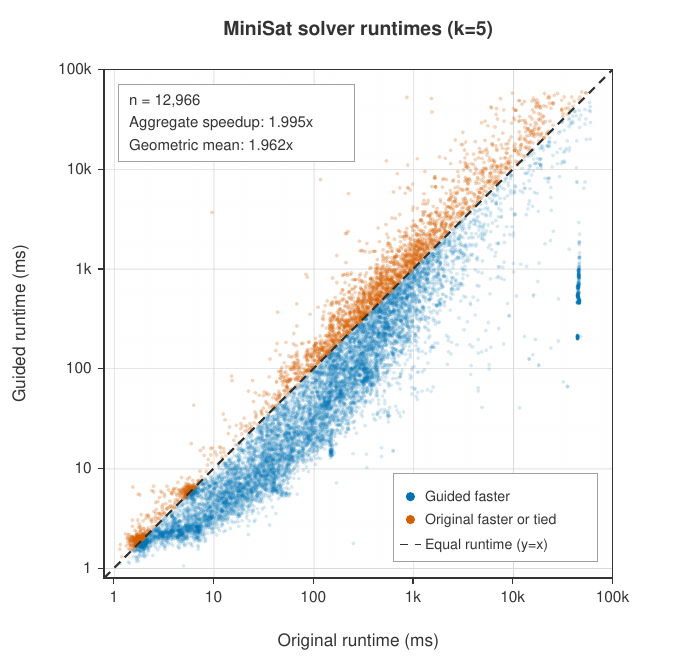}
        \small (b) $k=5$.
    \end{minipage}
    \caption{Scatter plot of runtimes on each instance.}
    \label{fig:runtime-comparison}
\end{figure}

\paragraph{Runtimes}
Figure~\ref{fig:runtime-comparison} compares the runtimes of our approach and \minisat\ in a scatter plot. Points below the diagonal correspond to
instances on which our treedepth-guided solver is faster than the original
solver.
Table~\ref{tab:category-speedup} provides a summary comparison of the runtimes in each benchmark category.
The reported values are the total runtimes of each approach, from launch to termination. For our algorithm, this includes the time spent parsing the program, generating the treedepth decomposition, and solving the SAT instance. For both approaches, we exclude the time CBMC spent generating the input SAT instances. CBMC timed out on some tasks. Therefore, we compare only tasks for which CBMC generated an instance and \minisat\ completed within the respective time limits.

\paragraph{Aggregate Statistics} For the tasks with $k=2$, the average treedepth was 20.91. The
original solver took an average of 1,079.94\,ms, while our treedepth-guided solver took an
average of 406.60\,ms, for a ratio of 2.656. The median times are 48.10\,ms and 16.50\,ms, respectively. For $k=5$, the average treedepth was 85.64. The
original solver took an average of 2,163.15\,ms, while our treedepth-guided solver
took an average of 1,084.24\,ms, giving a speedup ratio of 1.995. The
corresponding median times are 144.42\,ms and 61.86\,ms.

\begin{table}[H]
\caption{Aggregate speedup by benchmark category. The columns labeled $k=2$
and $k=5$ report aggregate speedups at the corresponding unwind bounds. Each ratio is the runtime of \minisat\ divided by that of our approach. $\#$ denotes the number of instances.}
\label{tab:category-speedup}
\centering
\small
\begin{tabular}{|l|r|r|r|r|}
\hline
\multirow{2}{*}{Category} & \multicolumn{2}{c|}{$k=2$} & \multicolumn{2}{c|}{$k=5$} \\
\cline{2-5}
& $\#$ & Ratio & $\#$ & Ratio \\
\hline
Arrays         &   544 & 2.57 &   523 & 3.24 \\
BitVectors     &    83 & 1.53 &    83 & 3.18 \\
Combinations   &   657 & 7.49 &   446 & 25.57 \\
ControlFlow    &   153 & 1.70 &   151 & 2.49 \\
ECA            & 1,254 & 6.57 &   497 & 3.19 \\
Floats         & 1,008 & 0.99 &   990 & 1.20 \\
Hardness       & 6,714 & 1.12 & 6,516 & 0.90 \\
Hardware       & 1,158 & 2.38 & 1,155 & 4.34 \\
Heap           &   591 & 5.22 &   579 & 4.59 \\
Loops          &   860 & 2.36 &   849 & 1.24 \\
ProductLines   &   597 & 8.69 &   597 & 6.90 \\
Recursive      &   194 & 3.10 &   190 & 0.82 \\
Sequentialized &   324 & 4.30 &   291 & 4.47 \\
XCSP           &    99 & 1.04 &    99 & 1.04 \\
\hline
\end{tabular}
\end{table}

\paragraph{Discussion}
In summary, our treedepth-guided algorithm approximately halves the runtime of \minisat. The speedup factor is 2.656 for $k=2$ and
1.995 for $k=5$.

We also observe that the benefit of using treedepth depends on formula size. For a small CNF, the original
solver can finish before the structural guidance has an opportunity to reduce
the search effort enough to offset its cost. The guided pipeline must
additionally analyze the CFG, construct and validate the treedepth decomposition,
export its preorder, and load that order into the solver. These are largely
fixed preprocessing costs,
so for small formulas it is preferable to use the original solver. As the CNF
becomes larger and SAT search dominates the total runtime, the reduction in
search enabled by the guided order has more opportunity to amortize the
construction overhead and yield a practical benefit.

\clearpage
\section{Summary} \label{sec:sat-conclusion}

This chapter showed how the structural sparsity of programs can be carried through a SAT-based verification pipeline and exploited directly by a CDCL solver. We first gave a linear-time, syntax-directed algorithm for constructing a treedepth decomposition of the control-flow graph of a structured program. The construction handles sequential composition, conditional branches, labeled loops, and \kw{break} and \kw{continue} statements. For a program $P$ with $n(P)$ statements and nesting depth $d(P)$, the resulting decomposition has depth at most $2 \cdot d(P) + 2 \cdot \lceil \log n(P) \rceil + 1$. This provides a constructive treedepth bound rather than merely establishing the existence of a shallow decomposition.

We then connected this program structure to the primal graph of a SAT encoding. Under the natural locality condition that each program point contributes at most $k$ variables and clauses relate variables belonging to the same or adjacent program points, the SAT instance has treedepth at most $k$ times that of the control-flow graph. Given the resulting decomposition, our treedepth-guided CDCL algorithm orders decision variables by a preorder traversal while retaining unit propagation, clause learning, and nonchronological backtracking. The analysis shows that every learned clause is confined to an ancestor chain and therefore preserves the validity of the decomposition. It also shows that the solver never revisits the same assignment to the ancestors of a variable. Consequently, a formula of length $m$ with a decomposition of depth $\t$ is solved in $\mathcal{O}(m \cdot 2^{\t} \cdot p(\t))$ time for a polynomial $p$, making the algorithm fixed-parameter tractable in treedepth and linear in the formula size for every fixed $\t$.

Finally, we implemented the decision strategy as an extension of \minisat\ and evaluated it on 15,148 \svcomp\ 2026 ReachSafety tasks from 14 categories. We constructed and validated the primal-graph decompositions directly from CBMC's unwound SSA representation and clause provenance, as described in Section~\ref{sec:sat-exper}. After applying the SAT-generation and timeout criteria from that section, we compared 14,236 instances for unwind bound $k=2$ and 12,966 for $k=5$. The average treedepths were 20.91 and 85.64, respectively. For $k=2$, the mean runtimes were 1,079.94\,ms for \minisat\ and 406.60\,ms for the guided solver, a ratio of 2.656; the respective medians were 48.10\,ms and 16.50\,ms. For $k=5$, the means were 2,163.15\,ms and 1,084.24\,ms, a ratio of 1.995, and the medians were 144.42\,ms and 61.86\,ms.

These experiments show that structural guarantees can coexist with practical conflict learning, although the gains are not uniform. Decomposition overhead can outweigh the search savings on small or easy formulas. The guarantee also requires a local SAT encoding and a sufficiently shallow decomposition. Within this setting, the method combines decomposition-based worst-case guarantees with practical CDCL.

\newpage

\chapter{Discussion and Conclusion}
\label{chp:conclusion}

\section{Discussion}
\label{sec:discussion}

The chapters of this thesis address different problems in program analysis and compiler optimization, but they follow a common methodology. We first identify structural properties of programs that are small in practice, express these properties through graph or syntactic parameters, and then design algorithms whose expensive part depends primarily on those parameters. This viewpoint separates the unavoidable worst-case difficulty of a problem from the structure of the instances encountered in practice.

\subsection{Structural Parameters as Algorithmic Interfaces}

Treewidth, treedepth, nesting depth, and branching factor play complementary roles throughout the thesis. Treewidth captures the local decomposability of control-flow graphs, while treedepth captures a stronger hierarchical structure that is useful for call graphs and SAT instances. Nesting depth and branching factor describe syntactic structure directly and can therefore be obtained without solving a general graph-decomposition problem. Treating these parameters as algorithmic interfaces makes it possible to reuse related decomposition techniques across shortest-path queries, algebraic program analysis, function merging, and SAT-based verification.

The results also illustrate that the choice of parameter matters. A parameter must be sufficiently expressive to support an efficient algorithm, but it must also remain small on the intended inputs. Stronger parameters can yield simpler or faster algorithms, whereas weaker parameters apply to broader classes of programs. The algorithms in this thesis expose these tradeoffs explicitly through their running-time bounds.

\subsection{Connecting Theory and Practice}

Parameterized analysis provides worst-case guarantees without discarding practical considerations. The shortest-path and algebraic-program-analysis algorithms separate preprocessing from query answering, which is advantageous when many queries are issued on the same program. The function-merging results identify the precise structural sources of combinatorial difficulty and guide an implementation that explores profitable reorderings. The SAT results similarly combine a decomposition-based guarantee with conflict-driven clause learning, a method that is effective in modern solvers.

These results depend on structural assumptions that should be measured rather than taken for granted. Decomposition quality, the cost of algebraic operations, the number of queries, and the sizes of the relevant parameters all influence practical performance. Consequently, an implementation should expose these quantities and retain a conventional fallback when the input does not exhibit the expected structure.

\section{Future Directions}
\label{sec:future}

Several directions could extend the results of this thesis. First, the shortest-path and algebraic-program-analysis data structures could be made incremental so that local changes to a program do not require complete preprocessing. This would make the techniques more suitable for interactive development environments and continuously evolving codebases.

Second, future tools could select structural parameters and decompositions automatically. A portfolio approach could measure treewidth, treedepth, nesting depth, and branching factor, estimate the corresponding algorithmic costs, and choose between a parameterized algorithm and a conventional baseline for each input.

Third, the function-merging approach could be integrated with broader compiler optimization pipelines. In particular, profile information, richer semantic equivalence checks, and the joint selection of function pairs and branch reorderings may improve both scalability and code-size reduction.

Finally, the treedepth-guided SAT approach could be evaluated with additional encodings, solvers, and benchmark families. Combining structural branching rules with established restart, clause-deletion, and variable-selection heuristics may retain the theoretical guarantee while improving performance on instances whose structure is only partially captured by treedepth.

\section{Conclusion}
\label{sec:conclusion}

This thesis developed parameterized algorithms for static program analysis and compiler optimization by exploiting structural properties of programs. After establishing the required foundations in graph theory and parameterized complexity, we presented an on-demand shortest-path data structure for graphs of bounded treewidth. We then used related decomposition techniques to accelerate intraprocedural and interprocedural algebraic program analysis, separating a one-time preprocessing phase from efficient source--target queries.

For compiler optimization, we formulated function merging with branch reordering and analyzed its complexity with respect to branching factor and nesting depth. The resulting algorithms and lower bounds clarify when the additional flexibility of reordering can be obtained efficiently. For SAT-based software verification, we established a constructive treedepth bound for structured programs and developed a treedepth-guided conflict-driven clause learning algorithm whose running time is linear in the instance size for bounded treedepth.

Taken together, these contributions demonstrate that structural parameterization is a useful bridge between theoretical guarantees and practical algorithms. By identifying the aspects of program structure that govern complexity, we can design methods that remain rigorous in the worst case while taking advantage of the regularity present in real software.

\newpage

\phantomsection

 \newpage

\end{document}